%% file: main.tex
\documentclass[a4paper]{article}
\input{entete}

\title{Metabolic pathway analysis for steady\hyp{}state models of cellular growth in the presence of biological constraints}
\author{Philippe Dague\\ \small{philippe.dague@universite-paris-saclay.fr}}
\date{
 LMF, Université Paris-Saclay, CNRS,  ENS Paris-Saclay \\91190 Gif-sur-Yvette, France}

\begin{document}
\maketitle

\begin{abstract}
Metabolic pathway analysis is a key method to study metabolism in its steady state (i.e., for constant concentrations of all internal molecular species) and null cellular growth (or, in practice, cellular growth approximated by the rate of an added virtual biomass reaction), which depends only on the stoichiometry of the metabolic reactions. The concept of elementary vectors  (\evs) plays a major role in this analysis of a network in terms of its non\hyp{}decomposable (without cancellation) pathways. The supports of the \evs contain, in particular, those of the elementary flux modes (\efms), which are the support\hyp{}minimal pathways, and \evs coincide with \efms when the only flux constraints are given by the irreversibility of certain reactions. Nevertheless, practical use of both \efms and \evs has been hampered by the combinatorial explosion of their number in large systems. In addition, if \evs give the possible pathways in a steady state, the real pathways are limited by biological constraints, such as thermodynamic or, more generally, kinetic constraints, and regulatory constraints issued from gene control. Taking these constraints into account from the beginning of the analysis is a way to both provide real solutions and target genome\hyp{}scale systems.  In~\cite{Dague2021}, we provided results on the mathematical structure and geometrical characterization of the flux solution space (which is no longer a convex polyhedral cone or a convex polyhedron) in the presence of such biological constraints and revisited the concept of \efms and \evs in this framework. Recent studies~\cite{deGroot2020,Muller2021,Muller2022} have extended the classical metabolic pathway analysis to the case of positive cellular growth, in the presence of cellular steady\hyp{}state self\hyp{}fabrication, which requires a cell to synthesize all of its components, including metabolites, enzymes, and ribosomes, in proportions that match its own composition. These studies generalize \evs to elementary growth modes (\egms), and elementary growth vectors (\egvs) in the presence of additional inhomogeneous linear constraints on fluxes and concentrations (defined then for a given growth rate)  that depend only on stoichiometry (and growth rate for \egvs). The situation is nevertheless quite different from that in the case of null growth: in the latter case, the concentrations of the metabolites are independent and can be imposed or assumed to act as a free parameter; in the case of positive growth, the concentrations of all internal species (metabolites, enzymes, ribosomes) are fixed, as is the growth rate too, by each solution flux.  Introducing kinetic constraints in the models of self\hyp{}fabrication is done in the form of either complete kinetic models if available or semi\hyp{}kinetic models that are constraint\hyp{}based models where only capacity constraints (bounds on the kinetics) are expressed. In kinetic models, the concentrations of cell components, in turn, affect the rates of metabolism and biosynthesis, and hence the growth rate. The studies in question describe all phenotypes that resolve this circular problem and, in the case of complete kinetic models, bring results concerning growth rate maximization. Actually, moving from the flux space to the space of ribosome fractions (allocated to the synthesis of each enzyme and the ribosome itself), at given metabolite concentration and growth rate, they show that the solutions in this new space, called growth states (\gss), constitute a polyhedron, whose vertices, which are also its support\hyp{}minimal vectors, are called elementary growth states (\egss), and that the maximum growth rate is attained at an \egs (to be compared to the classical enzyme allocation problem of the null cellular growth case, where it is known that the specific flux of any given reaction, so in particular the growth rate mimicked by the biomass reaction flux, attains its maximum at an \efm). In this article, we revisit and extend the results of~\cite{Dague2021} to the case of positive cellular growth by drawing on~\cite{deGroot2020,Muller2021,Muller2022}, precising the structure of the flux solution space and the characterization and computation of \egms and \egvs in the presence of thermodynamic or kinetic constraints, as well as the relationship with the ribosome fraction solution space and the \egss in the presence of complete kinetic models (possibly augmented by linear constraints on fluxes and concentrations). We also demonstrate a new result establishing a relationship between network autocatalysis and kinetics. Then, we generalize to a positive growth rate the results of~\cite{Dague2021} about the structure of the flux solution space in the presence of regulatory constraints expressed by a general Boolean constraint, as a disjoint union of semi\hyp{}open polyhedral cones or polyhedra, and provide algorithms to compute the new \efms and \swndvs (support\hyp{}wise non\hyp{}decomposable vectors, corresponding to pathways which cannot be decomposed into pathways involving fewer reactions) which appear with these constraints. Finally, we show how these results extend to the case of mixed constraints, thermodynamic or kinetic, and regulatory. This article thus constitutes both a research paper, refining and extending several results of~\cite{deGroot2020,Muller2021,Muller2022} concerning kinetics, while fixing some flaws in several statements and proofs in~\cite{deGroot2020,Muller2021}, and bringing entirely new results concerning thermodynamics and gene regulation, and a self\hyp{}contained survey paper allowing comparison with unified notations of the null and positive cellular growth cases. 
\end{abstract}


\section{Introduction}\label{intro}
Traditional metabolic models of cellular growth at steady state are actually null growth models equipped with a virtual approximate biomass reaction, whose stoichiometry aims to specify biomass composition in terms of precursor metabolites in the correct proportions, and whose rate is assumed to approximate the actual growth rate. Such models depend only on the stoichiometry of the metabolic reactions. The flux solution space is a polyhedral cone (the flux cone, whose elements are called flux modes) when only irreversibility of some reactions is taken into account, and a convex polyhedron (the flux polyhedron, whose elements are called flux vectors) when inhomogeneous linear constraints on fluxes are added in the model. They are characterized by a unique minimal set of generators (for the conformal sum, i.e., without cancellation), called elementary vectors \evs, made up of conformally non\hyp{}decomposable vectors in the first case (defined up to a positive proportional coefficient, i.e., rays), and of the convex\hyp{}conformally non\hyp{}decomposable vectors, together with the conformally non\hyp{}decomposable vectors of the associated recession cone, in the second case. If we consider each tope of the solution space (i.e., each maximal part of the solution space included in a closed orthant, that is, with fixed signs for its fluxes) separately, then the \evs are the edges of the tope (a cone) in the first case and the vertices of the tope (a polyhedron), together with the edges of its associated recession cone, in the second case. In the first case of a flux cone, \evs coincide with its support\hyp{}minimal vectors, called elementary flux modes \efms.  \evs and \efms represent thus the non\hyp{}decomposable and minimal metabolic pathways, respectively. 

Nevertheless, despite the improvement of the algorithms and implementations to compute them (up to millions, even billions), their practical use is still hampered by the combinatorial explosion of their number in genome\hyp{}scale metabolic systems: counting the edges of a polyhedral cone or the vertices of a polytope has been proven to be a \#P\hyp{}complete problem, and so is the problem of counting the number of $\evs$ or $\efms$ of a metabolic network. Moreover, most of the computed \evs or \efms are not biologically valid, because only stoichiometry and certain flux constraints are taken into account. For both scaling up to large systems and limiting the number of biologically invalid solutions, it is necessary to consider additional biological constraints, such as thermodynamic or, more generally, kinetic constraints, as well as regulatory constraints from the genetic network. These biological constraints must be taken into account when characterizing and computing \evs or \efms, because filtering the solutions afterward would not reduce complexity. This is why we provided results in~\cite{Dague2021} on the mathematical structure and geometric characterization of the flux solution space in the presence of such biological constraints, and revisited the concept of \evs and \efms in this framework. We showed in particular that the solution space in the presence of thermodynamic or kinetic (with enzyme concentrations varying freely) constraints, with varying metabolite concentrations possibly bounded by constraints, is in general no longer a cone or a polyhedron, but is a union of particular faces of the original cone or polyhedron that we characterized, and that \evs are just those of the original \evs that satisfy the biological constraints, and still coincide with \efms in the absence of inhomogeneous linear constraints on fluxes. 

The drawback of this approach is that, on the one hand, biomass composition (and thus the stoichiometry of the biomass reaction used) is often not known precisely and may vary drastically across conditions and strains, and, on the other hand, model predictions, and also \evs and \efms, crucially depend on the biomass reaction. This is why, in order to better understand the process of cellular growth and describe all cellular phenotypes across growth conditions, recent studies~\cite{deGroot2020,Muller2021,Muller2022} have extended the classical metabolic models to the case of positive cellular growth, by modeling explicitly cellular steady\hyp{}state self\hyp{}fabrication, which requires a cell to synthesize all of its components, including metabolites, enzymes, and ribosomes, in proportions that match its own composition. These studies generalize \evs to elementary growth modes (\egms), in the absence of additional inhomogeneous linear constraints on fluxes and concentrations (with growth cone as flux solution space, whose elements are growth modes), and elementary growth vectors (\egvs), only defined for a given growth rate $\mu$, in the presence of such additional constraints (with growth polyhedron for a given $\mu$ as flux solution space, whose elements are the growth vectors for $\mu$), that depend only on stoichiometry (and on growth rate for \egvs). The situation is nevertheless quite different from that in the case of null growth: in the latter case, the concentrations of the metabolites are independent and can be imposed or assumed to act as a free parameter, constraining thus the fluxes (the reason why the flux solution space is in general no longer a cone or a polyhedron); in the case of positive growth, the concentrations of all internal species (metabolites, enzymes, ribosomes) are imposed, as is the growth rate $\mu$ too, by each solution flux, and thus attached to this flux.  Introducing kinetic constraints in the models of self\hyp{}fabrication is done in the form of either complete kinetic models if available or semi\hyp{}kinetic models that are constraint\hyp{}based models where only capacity constraints (bounds on the kinetics) are expressed. In kinetic models, the concentrations of cell components, in turn, affect the rates of metabolism and biosynthesis, and hence the growth rate, creating a circular problem. The studies in question describe all phenotypes that resolve this problem. In particular, complete kinetic models enable the study of growth rate maximization: one can eliminate the reaction fluxes and the concentrations of enzymes and the ribosome pool, while retaining as problem variables the ribosome fractions allocated to the synthesis of each enzyme and the ribosome itself, as well as the metabolite concentrations and the growth rate. The solutions in the space of ribosome fractions, for each given metabolite concentration and growth rate, are called growth states (\gss) and constitute a polyhedron whose vertices are called elementary growth states (\egss), and are also the support\hyp{}minimal vectors of the polyhedron. One finds that the maximum growth rate is attained at an \egs (to be compared to the classical enzyme allocation problem of the null cellular growth case, where it is known that the specific flux of any given reaction, so in particular the growth rate mimicked by the biomass reaction flux, attains its maximum at an \efm). Some of these studies also consider the dependence of any given \egs on $\mu$, the relation between \egss and \efms, and the relationship between autocatalysis and kinetics.

In this article, we revisit and extend the results of~\cite{Dague2021} to the case of positive cellular growth by drawing on the studies~\cite{deGroot2020,Muller2021,Muller2022}. We precisely characterize the structure of the flux solution space and the computation of \egms and \egvs in the presence of thermodynamic constraints alone (not covered by these studies) or kinetic constraints, as well as the relationship with the ribosome fraction solution space and the computation of \egss in the presence of complete kinetic models (and even if inhomogeneous linear constraints on fluxes and concentrations are added). We prove in particular that, with a complete kinetic model, the flux solution space is in general a semi\hyp{}open polytope, more precisely a polytope from which one of its faces has been removed, and is in one\hyp{}to\hyp{}one correspondence with the ribosome fraction solution space, which is a polyhedron, the first one being a standard (closed) polytope if and only if the second one is bounded (i.e., is a polytope). Another new result we prove is the complete characterization of the minimally autocatalytic sets of reactions in terms of the supports of the \egs, which was just informally conjectured in~\cite{Muller2021}. We also fix inaccuracies, or even flaws, in several statements or proofs in~\cite{deGroot2020}, often already noted in~\cite{Muller2021}, but also a few in~\cite{Muller2021} (one in particular concerning a result in~\cite{deGroot2020} claimed to be incorrect, when it is actually correct). This concerns in particular the precise conditions on an \egs to be continuously extendable as a function of the growth rate, then on an optimal \egs (i.e., an \egs at which the growth rate reaches its maximum) to satisfy the ribosome capacity constraint with equality, and also on the stoichiometric matrix of metabolism for an \egs to be approximated by an \efm.  We also give a direct proof of the dependence of an \egs on the growth rate, both in the general case and under the assumption of proportional synthesis. Then, we generalize to an arbitrary nonnegative cellular growth the results of~\cite{Dague2021} about regulatory constraints expressing qualitatively the gene control in the form of a general Boolean constraint on the fluxes, where a positive literal is interpreted as a nonzero flux and a negative literal as a zero flux. We provide the structure of the flux solution space as a finite disjoint union of semi\hyp{}open (i.e., without certain of their faces) polyhedral cones or semi\hyp{}open polyhedra, and we determine that the elementary vectors in the presence of the regulatory constraint are just those initial ones which verify the constraint. We show that this is not the case for the support\hyp{}minimal vectors (\efms), for which we give an algorithm to compute them: in general, new ones appear with the constraint which did not exist in its absence. In this context, the proper concept of non\hyp{}decomposability is not in terms of fluxes but in terms of the reactions involved in the pathways of the decomposition, i.e., non\hyp{}decomposability into vectors with strictly smaller supports than the support of the original vector. This concept was introduced in~\cite{Dague2021} as support\hyp{}wise (convex-)conformally non\hyp{}decomposability, and we generalize to an arbitrary nonnegative cellular growth the algorithm of~\cite{Dague2021} to compute the support\hyp{}wise (convex-)conformally non\hyp{}decomposable vectors \swndvs (those which existed in the absence of the regulatory constraint and which verify it, and the new ones which appear with the constraint). Finally, we show that these results, in the presence of each type of constraint (thermodynamic, kinetic, regulatory), extend to the case of mixed constraints of different types.

To ensure this paper is self\hyp{}contained and requires no prior knowledge, and allows detailed comparison of the null and non\hyp{}null cellular growth cases with unified notations, we provide the main results of~\cite{Dague2021} (with their proofs), together with the main results of~\cite{deGroot2020,Muller2021,Muller2022} (with possibly corrected proofs or new proofs). The structure of the paper is as follows. In section~\ref{state-of-the-art}, we provide the state of the art of metabolic models of cellular growth based only on stoichiometry (\ref{2.1}), in particular the structure of the flux solution space at steady state, both in the absence (\ref{2.2}) and in the presence (\ref{2.3}) of additional inhomogeneous linear constraints on fluxes and/or concentrations, and each time for both the null (\ref{2.2.1},\ref{2.3.1}) and non\hyp{}null (\ref{2.2.2},\ref{2.3.2}) growth rate cases, and then we consider the case of models of self\hyp{}fabrication with, in addition to metabolism, the synthesis of enzymes and ribosomes (\ref{2.4}) and transpose the previous results about the structure of the flux solution space at steady state, both in the absence (\ref{2.4.1}) and in the presence (\ref{2.4.2}) of additional inhomogeneous linear constraints, and each time for both the null (\ref{2.4.1.1},\ref{2.4.2.1}) and non\hyp{}null (\ref{2.4.1.2},\ref{2.4.2.2}) growth rate cases. In this section, the results, being known, are given without proof, with references to the relevant articles that provide the proofs. In section~\ref{thermo}, we deal with thermodynamic constraints, first at null growth rate (\ref{3.1}, based on~\cite{Dague2021}), for known (\ref{3.1.1}) or unknown (\ref{3.1.2}) concentrations of internal species and, in the latter case, in the absence (\ref{3.1.2.1}) or presence (\ref{3.1.2.2}) of constraints on these concentrations, and then at non\hyp{}null growth rate (\ref{3.2}), for fixed (\ref{3.2.1}) or arbitrary (\ref{3.2.2}) concentrations of internal species. In this section, for the sake of completeness, the proofs are provided. In section~\ref{kinetics}, we deal with kinetic constraints (which encompass thermodynamic constraints) by drawing on~\cite{Dague2021} for the null growth rate case and on the studies~\cite{deGroot2020,Muller2021,Muller2022} for the non\hyp{}null case. Most of the new results are in this section, and all the proofs are provided (original or adapted from these studies, with corrections to any flaws). We consider first the null growth rate case (\ref{4.1}), either with known (\ref{4.1.1}) or unknown (\ref{4.1.2}) metabolite concentration by dealing in this latter case with an approximate constraint\hyp{}based kinetic model (\ref{4.1.2.1}), and review with a precise proof the result regarding the enzyme allocation problem, namely the maximum of the specific flux of any given reaction is attained (at least) at an \efm (\ref{4.1.3}). Then we consider the non\hyp{}null growth rate case (\ref{4.2}) with either a precise kinetic model with known rate laws (\ref{4.2.1}) or an approximate constraint\hyp{}based kinetic model (\ref{4.2.2}), and, in the presence of a precise model, we consider the one\hyp{}to\hyp{}one mapping of the solution space from the flux space to the space of ribosome fractions and introduce \gss and \egss  (\ref{4.2.3}). Then we review the result regarding the growth rate maximization problem: the maximum growth rate is attained (at least) at an \egs, and give a rigorous proof that the ribosome capacity is active at any nondegenerate optimal \egs (\ref{4.2.4}). In (\ref{4.2.5}), we study the relationship between autocatalysis and kinetics, characterizing the minimally autocatalytic sets of reactions in terms of the supports of the \egs, solving a conjecture in~\cite{Muller2021}. We then illustrate all the results of this section on the three toy examples of~\cite{Muller2021}, which we develop in much greater detail (\ref{4.2.6}). We conclude this section by giving in (\ref{4.2.7}) a direct proof of the dependency of a nondegenerate \egs on the growth rate and in (\ref{4.2.8}) the proof of the approximation of an \egs by an \efm, each time for both the general case and under the assumption of proportional synthesis. In section~\ref{regulation}, we deal with regulatory constraints in the form of general Boolean constraints on the fluxes, and we generalize to the case of an arbitrary nonnegative growth rate the results given in~\cite{Dague2021} for null growth rate. We begin by stating the problem and describing the structure of the solution space under these constraints (\ref{5.1}), and we characterize \evs and \efms (\ref{5.2}). Then, we show that, in general, new \efms appear with these constraints, and we give an algorithm to compute them from a general initial solution space in the form of an arbitrary polyhedral cone or polyhedron (\ref{5.3}). In (\ref{5.4}), we revisit the concept of non\hyp{}decomposability, recalling the definition of support\hyp{}wise (convex-)conformally non\hyp{}decomposable vectors \swndvs introduced in~\cite{Dague2021}, and we precisely characterize these vectors by an algorithm which generalizes the algorithm given in~\cite{Dague2021} which was valid only for null growth rate. In section~\ref{mixed}, we show how the results obtained in the three previous sections for each type of constraint (thermodynamic, kinetic, regulatory) can be combined in the presence of mixed constraints of various types. Finally, section \ref{conclusion} concludes this work.

\section{State of the art of stoichiometry\hyp{}based metabolic models for null or non\hyp{}null growth rate} \label{state-of-the-art}
We provide a summary of the state of the art about metabolic models based only on stoichiometry, and establish the notations used throughout the paper. The results quoted being known, are thus given without proof, and the reader is invited to refer  to~\cite{Urbanczik2005,Wagner2005,Trinh2009,llaneras2010,Zanghellini2013,Muller2016,Klamt2017} for the null growth rate case and to~\cite{deGroot2020,Muller2021,Muller2022} for the non\hyp{}null growth rate case, in addition to the references in the text, for the proofs or surveys.

\subsection{Metabolic models of cellular growth}\label{2.1}
A metabolic network is made up of a set $\mathsf{R}$ of chemical reactions. $\Irr\subseteq\mathsf{R}$ denotes the subset of irreversible reactions. Each reaction consumes, resp., produces certain molecular species, called substrates, resp., products of the reaction. Each molecular species is assigned its stoichiometric coefficient in the reaction (counted negatively for substrates and positively for products). We distinguish between internal and external molecular species with respect to the system under study (e.g., a bacterium, an eukaryotic cell). Reactions involving both internal and external species are transfer (or exchange) reactions, while reactions involving only internal species are internal reactions. Let $\mathsf{Mol}$ be the set of internal molecular species ($|\mathsf{Mol}|\le|\mathsf{R}|$). The network is thus given by its stoichiometric matrix $\St \in \R^\mathsf{{Mol \times R}}$, where coefficient $\St_{ji}$ (unit: $1$) is the stoichiometric coefficient of internal molecular species $j$ in reaction $i$ (positive if $j$ is a product of reaction $i$ and negative if it is a substrate). A state of the network at a given time $t$ is given by the vector $\X(t) \in \R_+^\mathsf{Mol}$ of the concentrations of internal molecular species at $t$ (unit: mol g$^{-1}$), and the net rates (or fluxes) in each of its reactions at $t$, i.e., by a flux vector (or rate vector, or flux distribution) $\V(\X(t)) \in \R^\mathsf{R}$ (unit: mol g$^{-1}$ s$^{-1}$)) that depends on the concentrations. The time evolution of the network is thus given by the mass balance equation, where both effects of reactions and dilution by growth are expressed:
 \begin{equation}
\label{dynamic}
\frac{d\X(t)}{dt} = \St \V(\X(t)) - \mu \X(t)
\end{equation}  
where $\mu\in\R_+$ is the growth rate (unit: s$^{-1}$), the positivity of the fluxes in the irreversible reactions (knowledge issued from the thermodynamics, when this one is not explicitly represented):
 \begin{equation}
\label{Irr}
 \V_\Irr \ge \0 
\end{equation}  
that represents $|\Irr|$ homogeneous half\hyp{}spaces,
and the linear constraint representing dry mass (or, alternatively, cell volume):
 \begin{equation}
\label{drymass}
 \mm^T \X = 1
\end{equation}  
where $\mm \in \R_+^{*\mathsf{Mol}}$ is the vector of molar masses of the internal molecular species (unit: g mol$^{-1}$), which fixes an inhomogeneous hyperplane orthogonal to $\mm$ as the space of the concentration vectors.

A consequence of~(\ref{dynamic},\ref{drymass}) is that the growth rate is imposed by each solution flux vector, given by:
 \begin{equation}
\label{growthrate}
 \mu = \mm^T \St \V.
\end{equation}  
If we explicitly distinguish transfer and internal reactions, with their associated stoichiometric submatrices $\St_{tr}$ and $\St_{int}$ respectively, we have $\mu = \mm^T \St_{tr} \V_{tr}$ since $\mm^T \St_{int} =\0$ by mass conservation, which shows that the growth rate is determined by the transfer reactions with the environment.

In such a growth model with $\mu>0$, there cannot be any conservation laws, i.e., Ker $\St^T\cap\R_+^\mathsf{Mol}=\{\0\}$, and we assume it is still the case for null growth. A consequence is that $\St^T\mm\neq\0$, and thus, for any given $\mu$, the solution of \eqref{growthrate}, which can be rewritten as $(\St^T\mm)^T\V=\mu$, is a hyperplane orthogonal to $\St^T\mm$.

Still, there can be dependent concentrations, i.e., possibly Ker $\St^T\neq\{\0\}$. But, in this case, it is common to pre\hyp{}process the matrix $\St$ to eliminate its linearly dependent rows, so that it is full rank, i.e., Ker $\St^T =\{\0\}$ or, equivalently, Im $\St =\R^\mathsf{Mol}$. We will assume it is the case.

\subsection{Steady state, flux cone and growth cone}\label{2.2}
We are interested in the steady\hyp{}state behavior of the network. The steady\hyp{}state assumption means that the concentrations of the internal molecular species remain constant over time (one speaks equivalently of balanced growth). At steady state, \eqref{dynamic} rewrites as:
 \begin{equation}
\label{steady}
 \St\V = \mu \X
\end{equation}  
and (\ref{steady},\ref{Irr},\ref{drymass}) constitute the metabolic model of cellular growth at steady state, with its consequence \eqref{growthrate}. We have two cases, depending on whether the growth rate is null.

\subsubsection{Null growth rate}\label{2.2.1}
When $\mu =0$, \eqref{steady} rewrites as:
 \begin{equation}
\label{stnullgr}
 \St\V = \0
\end{equation}  
which, together with~\eqref{Irr}, constitutes the null growth model at steady state (actually, by~\eqref{growthrate}, $\mu =0$ is equivalent to~\eqref{stnullgr}). Note that in this model (in the absence of the kinetic constraints), the concentration vector $\X$ can be fixed arbitrarily, independently of the solution flux $\V$, just constrained by \eqref{drymass}.

The solution space $Sol^0_{\St,\Irr}$, which depends only on the stoichiometry and irreversibility, is the intersection of a linear subspace, the kernel of $\St$ (of dimension $|\mathsf{R}|-|\mathsf{Mol}|$ if $\St$ is full rank), with $|\Irr|$ homogeneous half\hyp{}spaces, each one having for frontier the hyperplane defined by the nullity of one coordinate. It is thus a particular case of a convex polyhedral cone, namely an s\hyp{}cone (for subspace cone or special cone), denoted $C_f$:
 \begin{equation}
\label{FC}
 Sol^0_{\St,\Irr} = C_f \df \{\V \in \R^\mathsf{R} \mid \St \V = \0, \V_{\Irr} \ge \0\}.
\end{equation}  
$C_f$ is called the flux cone, and its elements are called flux modes and denoted \fms.

Elementary vectors (noted \evs) of a general convex polyhedral cone $C = \{\x \in \R^n \mid \A \x \ge \0\}$ are by definition the conformally non\hyp{}decomposable vectors of $C$ (unique up to positive scalar multiplication and thus often not distinguished from the elementary rays they define), i.e., non\hyp{}decomposable without any cancellations. This means that a nonzero vector $\x$ of   $C$ is called conformally non\hyp{}decomposable, if:
 \begin{equation}
\label{cnd}
\x = \x^1 \oplus \x^2, \text{ with nonzero } \x^1, \x^2 \in C, 
\text{ implies } \x^1 = \lambda\x^2 \text{ with } \lambda > 0
\end{equation}  
where $\oplus$ denotes the so\hyp{}called conformal sum:
 \begin{equation}
\label{conformal-sum}
\x = \x^1 \oplus \x^2 \df \x = \x^1 + \x^2 \text{  and  } sign(\x^1), sign(\x^2) \le sign(\x)
\end{equation}  
with sign vector $sign(\x)$ defined by applying the sign function component\hyp{}wise, and partial order $\le$ defined by applying the partial order induced by $0 < -$ and $0 < +$ component\hyp{}wise.

Denoting by $\ e^g$ the representative vectors of the elementary rays, indexed by a (finite) set $G$, they constitute the unique minimal set of generators of $C$ for the conformal conical sum. This applies in particular to the flux cone $C_f$ with the so\hyp{}called elementary flux vectors (noted \efvs) indexed by $G_0$:
 \begin{equation}
\label{c-0-generators}
C_f = cone_\oplus(\{\e^g \mid g \in G_0\}) \df \{{\bigoplus}_{g \in G_0} \beta_g \e^g \mid \beta_g \ge 0\} 
\end{equation}  
where $cone_\oplus$ denotes the conformal conical hull.

For computational purpose, it is important to notice that the \evs of $C$ are nothing else as the extreme vectors (i.e., the non\hyp{}decomposable vectors for the standard sum, noted \exvs) of the so\hyp{}called topes (noted \Ts) $C_{\le\boldsymbol{\upeta}^j}$ of $C$, where $C_{\le\boldsymbol{\upeta}^j}=\{\x \in C \mid sign(\x) \le \boldsymbol{\upeta}^j\}$, with $\{\boldsymbol{\upeta}^j\}$ the maximal (for the above partial order) sign vectors of
$sign(C)=\{sign(\x) \mid \x \in C\}$. Each $C_{\le\boldsymbol{\upeta}^j}$ is a pointed cone (i.e., containing no line) included in the closed orthant $O_{\boldsymbol{\upeta}^j}=\{\x \in R^\mathsf{R} \mid sign(\x) \le \boldsymbol{\upeta}^j\}$, and its extreme vectors are its edges (faces of dimension one). This applies in particular to the flux cone $C_f$, whose $\efvs$ are the edges of all its flux topes (\FTs).

Another important concept is that of a support\hyp{}minimal vector. The support of a vector $\x\in\R^n$ is given by the set of indices of its nonzero components: $supp(\x)=\{i\mid\x_i\neq 0\}$. Given a subset $X$ of vector space $\R^n$, a nonzero vector $\x \in X$ is called support\hyp{}minimal (in $X$), if:
 \begin{equation}
\label{sm}
supp(\x^\prime) \subseteq supp(\x), \text{ with nonzero } \x^\prime \in X, \text{ implies } supp(\x^\prime) = supp(\x).
\end{equation}  

A nonzero vector $\x$ of a convex polyhedral cone $C$ is called an elementary flux mode if it is support\hyp{}minimal in $C$. Elementary flux modes, denoted \efms, are unique up to positive scalar multiplication. This applies to the flux cone $C_f$ where the \efms are in one\hyp{}to\hyp{}one correspondence with minimal sign vectors of $sign(C_f)$, and are thus a concept dual of \FTs. This concept of \efm is biologically significant because it represents a minimal pathway operating in a steady state, i.e., with all reactions necessarily active (with nonzero net rates), which means that no proper sub\hyp{}pathway can operate in a steady state.

If, for a general polyhedral cone $C$, there is no direct relationship between elementary flux modes and elementary vectors, it happens that, for a s\hyp{}cone $C_f$, support minimality and conformal non\hyp{}decomposability are equivalent properties, and thus there is an identity between elementary flux modes and elementary flux vectors: \efms = \efvs. 
For a general cone $C$, it remains true that the supports of the \efms are the minimal elements (for subset inclusion) of the set of supports of the $\evs$. In addition, as any vector which is support\hyp{}minimal in a given tope of $C$ is actually support\hyp{}minimal in $C$, $\efms$ of $C$ can also be computed tope by tope.

\subsubsection{Non\hyp{}null growth rate}\label{2.2.2}
Knowing that, by definition, $\mu\geq 0$ and $\X\geq\0$, a consequence of \eqref{steady} is:
 \begin{equation}
\label{stnonnullgr}
 \St\V \geq \0.
\end{equation}  
Each solution $\V$ of \eqref{stnonnullgr} is provided with its associated growth rate 
 \begin{equation}\label{muV}
\mu(\V) = \mm^T \St \V 
\end{equation} 
coming from \eqref{growthrate}, and, if $\mu(\V)\neq 0$ (which is equivalent, as $\mm$ is a positive vector and $\St\V$ a nonnegative vector, to $\St\V \neq \0$) its associated concentration vector 
\begin{equation}\label{XV}
\X(\V)=\mu(\V)^{-1}\St\V
\end{equation} 
coming from \eqref{steady}. The situation is thus completely different from that of null growth, as this time the concentration vector is imposed by each solution flux vector, even without modeling the kinetics. Reciprocally, from a solution $\V$ of \eqref{stnonnullgr}, such that $\St\V \neq \0$, together with its (non\hyp{}null) associated growth rate and concentration vector, \eqref{steady} follows, as well as \eqref{drymass}. It results that the steady\hyp{}state model (\ref{steady},\ref{Irr},\ref{drymass}) is equivalent, in the case of non\hyp{}null growth, to the model given by ($\ref{stnonnullgr},\ref{Irr})$ with $\St\V \neq \0$, each solution flux vector being equipped with its associated growth rate and concentration vector.

In total, the global solution space for both null and non\hyp{}null growth rates, $Sol_{\St,\Irr}$, that depends only on the stoichiometry and irreversibility, is the intersection of $|\mathsf{Mol}|+|\Irr|$ homogeneous half\hyp{}spaces. It is thus a convex polyhedral cone of dimension $|\mathsf{R}|$, called the growth cone and noted $C_g$:
 \begin{equation}
\label{GC}
 Sol_{\St,\Irr} = C_g \df \{\V \in \R^\mathsf{R} \mid \St \V \ge \0, \V_{\Irr} \ge \0\}.
\end{equation}  
Following~\cite{Muller2021,Muller2022}, the elements of $C_g$ are called growth modes and denoted \gms. The flux cone $C_f$ corresponding to null growth rate is thus the face of $C_g$ defined by $\St \V = \0$ (of dimension $|\mathsf{R}|-|\mathsf{Mol}|$ if $\St$ is full rank). And the solution space for non\hyp{}null growth rate, $Sol^>_{\St,\Irr}$, is given by the cone $C_g$ with its face $C_f$ removed:
 \begin{equation}
\label{GC+}
 Sol^>_{\St,\Irr} = C_g\backslash C_f \df \{\V \in \R^\mathsf{R} \mid \St \V \ge \0, \V_{\Irr} \ge \0, \St \V \neq\0\}.
\end{equation}  
The growth modes in $C_g\backslash C_f$ have their associated positive growth rate and concentration vector:
 \begin{equation}
\label{assocgrcv}
 \forall \V\in C_g\backslash C_f, \text{  }\mu(\V) = \mm^T \St \V>0\text{  and  } \X(\V)=\mu(\V)^{-1}\St\V.
\end{equation}  
Note that $\mu(\V)$ is a function linear in $\V$ and that $\X(\V)$ is scale invariant, i.e., $\X(\lambda\V)=\X(\V)$ for all $\lambda >0$.

The elementary vectors, i.e., conformally non\hyp{}decomposable vectors, of $C_g$ are called in~\cite{Muller2021,Muller2022} elementary growth modes and noted $\egms$. As $C_g$ is not an s\hyp{}cone, they are not support\hyp{}minimal in $C_g$ in general. They are made up of the $\efms$ of the face $C_f$ (support\hyp{}minimal in $C_f$ but not in $C_g$) with representatives $\e^g$ indexed by $G_0$ from one side~\eqref{c-0-generators}, and the elementary growth modes in $C_g\backslash C_f$ with representatives $\e^g$ indexed by $G_>$ from the other side:
 \begin{equation}
\label{c-generators}
C_g = cone_\oplus(\{\e^g \mid g \in G_0\cup G_>\}) \df \{{\bigoplus}_{g \in G_0\cup G_>} \beta_g \e^g \mid \beta_g \ge 0\}. 
\end{equation}  
Growth modes with non\hyp{}null growth rate are thus given by:
 \begin{equation}
\label{c-+-generators}
C_g\backslash C_f = \{{\bigoplus}_{g \in G_0\cup G_>} \beta_g \e^g \mid \beta_g \ge 0, \sum_{g\in G_>}\beta_g>0\}. 
\end{equation}  
Recall that the $\egms$ of $C_g$ coincide with the $\exvs$ of the topes of $C_g$, i.e., the edges of each of these topes.

\subsection{Steady state in presence of additional inhomogeneous linear constraints, flux polyhedron and growth polyhedron}\label{2.3}
Very often, kinetic models are not yet available, and constraint\hyp{}based models are used as an alternative. They neglect the non\hyp{}linear dependence of the kinetics on the concentrations and express only in a qualitative way constraints issued from kinetics.
\subsubsection{Null growth rate}\label{2.3.1}
These qualitative constraints are typically lower and upper bounds regarding reaction rates or, more generally, any set  of inhomogeneous linear constraints on fluxes, denoted $\ILC^0$, that can be written in the general form:
 \begin{equation}
\label{ILC}
\ILC^0(\V)\df\B\V \ge \vb
\end{equation}  
where $\B \in \R^{l \times\mathsf{R}}$ and $\vb \in \R^{*l}$ , defining a general convex polyhedron $P_{\ILC^0} = \{\V \in \R^\mathsf{R} \mid \B \V \ge \vb\}$. The steady\hyp{}state model at null growth is then given by (\ref{stnullgr},\ref{Irr},\ref{ILC}). The solution space $Sol^0_{\St,\Irr,\ILC^0}$ is thus now a polyhedron, called the flux polyhedron, denoted $P_f$ and defined by:
 \begin{equation}
\label{FP}
 Sol^0_{\St,\Irr,\ILC^0} = P_f \df C_f \cap P_{\ILC^0} \df \{\V \in \R^\mathsf{R} \mid \St \V = \0, \V_\Irr \ge \0, \B\V \ge \vb\}.
\end{equation}  
The elements of $P_f$ are called flux vectors and denoted $\fvs$. They are determined only by stoichiometry, irreversibility, and additional linear constraints.

To a general convex polyhedron $P$, defined implicitly by finitely many linear inequalities, $P=\{\x \in \R^n \mid \A \x \ge \vb\}$, is associated its recession cone $C_P = \{\x \in \R^n \mid \A \x \ge \0\}$, which is the polyhedral cone containing all unbounded directions (rays) of $P$. A bounded polyhedron, i.e., such that $C_P = \{\0\}$, is called a polytope. We have $C_{P_f}=C_f\cap\{\V \in \R^\mathsf{R} \mid \B \V \ge \0\}$, which is not an s\hyp{}cone in general.

Elementary vectors of a convex polyhedral cone generalize to a convex polyhedron $P$ as follows. They are made up of the elementary vectors of the recession cone $C_P$ (also called ``unbounded'' elementary vectors) from one side, and the convex\hyp{}conformally non\hyp{}decomposable vectors of $P$ (also called ``bounded'' elementary vectors or elementary points) from the other side, where a vector $\x$ of  a polyhedron $P$ is called convex\hyp{}conformally non\hyp{}decomposable, if:
 \begin{equation}
\label{ccnd}
\x = \lambda\x^1 \oplus (1-\lambda)\x^2, \text{ with } \x^1, \x^2 \in P\text{ and } 0<\lambda<1, \text{ implies } \x^1 = \x^2.
\end{equation}  

Denoting by $\e^g$'s the $\evs$ of $P$, i.e., the convex\hyp{}conformally non\hyp{}decomposable vectors of $P$, indexed by a (finite) set $PG$, together with representatives of the conformally non\hyp{}decomposable vectors of $C_P$, indexed by a (finite) set $VG$, they constitute the unique minimal set of generators of $P$ for the conformal conical and convex sums. This applies in particular to the flux polyhedron $P_f$ with the so\hyp{}called elementary flux vectors (\efvs) indexed by $PG_0$ and $VG_0$ (for elementary rays of $C_{P_f}$):
 \begin{gather}
P_f = conv_\oplus(\{\e^g \mid g \in PG_0\}) \oplus cone_\oplus(\{\e^g \mid g \in VG_0\}) \nonumber\\
\df \{{\bigoplus}_{g \in PG_0} \alpha_g \e^g \oplus {\bigoplus}_{g \in VG_0} \beta_g \e^g \mid \alpha_g,\beta_g \ge 0, {\sum}_{g \in PG_0} \alpha_g = 1\} \label{conv-0-generators}
\end{gather}   
where $conv_\oplus$ denotes the conformal convex hull.

For computational purpose, in the same way as the conformally non\hyp{}decomposable vectors of $C_P$ (the $\e^g$'s indexed by $VG$) are the extreme vectors, which coincide with the edges, of the topes of $C_P$, then the convex\hyp{}conformally non\hyp{}decomposable vectors of $P$ (the $\e^g$'s indexed by $PG$) are the extreme points (i.e., the convex non\hyp{}decomposable vectors for the standard sum, noted \exps), which coincide with the vertices (faces of null dimension), of the topes  $P_{\le\boldsymbol{\upeta}^j}$ of $P$, where $P_{\le\boldsymbol{\upeta}^j}=\{\x \in P \mid sign(\x) \le \boldsymbol{\upeta}^j\}$, with $\{\boldsymbol{\upeta}^j\}$ the maximal sign vectors of
$sign(P)=\{sign(\x) \mid \x \in P\}$, are pointed polyhedra (i.e., containing no line, that is, whose recession cone is pointed), each one included in a closed orthant. This applies in particular to the flux polyhedron $P_f$.

For a flux polyhedron $P_f$, there is no direct relationship between support\hyp{}minimal \eqref{sm} vectors and elementary vectors, as was the case for s\hyp{}cones $C_f$. Nevertheless, it remains true, even for a general polyhedron $P$, that the minimal supports of the nonzero vectors are the minimal (for subset inclusion) nonempty elements of the set of supports of the elementary points. In particular, for a metabolic network, this means that any set of reactions forming a minimal pathway corresponds to a specific elementary flux. In addition, as any vector which is support\hyp{}minimal in a given tope of $P$ is actually support\hyp{}minimal in $P$, thus support\hyp{}minimal vectors of $P$ can also be computed tope by tope.

\subsubsection{Non\hyp{}null growth rate}\label{2.3.2}
In addition to bounds on fluxes, linear capacity constraints may also exist on fluxes and concentrations together in models of non\hyp{}null growth, arising from catalytic (e.g., capacity constraints for all catalysts and membrane constraints) as well as non\hyp{}catalytic (e.g., bounds on concentrations) processes. Generally speaking, the linear constraints in question, noted $\ILC$, can be written in the general form:
 \begin{equation}
\label{xvILC}
\ILC(\X,\V)\df\A\X+\B\V \ge \vb
\end{equation}  
where $\A \in \R^{l \times\mathsf{Mol}}, \B \in \R^{l \times\mathsf{R}}$ and $\vb \in \R^{*l}$. Note that, taken into account the steady\hyp{}state equation \eqref{steady}, \eqref{xvILC} is equivalent, for non\hyp{}null growth, to:
 \begin{equation}
\label{vILC}
(\A\St+\mu\B)\V \ge \mu\vb
\end{equation}  
that defines, for each given $\mu>0$, a convex polyhedron $P_\ILC^\mu$.
It results that the steady\hyp{}state model (\ref{steady},\ref{Irr},\ref{drymass},\ref{xvILC}) is equivalent, in the case of non\hyp{}null growth, to the model given by ($\ref{stnonnullgr},\ref{Irr},\ref{vILC})$ with $\St\V \neq \0$, each solution flux vector being equipped with its associated growth rate and concentration vector. The corresponding solution space $Sol^>_{\St,\Irr,\ILC}$ is  defined by:
 \begin{equation}
\label{sol+}
 Sol^>_{\St,\Irr,\ILC} =  \{\V \in \R^\mathsf{R} \mid \St \V \ge \0, \V_{\Irr} \ge \0, (\A\St+(\mm^T \St \V)\B)\V \ge (\mm^T \St \V)\vb, \St \V \neq\0\}.
\end{equation}  
We see that the constraint $(\A\St+(\mm^T \St \V)\B)\V \ge (\mm^T \St \V)\vb$ is not linear, but quadratic in $\V$, which implies that the solution space cannot be represented as usual in the framework of linear programming and convex geometry. To obtain a linear constraint, we will reason at a fixed positive growth rate $\mu$.

Consider first, for any given $\mu>0$, the special case of $\ILC$ given by: $\A=\0, \B=$ {\scriptsize $\begin{pmatrix} \mm^T \St \\ -\mm^T \St  \end{pmatrix}$}, $\vb=$ {\scriptsize $\begin{pmatrix} \mu \\ -\mu \end{pmatrix}$}. These particular linear constraints thus represent the inhomogeneous hyperplane $\mm^T \St \V=\mu$ that fixes the growth rate to $\mu$. In the absence of any other inhomogeneous linear constraint, we obtain as the solution space the $\gms$ of $C_g$ whose associated growth rate is equal to $\mu$:
 \begin{equation}
\label{GCmu}
 C_g^\mu \df \{\V\in C_g\mid\mu(\V)=\mu\} = \{\V \in \R^\mathsf{R} \mid \St \V \ge \0, \V_{\Irr} \ge \0, \mm^T \St \V=\mu\}.
\end{equation}  
We have thus $Sol^>_{\St,\Irr}=C_g\backslash C_f=\bigcup_{\mu>0}C_g^\mu$ and, for any $\mu>0$, $Sol^\mu_{\St,\Irr}=C_g^\mu=  \mu C_g^1$ is the intersection of the cone $C_g$ with an inhomogeneous hyperplane, thus a convex polyhedron, whose recession cone is equal to $C_f$ (so, take care that $C_g^\mu$ is no longer a cone but a polyhedron though we keep for consistency with $C_g$ the symbol $C$ to denote it). Note that this definition of $C_g^\mu$ holds also for $\mu=0$ and provides $C_g^0=C_f$, thus $Sol_{\St,\Irr}=C_g=\bigcup_{\mu\geq 0}C_g^\mu$. For any $\mu>0$, if the $\overline{\e}^g$'s, indexed by $G_\mu$, are the convex\hyp{}conformally non\hyp{}decomposable vectors of $C_g^\mu$ (the $\e^g$'s, indexed by $G_0$, being as previously representative of the conformally non\hyp{}decomposable vectors of $C_f$), we have:
 \begin{equation}
\label{c-mu-generators}
C_g^\mu = \{{\bigoplus}_{g \in G_\mu} \alpha_g \overline{\e}^g \oplus{\bigoplus}_{g \in G_0} \beta_g \e^g \mid \alpha_g, \beta_g \ge 0, \sum_{g\in G_\mu}\alpha_g=1\}. 
\end{equation}  
Note that we can take $G_\mu=G_>$ and, if the representatives $\e^g, g\in G_>$, in~\eqref{c-generators} are chosen normalized by $\mu(\e^g)=1$, then we have $\overline{\e}^g=\mu\e^g$. We can thus continue to call \egms the elementary vectors of $C_g^\mu$, made up of the \efms $\e^g$ of $C_f$ and the vertices $\overline{\e}^g$ of $C_g^\mu$. For any growth mode $\V\in C_g^\mu$, decomposed as $\V=\sum_{g \in G_\mu}\alpha_g \e^g +\sum_{g \in G_0} \beta_g \e^g$, with $\alpha_g, \beta_g \ge 0$ and $\sum_{g\in G_\mu}\alpha_g=1$, its associated concentration vector is given by: $\X(\V)=\sum_{g \in G_\mu}\alpha_g \X(\e^g)$.
If we fix the concentration vector $\X \in \R_+^\mathsf{Mol}$, with  $\mm^T \X =1$, the growth modes with growth rate $\mu>0$ and associated concentration vector $\X$ are given by the polyhedron $C_g^\mu(\X)$ (whose recession cone is identical to $C_f$):
 \begin{equation}
\label{GCmuX}
C_g^\mu(\X) \df C_g^\mu\cap  \{\V \in \R^\mathsf{R} \mid \St \V =\mu\X\}=  \{\V \in \R^\mathsf{R} \mid \St \V =\mu\X, \V_{\Irr} \ge \0\}.
\end{equation}  
$Sol^\mu_{\St,\Irr}(\X)=C_g^\mu(\X)=\mu C_g^1(\X)$ is the intersection of $C_g^\mu$ with the affine subspace $A^\mu_\St(\X)=\mu\V_0 +$Ker $\St$, with $\V_0$ any vector such that $\St \V_0 =\X$. The growth modes with arbitrary positive growth rate and associated concentration vector $\X$ are given by: 
\begin{equation}
\label{GC+X}
Sol^>_{\St,\Irr}(\X)=C_g^>(\X)\df\bigcup_{\mu>0}\mu C_g^1(\X)
\end{equation} 
i.e., the conical hull of the polyhedron $C_g^1(\X)$, excluding $\0$.

Come back now to the general case of $\ILC$ given by \eqref{xvILC}, in addition to those linear constraints, given by $\mm^T \St \V=\mu$, fixing the growth rate to a given $\mu>0$. We have thus $Sol^>_{\St,\Irr,\ILC}=\bigcup_{\mu>0}P_g^\mu$, with:
 \begin{equation}
\label{GP}
 P_g^\mu \df C_g^\mu\cap P_\ILC^\mu \df\{\V \in \R^\mathsf{R} \mid \St \V \ge \0, \V_{\Irr} \ge \0, \mm^T \St \V=\mu, (\A\St+\mu\B)\V \ge \mu\vb\}.
\end{equation}  
For any given $\mu>0$, $Sol^\mu_{\St,\Irr,\ILC}=P_g^\mu$ is a convex polyhedron called in~\cite{Muller2021,Muller2022} the growth polyhedron (for growth rate $\mu$), and its elements are called growth vectors (associated to $\mu$) and denoted $\gvs$. They are determined by stoichiometry, irreversibility, additional linear constraints, and growth rate, and do not depend on concentrations; however, each growth vector $\V$ has its associated concentration vector $\X(\V) = \mu^{-1}\St\V$. The recession cone of $P_g^\mu$ is identical to that of $P_f$ (and thus independent from $\mu$): $C_{P_g^\mu}=C_{P_f}=C_f\cap\{\V \in \R^\mathsf{R} \mid \B \V \ge \0\}$. If we define, for $\mu =0$, $P_g^0\df P_f$, then we obtain that the global solution space, for both null and non\hyp{}null growth rates, is given by: $Sol_{\St,\Irr,\ILC}=\bigcup_{\mu\geq 0}P_g^\mu$.

The elementary vectors of $P_g^\mu$, for $\mu >0$, are called elementary growth vectors and are denoted \egvs (contrary to \egms, which are defined independently of $\mu$, \egvs are thus only defined for each given $\mu$). They are made up of the convex\hyp{}conformally non\hyp{}decomposable vectors $\e^g$ of $P_g^\mu$, indexed by a finite set $PG_\mu$, together with representatives $\e^g$ of the conformally non\hyp{}decomposable rays of $C_{P_f}$, indexed by the finite set $VG_0$:
 \begin{equation*}
P_g^\mu = conv_\oplus(\{\e^g \mid g \in PG_\mu\}) \oplus cone_\oplus(\{\e^g \mid g \in VG_0\})
\end{equation*}  
  \begin{equation}
\label{conv-p-generators}
\df \{{\bigoplus}_{g \in PG_\mu} \alpha_g \e^g \oplus {\bigoplus}_{g \in VG_0} \beta_g \e^g \mid \alpha_g,\beta_g \ge 0, {\sum}_{g \in PG_\mu} \alpha_g = 1\}.
\end{equation}   
For any growth vector $\V\in P_g^\mu$, decomposed as $\V=\sum_{g \in PG_\mu}\alpha_g \e^g +\sum_{g \in VG_0} \beta_g \e^g$, with $\alpha_g, \beta_g \ge 0$ and $\sum_{g\in G_\mu}\alpha_g=1$, its associated concentration vector is given by: $\X(\V)=\sum_{g \in PG_\mu}\alpha_g \X(\e^g)$. Note that \eqref{conv-p-generators} still holds for $\mu =0$ (cf. \eqref{conv-0-generators}). If we fix the concentration vector $\X \in \R_+^\mathsf{Mol}$, with  $\mm^T \X =1$, the growth vectors with growth rate $\mu>0$ and associated concentration vector $\X$ are given by the polyhedron $P_g^\mu(\X)$ (whose recession cone is identical to $C_{P_f}$):
 \begin{equation}
\label{GPmuX}
P_g^\mu(\X) \df P_g^\mu\cap  \{\V \in \R^\mathsf{R} \mid \St \V =\mu\X\}=  \{\V \in \R^\mathsf{R} \mid \St \V =\mu\X, \V_{\Irr} \ge \0, \B\V \ge \vb - \A\X\}.
\end{equation}  
$Sol^\mu_{\St,\Irr,\ILC}(\X)=P_g^\mu(\X)$ is the intersection of $P_g^\mu$ with the affine subspace $A^\mu_\St(\X)$. It is also the intersection of $C_g^\mu(\X)=\mu C_g^1(\X)$ with the convex polyhedron $P_\ILC(\X)$ defined by $\B\V \ge \vb - \A\X$, which is independent from $\mu$. The growth vectors with arbitrary positive growth rate and associated concentration vector $\X$ are given by: 
\begin{equation}
\label{GP+X}
Sol^>_{\St,\Irr,\ILC}(\X)=Sol^>_{\St,\Irr}(\X)\cap P_\ILC(\X) =\bigcup_{\mu>0} \mu C_g^1(\X)\cap P_\ILC(\X)
\end{equation} 
i.e., a convex polyhedron (intersection of the conical hull of $C_g^1(\X)$ with $P_\ILC(\X)$) excluding $\0$.

\subsection{Simple models of self\hyp{}fabrication}\label{2.4}
The models of self\hyp{}fabrication consider both metabolism and the synthesis of enzymes and ribosomes. The set $\mathsf{R}$ of reactions is thus partitioned into the set $\mathsf{R^{met}}$ of metabolic reactions (catalyzed by an enzyme, with one reaction per enzyme) and the set $\mathsf{R^{syn}}$ of synthesis (of enzymes and the ribosome) reactions (catalyzed by the ribosome, with one reaction synthesizing each enzyme and one reaction synthesizing the ribosome): $\mathsf{R}=\mathsf{R^{met}}\cup\mathsf{R^{syn}}$.  $\overline{\Irr}\subseteq\mathsf{R^{met}}$ denotes the subset of irreversible metabolic reactions, and the synthesis reactions are assumed to be irreversible. Note that we work in this paper with coarse\hyp{}grained models, where catalysis occurs on the level of individual reactions (catalysis cannot thus be identified from the stoichiometry matrix, and the catalyst of every catalytic reaction is specified explicitly apart), unlike what happens with detailed models where individual reactions are not catalytic (enzyme and its various bindings with substrates are present as reactants of detailed reactions and appear thus in the stoichiometry matrices of small subnetworks). The set $\mathsf{Mol}$ of internal molecular species is partitioned then into the set $\mathsf{Met}$ of metabolites and the set $\mathsf{Mac}$ of catalytic macromolecules, namely enzymes and the ribosome pool: $\mathsf{Mol}=\mathsf{Met}\cup\mathsf{Mac}$ with $\mathsf{Mac}=\mathsf{Enz}\cup\{\mathsf{rib}\}$. We index $\mathsf{R^{met}}$ by $\mathsf{Enz}$ by indexing each metabolic reaction by its catalyzing enzyme, and $\mathsf{R^{syn}}$ by $\mathsf{Mac}$ by indexing each synthesis reaction by its synthesized macromolecule. The stoichiometric matrix $\St$ is thus subdivided as follows:
 \begin{equation}
\label{stsf}
\St=\begin{pmatrix} \St^{met} & -\St^{syn} \\ \0 & \I \end{pmatrix}
\end{equation}  
where $\St^{met}\in\R^\mathsf{{Met \times Enz}}$ is the usual stoichiometric matrix of metabolism ($|\mathsf{Met}|\le|\mathsf{Enz}|$), and $\St^{syn}\in\R^\mathsf{{Met \times Mac}}$ records the stoichiometric number of metabolites needed for the synthesis of each enzyme and the ribosome. We will assume that $\St^{met}$ is full rank, i.e., Im $\St^{met} =\R^\mathsf{Met}$. Take care that, due to the presence of the negative sign in front of $\St^{syn}$, the sign convention for the elements of $\St^{syn}$ is the opposite of the usual one, the substrates being positively counted; actually, most of the entries of $\St^{syn}$ are nonnegative, the only negative entries corresponding to metabolites that are produced when enzymes are synthesized, such as ADP. We will then assume that every column of $\St^{syn}$ has at least one positive entry (i.e., each enzyme (and the ribosome) requires at least one metabolite to be consumed for its synthesis) and that every row of $\St^{syn}$ is either nonnegative or nonpositive (i.e., metabolites that are produced in synthesis reactions are different from those that are consumed). Finally, $\I\in\R^\mathsf{{Mac \times Mac}}$ is the identity matrix, denoting that each enzyme (and the ribosome) is made by one enzyme (resp., ribosome) synthesis reaction. The rate vector $\V\in \R^\mathsf{R}$ is also split into the metabolic rate vector $\vct\in \R^\mathsf{Enz}$ and the synthesis rate vector $\w\in \R_+^\mathsf{Mac}$: $\V=\begin{pmatrix}
\vct \\ \w \end{pmatrix}$. And we have $\w=\begin{pmatrix}
\w_E \\ w_r \end{pmatrix}$, where $\w_E\in \R_+^\mathsf{Enz}$ is the enzyme synthesis rate vector, and $w_r\in \R_+$ the ribosome synthesis rate. In the same way, the concentration vector $\X \in \R_+^\mathsf{Mol}$ is split into the metabolite concentration vector $\x \in \R_+^\mathsf{Met}$ and the enzyme/ribosome concentration vector $\vc \in \R_+^\mathsf{Mac}$: $\X=\begin{pmatrix}\x \\ \vc \end{pmatrix}$, with $\vc=\begin{pmatrix}\vc_E \\ c_r \end{pmatrix}$, where $\vc_E\in \R_+^\mathsf{Enz}$ is the enzyme concentration vector, and $c_r\in \R_+$ the ribosome concentration. And the vector $\mm \in \R_+^{*\mathsf{Mol}}$ of molar masses is split into the vector $\mm_x \in \R_+^{*\mathsf{Met}}$ of molar masses of metabolites and the vector $\mm_c=\begin{pmatrix}\mm_E \\ \rho_r\end{pmatrix}\in \R_+^{*\mathsf{Mac}}$ of molar masses of enzymes $\mm_E$ and ribosome $\rho_r$:  $\mm=\begin{pmatrix}\mm_x \\ \mm_c \end{pmatrix}$.

The dynamic growth model (\ref{dynamic},\ref{Irr},\ref{drymass}) takes thus the form:
 \begin{gather}
\frac{d}{dt}\begin{pmatrix} \x(t) \\ \vc(t)\end{pmatrix} = \begin{pmatrix} \St^{met} & -\St^{syn} \\ \0 & \I \end{pmatrix} \begin{pmatrix}\vct(\x(t),\vc(t)) \\ \w(\x(t),\vc(t)) \end{pmatrix} - \mu \begin{pmatrix}\x(t) \\ \vc(t) \end{pmatrix}  \label{dynamicsf}\\
 \vct_{\overline{\Irr}} \ge \0 \quad\quad\quad \w\ge\0 \label{Irrsf}\\
  \mm_x^T \x + \mm_c^T \vc = 1. \label{drymasssf}
\end{gather}  
A consequence of~(\ref{dynamicsf},\ref{drymasssf}) is that the growth rate is imposed by each solution flux vector, given by:
 \begin{equation}
\label{growthratesf}
 \mu = \mm_x^T (\St^{met} \vct -  \St^{syn}\w) + \mm_c^T\w.
\end{equation}  
A consequence of~\eqref{drymasssf} is:
\begin{equation}\label{drymassmetsf}
 \mm_x^T \x \le 1.
\end{equation}  

\subsubsection{Steady state}\label{2.4.1}
At steady state, \eqref{dynamicsf} rewrites as:
\begin{gather} 
 \St^{met}\vct - \St^{syn}\w = \mu \x \label{steadymetsf}  \\
 \w =\mu\vc. \label{steadysynsf} 
\end{gather}
Note that, at steady state, $\w\geq\0$, i.e., the synthesis reactions are necessarily irreversible, even if we had not supposed so. 
\paragraph{Null growth rate} \label{2.4.1.1}
From (\ref{steadymetsf},\ref{steadysynsf},\ref{growthratesf}), the case of a null growth rate is equivalent to:
\begin{equation}
\label{stnullgrsf}  
 \St^{met}\vct  = \0 \quad\quad\quad \w =\0.
\end{equation}
Note that, from \eqref{steadymetsf}, if $\St^{met}\vct  = \0$, then  $\St^{syn}\w  = -\mu\x\leq\0$ with $\w\geq\0$ and thus, from the properties assumed for the matrix $\St^{syn}$, it results that $\w=\0$. This means that, in \eqref{stnullgrsf}, $\w=\0$ is actually a consequence of $\St^{met}\vct  = \0$, and finally $\mu=0$ is equivalent to $\St^{met}\vct  = \0$.
The steady state model with a null growth rate boils down to a standard steady state metabolic model with no synthesis at all, and the results of subsubsection~\ref{2.2.1} apply by replacing $\St$ with $\St^{met}$. In particular, the solution space $\overline{Sol}^0_{\St^{met},\overline{\Irr}}$ depends only on the metabolic stoichiometry and the irreversibility, and is given by the flux cone, denoted $\overline{C}_f$, of dimension $|\mathsf{Enz}|-|\mathsf{Met}|$ (as $\St^{met}$ is full rank):
 \begin{equation}
\label{FCsf}
 \overline{Sol}^0_{\St^{met},\overline{\Irr}} = \overline{C}_f \df \{(\vct,\0) \in \R^\mathsf{Enz} \times \R^\mathsf{Mac} \mid \St^{met} \vct = \0, \vct_{\overline{\Irr}} \ge \0\}.
\end{equation}  
$\overline{C}_f$ is an s\hyp{}cone, and the \efvs (identical to \efms) constitute its generators for the conformal conical sum, similarly to \eqref{c-0-generators}.

Actually, this model is rarely used in this manner, i.e., to handle the null growth rate case. In the absence of an explicit modeling of the self\hyp{}fabrication by synthesis reactions, and relying only on the metabolic model, an attempt to capture, nevertheless, cellular growth is achieved by introducing a so\hyp{}called ``biomass reaction'' $\mathsf{bm}$, which is a virtual reaction with fixed stoichiometry (given by the vector $-\mathsf{s^{bm}}$) used to model the average demand for biomass components (i.e., $\mathsf{bm}$ consumes all precursor metabolites necessary for cell synthesis in -- approximately -- the right proportions). The assumption is made that the growth rate $\mu$ is proportional to the rate of $\mathsf{bm}$ and thus the problem of maximizing $\mu$ at steady state boils down to the linear optimization problem of maximizing the rate of $\mathsf{bm}$. In such an approximate model of cellular growth, the stoichiometry matrix considered is thus $\begin{pmatrix} \St^{met} & -\mathsf{s^{bm}}\end{pmatrix}$ and the solution space is given by the s\hyp{}cone $\overline{C}^{\mathsf{bm}}_f$:
\begin{equation}
\label{FCbm}
 \overline{Sol}^{\mathsf{bm}}_{\St^{met},\overline{\Irr}} = \overline{C}^{\mathsf{bm}}_f \df \{(\vct,v_{\mathsf{bm}}) \in \R^{\mathsf{Enz}\cup\{\mathsf{bm}\}} \mid \begin{pmatrix} \St^{met} & -\mathsf{s^{bm}}\end{pmatrix} \begin{pmatrix} \vct \\ v_{\mathsf{bm}}\end{pmatrix} = \0, \vct_{\overline{\Irr}} \ge \0\}
\end{equation}  
where $\mu$ is proportional to $v_{\mathsf{bm}}$. And again the \efvs are the generators of $\overline{C}^{\mathsf{bm}}_f$ for the conformal conical sum.
\paragraph{Non\hyp{}null growth rate}\label{2.4.1.2}
A consequence of (\ref{steadymetsf},\ref{steadysynsf}) is:
 \begin{equation}
\label{stnonnullgrsf}
 \St^{met}\vct - \St^{syn}\w \geq\0 \quad\quad\quad\w\geq\0.
\end{equation}  
Each solution $(\vct,\w)$ of \eqref{stnonnullgrsf} is provided with its associated growth rate 
\begin{equation}\label{muvw}  
\mu(\vct,\w) = \mm_x^T (\St^{met} \vct -  \St^{syn}\w) + \mm_c^T\w 
\end{equation}
coming from \eqref{growthratesf}, and, if $\mu(\vct,\w)\neq 0$ (which is equivalent, from the fact that $\mm_x$ and $\mm_c$ are positive vectors and from the properties of $\St^{syn}$, to $\St^{met}\vct \neq \0$), its associated concentration vectors 
\begin{equation}\label{xcvw}
\x(\vct,\w)=\mu(\vct,\w)^{-1}(\St^{met}\vct - \St^{syn}\w) \quad\quad\vc(\vct,\w)=\mu(\vct,\w)^{-1}\w
\end{equation}
coming from (\ref{steadymetsf},\ref{steadysynsf}). Reciprocally, from a solution $(\vct,\w)$ of \eqref{stnonnullgrsf}, such that $\St^{met}\vct \neq \0$, together with its (non\hyp{}null) associated growth rate and concentration vectors, (\ref{steadymetsf},\ref{steadysynsf}) follow, as well as \eqref{drymasssf}. It results that the steady\hyp{}state growth model (\ref{steadymetsf},\ref{steadysynsf},\ref{Irrsf},\ref{drymasssf}) is equivalent, in the case of non\hyp{}null growth, to the model given by (\ref{stnonnullgrsf},\ref{Irrsf}) with $\St^{met}\vct \neq \0$, each solution flux vector being equipped with its associated growth rate and concentration vectors.

In total, the global solution space for both null and non\hyp{}null growth rates, $\overline{Sol}_{\St,\overline{\Irr}}$, that depends only on the stoichiometry and irreversibility, is the  growth cone $\overline{C}_g$ of dimension $|\mathsf{Enz}|+|\mathsf{Mac}|=2|\mathsf{Enz}|+1$ whose elements are the growth modes \gms:
 \begin{equation}
\label{GCsf}
 \overline{Sol}_{\St,\overline{\Irr}} = \overline{C}_g \df \{(\vct,\w) \in \R^\mathsf{Enz} \times \R^\mathsf{Mac} \mid \St^{met}\vct - \St^{syn}\w \geq\0, \vct_{\overline{\Irr}} \ge \0, \w\ge\0\}.
\end{equation}  
The flux cone $\overline{C}_f$ corresponding to null growth rate is thus the face of $\overline{C}_g$ of dimension $|\mathsf{Enz}|-|\mathsf{Met}|$ defined by $\St^{met}\vct = \0$ (and thus $\w=\0$). And the solution space for non\hyp{}null growth rate, $\overline{Sol}^>_{\St,\overline{\Irr}}$, is given by the cone $\overline{C}_g$ with its face $\overline{C}_f$ removed:
 \begin{equation}
\label{GC+sf}
\overline{Sol}^>_{\St,\overline{\Irr}} = \overline{C}_g\backslash \overline{C}_f \df \{(\vct,\w) \in \R^\mathsf{Enz} \times \R^\mathsf{Mac} \mid \St^{met}\vct - \St^{syn}\w \geq\0, \vct_{\overline{\Irr}} \ge \0, \w\ge\0,\St^{met}\vct\neq\0\}.
\end{equation}  
The growth modes in $\overline{C}_g\backslash \overline{C}_f$ have their associated positive growth rate~\eqref{muvw} and concentration vectors~\eqref{xcvw}. 
Note that, for a growth mode $(\vct,\w)\in \overline{C}_g\backslash \overline{C}_f$, $\w\neq\0$ as soon as $\vc\neq\0$.

The elementary growth modes \egms are the conformally non\hyp{}decomposable vectors of $\overline{C}_g$. They are made up of the $\efms$ of the face $\overline{C}_f$ (support\hyp{}minimal in $\overline{C}_f$ but not in $\overline{C}_g$) and the elementary growth modes in $\overline{C}_g\backslash \overline{C}_f$, and we have the decompositions as conformal conical hulls similar to (\ref{c-generators},\ref{c-+-generators}).

The $\gms$ of $\overline{C}_g$ whose associated growth rate is equal to a given $\mu$ are obtained as the intersection $\overline{C}_g^\mu$ of the cone $\overline{C}_g$ with the hyperplane of equation $\mu(\vct,\w)=\mu$:
 \begin{gather}
 \overline{C}_g^\mu \df \{(\vct,\w)\in \overline{C}_g\mid\mu(\vct,\w)=\mu\} \nonumber\\
 = \{(\vct,\w) \in \R^\mathsf{Enz} \times \R^\mathsf{Mac} \mid \St^{met}\vct - \St^{syn}\w \geq\0, \vct_{\overline{\Irr}} \ge \0, \w\ge\0,\mm_x^T (\St^{met} \vct -  \St^{syn}\w) + \mm_c^T\w=\mu\}.
 \label{GCmusf}
\end{gather}  
Note that $\overline{C}_g^\mu = \mu\overline{C}_g^1$ for any $\mu>0$. We have thus $\overline{C}_g=\bigcup_{\mu\geq 0}\overline{C}_g^\mu$, with $\overline{C}_g^0=\overline{C}_f$ and, for any $\mu>0$, $\overline{Sol}^\mu_{\St,\overline{\Irr}}=\overline{C}_g^\mu$ a convex polyhedron, whose recession cone is equal to $\overline{C}_f$. We thus have a canonical conformal decomposition analogous to \eqref{c-mu-generators} for $\overline{C}_g^\mu$ for any $\mu>0$, and we can continue to call \egms the elementary vectors of $\overline{C}_g^\mu$, made up of the \efms of $\overline{C}_f$ and the vertices of $\overline{C}_g^\mu$.

If we fix the metabolite concentration vector $\x \in \R_+^\mathsf{Met}$ satisfying~\eqref{drymassmetsf}, the growth modes with positive growth rate $\mu$ and associated metabolite concentration vector $\x$ are given by the polyhedron $\overline{C}_g^\mu(\x)$ of dimension $2|\mathsf{Enz}|-|\mathsf{Met}|$ (whose recession cone is identical to $\overline{C}_f$):
 \begin{gather}
\overline{C}_g^\mu(\x) \df \overline{C}_g^\mu\cap  \{(\vct,\w) \in \R^\mathsf{Enz} \times \R^\mathsf{Mac} \mid \St^{met}\vct - \St^{syn}\w  =\mu\x\}\nonumber \\
= \{(\vct,\w) \in \R^\mathsf{Enz} \times \R^\mathsf{Mac} \mid \St^{met}\vct - \St^{syn}\w  =\mu\x, \vct_{\overline{\Irr}} \ge \0, \w\ge\0, \mm_c^T\w=\mu(1-\mm_x^T\x)\}.
\label{GCmuXsf}
\end{gather}  
$\overline{Sol}^\mu_{\St,\overline{\Irr}}(\x)=\overline{C}_g^\mu(\x)=\mu\overline{C}_g^1(\x)$ is the intersection of $\overline{C}_g^\mu$ with the affine subspace $A^\mu_{\St^{met},\St^{syn}}(\x)=(\mu\vct_0,\0) +$Ker $\begin{pmatrix} \St^{met} & -\St^{syn}\end{pmatrix}$, with $\vct_0$ any vector such that $\St^{met} \vct_0 =\x$. The growth modes with arbitrary positive growth rate and associated metabolite concentration vector $\x$ are given by:
\begin{equation}
\label{GC+Xsf}
\overline{Sol}^>_{\St,\overline{\Irr}}(\x)=\overline{C}_g^>(\x)\df\bigcup_{\mu>0}\mu \overline{C}_g^1(\x)
\end{equation}
i.e., the conical hull of the polyhedron $\overline{C}_g^1(\x)$ excluding $\0$.

\subsubsection{Steady state in presence of additional inhomogeneous linear constraints}\label{2.4.2}
Consider now the case of a constraint\hyp{}based model where inhomogeneous linear constraints are added.

\paragraph{Null growth rate}\label{2.4.2.1}
We assume that an arbitrary set $\overline{\ILC}^0$ of inhomogeneous linear constraints on fluxes is added. But, as $\w=\0$ at null growth rate \eqref{stnullgrsf}, the constraints can be only on the metabolic fluxes:
 \begin{equation}
\label{ILCsf}
\overline{\ILC}^0(\vct)\df\B_1\vct \ge \vb
\end{equation}  
where $\B_1 \in \R^{l \times\mathsf{Enz}}$ and $\vb \in \R^{*l}$ , defining a general convex polyhedron $\overline{P}_{\overline{\ILC}^0} = \{(\vct,\0) \in \R^\mathsf{Enz} \times \R^\mathsf{Mac} \mid \B_1\vct \ge \vb\}$. The solution space $\overline{Sol}^0_{\St^{met},\overline{\Irr},\overline{\ILC}^0}$  for the steady\hyp{}state model at null growth is thus now the flux polyhedron denoted $\overline{P}_f$ defined by:
 \begin{equation}
\label{FPsf}
\overline{Sol}^0_{\St^{met},\overline{\Irr},\overline{\ILC}^0} = \overline{P}_f \df \overline{C}_f \cap \overline{P}_{\overline{\ILC}^0} \df \{(\vct,\0) \in \R^\mathsf{Enz} \times \R^\mathsf{Mac} \mid \St^{met} \vct = \0, \vct_{\overline{\Irr}} \ge \0, \B_1\vct \ge \vb\}.
\end{equation}  
The elements of $\overline{P}_f$ are the flux vectors $\fvs$, determined only by metabolic stoichiometry, irreversibility, and the additional linear constraints. The recession cone of $\overline{P}_f$ is given by: $C_{\overline{P}_f}=\overline{C}_f\cap\{(\vct,\0) \in \R^\mathsf{Enz} \times \R^\mathsf{Mac} \mid \B_1 \vct \ge \0\}$ and the conformal decomposition of $\overline{P}_f$ into \efvs is analogous to \eqref{conv-0-generators}.
\paragraph{Non\hyp{}null growth rate}\label{2.4.2.2}
At non\hyp{}null growth rate, an arbitrary set $\overline{\ILC}$ of inhomogeneous linear constraints on both (metabolic and synthesis) fluxes and (metabolite and enzyme/ribosome) concentrations can be added:
 \begin{equation}
\label{xvILCsf}
\overline{\ILC}(\x,\vc,\vct,\w)\df\A_1\x+\A_2\vc+\B_1\vct+\B_2\w \ge \vb
\end{equation}  
where $\A_1 \in \R^{l \times\mathsf{Met}}, \A_2 \in \R^{l \times\mathsf{Mac}}, \B_1 \in \R^{l \times\mathsf{Enz}},\B_2 \in \R^{l \times\mathsf{Mac}}$ and $\vb \in \R^{*l}$. Note that, taken into account the steady\hyp{}state equations (\ref{steadymetsf},\ref{steadysynsf}), \eqref{xvILCsf} is equivalent, for non\hyp{}null growth, to:
 \begin{equation}
\label{vILCsf}
(\A_1\St^{met}+\mu\B_1)\vct + (\A_2-\A_1\St^{syn}+\mu\B_2)\w\ge \mu\vb
\end{equation}  
that defines, for each given $\mu>0$, a convex polyhedron $\overline{P}_{\overline{\ILC}}^\mu$ in $\R^\mathsf{Enz} \times \R^\mathsf{Mac}$.
It results that the steady\hyp{}state model (\ref{steadymetsf},\ref{steadysynsf},\ref{Irrsf},\ref{drymasssf},\ref{xvILCsf}) is equivalent, in the case of non\hyp{}null growth, to the model given by ($\ref{stnonnullgrsf},\ref{Irrsf},\ref{vILCsf})$ with $\St^{met}\vct \neq \0$, each solution flux vector $(\vct,\w)$ being equipped with its associated growth rate $\mu(\vct,\w)$~\eqref{muvw} and concentration vectors $\x(\vct,\w), \vc(\vct,\w)$~\eqref{xcvw}. The corresponding solution space $\overline{Sol}^>_{\St,\overline{\Irr},\overline{\ILC}}$ is  defined by:
 \begin{gather}
 \overline{Sol}^>_{\St,\overline{\Irr},\overline{\ILC}} = \{(\vct,\w) \in \R^\mathsf{Enz} \times \R^\mathsf{Mac} \mid \St^{met}\vct - \St^{syn}\w \geq\0, \vct_{\overline{\Irr}} \ge \0, \w\ge\0,\St^{met}\vct \neq \0, \nonumber \\
 (\A_1\St^{met}+(\mm_x^T \St^{met} \vct  + (\mm_c^T- \mm_x^T \St^{syn})\w)\B_1)\vct \nonumber \\
 + (\A_2-\A_1\St^{syn}+(\mm_x^T \St^{met} \vct  + (\mm_c^T- \mm_x^T \St^{syn})\w)\B_2)\w\ge (\mm_x^T \St^{met} \vct  + (\mm_c^T- \mm_x^T \St^{syn})\w)\vb\}. \label{sol+sf}
\end{gather}  
We see that the last constraint, derived from $\overline{\ILC}$, is not linear, but quadratic in $(\vct,\w)$, which implies that the solution space cannot be represented in the framework of linear programming and convex geometry. To obtain a linear constraint, we will reason at a fixed positive growth rate $\mu$.

We have $\overline{Sol}^>_{\St,\overline{\Irr},\overline{\ILC}}=\bigcup_{\mu>0}\overline{P}_g^\mu$, with:
 \begin{gather}
 \overline{P}_g^\mu \df \overline{C}_g^\mu\cap \overline{P}_{\overline{\ILC}}^\mu \df \{(\vct,\w) \in \R^\mathsf{Enz} \times \R^\mathsf{Mac} \mid \St^{met}\vct - \St^{syn}\w \geq\0, \vct_{\overline{\Irr}} \ge \0, \w\ge\0,\nonumber \\
\mm_x^T \St^{met} \vct  + (\mm_c^T- \mm_x^T \St^{syn})\w=\mu,
(\A_1\St^{met}+\mu\B_1)\vct + (\A_2-\A_1\St^{syn}+\mu\B_2)\w\ge \mu\vb\}. \label{GPsf}
\end{gather}  
For any given $\mu>0$, $\overline{Sol}^\mu_{\St,\overline{\Irr},\overline{\ILC}}=\overline{P}_g^\mu$ is a convex polyhedron, still called the growth polyhedron (for growth rate $\mu$), and its elements are the growth vectors $\gvs$ (associated to $\mu$). They are determined by stoichiometry, irreversibility, additional linear constraints, and growth rate, and do not depend on concentrations; however, each growth vector $(\vct,\w)$ is provided with its associated concentration vectors $\x(\vct,\w)=\mu^{-1}(\St^{met}\vct - \St^{syn}\w)$ and $\vc(\vct,\w)=\mu^{-1}\w$. The recession cone of $\overline{P}_g^\mu$ is identical to that of $\overline{P}_f$ (and thus independent from $\mu$): $C_{\overline{P}_g^\mu}=C_{\overline{P}_f}=\overline{C}_f\cap\{(\vct,\0) \in \R^\mathsf{Enz} \times \R^\mathsf{Mac} \mid \B_1 \vct \ge \0\}$. The conformal decomposition of $\overline{P}_g^\mu$ according to the elementary growth vectors $\egvs$ is analogous to \eqref{conv-p-generators}.

If we define, for $\mu =0$, $\overline{P}_g^0\df \overline{P}_f$, then this decomposition still holds for $\mu =0$ and we obtain that the global solution space, for both null and non\hyp{}null growth rates, is given by: $\overline{Sol}_{\St,\overline{\Irr},\overline{\ILC}}\df \overline{Sol}^0_{\St,\overline{\Irr},\overline{\ILC}}\cup \overline{Sol}^>_{\St,\overline{\Irr},\overline{\ILC}}=\bigcup_{\mu\geq 0}\overline{P}_g^\mu$.

If we fix the metabolite concentration vector $\x \in \R_+^\mathsf{Met}$ satisfying~\eqref{drymassmetsf},  the growth vectors with positive growth rate $\mu$ and associated metabolite concentration vector $\x$ are given by the polyhedron $\overline{P}_g^\mu(\x)$ (whose recession cone is identical to that of $\overline{P}_f$):
 \begin{gather}
\overline{P}_g^\mu(\x) \df \overline{P}_g^\mu\cap\{(\vct,\w) \in \R^\mathsf{Enz} \times \R^\mathsf{Mac}  \mid \St^{met}\vct - \St^{syn}\w =\mu\x\} \nonumber \\
\df \{(\vct,\w) \in \R^\mathsf{Enz} \times \R^\mathsf{Mac}  \mid \St^{met}\vct - \St^{syn}\w =\mu\x,\vct_{\overline{\Irr}} \ge \0, \w\ge\0, \mm_c^T\w=\mu(1-\mm_x^T\x), \nonumber \\
\mu\B_1\vct + (\A_2+\mu\B_2)\w\ge \mu\vb-\mu\A_1\x\}.
\label{GPxsf}
\end{gather}  
$\overline{Sol}^\mu_{\St,\overline{\Irr},\overline{\ILC}}(\x)=\overline{P}_g^\mu(\x)$ is the intersection of $\overline{P}_g^\mu$ with the affine subspace $A^\mu_{\St^{met},\St^{syn}}(\x)$. It is also the intersection of $\overline{C}_g^\mu(\x)$ with the convex polyhedron $\overline{P}_{\overline{\ILC}}^\mu(\x)$ defined by the equations $\mu\B_1\vct + (\A_2+\mu\B_2)\w\ge \mu\vb-\mu\A_1\x$. Note that $\overline{Sol}^>_{\St,\overline{\Irr},\overline{\ILC}}(\x)=\bigcup_{\mu>0} \overline{P}_g^\mu(\x)$ is no longer a polyhedron excluding $\0$, except if $\A_2$ is null. In this latter case, the linear constraints are reduced to $\B_1\vct + \B_2\w\ge \vb-\A_1\x$, independent of $\mu$, and define a polyhedron $\overline{P}_{\overline{\ILC}}(\x)$, and $\overline{Sol}^>_{\St,\overline{\Irr},\overline{\ILC}}(\x)$ is the intersection of the conical hull of $\overline{C}_g^1(\x)$ with this polyhedron (excluding $\0$).

\section{Thermodynamic constraints}\label{thermo}
In fact, the models presented in section~\ref{intro} are an under\hyp{}approximation of reality because they do not take into account all biological constraints. By consequence, their solution spaces in terms of flux vectors are larger than would be the real ones, which means that certain solutions are spurious. Instead of filtering these solutions afterward based on the new constraints, there is a significant computational advantage in integrating as many of these constraints as possible into the model and studying the structure of the new, restricted solution space. Let us begin with the thermodynamic constraints.

Thermodynamics dictates the direction of a reaction based on the concentrations of reactants and products (and the reaction stoichiometry and equilibrium constant).
Assuming constant pressure and a closed system, according to the second law of thermodynamics, a reaction $i$ proceeds spontaneously only in the direction of its negative Gibbs free energy $\Delta_r G_i$~\cite{Atkins2014}, given by:
\begin{equation}
\label{gibbs}
\Delta_r G_i = RT \ln ({\prod}_{j\in\mathsf{Mol}} \X_j^{\St_{ji}} / \hat{K}_{eq}^i)
\end{equation}
  where:
$R$ is the molar gas constant, $T$ the absolute temperature, $\hat{K}_{eq}^i$ the apparent equilibrium constant of the reaction $i$ (that involves, when $i$ is a transfer reaction, the concentrations of external molecular species, which are assumed to be known from the environment), and, as above, $\X_j$ is the concentration of internal molecular species $j$ (assumed to be non\hyp{}zero)  and $\St_{ji}$ the stoichiometric coefficient of $j$ in reaction $i$. This means that $\Delta_r G_i < 0$, (resp., $\Delta_r G_i > 0$) is a necessary condition to get $\V_i > 0$ (resp., $\V_i < 0$), which can be expressed by the constraint: $sign(\V_i) \le -sign(\Delta_r G_i)$.
And a flux vector $\V$  is thermodynamically feasible~\cite{Henry2007} if and only if all its components $\V_i$ satisfy such a constraint (it is enough to consider those $i \in supp(\V)$ as the constraint is trivially satisfied when $\V_i = 0$). The thermodynamic constraint for $\V$, that depends on the 
vector $\X$ of internal molecular species concentrations, can thus be defined as:
\begin{equation}
\label{tcX}
\tc_\X(\V) \df \forall i \in supp(\V), sign(\V_i) = -sign(\Delta_r G_i)= -sign(
{\prod}_{j\in\mathsf{Mol}} \X_j^{\St_{ji}} - \hat{K}_{eq}^i).
\end{equation}

For given $\X$, let   $\ts_\X \in \{-,0,+\}^\mathsf{R}$ be the fixed thermodynamic sign vector defined by:
 \begin{equation}
\label{tsX}
(\ts_\X)_i \df -sign(
{\prod}_{j\in\mathsf{Mol}} \X_j^{\St_{ji}} - \hat{K}_{eq}^i)
 \quad \quad \text{for } i \in \mathsf{R}.
\end{equation}
Then the thermodynamic constraint $\tc_\X$ can be rewritten as:
\begin{equation}
\label{tcXtsX}
\tc_\X(\V) = sign(\V) \le \ts_\X.
\end{equation}
Thus, the set $Sol_{\tc_\X}$ of vectors $\V$ satisfying the constraint $\tc_\X(\V)$ is the set of vectors that conform to the thermodynamic sign vector $\ts_\X$, i.e., the closed orthant $O_{\ts_\X}$ defined by $\ts_\X$, of dimension $|\mathsf{R}|$ if $\ts_\X$ has full support, i.e.,  $(\ts_\X)_i \neq 0$ for all $i$, of lesser dimension otherwise.

In a model of self\hyp{}fabrication, with $\St$ given by \eqref{stsf}, the thermodynamic constraint for metabolic reactions applies to $\vct$ and depends on the vector $\x$ of metabolite concentrations:
\begin{equation}\label{tcxsf}
\tc^{met}_\x(\vct) \df \forall i \in supp(\vct), sign(\vct_i) = -sign(
{\prod}_{j\in\mathsf{Met}} \x_j^{\St^{met}_{ji}} - \hat{K}_{eq}^i) 
\end{equation} 
which can be expressed as:
\begin{equation}
\label{tctssf}
\tc^{met}_\x(\vct) = sign(\vct) \le \ts^{met}_\x
\end{equation}
by introducing the thermodynamic sign vector defined, for a given $\x$, by:
\begin{equation}\label{tsmet}
(\ts^{met}_\x)_i \df -sign(
{\prod}_{j\in\mathsf{Met}} \x_j^{\St^{met}_{ji}} - \hat{K}_{eq}^i) \quad \quad \text{for } i \in \mathsf{Enz}  
\end{equation}
The set $Sol_{\tc^{met}_\x}$ of vectors $\vct$ satisfying the constraint $\tc^{met}_\x(\vct)$ is thus the set of vectors that conform to the thermodynamic sign vector $\ts^{met}_\x$, i.e., the closed orthant $O_{\ts^{met}_\x}$ defined by $\ts^{met}_\x$.

Regarding synthesis reactions, we observed that they are irreversible, and we will see that the associated kinetic functions (whose signs provide the thermodynamic constraint) depend only on $\x$ and not on $\vc$ (i.e., they are independent of the concentrations of the enzymes/ribosome synthesized), and are positive. So the thermodynamic constraint is automatically satisfied for these reactions.

Note that irreversible reactions listed in $\Irr$ are based on expert knowledge, which can be viewed as a form of compiled thermodynamic knowledge. Therefore, we will assume thermodynamic consistency in these irreversibility data, meaning that any thermodynamically feasible flux vector satisfies these constraints. We thus assume $(\ts_\X)_i\ge0$ for all $i\in\Irr$, i.e., that the concentrations $\X_j$ of internal molecular species $j$ satisfy: 
\begin{equation}
\label{tcirr}
{\prod}_{j\in\mathsf{Mol}} \X_j^{\St_{ji}} \le \hat{K}_{eq}^i \quad\text{ for } i\in\Irr.
\end{equation}
For a model of self\hyp{}fabrication, this applies to irreversible metabolic reactions listed in $\overline{\Irr}$. We thus assume $(\ts^{met}_\x)_i\ge 0$ for all $i\in\overline{\Irr}$, i.e., that the concentrations $\x_j$ of metabolites $j$ satisfy:
\begin{equation}
\label{tcirrsf}
{\prod}_{j\in\mathsf{Met}} \x_j^{\St^{met}_{ji}} \le \hat{K}_{eq}^i \quad\text{ for } i\in\overline{\Irr}.
\end{equation}
With these assumptions, thermodynamic constraints only apply to reactions in $\mathsf{R}\backslash\Irr$ (resp., in $\mathsf{Enz}\backslash\overline{\Irr}$ for a self\hyp{}fabrication model).

According to thermodynamics, the directions of reaction rates depend on the concentrations of the internal molecular species. The situation is thus completely different for the case of null growth rate, where we saw that these concentrations can be fixed arbitrarily, independently of the solution flux vector, and for the case of non\hyp{}null growth rate, where we saw that these concentrations are imposed by each solution flux vector.

\subsection{Null growth rate}\label{3.1}
We refer the reader to \cite{Dague2021} for proofs and details and present only the main results. In the following, for what concerns models of self\hyp{}fabrication at null growth rate, so with $\w=\0$, in order to simplify the notations we identify the subspace $\R^\mathsf{Enz} \times \{\0\}$ of $\R^\mathsf{Enz} \times \R^\mathsf{Mac}$ with $\R^\mathsf{Enz}$ and consider thus $\overline{C}_f$ and $\overline{P}_f$ as subsets of $\R^\mathsf{Enz}$, i.e. of a space of dimension $|\mathsf{Enz}|$ instead of $|\mathsf{R}|$, as thermodynamic constraints for these models will be expressed in this space.

\subsubsection{Fixed internal concentrations}\label{3.1.1}
Assume first that the concentration vector $\X$ of the internal molecular species (resp., $\x$ of the metabolites for a self\hyp{}fabrication model) is known and given, satisfying (\ref{drymass},\ref{tcirr}) (resp., (\ref{drymassmetsf},\ref{tcirrsf})). Then the space of flux modes in $C_f$ (resp., $\overline{C}_f$) satisfying the thermodynamic constraint $\tc_\X$ (resp., $\tc^{met}_\x$) is an s\hyp{}cone, made up of vectors of $C_f$ (resp., $\overline{C}_f$) which conform to the thermodynamic sign vector $\ts_\X$ (resp., $\ts^{met}_\x$):
 \begin{gather}
 Sol^0_{\St,\Irr,\tc_\X} \df Sol^0_{\St,\Irr} \cap Sol_{\tc_\X} = C_{f\leq\ts_\X} \label{tcxFC} \\
  \overline{Sol}^0_{\St^{met},\overline{\Irr},\tc^{met}_\x} \df \overline{Sol}^0_{\St^{met},\overline{\Irr}}\cap Sol_{\tc^{met}_\x} = {\overline{C}}_{f\leq\ts^{met}_\x}. \label{tcxFCsf}
\end{gather}  
This flux cone consists of a single flux tope \FT. \FT is given by $C_{f\le\boldsymbol{\upeta}}$ (resp., ${\overline{C}}_{f\le\boldsymbol{\upeta}}$), where $\boldsymbol{\upeta}$ is the (unique) maximal sign vector in $sign(C_f)$ (resp., $sign(\overline{C}_f)$, such that $\boldsymbol{\upeta}\leq\ts_\X$ (resp., $\boldsymbol{\upeta}\leq\ts_\X^{met}$). Considering the decomposition of $C_f$ (resp., $\overline{C}_f$) into flux topes $C_{f\le\boldsymbol{\upeta^j}}$ (resp., ${\overline{C}}_{f\le\boldsymbol{\upeta^j}}$), we have: $\boldsymbol{\upeta}_i=\ts_{\X i}$ (resp., $=\ts^{met}_{\x i}$) if it exists $j$ with $\boldsymbol{\upeta}^j_i=\ts_{\X i}$ (resp., $=\ts^{met}_{\x i}$), and $=0$ else. Its \efvs (identical to \efms and \exvs) are those \efvs (identical to $\efms$) of $C_f$ (resp., $\overline{C}_f$) which satisfy the constraint $\tc_\X$ (resp., $\tc^{met}_\x$), i.e., which conform to $\ts_\X$ (resp., $\ts^{met}_\x$). 

This generalizes to the case with additional inhomogeneous linear constraints $\ILC^0$ (resp., $\overline{\ILC}^0$). The space of flux vectors in $P_f$ (resp., $\overline{P}_f$) satisfying the thermodynamic constraint $\tc_\X$ (resp., $\tc^{met}_\x$) is a flux polyhedron, made up of vectors of $P_f$ (resp., $\overline{P}_f$) which conform to the thermodynamic sign vector $\ts_\X$ (resp., $\ts^{met}_\x$):
 \begin{gather}
 Sol^0_{\St,\Irr,\ILC^0,\tc_\X} \df Sol^0_{\St,\Irr,\ILC^0} \cap Sol_{\tc_\X} = P_{f\leq\ts_\X} \label{tcxFP} \\
  \overline{Sol}^0_{\St^{met},\overline{\Irr},\overline{\ILC}^0,\tc^{met}_\x} \df \overline{Sol}^0_{\St^{met},\overline{\Irr},\overline{\ILC}^0}\cap Sol_{\tc^{met}_\x} = {\overline{P}}_{f\leq\ts^{met}_\x}.
 \label{tcxFPsf}
\end{gather}  
This flux polyhedron consists of a single flux tope \FT. \FT is given by $P_{f\le\boldsymbol{\upeta}}$ (resp., ${\overline{P}}_{f\le\boldsymbol{\upeta}}$), where $\boldsymbol{\upeta}$ is the (unique) maximal sign vector in $sign(P_f)$ (resp., $sign(\overline{P}_f)$, such that $\boldsymbol{\upeta}\leq\ts_\X$ (resp., $\boldsymbol{\upeta}\leq\ts_\X^{met}$). Considering the decomposition of $P_f$ (resp., $\overline{P}_f$) into flux topes $P_{f\le\boldsymbol{\upeta^j}}$ (resp., ${\overline{P}}_{f\le\boldsymbol{\upeta^j}}$), we have: $\boldsymbol{\upeta}_i=\ts_{\X i}$ (resp., $=\ts^{met}_{\x i}$) if it exists $j$ with $\boldsymbol{\upeta}^j_i=\ts_{\X i}$ (resp., $=\ts^{met}_{\x i}$), and $=0$ else. Its \efvs (identical to the union of its \exps and  the \exvs of its recession cone) are those $\efvs$ of $P_f$ (resp., $\overline{P}_f$) which satisfy the constraint $\tc_\X$ (resp., $\tc^{met}_\x$), i.e., which conform to $\ts_\X$ (resp., $\ts^{met}_\x$). 

\subsubsection{Arbitrary internal concentrations}\label{3.1.2}
Let us now consider the more usual case where the concentrations of the internal molecular species are unknown. The flux vector $\V$ (resp., $\vct$ for a self\hyp{}fabrication model) is no longer constrained by $\tc_\X$ (resp., $\tc^{met}_\x$) for a fixed concentration vector $\X$ (resp., $\x$), but by the union of these constraints for all $\X$ (resp., $\x$), i.e., by a constraint that is existentially quantified on internal concentrations, of the form $\exists \X \text{ } \tc_\X$, (resp., $\exists \x \text{ } \tc^{met}_\x$). Now, the existential quantification is not necessarily over all internal concentration vectors $\X \in \R_+^{*\mathsf{Mol}}$ (resp., $\x \in \R_+^{*\mathsf{Met}}$), but the constraint can be tightened by restricting the internal concentration vectors involved. Actually, we know that these concentration vectors should satisfy the constraints (\ref{drymass},\ref{tcirr}) (resp., (\ref{drymassmetsf},\ref{tcirrsf})), and other constraints may be added, such that lower bounds and upper bounds on concentrations that are often known. In whole generality, we will note $\cc(\X)$ (resp., $\cc^{met}(\x)$) the resulting constraint on internal concentrations that is considered and define the constraint $\tc(\V)$ (resp., $\tc^{met}(\vct)$), parameterized by $\cc$ (resp., $\cc^{met}$), as (the complete notation should be $\tc_\cc(\V)$ (resp., $\tc^{met}_{\cc^{met}}(\vct)$) but we avoid complicating the notation, keeping in mind that $\cc$ (resp., $\cc^{met}$) is implicit):
\begin{gather}
\tc(\V) \df \exists \X \text{ } \cc(\X)\land \tc_\X(\V) = \exists \X \text{ } \cc(\X)\land sign(\V) \le \ts_\X  \label{tcb} \\
\tc^{met}(\vct) \df \exists \x \text{ } \cc^{met}(\x)\land\tc^{met}_\x(\vct) = \exists \x \text{ }\cc^{met}(\x)\land sign(\vct) \le \ts^{met}_\x. \label{tcbsf}
\end{gather}   
The absence of constraints on the internal concentrations is simply expressed by giving to $\cc$ (resp., $\cc^{met}$) the value $True$.

The set $Sol_\tc$ (resp., $Sol_{\tc^{met}}$) of vectors $\V$ (resp., $\vct$) satisfying the constraint $\tc(\V)$ (resp., $\tc^{met}(\vct)$) is thus the set of vectors that conform to the thermodynamic sign vector $\ts_\X$ for some $\X$ satisfying $\cc$ (resp., $\ts^{met}_\x$ for some $\x$ satisfying $\cc^{met}$), i.e., the union, for all $\X$ such that $\cc(\X)$ is true (resp., for all $\x$ such that $\cc^{met}(\x)$ is true), of closed orthants $O_{\ts_\X}$ (resp., $O_{\ts^{met}_\x}$): $Sol_\tc = {\bigcup}_{\X \mid  \cc(\X)} Sol_{\tc_\X} = {\bigcup}_{\X \mid  \cc(\X)} O_{\ts_\X}$ (resp., $Sol_{\tc^{met}} = {\bigcup}_{\x \mid  \cc^{met}(\x)} Sol_{\tc^{met}_\x} = {\bigcup}_{\x \mid  \cc^{met}(\x)} O_{\ts^{met}_\x}$). This is obviously enough to take the union over the maximal $\ts_\X$'s (resp., $\ts^{met}_\x$'s) when $\X$ (resp., $\x$) varies, leading to a finite union.

It follows that the space of flux modes in $C_f$ (resp., $\overline{C}_f$) satisfying the thermodynamic constraint $\tc$ (resp., $\tc^{met}$) is a finite union of s\hyp{}cones, made up of vectors of $C_f$ (resp., $\overline{C}_f$) which conform to the thermodynamic sign vector $\ts_\X$ (resp., $\ts^{met}_\x$) for some $\X$ satisfying $\cc$ (resp., $\x$ satisfying $\cc^{met}$):
 \begin{gather}
 Sol^0_{\St,\Irr,\tc} \df Sol^0_{\St,\Irr} \cap Sol_{\tc} = {\bigcup}_{\X \mid  \cc(\X)}C_{f\leq\ts_\X} \label{tcFC} \\
  \overline{Sol}^0_{\St^{met},\overline{\Irr},\tc^{met}} \df \overline{Sol}^0_{\St^{met},\overline{\Irr}}\cap Sol_{\tc^{met}} = {\bigcup}_{\x \mid  \cc^{met}(\x)}\overline{C}_{f\leq\ts^{met}_\x}. \label{tcFCsf}
\end{gather}  
The \efvs (identical to \efms) are those $\efms$ of $C_f$ (resp., $\overline{C}_f$) which satisfy the constraint $\tc$ (resp., $\tc^{met}$), i.e., which conform to $\ts_\X$ (resp., $\ts^{met}_\x$) for some $\X$ satisfying $\cc$ (resp., $\x$ satisfying $\cc^{met}$). Considering the decomposition of $C_f$ (resp., $\overline{C}_f$) into flux topes, we can proceed flux tope by flux tope for the computation of the \efms. Starting from a \FT $C_{f\le\boldsymbol{\upeta}}$ (resp., $\overline{C}_{f\le\boldsymbol{\upeta}}$),  we have: ${\bigcup}_{\X \mid  \cc(\X)}(C_{f\le\boldsymbol{\upeta}})_{\le\ts_\X}={\bigcup}_iC_{f\le\boldsymbol{\upeta^i}}$ (resp., ${\bigcup}_{\x \mid  \cc^{met}(\x)}(\overline{C}_{f\le\boldsymbol{\upeta}})_{\le\ts^{met}_\x}={\bigcup}_i\overline{C}_{f\le\boldsymbol{\upeta^i}}$) where $\{\boldsymbol{\upeta^i}\}$ are the maximal sign vectors in \{\textit{inf}$(\boldsymbol{\upeta},\ts_\X)\mid \cc(\X)\}$  (resp., \{\textit{inf}$(\boldsymbol{\upeta},\ts^{met}_\x)\mid \cc^{met}(\x)\}$), with \textit{inf} defined component\hyp{}wise on sign vectors from \textit{inf}$(+,-)=0$, and the set of \efms for the \FT is equal to ${\bigcup}_i\exvs(C_{f\le\boldsymbol{\upeta^i}})$ (resp., ${\bigcup}_i\exvs(\overline{C}_{f\le\boldsymbol{\upeta^i}})$). So, the solution space is no longer convex but made up of particular faces $C_{f\le\boldsymbol{\upeta^i}}$ (resp., $\overline{C}_{f\le\boldsymbol{\upeta^i}}$) of each flux tope $C_{f\le\boldsymbol{\upeta}}$ (resp., $\overline{C}_{f\le\boldsymbol{\upeta}}$), with $\boldsymbol{\upeta^i} \le \boldsymbol{\upeta}$ and its elementary flux vectors, identical to elementary flux modes, coincide with the extreme vectors of these $C_{f\le\boldsymbol{\upeta^i}}$'s (resp., $\overline{C}_{f\le\boldsymbol{\upeta^i}}$'s).  

In presence of additional inhomogeneous linear constraints $\ILC^0$~\eqref{ILC} (resp., $\overline{\ILC}^0$~\eqref{ILCsf}), the space of flux vectors in $P_f$ (resp., $\overline{P}_f$) satisfying the thermodynamic constraint $\tc$ (resp., $\tc^{met}$) is a finite union of  flux polyhedra, made up of vectors of $P_f$ (resp., $\overline{P}_f$) which conform to the thermodynamic sign vector $\ts_\X$ (resp., $\ts^{met}_\x$) for some $\X$ satisfying $\cc$ (resp., $\x$ satisfying $\cc^{met}$):
 \begin{gather}
 Sol^0_{\St,\Irr,\ILC^0,\tc} \df Sol^0_{\St,\Irr,\ILC^0} \cap Sol_{\tc} = {\bigcup}_{\X \mid  \cc(\X)}P_{f\leq\ts_\X} \label{tcFP} \\
  \overline{Sol}^0_{\St^{met},\overline{\Irr},\overline{\ILC}^0,\tc^{met}} \df \overline{Sol}^0_{\St^{met},\overline{\Irr},\overline{\ILC}^0}\cap Sol_{\tc^{met}} = {\bigcup}_{\x \mid  \cc^{met}(\x)}\overline{P}_{f\leq\ts^{met}_\x}.
 \label{tcFPsf}
\end{gather}  
The \efvs are those $\efvs$ of $P_f$ (resp., $\overline{P}_f$) which satisfy the constraint $\tc$ (resp., $\tc^{met}$), i.e., which conform to $\ts_\X$ (resp., $\ts^{met}_\x$) for some $\X$ satisfying $\cc$ (resp., $\x$ satisfying $\cc^{met}$). Considering the decomposition of $P_f$ (resp., $\overline{P}_f$) into flux topes, we can proceed flux tope by flux tope for the computation of the \efvs. Starting from a \FT $P_{f\le\boldsymbol{\upeta}}$ (resp., $\overline{P}_{f\le\boldsymbol{\upeta}}$),  we have: ${\bigcup}_{\X \mid  \cc(\X)}(P_{f\le\boldsymbol{\upeta}})_{\le\ts_\X}={\bigcup}_iP_{f\le\boldsymbol{\upeta^i}}$ (resp., ${\bigcup}_{\x \mid  \cc^{met}(\x)}(\overline{P}_{f\le\boldsymbol{\upeta}})_{\le\ts^{met}_\x}={\bigcup}_i\overline{P}_{f\le\boldsymbol{\upeta^i}}$) where $\{\boldsymbol{\upeta^i}\}$ are the maximal sign vectors in \{\textit{inf}$(\boldsymbol{\upeta},\ts_\X)\mid \cc(\X)\}$  (resp., \{\textit{inf}$(\boldsymbol{\upeta},\ts^{met}_\x)\mid \cc^{met}(\x)\}$), and the set of \efvs for the \FT is equal to ${\bigcup}_i\exps(P_{f\le\boldsymbol{\upeta^i}})\cup{\bigcup}_i\exvs(C_{P_{f\le\boldsymbol{\upeta^i}}})$ (resp., ${\bigcup}_i\exps(\overline{P}_{f\le\boldsymbol{\upeta^i}})\cup{\bigcup}_i\exvs(C_{\overline{P}_{f\le\boldsymbol{\upeta^i}}})$). So, the solution space is no longer convex but made up of particular faces $P_{f\le\boldsymbol{\upeta^i}}$ (resp., $\overline{P}_{f\le\boldsymbol{\upeta^i}}$) of each flux tope $P_{f\le\boldsymbol{\upeta}}$ (resp., $\overline{P}_{f\le\boldsymbol{\upeta}}$), with $\boldsymbol{\upeta^i} \le \boldsymbol{\upeta}$, and its elementary flux vectors coincide with the extreme points of these $P_{f\le\boldsymbol{\upeta^i}}$'s (resp., $\overline{P}_{f\le\boldsymbol{\upeta^i}}$'s) together with the extreme vectors of their recession cones $C_{P_{f\le\boldsymbol{\upeta^i}}}$'s (resp., $C_{\overline{P}_{f\le\boldsymbol{\upeta^i}}}$'s). 

This result can be refined in order to characterize the faces $C_{f\le\boldsymbol{\upeta^i}}$ (resp., $\overline{C}_{f\le\boldsymbol{\upeta^i}}$) or $P_{f\le\boldsymbol{\upeta^i}}$ (resp., $\overline{P}_{f\le\boldsymbol{\upeta^i}}$) of each flux tope that are involved. 

\paragraph{Absence of constraints on internal concentrations}\label{3.1.2.1}
Consider first the situation as if there were no constraints on the internal concentrations, i.e., that $\cc(\X)=True$ (resp., $\cc^{met}(\x)=True$), which means that we do not take into account dry mass and irreversibility constraints~(\ref{drymass},\ref{tcirr}) (resp., (\ref{drymassmetsf},\ref{tcirrsf})). Let us begin by studying $Sol_\tc = {\bigcup}_\X O_{\ts_\X}$ (resp., $Sol_{\tc^{met}} = {\bigcup}_\x O_{\ts^{met}_\x}$). We have:
$\V \in {\bigcup}_\X  O_{\ts_\X} \Leftrightarrow \exists \X \in \R_+^{*\mathsf{Mol}} \text{ } (sign(\V) \leq \ts_\X) \Leftrightarrow \exists \X \in \R_+^{*\mathsf{Mol}} \text{ } \forall i\in\mathsf{R}\text{ } (sign(\V_i) \leq -sign(
{\prod}_{j\in\mathsf{Mol}} \X_j^{\St_{ji}} - \hat{K}_{eq}^i))$. To obtain linear expressions, we will work with the logarithm of the internal concentrations, i.e., with the vector $\LX \in \R^\mathsf{Mol}$ defined by: $\LX_j = ln(\X_j)$. By applying the monotonic logarithm function (and noting $\LK \in \R^{\mathsf{R}}$ the vector defined by: $({\LK})_i = ln(\hat{K}_{eq}^i)$), we obtain:
$\V \in {\bigcup}_\X  O_{\ts_\X}\Leftrightarrow \exists \LX \in \R^\mathsf{Mol}\quad \forall i\in\mathsf{R}\quad (sign(\V_i) \leq -sign({\sum}_{j\in\mathsf{Mol}} \St_{ji} \LX_j - ({\LK})_i) \Leftrightarrow \exists \LX \in \R^{\mathsf{Mol}} \text{ } \forall i \in supp(\V) \text{ } (sign(\V_i)$ ${\sum}_{j\in\mathsf{Mol}} \St_{ji} \LX_j < sign(\V_i)(\LK)_i)\Leftrightarrow \exists \LX \in \R^{\mathsf{Mol}} \text{ } diag(sign(\V))\St^T\LX<diag(sign(\V))\LK$, where $diag(sign(\V))\in  \R^{supp(\V) \times \mathsf{R}}$ is the diagonal matrix built with the $sign(\V_i)$'s, from which null lines are removed and $\R^{supp(\V)}$ the subspace of $\R^\mathsf{R}$ of vectors having a null component outside the support of $\V$. In the same way, we have: $\vct \in {\bigcup}_\x  O_{\ts^{met}_\x}\Leftrightarrow \exists \Lx \in \R^{\mathsf{Met}} \text{ } \forall i \in supp(\vct) \text{ } (sign(\vct_i){\sum}_{j\in\mathsf{Met}} \St^{met}_{ji} \Lx_j < sign(\vct_i)(\LK^{met})_i)\Leftrightarrow \exists \Lx \in \R^{\mathsf{Met}} \text{ }diag(sign(\vct)) \St^{met\text{ }T}\Lx <diag(sign(\vct)) \LK^{met}$, where $\LK^{met} \in \R^{\mathsf{Enz}}$ is restricted to the metabolic reactions.

We will now utilize Gale's theorem (also known as the Kuhn\hyp{}Fourier theorem). Let us remind that this theorem, which is a form of  Farkas' duality lemma, states that, for any $\A \in \R^{p \times q}$ and $\vb \in \R^p$, exactly one of the following statements holds: (a) there exists $\y \in \R^q$ such that $\A\y < \vb$; (b) there exists $\z \in \R^p \backslash \{\0\}$ such that $\z \geq \0$, $\z^T \A =\0$ and $\z^T \vb \leq 0$ ($\x < \y$ means $\x_i < \y_i$ for all $i$).

 Applying this theorem to $\A = diag(sign(\V))\St^T \in \R^{supp(\V) \times \mathsf{Mol}}$ and $\vb = diag(sign(\V))\LK\in \R^{supp(\V)}$ provides: $\V \in {\bigcup}_\X  O_{\ts_\X}\Leftrightarrow \forall \z\in \R^{supp(\V)} \backslash \{\0\} (\z \geq \0, \forall j\in\mathsf{Mol}$ ${\sum}_{i\in\mathsf{R}} \St_{ji} sign(\V_i)\z_i = 0 \Rightarrow {\sum}_{i\in\mathsf{R}} sign(\V_i) \z_i (\LK)_i > 0) \Leftrightarrow \forall \z\in \R^\mathsf{R} \backslash \{\0\}(sign(\z) \leq sign(\V), \St \z = \0 \Rightarrow \z^T \LK > 0)$. In the same way, for a model of self\hyp{}fabrication, we obtain: $\vct \in {\bigcup}_\x  O_{\ts^{met}_\x}\Leftrightarrow \forall \z\in \R^\mathsf{Enz} \backslash \{\0\}(sign(\z) \leq sign(\vct), \St^{met} \z = \0 \Rightarrow \z^T \LK^{met} > 0)$.

We thus obtain: $Sol^0_{\St,\Irr,\tc}  = \{\V \in C_f \mid \forall \z\in C_f \backslash \{\0\} (sign(\z) \leq sign(\V) \Rightarrow \z^T \LK > 0)\}$. This can be rewritten as: $Sol^0_{\St,\Irr,\tc}  = \{\V \in C_f \mid  C_{f\le sign(\V)}  \backslash \{\0\}  \subseteq H^+_{\LK}\}$,  where  $H^+_{\LK} \df \{\z \in \R^\mathsf{R} \mid \z^T \LK > 0\}$ is an open half\hyp{}space with  the hyperplane $H_{\LK} \df \{\z \in \R^\mathsf{R} \mid \z^T \LK = 0\}$ as frontier. Considering the decomposition of $C_f$ into \FTs $C_{f\le\boldsymbol{\upeta}}$, this is equivalent to: $Sol^0_{\St,\Irr,\tc}  = \bigcup_{\boldsymbol{\upeta}}\{\V \in C_{f\le\boldsymbol{\upeta}} \mid C_{f\le sign(\V)}  \backslash \{\0\}  \subseteq H^+_{\LK}\}$ for all $\boldsymbol{\upeta}$'s maximal sign vectors in $sign(C_f)$.
Now, note that, in this formula, $C_{f\le sign(\V)}$ is the minimal  face  (for set inclusion) of $C_{f\le\boldsymbol{\upeta}}$ containing $\V$. We finally obtain: 
 \begin{equation}
\label{facesTCFC}
(Sol^0_{\St,\Irr,\tc})_{\le\boldsymbol{\upeta}}  = {\bigcup}_i C_{f\le\boldsymbol{\upeta^i}}  \text{ for all maximal } \boldsymbol{\upeta^i} \le \boldsymbol{\upeta} \text{ s.t. } C_{f\le\boldsymbol{\upeta^i}}\backslash \{\0\} \subseteq H^+_{\LK}.
\end{equation}  
That is to say $Sol^0_{\St,\Irr,\tc}$ is the union of all the maximal faces $C_{f\le\boldsymbol{\upeta^i}}$ of the \FTs for $C_f$ such that $C_{f\le\boldsymbol{\upeta^i}}\backslash \{\0\} \subseteq H^+_{\LK}$ or, equivalently, the union of all maximal faces $F_i$ of the $C_f \cap O$'s for all $\mathsf{R}$\hyp{}orthants $O$ such that $F_i\backslash \{\0\} \subseteq H^+_{\LK}$. $Sol^0_{\St,\Irr,\tc}\backslash\{\0\}$ is thus a connected set.

A consequence, regarding \efvs (identical to \efms), is:
 \begin{equation}
\label{efmscfctc}
\efms(Sol^0_{\St,\Irr,\tc}) = \efms(C_f) \cap H^+_{\LK}
\end{equation}  
i.e., the elementary flux modes are exactly those elementary flux modes of $C_f$ that satisfy the thermodynamic constraint, i.e., that belong to the open half\hyp{}space $H^+_{\LK}$.
We can equivalently write: 
  \begin{gather}\label{efmsfcplus}
\efms(Sol^0_{\St,\Irr,\tc}) = \efms(C^+_{f\LK}) \backslash H_{\LK}\nonumber\\
\text{with } C^+_{f\LK} \df \{\V \in \R^\mathsf{R} \mid \St \V = \0, \V_\Irr \ge 0, \V^T \LK \geq 0\}
\end{gather}  
where $C^+_{f\LK}$ is the polyhedral cone obtained from $C_f$  merely by adding  the homogeneous linear inequality $\V^T \LK \geq 0$~\cite{Peres2018}, which gives a practical method of computation. Each flux mode of $Sol^0_{\St,\Irr,\tc}$ is a conformal conical sum of these $\efms$, but the converse is false as $Sol^0_{\St,\Irr,\tc}$ is not convex. Thus the set of $\efms$, considered globally, does not characterize the solution space $Sol^0_{\St,\Irr,\tc}$. More precisely, we have: 
 \begin{equation}
\label{ltcs}
(Sol^0_{\St,\Irr,\tc})_{\le\boldsymbol{\upeta}}   = {\bigcup}_i cone_\oplus(E_i)  \text{ with } E_i = \efms(C_{f\le\boldsymbol{\upeta^i}}) \text{ and } C_{f\le\boldsymbol{\upeta^i}} \text{ as in }\eqref{facesTCFC}
\end{equation}  
i.e., $Sol^0_{\St,\Irr,\tc}$ is characterized by the decomposition of the set of \efms into the (non\hyp{}disjoint) subsets $E_i$. Now, the $E_i$'s are exactly the maximal subsets of $\efms$ included in a given flux tope for $C_f$ (i.e., in a given $\mathsf{R}$\hyp{}orthant $O$) and whose conical hull is included in $Sol^0_{\St,\Irr,\tc}$, i.e., all vectors in this hull must satisfy the constraint $\tc$: $E_i$ maximal such that $E_i \subseteq \efms(Sol^0_{\St,\Irr,\tc})$ and $E_i \subseteq O$ with $O$ $\mathsf{R}$\hyp{}orthant and $cone_\oplus(E_i) \subseteq Sol^0_{\St,\Irr,\tc}$. Such an $E_i$ is called a largest thermodynamically consistent set (LTCS) of \efms~\cite{Gerstl2016} in $O$ (or, equivalently, in the flux tope $C_{f\le\boldsymbol{\upeta}}= C_f \cap O$ defined by $O$).

The results are analogous for a model of self\hyp{}fabrication:
\begin{equation}
\label{facesTCFCsf}
(\overline{Sol}^0_{\St^{met},\overline{\Irr},\tc^{met}} )_{\le\boldsymbol{\upeta}}  = {\bigcup}_i \overline{C}_{f\le\boldsymbol{\upeta^i}}  \text{ for all maximal } \boldsymbol{\upeta^i} \le \boldsymbol{\upeta} \text{ s.t. } \overline{C}_{f\le\boldsymbol{\upeta^i}}\backslash \{\0\} \subseteq H^+_{\LK^{met}}.
\end{equation}  
 \begin{equation}
\label{efmscfctcsf}
\efms(\overline{Sol}^0_{\St^{met},\overline{\Irr},\tc^{met}}) = \efms(\overline{C}_f) \cap H^+_{\LK^{met}}
\end{equation}  
\begin{equation}
\label{ltcssf}
(\overline{Sol}^0_{\St^{met},\overline{\Irr},\tc^{met}})_{\le\boldsymbol{\upeta}}   = {\bigcup}_i cone_\oplus(\overline{E}_i)  \text{ with } \overline{E}_i = \efms(\overline{C}_{f\le\boldsymbol{\upeta^i}}) \text{ and } \overline{C}_{f\le\boldsymbol{\upeta^i}} \text{ as in }\eqref{facesTCFCsf}.
\end{equation}  

If inhomogeneous linear constraints $\ILC^0$~\eqref{ILC} are added, we have   $Sol^0_{\St,\Irr,\ILC^0,\tc} = Sol^0_{\St,\Irr,\tc} \cap P_{\ILC^0}$ and we obtain in the same way, for all $\boldsymbol{\upeta}$'s maximal sign vectors in $sign(C_f)$:
 \begin{equation}
\label{facesTCFP}
(Sol^0_{\St,\Irr,\ILC^0,\tc})_{\le\boldsymbol{\upeta}}  = {\bigcup}_i P_{f\le\boldsymbol{\upeta^i}}  \text{ for all maximal } \boldsymbol{\upeta^i} \le \boldsymbol{\upeta} \text{ s.t. } C_{f\le\boldsymbol{\upeta^i}}\backslash \{\0\} \subseteq H^+_{\LK}.
\end{equation}  
That is to say  $Sol^0_{\St,\Irr,\ILC^0,\tc}$ is the union of all the flux polyhedra  $P_{f\le\boldsymbol{\upeta^i}}=C_{f\le\boldsymbol{\upeta^i}}\cap P_\ILC$  such that $C_{f\le\boldsymbol{\upeta^i}}$ is a maximal face of a \FT for $C_f$ verifying $C_{f\le\boldsymbol{\upeta^i}}\backslash \{\0\} \subseteq H^+_{\LK}$ or, equivalently, the union of the $F_i \cap P_\ILC$ for all maximal faces $F_i$ of the $C_f \cap O$'s for all $\mathsf{R}$\hyp{}orthants $O$ such that $F_i\backslash \{\0\} \subseteq H^+_{\LK}$.
Take care because the $P_{f\le\boldsymbol{\upeta^i}}$'s involved are faces of $P_{f\le\boldsymbol{\upeta}}$ included in $H^+_{\LK} \cup \{\0\}$, but not any face of $P_{f\le\boldsymbol{\upeta}}$ included in $H^+_{\LK} \cup \{\0\}$ is included in $Sol^0_{\St,\Irr,\ILC,\tc}$ (as such a face may be defined by inhomogeneous equality constraints coming from $\ILC^0$ and not only by nullity constraints of the form $\V_i = 0$). $Sol^0_{\St,\Irr,\ILC^0,\tc}$ is no longer a connected set in general. The elementary flux vectors are those of $P_f$ that satisfy $\tc$ and are given by the extreme points of these $P_{f\le\boldsymbol{\upeta^i}}$'s together with the extreme vectors of their recession cones $C_{P_{f\le\boldsymbol{\upeta^i}}}$'s. 

Again, results are analogous for a model of self\hyp{}fabrication with inhomogeneous linear constraints $\overline{\ILC}^0$~\eqref{ILCsf}. From $\overline{Sol}^0_{\St^{met},\overline{\Irr},\overline{\ILC}^0,\tc^{met}}=\overline{Sol}^0_{\St^{met},\overline{\Irr},\tc^{met}}\cap\overline{P}_{\overline{\ILC}^0}$, we obtain:
 \begin{equation}
\label{facesTCFPsf}
( \overline{Sol}^0_{\St^{met},\overline{\Irr},\overline{\ILC}^0,\tc^{met}})_{\le\boldsymbol{\upeta}}  = {\bigcup}_i \overline{P}_{f\le\boldsymbol{\upeta^i}}  \text{ for all maximal } \boldsymbol{\upeta^i} \le \boldsymbol{\upeta} \text{ s.t. } \overline{C}_{f\le\boldsymbol{\upeta^i}}\backslash \{\0\} \subseteq H^+_{\LK^{met}}
\end{equation}  
for all $\boldsymbol{\upeta}$'s maximal sign vectors in $sign(\overline{C}_f)$.

\paragraph{Presence of constraints on internal concentrations}\label{3.1.2.2}
Consider now the case where constraints on the (unknown) internal concentrations are taken into account, i.e., the case where $\cc(\X)$ is not trivially $True$. In order to generalize the reasoning above by utilizing Gale's theorem again, we assume in this paragraph that these constraints are linear in terms of the logarithm of the internal concentrations: 
\begin{equation}\label{ccx}
\cc(\X) \equiv \A'\LX<\vb'
\end{equation}
where $\A'\in \R^{m\times\mathsf{Mol}}$ and $\vb'\in\R^m$. We can in particular express in $\cc$ the constraints ${\sum}_{j\in\mathsf{Mol}} \St_{ji} \LX_j < ({\LK})_i$ for $i\in\Irr$, issued from irreversibility~\eqref{tcirr}, assumed here provided with a strict inequality. We can also express known lower $\X^-$ and upper $\X^+$ bounds on internal concentrations by $-\LX<-\LX^-$ and $\LX<\LX^+$. In this case, we have $m=|\Irr|+2|\mathsf{Mol}|$ and $\A'=
\begin{pmatrix}
\St^T_{\Irr} \\ -\I_\mathsf{Mol} \\ \I_\mathsf{Mol}
\end{pmatrix}$, where $\St_{\Irr}$ is the matrix $\St$ restricted to irreversible reactions, and $\vb'=
\begin{pmatrix}
{\LK}_{\Irr} \\ -\LX^- \\ \LX^+
\end{pmatrix} = ln
\begin{pmatrix}
\hat{\textbf{K}}_{\textbf{eq}\Irr} \\ (\X^-)^{-1} \\ \X^+
\end{pmatrix}$. But note that we cannot express in this framework the dry mass constraint~\eqref{drymass}, which is not linear in $\LX$, so the solution space obtained will be an under\hyp{}approximation of the real one (i.e., less constrained, so bigger).

We have $Sol^0_{\St,\Irr,\tc} = C_f \cap {\bigcup}_{\X \mid \cc(\X)} O_{\ts_\X}$ and, from what precedes: $\V \in {\bigcup}_{\X \mid \cc(\X)} O_{\ts_\X}\Leftrightarrow \exists \LX \in \R^{\mathsf{Mol}} \text{ } diag(sign(\V)) \St^T\LX<diag(sign(\V))\LK \land \A'\LX<\vb'$. Applying Gale's theorem in this formula to $
\begin{pmatrix}
\A \\ \A'
\end{pmatrix}
\in \R^{(supp(\V)+m)\times \mathsf{Mol}}$ and $
\begin{pmatrix}
\vb \\ \vb'
\end{pmatrix}
\in \R^{supp(\V)+m}$ (with $\A = diag(sign(\V))\St^T$ and $\vb = diag(sign(\V))\LK$ as above) provides: $\V \in {\bigcup}_{\X \mid \cc(\X)} O_{\ts_\X}\Leftrightarrow \forall $\Lz$
\in \R^{supp(\V)+m}\backslash\{0\} (\Lz \geq \0, \Lz^T
\begin{pmatrix}
\A \\ \A'
\end{pmatrix}
= \0 \Rightarrow \Lz^T
\begin{pmatrix}
\vb \\ \vb'
\end{pmatrix}
> 0) \Leftrightarrow \forall 
\begin{pmatrix}
\z \\ \z'
\end{pmatrix}
\in \R^{\mathsf{R}+m}\backslash\{0\} (sign(\z)\le sign(\V), \z'\ge\0, (\St \text{ }\A'^T)
\begin{pmatrix}
\z \\ \z'
\end{pmatrix}
=\0 \Rightarrow (\z^T\text{ }\z'^T)
\begin{pmatrix}
\LK \\ \vb'
\end{pmatrix}
> 0)$.

Let $C_f^{\A'}$ the s\hyp{}cone, called the lift of $C_f$ to $\R^{\mathsf{R}+m}$ with $\A'$, defined by: $C_f^{\A'} \df \{
\begin{pmatrix}
\z \\ \z'
\end{pmatrix}
\in \R^{\mathsf{R}+m} \mid (\St \text{ }\A'^T)
\begin{pmatrix}
\z \\ \z'
\end{pmatrix}
=\0, \z_{\Irr}\ge\0,\z'\ge\0\}$. We have: $C_f^{\A'} \cap (\R^\mathsf{R} \times \{\0\}) = C_f$. 

We thus obtain: $Sol^0_{\St,\Irr,\tc} = \{\V \in C_f \mid \forall 
\begin{pmatrix}
\z \\ \z'
\end{pmatrix}
\in C_f^{\A'}\backslash\{0\} (sign(\z) \leq sign(\V) \Rightarrow (\z^T\text{ }\z'^T)
\begin{pmatrix}
\LK \\ \vb'
\end{pmatrix}$
$> 0)\}$. 
This is equivalent to (for all flux topes $C_{f\le\boldsymbol{\upeta}}$ for $C_f$, i.e., for all $\boldsymbol{\upeta}$ maximal in $sign(C_f)$): $(Sol^0_{\St,\Irr,\tc})_{\le\boldsymbol{\upeta}}  = \{\V \in C_{f\le\boldsymbol{\upeta}}  \mid \forall 
\begin{pmatrix}
\z \\ \z'
\end{pmatrix}
\in C_f^{\A'}\backslash\{0\} (\z \in O_{sign(\V)} \Rightarrow (\z^T\text{ }\z'^T)
\begin{pmatrix}
\LK \\ \vb'
\end{pmatrix}
> 0)\} = \{\V \in C_{f\le\boldsymbol{\upeta}} \mid  (C_f^{\A'} \cap (O_{sign(\V)}  \times \R_+^{m})) \backslash \{\0\} \subseteq H^+_{\LK \vb'}\}$, where $H^+_{\LK \vb'} \df \{\Lz \in \R^{\mathsf{R}+m} \mid \Lz^T 
\begin{pmatrix}
\LK \\ \vb'
\end{pmatrix}
> 0\}$ is an open half\hyp{}space with  the hyperplane $H_{\LK\vb'} \df \{\Lz \in \R^{\mathsf{R}+m} \mid \Lz^T 
\begin{pmatrix}
\LK \\ \vb'
\end{pmatrix}
= 0\}$ as frontier. We have $H^+_{\LK\vb'} \cap (\R^\mathsf{R}\times\{\0\}) = H^+_{\LK}$ and $H_{\LK\vb'} \cap (\R^\mathsf{R}\times\{\0\}) = H_{\LK}$. Let us note $\boldsymbol{\upeta}\boldsymbol{+}$ the sign vector of dimension $|\mathsf{R}|+m$ obtained by concatenation of $\boldsymbol{\upeta}$ of dimension $|\mathsf{R}|$ and $\boldsymbol{+}$ of dimension $m$, thus $C^{\A'}_{f\le\boldsymbol{\upeta}\boldsymbol{+}} = C_f^{\A'} \cap (O_{\boldsymbol{\upeta}}  \times \R_+^{m})$ and $C^{\A'}_{f\le\boldsymbol{\upeta}\boldsymbol{+}} \cap (\R^\mathsf{R} \times \{\0\}) = C_{f\le\boldsymbol{\upeta}}$. For any face $F$ of $C_{f\le\boldsymbol{\upeta}}$, let us define its lift to $\R^{\mathsf{R}+m}$ with $\A'$ as the maximal face of $C^{\A'}_{f\le\boldsymbol{\upeta}\boldsymbol{+}}$ whose intersection with $\R^\mathsf{R} \times \{\0\}$ is equal to $F$. Then, in the formula above, $C_f^{\A'} \cap (O_{sign(\V)}  \times \R_+^{m})$ is the lift to $\R^{\mathsf{R}+m}$ with $\A'$ of $C_{f\le sign(\V)}$, the minimal face of the flux tope $C_{f\le\boldsymbol{\upeta}}$ containing $\V$. Thus finally: 
  \begin{gather}
(Sol^0_{\St,\Irr,\tc})_{\le\boldsymbol{\upeta}}  = {\bigcup}_j C_{f\le\boldsymbol{\upeta^j}}  \text{ for all maximal } \boldsymbol{\upeta^j} \le \boldsymbol{\upeta} \text{ s.t. } F_j\backslash \{\0\} \subseteq H^+_{\LK\vb'}, \nonumber \\
 \text{where } F_j \text{ is the lift of } C_{f\le\boldsymbol{\upeta^j}} \text{ to } \R^{\mathsf{R}+m} \text{ with } \A'. \label{facesTCbFC}
\end{gather}  
So we have the result that the space of flux vectors in $C_f$  satisfying the thermodynamic constraint $\tc$, with linear constraints $\cc$ in terms of the logarithm of internal concentrations given by $\A'$ and $\vb'$, is a finite union of s\hyp{}cones,  obtained as all the maximal faces of all the flux topes $C_{f\le\boldsymbol{\upeta}}$ whose lifts to $\R^{\mathsf{R}+m}$ with $\A'$ are entirely contained (except the null vector) in the open half\hyp{}space  $H^+_{\LK\vb'}$. Note that any $C_{f\le\boldsymbol{\upeta^j}}$ given by \eqref{facesTCbFC} is a face of a certain $C_{f\le\boldsymbol{\upeta^i}}$ given by \eqref{facesTCFC} (i.e., $\forall \boldsymbol{\upeta^j} \exists \boldsymbol{\upeta^i} \text{ } \boldsymbol{\upeta^j} \le \boldsymbol{\upeta^i}$). $Sol^0_{\St,\Irr,\tc}\backslash \{\0\}$ is no longer a connected set in general.

A consequence, regarding \efvs (identical to \efms), is:
  \begin{gather}
\efms((Sol^0_{\St,\Irr,\tc})_{\le\boldsymbol{\upeta}}) = \efms(C_{f\le\boldsymbol{\upeta}}) \cap Sol_\tc = \{\V \in \efms(C_{f\le\boldsymbol{\upeta}}) \mid  F_{\V}\backslash \{\0\} \subseteq H^+_{\LK\vb'}\}, \nonumber \\
\text{where } F_{\V} \text{ is the lift of } \R_+\V \text{ to } \R^{\mathsf{R}+m} \text{ with } \A' \label{efmscfctcb}
\end{gather}  
i.e., the elementary flux modes are exactly those elementary flux modes in each flux tope $C_{f\le\boldsymbol{\upeta}}$ that satisfy $\tc$, i.e., whose lift (as a ray) is included in $H^+_{\LK\vb'} \cup \{\0\}$.

Each flux mode of $Sol^0_{\St,\Irr,\tc}$ is a conformal conical sum of these $\efms$, but the converse is false as $Sol^0_{\St,\Irr,\tc}$ is not convex.  More precisely, we have: 
 \begin{equation}
\label{ltcbs}
(Sol^0_{\St,\Irr,\tc})_{\le\boldsymbol{\upeta}}  = {\bigcup}_j cone_\oplus(E_j)  \text{ with } E_j = \efms(C_{f\le\boldsymbol{\upeta^j}}) \text{ and } \boldsymbol{\upeta^j} \text{ as in }\eqref{facesTCbFC}
\end{equation}  
i.e., $Sol^0_{\St,\Irr,\tc}$ is characterized by the decomposition of the set of \efms into the (non\hyp{}disjoint) subsets $E_j$ that are the \efms of the flux cones $C_{f\le\boldsymbol{\upeta^j}}$ in the decomposition~\eqref{facesTCbFC}. Now, the $E_j$'s are exactly the maximal subsets of $\efms$ included in a given flux tope for $C_f$ (i.e., in a given $\mathsf{R}$\hyp{}orthant $O$) and whose conical hull is included in $Sol^0_{\St,\Irr,\tc}$, i.e., all vectors in this hull must satisfy the constraint $\tc$: $E_j$ maximal such that $E_j \subseteq \efms(Sol^0_{\St,\Irr,\tc})$ and $E_j \subseteq O$ with $O$ $\mathsf{R}$\hyp{}orthant and $cone_\oplus(E_j) \subseteq Sol^0_{\St,\Irr,\tc}$. Such an $E_j$ is called a largest thermodynamically consistent set (LTCS) of \efms in $O$ (or, equivalently, in the flux tope $C_{f\le\boldsymbol{\upeta}}= C_f \cap O$ defined by $O$) for constraints $\cc$ on internal concentrations and is included in a certain LTCS $E_i$ as in \eqref{ltcs}.

The results are analogous for a model of self\hyp{}fabrication, with regard to thermodynamic constraint $\tc^{met}$ with associated constraints $\cc^{met}$ on metabolite concentrations, assumed in this paragraph linear in terms of the logarithm of these concentrations, given by: 
\begin{equation}\label{ccxsf}
\cc^{met}(\x) \equiv \A'\Lx<\vb'
\end{equation}
where $\A'\in \R^{m\times\mathsf{Met}}$ and $\vb'\in\R^m$ (again, the constraints~\eqref{tcirrsf} issued from irreversibility with strict inequality as well as lower and upper bounds on metabolite concentrations can be expressed with $\cc^{met}$, but not the dry mass constraint~\eqref{drymassmetsf}, giving rise to an under\hyp{}approximation of the real solution space). By defining the lift of $\overline{C}_f$ to $\R^{\mathsf{Enz}+m}$ with $\A'$ as the s\hyp{}cone: $\overline{C}_f^{\A'} \df \{
\begin{pmatrix}
\z \\ \z'
\end{pmatrix}
\in \R^{\mathsf{Enz}+m} \mid (\St^{met} \text{ }\A'^T)
\begin{pmatrix}
\z \\ \z'
\end{pmatrix}
=\0, \z_{\overline{\Irr}}\ge\0,\z'\ge\0\}$, we have: 
\begin{gather}
(\overline{Sol}^0_{\St^{met},\overline{\Irr},\tc^{met}} )_{\le\boldsymbol{\upeta}}  = {\bigcup}_j \overline{C}_{f\le\boldsymbol{\upeta^j}}  \text{ for all maximal } \boldsymbol{\upeta^j} \le \boldsymbol{\upeta} \text{ s.t. } \overline{F}_j\backslash \{\0\} \subseteq H^+_{\LK^{met}\vb'},\nonumber \\
 \text{where } \overline{F}_j \text{ is the lift of } \overline{C}_{f\le\boldsymbol{\upeta^j}} \text{ to } \R^{\mathsf{Enz}+m} \text{ with } \A' \label{facesTCbFCsf}
\end{gather}  
  \begin{gather}
\efms((\overline{Sol}^0_{\St^{met},\overline{\Irr},\tc^{met}})_{\le\boldsymbol{\upeta}}) = \efms(\overline{C}_{f\le\boldsymbol{\upeta}}) \cap Sol_{\tc^{met}} = \{\vct \in \efms(\overline{C}_{f\le\boldsymbol{\upeta}}) \mid  \overline{F}_{\vct}\backslash \{\0\} \subseteq H^+_{\LK^{met}\vb'}\}, \nonumber \\
\text{where } \overline{F}_{\vct} \text{ is the lift of } \R_+\vct \text{ to } \R^{\mathsf{Enz}+m} \text{ with } \A' \label{efmscfctcbsf}
\end{gather}  
\begin{equation}
\label{ltcsbsf}
(\overline{Sol}^0_{\St^{met},\overline{\Irr},\tc^{met}})_{\le\boldsymbol{\upeta}}   = {\bigcup}_j cone_\oplus(\overline{E}_j)  \text{ with } \overline{E}_j = \efms(\overline{C}_{f\le\boldsymbol{\upeta^j}}) \text{ and } \boldsymbol{\upeta^j} \text{ as in }\eqref{facesTCbFCsf}.
\end{equation}  

If inhomogeneous linear constraints $\ILC^0$~\eqref{ILC} are added, we have $Sol^0_{\St,\Irr,\ILC^0,\tc} = Sol^0_{\St,\Irr,\tc} \cap P_{\ILC^0}$ and thus, for all $\boldsymbol{\upeta}$'s maximal sign vectors in $sign(C_f)$:  
 \begin{equation}
\label{facesTCbFP}
(Sol^0_{\St,\Irr,\ILC^0,\tc})_{\le\boldsymbol{\upeta}}  = {\bigcup}_j P_{f\le\boldsymbol{\upeta^j}}\text{ with } \boldsymbol{\upeta^j} \text{ as in }\eqref{facesTCbFC}. 
\end{equation}  
That is to say  $Sol^0_{\St,\Irr,\ILC^0,\tc}$ is the union of all the flux polyhedra  $P_{f\le\boldsymbol{\upeta^j}}=C_{f\le\boldsymbol{\upeta^j}}\cap P_{\ILC^0}$, intersections of the flux cones $C_{f\le\boldsymbol{\upeta^j}}$ with the polyhedron $P_{\ILC^0}$, where the $\boldsymbol{\upeta^j}$'s are as in~\eqref{facesTCbFC}. $Sol^0_{\St,\Irr,\ILC^0,\tc}$ is no longer a connected set in general. The elementary flux vectors are those elementary flux vectors in each flux tope $P_{f\le\boldsymbol{\upeta}}$ that satisfy $\tc$ and are given by the extreme points of these $P_{f\le\boldsymbol{\upeta^j}}$ together with the extreme vectors of their recession cones $C_{P_{f\le\boldsymbol{\upeta^j}}}$. 

Again, the results are similar for a model of self\hyp{}fabrication with inhomogeneous linear constraints $\overline{\ILC^0}$~\eqref{ILCsf} and we have:
 \begin{equation}
\label{facesTCbFPsf}
(\overline{Sol}^0_{\St^{met},\overline{\Irr},\overline{\ILC}^0,\tc^{met}})_{\le\boldsymbol{\upeta}}  = {\bigcup}_j \overline{P}_{f\le\boldsymbol{\upeta^j}}\text{ with } \boldsymbol{\upeta^j} \text{ as in }\eqref{facesTCbFCsf}. 
\end{equation} 

\subsection{Non\hyp{}null growth rate}\label{3.2}
We saw that: $Sol^>_{\St,\Irr} = \bigcup_{\mu>0}C_g^\mu$~(\ref{GC+},\ref{GCmu}) and, for models of self\hyp{}fabrication: $\overline{Sol}^>_{\St,\overline{\Irr}} = \bigcup_{\mu> 0}\overline{C}_g^\mu$ (\ref{GC+sf},\ref{GCmusf}). And, with additional inhomogeneous linear constraints $\ILC$, resp., $\overline{\ILC}$, that: $Sol^>_{\St,\Irr,\ILC}=\bigcup_{\mu>0}P_g^\mu$ \eqref{GP}, resp.: $\overline{Sol}^>_{\St,\overline{\Irr},\overline{\ILC}}=\bigcup_{\mu>0}\overline{P}_g^\mu$~\eqref{GPsf}.

\subsubsection{Fixed internal concentrations}\label{3.2.1}
Assume first that the concentration vector $\X$ of the internal molecular species (resp., $\x$ of the metabolites for a self\hyp{}fabrication model) is fixed and given, satisfying (\ref{drymass},\ref{tcirr}) (resp., (\ref{drymassmetsf},\ref{tcirrsf})). Then the space of growth modes satisfying the thermodynamic constraint $\tc_\X$ (resp., $\tc^{met}_\x$) is given by those vectors of $C_g^>(\X)$~\eqref{GC+X} (resp., $\overline{C}_g^>(\x)$~\eqref{GC+Xsf}) which conform to the thermodynamic sign vector $\ts_\X$ (resp., $\ts^{met}_\x\boldsymbol{+}$):
\begin{gather}
Sol^>_{\St,\Irr,\tc_\X}(\X)=C_g^>(\X)_{\le\ts_\X}=\bigcup_{\mu>0} \mu C_g^1(\X)_{\le\ts_\X} \label{TC+X}\\
\overline{Sol}^>_{\St,\overline{\Irr},\tc^{met}_\x}(\x)=\overline{C}_g^>(\x)_{\le\ts^{met}_\x\boldsymbol{+}}=\bigcup_{\mu>0}\mu\overline{C}_g^1(\x)_{\le\ts^{met}_\x\boldsymbol{+}}.\label{TC+xsf}
\end{gather}
In both cases, it is thus a cone (conical hull of the polyhedron $C_g^1(\X)_{\le\ts_\X}$, resp., $\overline{C}_g^1(\x)_{\le\ts^{met}_\x\boldsymbol{+}}$) excluding $\0$. 

In presence of additional inhomogeneous linear constraints $\ILC$, (resp., $\overline{\ILC}$), we obtain:
\begin{gather}
Sol^>_{\St,\Irr,\ILC,\tc_\X}(\X)=\bigcup_{\mu>0} P_g^\mu(\X)_{\le\ts_\X} =C_g^>(\X)_{\le\ts_\X}\cap P_\ILC(\X) =\bigcup_{\mu>0} \mu C_g^1(\X)_{\le\ts_\X}\cap P_\ILC(\X)\label{TC+XILC}\\
\overline{Sol}^>_{\St,\overline{\Irr},\overline{\ILC},\tc^{met}_\x}(\x)=\bigcup_{\mu>0} \overline{P}_g^\mu(\x)_{\le\ts^{met}_\x\boldsymbol{+}}=\bigcup_{\mu>0}(\overline{C}_g^\mu(\x)_{\le\ts^{met}_\x\boldsymbol{+}} \cap \overline{P}_{\overline{\ILC}}^\mu(\x)).\label{TC+xILCsf}
\end{gather} 
In the first case, the solution space is thus a polyhedron excluding $\0$, but not in the second case (where we have to reason on the polyhedron $\overline{Sol}^\mu_{\St,\overline{\Irr},\overline{\ILC},\tc^{met}_\x}(\x)=\overline{P}_g^\mu(\x)_{\le\ts^{met}_\x\boldsymbol{+}}$ obtained for each given positive growth rate), except if $\A_2$ is null in $\overline{\ILC}$~\eqref{xvILCsf}, i.e., concentrations of enzymes/ribosome do not appear in the linear constraints, in which case $\overline{Sol}^>_{\St,\overline{\Irr},\overline{\ILC},\tc^{met}_\x}(\x)=\overline{C}_g^>(\x)_{\le\ts^{met}_\x\boldsymbol{+}} \cap \overline{P}_{\overline{\ILC}}(\x)$.

\subsubsection{Arbitrary internal concentrations}\label{3.2.2}
Let us now consider the case where the concentrations of the internal molecular species (resp., of the metabolites for a self\hyp{}fabrication model) are free to vary. We know that the internal concentration vector $\X\in\R_+^{*\mathsf{Mol}}$ (resp., $\x\in\R_+^{*\mathsf{Met}}$) is determined by the solution rate vector $\V$ (resp., $(\vct,\w)$), given by $\X(\V)$~\eqref{XV} (resp., $\x(\vct,\w)$~\eqref{xcvw}). We thus define the thermodynamic constraint $\tc(\V)$ (resp., $\tc^{met}(\vct,\w)$) as:
\begin{gather}
\tc(\V) \df  \tc_{\X(\V)}(\V) =  sign(\V) \le \ts_{\X(\V)} \label{tc} \\
\tc^{met}(\vct,\w) \df \tc^{met}_{\x(\vct,\w)}(\vct) = sign(\vct) \le \ts^{met}_{\x(\vct,\w)}. \label{tcsf}
\end{gather}   
Unlike the null growth rate case, we do not have a characterization of the global solution space in terms of linear/convex geometry. To stay in this framework, we have to reason locally for each possible concentration vector $\X$ (resp., $\x$), i.e., considering $Sol^>_{\St,\Irr,\tc}(\X)=Sol^>_{\St,\Irr,\tc_\X}(\X)$ (resp., $\overline{Sol}^>_{\St,\overline{\Irr},\tc^{met}}(\x)=\overline{Sol}^>_{\St,\overline{\Irr},\tc^{met}_\x}(\x)$) given by~\eqref{TC+X} (resp., \eqref{TC+xsf}), and, in the presence of additional inhomogeneous linear constraints, $Sol^>_{\St,\Irr,\ILC,\tc}(\X)=Sol^>_{\St,\Irr,\ILC,\tc_\X}(\X)$ (resp., $\overline{Sol}^>_{\St,\overline{\Irr},\overline{\ILC},\tc^{met}}(\x)=\overline{Sol}^>_{\St,\overline{\Irr},\overline{\ILC},\tc^{met}_\x}(\x)$) given by~\eqref{TC+XILC} (resp., \eqref{TC+xILCsf}). The global solution spaces $Sol^>_{\St,\Irr,\tc}$ (resp., $\overline{Sol}^>_{\St,\overline{\Irr},\tc^{met}}$) from one hand and $Sol^>_{\St,\Irr,\ILC,\tc}$ (resp., $\overline{Sol}^>_{\St,\overline{\Irr},\overline{\ILC},\tc^{met}}$) from the other hand are the (infinite) unions of these local solution spaces for all possible concentration vectors $\X$ (resp., $\x$), satisfying~\eqref{drymass} (resp., \eqref{drymassmetsf}). 

\section{Kinetic constraints}\label{kinetics}
We will now show how kinetic constraints are introduced into the self\hyp{}fabrication model. Metabolic reactions in $\mathsf{R^{met}}$ are catalyzed by enzymes, and synthesis reactions in $\mathsf{R^{syn}}$ are catalyzed by the ribosome. The catalytic mechanisms of key enzymes have been extensively investigated and described using mathematical formulas. However, many kinetic equations are still unknown and have to be substituted by standard rate laws such as mass\hyp{}action kinetics, power laws, reversible Hill kinetics, lin\hyp{}log kinetics, convenience kinetics, generic rate equations, or TKM rate laws~\cite{Liebermeister2010}. What is important for our study is that these modular rate laws (pre\hyp{}multiplied by the compartment volume) share the following general form, for a metabolic reaction in $\mathsf{R^{met}}$ indexed by $i$ with rate $\vct_i$, catalyzed by the enzyme $i\in\mathsf{Enz}$ whose concentration is $\vc_i$, and whose reactants have a concentration given by the vector $\x$:
\begin{equation}
\label{kinetics-met}
\vct_i = \kappa^{met}_i(\x) \vc_i 
\end{equation}
where $\kappa^{met}_i$ depends, in addition to the metabolite concentrations $\x$, on reaction $i$ stoichiometry, the rate law considered, allosteric regulation, and parameters. In the general form of $\kappa^{met}_i = f_i^{reg} \frac{T_i}{D_i + D_i^{reg}}$, $T_i$ is the thermodynamic numerator (which can be written in the compact form $k_i^+ \theta_i^+ - k_i^- \theta_i^-$ with turnover rate parameters $k_i^\pm$) that gives its sign to $\kappa^{met}_i$ (and thus to $\vct_i$) and reflects the relationship between chemical potentials and reaction directions and ensures that
the rate vanishes at chemical equilibrium, $f_i^{reg}$ and $D_i^{reg}$, both positive, implement enzyme regulation (partial or complete for the first one, specific for the second) and $D_i$ is the (positive) kinetic denominator,  a polynomial of scaled reactant concentrations whose terms correspond to different binding states of the enzyme (reducing the enzyme amount available for catalysis), which depends on the rate law considered. The reaction rate is thus proportional to the enzyme concentration and depends nonlinearly on the reactant concentrations.

For given metabolite and enzyme concentration vectors $\x,\vc_E$, the metabolic kinetic constraint $\kc^{met}_{\x,\vc_E}$ on the flux vector $\vct$ is thus defined as: 
\begin{equation}
\label{kcmetxc}
\kc^{met}_{\x,\vc_E}(\vct) \df \vct = \kap^{met}(\x) \circ \vc_E  
\end{equation}
where $\kap^{met}$ is the vector of rate laws $\kappa^{met}_i$ of the metabolic reactions and $\circ$ is the component\hyp{}wise  product of vectors: $(\y \circ \z)_i = \y_i \z_i$ or, equivalently, $\y \circ \z= diag(\y) \z$, where $diag(\y)$ is the diagonal matrix built from the components $\y_i$. It expresses that the metabolic flux vector is a component\hyp{}wise linear function of the enzyme concentration vector (and nonlinear of the metabolite concentration vector). For given rate laws $\kap^{met}$ and given metabolite and enzyme concentrations $\x$ and $\vc_E$, the kinetic constraint $\kc^{met}_{\x,\vc_E}$ defines completely and uniquely the only flux vector that satisfies it: $Sol_{\kc^{met}_{\x,\vc_E}} = \{\kap^{met}(\x) \circ \vc_E\}$.

For nonzero $\vc_i$, the sign of $T_i$ gives the direction in which reaction $i$ proceeds, so in this sense the kinetic constraint $\kc^{met}_{\x,\vc_E}$ subsumes the thermodynamic constraint $\tc^{met}_\x$, and we will assume the consistency of thermodynamic and kinetic constraints, i.e.:
\begin{equation}
\label{ktx}
sign(\kap^{met}(\x)) = \ts^{met}_\x.
\end{equation}
In particular, this sign is nonnegative for the irreversible metabolic reactions in $\overline{\Irr}$, which means that the metabolite concentration vector $\x$ has to satisfy:
\begin{equation}\label{metirr}
\kap^{met}_{\overline{\Irr}}(\x)\ge 0
\end{equation}
(equivalent to \eqref{tcirrsf}).

In the same way, kinetics for every synthesis reaction in $\mathsf{R^{syn}}$ indexed by its produced enzyme or ribosome $i\in\mathsf{Mac}$, with rate $\w_i$, catalyzed by the fraction $\alpha_i$ of the total ribosome pool $r$ of concentration $c_r$ that is allocated to produce $i$, provides:
\begin{equation}
\label{kinetics-syn}
\w_i = \kappa^{syn}_i(\x) \alpha_i c_r
\end{equation}
with positive rate law $\kappa^{syn}_i(\x)> 0$ (for any $\x$ verifying \eqref{drymasssf}),  which depends only on the concentrations of the metabolite reactants and not on the concentration of the enzyme or ribosome $i$ produced, ensuring thus the irreversibility of reaction $i$ and its activity as soon as $\alpha_i c_r\neq 0$. The reaction rate is thus proportional to the ribosome concentration and depends nonlinearly on the metabolite reactant concentrations. The fraction $\alpha_i$, which plays the role of a control parameter, is the result of gene expression.

For a given metabolite concentration vector $\x$, a given vector $\alp\ge\0$ of the fractions of the ribosome pool allocated to the production of the various macromolecules (enzymes and ribosome itself), and a given ribosome concentration $c_r$, the synthesis kinetic constraint $\kc^{syn}_{\x,\alp,c_r}$ on the flux vector $\w$ is thus defined as: 
\begin{equation}
\label{kcsynxc}
\kc^{syn}_{\x,\alp,c_r}(\w) \df \w = \kap^{syn}(\x) \circ \alp\text{ }c_r  
\end{equation}
where $\kap^{syn}$ is the positive vector of rate laws $\kappa^{syn}_i$ of the synthesis reactions:
\begin{equation}\label{synirr}
\kap^{syn}(\x)>0
\end{equation}
It expresses that the synthesis flux vector is a linear function of the ribosome concentration and a component\hyp{}wise linear function of the ribosome fractions allocation vector (and nonlinear of the metabolite concentration vector). We have the following ribosome capacity constraint on the control parameters of the cell:
\begin{equation}
\label{alpha}
\sum_{i\in\mathsf{Mac}}\alpha_i\le\overline{\alpha}\le 1
\end{equation}
where $\overline{\alpha}$ is the fraction of all the ribosomes that are actively involved in the synthesis of new proteins and ribosomes.

\subsection{Null growth rate}\label{4.1}
Note that, as $\w=\0$ at null growth rate, it follows from \eqref{kcsynxc} that $c_r=0$ (we exclude the degenerate case $\kap^{syn}(\x) \circ \alp=\0$ by assuming $\alp\neq\0$).
\subsubsection{Fixed metabolite concentration}\label{4.1.1}
Assume first that the metabolite concentrations are known, given by the vector $\x$, satisfying (\ref{drymassmetsf},\ref{tcirrsf}). If the enzyme concentrations are allowed to vary, subject to given constraints $\cc^{enz}_\x(\vc_E)$, assumed to be linear, the corresponding metabolic kinetic constraint is defined as:
\begin{equation}
\label{kcmetx}   
\kc^{met}_\x(\vct) \df \exists \vc_E\text{ }\cc^{enzz}_\x(\vc_E)\land \kc^{met}_{\x,\vc_E}(\vct).
\end{equation}

If there were no constraints on the enzyme concentrations (i.e., $\cc^{enz}_\x(\vc_E)=True$), we would have: $\kc^{met}_\x(\vct) \Leftrightarrow \exists\vc_E\in \R^{\mathsf{Enz}}_+$ $\kc^{met}_{\x,\vc_E}(\vct) \Leftrightarrow \exists\vc_E\in \R^{\mathsf{Enz}}_+ \text{ } \vct= \kap^{met}(\x) \circ \vc_E \Leftrightarrow sign(\vct) \leq sign(\kap^{met}(\x)) \Leftrightarrow sign(\vct) \le \ts^{met}_\x \Leftrightarrow \tc^{met}_\x(\vct)$. So, the metabolic kinetic constraint would be identical to the thermodynamic constraint: $\kc^{met}_\x(\vct)=\tc^{met}_\x(\vct)$, and the solution spaces would be given by \eqref{tcxFCsf} and \eqref{tcxFPsf}, respectively, i.e., the vectors of the initial flux cone, respectively flux polyhedron, which conform to $\ts^{met}_\x$, and the \efvs by those initial \efvs which satisfy $\tc^{met}_\x$, i.e., conform to $\ts^{met}_\x$.

Actually, the enzyme concentrations have to satisfy the inhomogeneous linear constraint $\mm_E^T \vc_E = 1-\mm_x^T \x$ issued from~\eqref{drymasssf} and $c_r=0$, and possibly other linear constraints, that we group together as:
\begin{equation}
\label{cccsf}  
\cc^{enz}_\x(\vc_E)\equiv \A_E\vc_E\ge\vb_E
\end{equation}
where $\A_E$ and $\vb_E$ depend in general on $\x$, but may be constant as well.

Assume first we are in the generic case where $\x$ satisfies $\kappa^{met}_i(\x)\neq 0$ for all $i\in\mathsf{Enz}$. From $\vc_E=\kap^{met}(\x)^{-1}\circ\vct$, these constraints transpose on linear constraints on $\vct$, that we denote by $\overline{\ILC}^0_{E,\x}$: 
\begin{equation}\label{lcenzc}
\overline{\ILC}^0_{E,\x}(\vct)\df\A_E diag(\kap^{met}(\x)^{-1})\vct\ge\vb_E. 
\end{equation}
The metabolic kinetic constraint is thus given by:
\begin{equation}\label{kcmetx=tcmetx}
\kc^{met}_\x(\vct)=\tc^{met}_\x(\vct)\land\overline{\ILC}^0_{E,\x}(\vct).
\end{equation}
Thus, we obtain: 
\begin{equation}\label{solkcmetx-lcenzc}
\overline{Sol}^0_{\St^{met},\overline{\Irr},\kc^{met}_\x}=\overline{Sol}^0_{\St^{met},\overline{\Irr},\overline{\ILC}^0_{E,\x},\tc^{met}_\x}\quad\overline{Sol}^0_{\St^{met},\overline{\Irr},\overline{\ILC}^0,\kc^{met}_\x}=\overline{Sol}^0_{\St^{met},\overline{\Irr},\overline{\ILC}^0\cup\overline{\ILC}^0_{E,\x},\tc^{met}_\x}
\end{equation}
both given by a formula analog to \eqref{tcxFPsf}, with the difference that $\overline{P}_f$ depends now on $\x$, so has to be replaced by:
$\overline{P}_{f\text{ }\x}= \overline{C}_f \cap \overline{P}_{\overline{\ILC}^0_{E,\x}}$, resp. by: $\overline{P}_{f\text{ }\x}= \overline{C}_f \cap \overline{P}_{\overline{\ILC}^0_{E,\x}}\cap \overline{P}_{\overline{\ILC}^0}$. In particular, the \efvs are those $\efvs$ of $\overline{P}_{f\text{ }\x}$ which satisfy the constraint $\tc^{met}_\x$, i.e., which conform to $\ts^{met}_\x$. 

If we are in the degenerate case where some $\kappa^{met}_i(\x)$ are null, we restrict the constraints $\cc^{enz}_\x$ on the enzyme concentrations to (this is actually the usual case) nonnegative lower and positive upper bounds, $b^-_i\le\vc_i\le b^+_i$, and a capacity constraint $\sum_i a_i\vc_i\le b$ (with nonnegative $a_i$ and positive $b$), i.e., the case where the matrix $\A_E$ has $\mathsf{Enz}$ diagonal entries $+1$ (with associated nonnegative entry in $\vb_E$), $\mathsf{Enz}$ diagonal entries $-1$ (with associated negative entry in $\vb_E$), and one row with nonpositive entries (and associated negative entry in $\vb_E$). Again, these constraints transpose on linear constraints on $\vct$: $\kappa^{met}_i(\x) b^-_i\le\vct_i\le \kappa^{met}_i(\x) b^+_i$ for those $i$'s such that $\kappa^{met}_i(\x)>0$, $\kappa^{met}_i(\x) b^+_i\le\vct_i\le \kappa^{met}_i(\x) b^-_i$ for those $i$'s such that $\kappa^{met}_i(\x)<0$, and $\sum_{i \mid \kappa^{met}_i(\x) \neq 0} a_i\kappa^{met}_i(\x)^{-1}\vct_i\le b - \sum_{i \mid \kappa^{met}_i(\x) = 0} a_i b^-_i$. And reciprocally, from $\vct$ satisfying these constraints (with $\vct_i=0$ when $\kappa^{met}_i(\x)=0$), follows the existence of $\vc_E$ satisfying $\cc^{enz}_\x(\vc_E)$ and $\vct= \kap^{met}(\x) \circ \vc_E$.  Denoting these constraints by $\overline{\ILC}^0_{E,\x}$ provides the same result as above~\eqref{solkcmetx-lcenzc}. Note that it remains true when replacing the constraint $\sum_i a_i\vc_i\le b$ by $\sum_i a_i\vc_i= b$ (case of $\mm_E^T \vc_E = 1-\mm_x^T \x$), by adding to $\overline{\ILC}^0_{E,\x}$ the constraint: $b - \sum_{i \mid \kappa^{met}_i(\x) = 0} a_i b^+_i\le\sum_{i \mid \kappa^{met}_i(\x) \neq 0} a_i\kappa^{met}_i(\x)^{-1}\vct_i$.

\subsubsection{Arbitrary metabolite concentration}\label{4.1.2}
Assume now that the metabolite concentration vector $\x$ is unknown, subject to constraints $\cc^{met}(\x)$ (that, if not taken trivially equal to $True$, should contain at least the constraints (\ref{drymassmetsf},\ref{tcirrsf})). The corresponding metabolic kinetic constraint is defined as:
\begin{equation}
\label{kcmet0}   
\kc^{met}(\vct) \df \exists\x\text{ }\cc^{met}(\x)\land\kc^{met}_\x(\vct).
\end{equation}

In the absence of constraints on enzyme concentrations, we would obtain, from the result of the previous subsection: 
\begin{equation}\label{kcmet=tcmet}
\kc^{met}(\vct)=\tc^{met}(\vct)  \text{ if }  \cc^{enz}_\x(\vc_E)=True
\end{equation}
i.e., the metabolic kinetic constraint is identical to the thermodynamic constraint, and the solution spaces are given by \eqref{tcFCsf} and \eqref{tcFPsf}, respectively (more precisely by \eqref{facesTCFCsf} and \eqref{facesTCFPsf}, respectively, if $\cc^{met}(\x)=True$, and by \eqref{facesTCbFCsf} and \eqref{facesTCbFPsf}, respectively, if $\cc^{met}(\x)$ satisfies \eqref{ccx}), i.e., are finite unions of polyhedral cones, respectively polyhedra, and the \efvs are those initial ones that satisfy $\tc^{met}$. The fact is that allowing enzyme concentrations $\vc_i$ to vary freely in $\R_+$ masks the nonlinearities in $\x$ due to the rate laws $\kappa^{met}_i$~\eqref{kinetics-met}. 

This is no longer true once constraints on enzyme concentrations are introduced. For example, if the enzyme concentrations are fixed, i.e., the vector $\vc_E$ is fixed, we have $\kc^{met}(\vct)=\exists\x\cc^{met}(\x)\land \vct = \kap^{met}(\x) \circ \vc_E$, and the solution space is no longer obtained as a union of cones or polyhedra, but its geometrical structure depends on the nonlinear rate laws $\kappa^{met}_i$. The same result is obtained in general for varying enzyme concentrations subject to linear constraints~\eqref{cccsf}. In this case, we have:
\begin{equation}\label{kcmetvstcmet}
\kc^{met}(\vct)=\exists\x\text{ }\cc^{met}(\x)\land\tc^{met}_\x(\vct)\land\overline{\ILC}^0_{E,\x}(\vct)
\end{equation}
and the linear/convex framework is valid only for each fixed $\x$ but not globally:
\begin{gather}
\overline{Sol}^0_{\St^{met},\overline{\Irr},\kc^{met}}= {\bigcup}_{\x \mid  \cc^{met}(\x)}\overline{Sol}^0_{\St^{met},\overline{\Irr},\overline{\ILC}^0_{E,\x},\tc^{met}_\x}\nonumber\\
\overline{Sol}^0_{\St^{met},\overline{\Irr},\overline{\ILC}^0,\kc^{met}}={\bigcup}_{\x \mid  \cc^{met}(\x)}\overline{Sol}^0_{\St^{met},\overline{\Irr},\overline{\ILC}^0\cup\overline{\ILC}^0_{E,\x},\tc^{met}_\x}\label{solkcmet}
\end{gather}
both given by a formula analog to \eqref{tcFPsf}, but with $\overline{P}_f$ replaced by:
$\overline{P}_{f\text{ }\x}= \overline{C}_f \cap \overline{P}_{\overline{\ILC}^0_{E,\x}}$, resp. by: $\overline{P}_{f\text{ }\x}= \overline{C}_f \cap \overline{P}_{\overline{\ILC}^0_{E,\x}}\cap \overline{P}_{\overline{\ILC}^0}$, the dependence on $\x$ preventing a global linear/convex structure.

\paragraph{Approximate constraint\hyp{}based kinetic model}\label{4.1.2.1}
The only way to stay in a linear/convex framework is to replace the precise kinetic model with given rate laws by an approximate constraint\hyp{}based model. For example, we can represent in the model only the lower and upper bounds on rate laws $\kappa^{met}_i$ provided by the catalytic rate parameters $k^-_i$ and $k^+_i$, which are a measure of the enzyme $i$'s efficiency: $-k^-_i\le\kappa^{met}_i(\x)\le k^+_i$ (with $k^-_i=0$ for $i\in\overline{\Irr}$). This means that we replace, for any $i\in\mathsf{Enz}$, the precise equation~\eqref{kinetics-met} by the qualitative constraint:
\begin{equation}
\label{qu-kinetics-met}
-k^-_i\vc_i\le\vct_i \le k^+_i \vc_i.
\end{equation}
The precise metabolic kinetic model~\eqref{kcmetxc} is thus replaced by the approximate kinetic model:
\begin{equation}
\label{qu-kcmetc}
\widetilde{\kc}^{met}_{\vc_E}(\vct) \df -\ck^-\circ\vc_E\le\vct \le \ck^+ \circ\vc_E
\end{equation}
where $\ck^-,\ck^+\in\R_+^{*\mathsf{Enz}}$ are the vectors of the catalytic rate parameters for the enzymes. We can in addition keep the sign constraint~\eqref{ktx}, which means keeping the thermodynamic constraint~\eqref{tctssf}, and define the approximate thermo\hyp{}kinetic model by:
\begin{equation}
\label{qu-kcmetxc}
\widetilde{\tkc}^{met}_{\x,\vc_E}(\vct) \df \widetilde{\kc}^{met}_{\vc_E}(\vct)\land\tc^{met}_\x(\vct)  = -\ck^-\circ\vc_E\le\vct \le \ck^+ \circ\vc_E\land sign(\vct)\le \ts^{met}_\x.
\end{equation}

With this model, linear constraints $\cc^{enz}(\vc_E)$ on enzyme concentrations can be introduced, with the important restriction that they are independent of $\x$ and limited to positive upper bounds, $\vc_i\le b^+_i$, and a capacity constraint $\sum_i a_i\vc_i\le b$ (with nonnegative $a_i$ and positive $b$), that includes $\mm_{c_E}^T \vc_E \leq 1$ (but not the more precise constraint $\mm_E^T \vc_E = 1-\mm_x^T \x$). This means that we consider the following approximate kinetic constraint:
\begin{equation}
\label{null-qu-kcmet}
\widetilde{\tkc}^{met}(\vct) \df\exists\x\text{ }(\cc^{met}(\x)\land\exists \vc_E\text{ } \cc^{enz}(\vc_E)\land\widetilde{\tkc}^{met}_{\x,\vc_E}(\vct))
\end{equation}
From~\eqref{qu-kinetics-met}, the restricted constraints $\cc^{enz}(\vc_E)$ admitted transpose to the following linear constraints on $\vct$: $-k^-_i b^+_i\le\vct_i \le k^+_i b^+_i$ and $-(\max_i k^-_i) b\le\sum_i a_i\vct_i\le (\max_i k^+_i) b$. Denoting this set of constraints by $\overline{\ILC}^0_E$, the solution spaces for $\widetilde{\tkc}^{met}(\vct)$ are given by: $\overline{Sol}^0_{\St,\overline{\Irr},\widetilde{\tkc}^{met}}=\overline{Sol}^0_{\St,\overline{\Irr},\overline{\ILC}^0_E,\tc^{met}}$ and by: $\overline{Sol}^0_{\St,\overline{\Irr},\overline{\ILC}^0,\widetilde{\tkc}^{met}}=\overline{Sol}^0_{\St,\overline{\Irr},\overline{\ILC}^0\cup\overline{\ILC}^0_E,\tc^{met}}$, i.e., by \eqref{tcFPsf} (more precisely by \eqref{facesTCFPsf} if $\cc^{met}(\x)=True$, and by \eqref{facesTCbFPsf} if $\cc^{met}(\x)$ satisfies \eqref{ccx}), i.e., are finite unions of polyhedra, and their \efvs are those of $\overline{Sol}^0_{\St^{met},\overline{\Irr},\overline{\ILC}^0_E}$, resp., $\overline{Sol}^0_{\St^{met},\overline{\Irr},\overline{\ILC}^0\cup\overline{\ILC}^0_E}$, which satisfy $\tc^{met}$. 

\subsubsection{Enzyme allocation problem}\label{4.1.3}
Result~\eqref{kcmet=tcmet}, together with \eqref{tcFCsf}, has important consequences on the constrained enzyme allocation problem in kinetic metabolic networks. Consider a kinetic metabolic network at null growth rate, without additional inhomogeneous linear constraints (i.e., $\overline{\ILC}^0$ empty), and with possible constraints $\cc^{met}(\x)$ on metabolite concentrations (such as \eqref{drymassmetsf}), but not on enzyme concentrations (i.e., $\cc^{enz}_\x(\vc_E) =True$, in particular \eqref{drymasssf} is not taken into account), i.e., with solution space $\overline{Sol}^0_{\St^{met},\overline{\Irr},\kc^{met}}$ given by \eqref{tcFCsf} as a finite union, for $\x$ varying satisfying $\cc^{met}(\x)$, of the flux cones $\overline{C}_{f\leq\ts^{met}_\x}$. The generic enzyme allocation problem consists in maximizing the specific flux (or specific rate, i.e., rate expressed per unit of biomass amount) of a given reaction, say $k$, defined as $\vct_k / E_T$, where $\vct$ is a flux vector in $\overline{Sol}^0_{\St^{met},\overline{\Irr},\kc^{met}}$ and $E_T$ denotes the total protein content in the system. $E_T$ is expressed in all generality as a fixed weighted sum of the enzyme concentrations, $E_T = \sum_{i\in\mathsf{Enz}} a_i \vc_i=\va^T\vc_E$ (the components $a_i$ of the vector $\va$ being given positive weights that denote the fraction of the resource used per unit of enzyme), able to encode different enzymatic constraints (such as limited cellular or membrane surface space) as well as other constraints regarding the abundance of certain enzymes. Likewise, the steady\hyp{}state flux component $\vct_k > 0$ may stand for diverse metabolic processes, ranging from the synthesis rate of a particular product within a specific pathway to the approximate rate of overall cellular growth (i.e., $k$ is then the virtual ``biomass reaction'' $\mathsf{bm}$, and $\overline{C}_{f}$ is replaced by $\overline{C}^{\mathsf{bm}}_f$~\eqref{FCbm}). The formation rate of a metabolic product expressed per gram of biomass and the specific growth rate of a cell are both examples of such specific rates. We seek to maximize the solution in $\overline{Sol}^0_{\St^{met},\overline{\Irr},\kc^{met}}$ by varying the metabolite concentrations, satisfying $\cc^{met}(\x)$, and the enzyme concentrations (without constraints), which gives rise to a complex, non\hyp{}convex optimization problem:
\begin{gather}\label{maxenzalloc}
\max_{\x\in\R_+^{*\mathsf{Met}},\vct,\vc_E}\frac{\vct_k}{\va^T\vc_E}\quad\text{ s.t. } \vct= \kap^{met}(\x) \circ \vc_E, \vct\in\overline{C}_{f\leq\ts^{met}_\x}, \cc^{met}(\x).
\end{gather}
Now, maximizing $\vct_k / E_T$ is equivalent to fixing the rate $\vct_k$ to a positive value, e.g., $1$, and minimizing the $E_T$ needed to attain this level of $\vct_k$. This means minimizing the function $\sum_{i\in\mathsf{Enz}\mid\kappa^{met}_i(\x)\neq 0} (a_i / \kappa^{met}_i(\x)) \vct_i$ by varying $\x$ satisfying $\cc^{met}(\x)$ and, for each given $\x$, the flux vector $\vct$ in $\overline{P}_{\x} = \overline{C}_{f\leq\ts^{met}_\x} \cap \{(\vct,\0) \mid \vct_k =1\}$, without any other constraint on $\vct$ as we assume there are no constraints on enzyme concentrations: 
\begin{gather}\label{minenzalloc}
\min_{\x\in\R_+^{*\mathsf{Met}},\vct}\sum_{i\in\mathsf{Enz}\mid\kappa^{met}_i(\x)\neq 0} (a_i / \kappa^{met}_i(\x)) \vct_i\quad\text{ s.t. } \vct\in\overline{P}_{\x}, \cc^{met}(\x).
\end{gather}
If all $\overline{P}_{\x}$'s are empty, the problem is unsolvable, i.e., $\vct_k > 0 $ is incompatible with the kinetics. Otherwise, i.e., when the problem is solvable, we consider each nonempty $\overline{P}_{\x}$ (in a finite number) successively. Such a $\overline{P}_{\x}$ is a flux polyhedron whose elementary flux points (identical to extreme points or vertices) correspond to the intersections of the hyperplane $\{(\vct,\0) \mid \vct_k =1\}$ with extreme rays (edges) of the flux cone $\overline{C}_{f\leq\ts^{met}_\x}$, i.e., $\efms$ of $\overline{Sol}^0_{\St^{met},\overline{\Irr}} = \overline{C}_f$, and whose elementary vectors of the recession cone (equal to extreme vectors), if any, correspond to the extreme rays of $\overline{C}_{f\leq\ts^{met}_\x} \cap \{(\vct,\0) \mid \vct_k =0\}$. As, for $\x$ fixed, the function to minimize is linear in $\vct$, its minimum on $\overline{P}_{\x}$ is reached on a lower\hyp{}dimensional face of $\overline{P}_{\x}$ (as $\vct_i / \kappa_i^{met}(\x) \geq 0$, $a_i > 0$ and  $\overline{P}_{\x}$ is included in a closed orthant, this face is necessarily a convex hull of certain vertices of $\overline{P}_{\x}$, i.e., is a polytope even if $\overline{P}_{\x}$ is not, with no extreme vector occurring as one of its generators), and thus reached in particular at at least one vertex, i.e., at an $\efm$. Now, as the total number of $\efms$ is finite, so is the number of those for which the minimum of the function occurs for any given $\x$, considering all nonempty $\overline{P}_{\x}$'s. So, when $\x$ varies in its domain, we obtain the result that the maximum of the specific flux $\vct_k / E_T$ occurs (at least) at an $\efm$ of $\overline{Sol}^0_{\St,\overline{\Irr}} = \overline{C}_f$. As the domain of variation of $\x$ is bounded ($\cc^{met}(\x)$ containing at least \eqref{drymassmetsf}), this maximum is attained at finite metabolite concentrations (assuming the $\kappa^{met}_i(\x)$'s are continuous functions, $\x$ realizing this maximum can be obtained as a limit if the domain of variation of $\x$ for a given $\overline{P}_{\x}$ is not closed).
 
 This result was already obtained in~\cite{Muller2014,Wortel2014} with a similar proof, but we rely this time on a precise characterization of the solution space $\overline{Sol}^0_{\St^{met},\overline{\Irr},\kc^{met}}$ given by $\eqref{tcFCsf}$ (with $\efms$ given by \eqref{c-0-generators}),  which was not the case in the above\hyp{}quoted works. Finally, the enzyme allocation problem can theoretically be solved by computing all the thermodynamically feasible $\efms$ having $k$ in their support (i.e., satisfying a given Boolean constraint, see next section for dealing with such regulatory constraints), say $\{\e^l\}$ (all components of which are fixed by $\e^l_k = 1$), and, for each one, by computing the minimum of $\sum_{i\in supp(\e^l)} (a_i /\kappa^{met}_i(\x))\e^l_i$ for $\x$ satisfying $\cc^{met}(\x)$, such that $sign(\kappa^{met}_i(\x)) = sign(\e_i^l)$ for all $i\in supp(\e^l)$, which is a much simpler optimization problem than the initial one. The global minimum is then the smallest of these local minima, for all $\e^l$'s. We then obtain the maximum value of the specific flux $\vct_k / E_T$, an $\efm$  where this maximum occurs, and the values of the metabolite concentrations for which it occurs.

Note that this result does not hold in general as soon as additional inhomogeneous linear constraints $\overline{\ILC}^0(\vct)$ on metabolic fluxes or constraints $\cc^{enz}_\x(\vc_E)$ on enzyme concentrations are added, implying to replace, in the reasoning above, $\overline{P}_{\x}$ by $\overline{P}_{\x} \cap \overline{P}_{\overline{\ILC}^0_{E,\x}}\cap \overline{P}_{\overline{\ILC}^0}$, which introduces new vertices that do not belong to $\efms$ of $\overline{C}_f$. Nevertheless, if these new constraints do not depend on $\x$, which is the case of $\overline{\ILC}^0$, the same reasoning shows that the maximum value of the specific flux $\vct_k / E_T$ occurs at a vertex of one of the polyhedra $\overline{P}_{\x} \cap \overline{P}_{\overline{\ILC}^0}$, as there are a finite number of such polyhedra. But for constraints depending on $\x$, such as $\cc^{enz}_\x(\vc_E)$, the polyhedra $\overline{P}_{\x} \cap \overline{P}_{\overline{\ILC}^0_{E,\x}}$ depend on $\x$, and not only on $\ts^{met}_\x$, and thus are not in finite number, and we do not have a similar result. For example, simply taking into account the dry mass constraint $\mm_E^T \vc_E = 1-\mm_x^T \x$, implies replacing $\overline{P}_{\x}$ by its intersection with the hyperplane (in $\vct$) given by the equation $\sum_{i\in\mathsf{Enz}} (\mm_i /\kappa^{met}_i(\x))\vct_i= 1-\mm_x^T \x$ if all $\kappa^{met}_i(\x)$ are non\hyp{}null, or by the half space given by the equation $\sum_{i\in\mathsf{Enz} \mid \kappa^{met}_i(\x) \neq 0} (\mm_i /\kappa^{met}_i(\x))\vct_i\le 1-\mm_x^T \x$ if at least one $\kappa^{met}_i(\x)$ is null, which depend on $\x$. 

\subsection{Non\hyp{}null growth rate}\label{4.2}
Kinetic constraints~(\ref{kcmetxc},\ref{kcsynxc}) make depend the rate vectors $\vct,\w$ nonlinearly on metabolite concentrations $\x$ and linearly on enzyme/ribosome concentrations $\vc$, which are themselves fixed by $\vct,\w$ at non\hyp{}null growth rate~\eqref{xcvw}. This circular problem is the main difference from the null\hyp{}growth\hyp{}rate case, where metabolite concentrations $\x$ can vary freely, independent of $\vct$.

Note that the ribosome concentration $c_r$ is necessarily positive at a positive growth rate: if $c_r$ were null, then $\w$ would be null by \eqref{kcsynxc}, and thus $\vc_E$ null by \eqref{steadysynsf}, $\vct$ null by \eqref{kcmetxc}, and finally $\x$ null by \eqref{steadymetsf}, which is contradictory with~\eqref{drymasssf}. As a consequence, $w_r$ is positive too, and~\eqref{drymassmetsf} can be rewritten: $\mm_x^T \x < 1$.

\subsubsection{Precise kinetic model with known rate laws}\label{4.2.1}
We consider first that the kinetic constraints are provided with explicit rate laws $\kap^{met}(\x)\in\R^\mathsf{Enz}$ and $\kap^{syn}(\x)\in\R_+^{*\mathsf{Mac}}$. Taking into account~\eqref{xcvw}, kinetic constraints~(\ref{kcmetxc},\ref{kcsynxc}) at positive growth rate are rewritten as:
\begin{gather}
\kc^{met}(\vct,\w) \df \vct = \mu(\vct,\w)^{-1}\kap^{met}(\x(\vct,\w)) \circ \w_E \label{kcmet}\\
\kc^{syn}_{\alp}(\vct,\w) \df \w = \mu(\vct,\w)^{-1}w_r\kap^{syn}(\x(\vct,\w)) \circ \alp \label{kcsyn}
\end{gather}
where $\mu(\vct,\w) = \mm_x^T (\St^{met} \vct -  \St^{syn}\w) + \mm_c^T\w$ and $\x(\vct,\w)=\mu(\vct,\w)^{-1}(\St^{met}\vct - \St^{syn}\w)$ are the growth rate and metabolite concentration vector associated to rate vectors $\vct,\w$. The associated enzyme/ribosome concentration vector, if needed, is given by: $\vc(\vct,\w)=\mu(\vct,\w)^{-1}\w$. We thus have: $\vct_i = \mu^{-1}\kappa^{met}_i(\x)\w_i$ and $\w _i= \mu^{-1}w_r\kappa^{syn}_i(\x) \alpha_i$ for all $i\in\mathsf{Enz}$, and (as $w_r\neq 0$) $\mu=\kappa^{syn}_r(\x)\alpha_r$, with $\mu=\mu(\vct,\w)$ and $\x=\x(\vct,\w)$. The growth rate is thus proportional to the fraction of the ribosome pool allocated to ribosome synthesis, with a coefficient determined by the rate law of the ribosome\hyp{}synthesis reaction. An upper bound for this rate law, provided by the catalytic rate parameter $k_r$ for the ribosome, bounds the growth rate from above by $k_r\alpha_r$ and thus, taking into account the ribosome capacity constraint~\eqref{alpha}, by $k_r\overline{\alpha}$: $\mu \le k_r\overline{\alpha}\le k_r$ (note that it is proven in~\cite{Muller2021} that the metabolic kinetic constraint~\eqref{kcmet} is enough to show that $\mu$ is bounded from above, without the need of the synthesis kinetic constraint~\eqref{kcsyn} together with the ribosome capacity constraint, but there is no explicit upper bound in this case). As $\w=\mu\vc$ and $\vc$ is bounded by $\mm_c^T \vc \le 1$~\eqref{drymasssf}, it results that $\w$ is bounded from above ($\w_i\le k_r\mm_{ci}^{-1}$).

We have seen that the steady\hyp{}state growth model is given, in the case of non\hyp{}null growth, by (\ref{stnonnullgrsf},\ref{Irrsf}) with $\St^{met}\vct \neq \0$ and has for solution space $\overline{Sol}^>_{\St,\overline{\Irr}} =\bigcup_{\mu> 0,\x\in\R_+^{\mathsf{Met}}}\overline{C}_g^\mu(\x)$~\eqref{GCmuXsf} and, if inhomogeneous linear constraints $\overline{\ILC}$~\eqref{xvILCsf} are added, $\overline{Sol}^>_{\St,\overline{\Irr},\overline{\ILC}}=\bigcup_{\mu>0,\x\in\R_+^{\mathsf{Met}}}\overline{P}_g^\mu(\x)$~\eqref{GPxsf}, where $\x$ varies submitted to $\mm_x^T \x < 1$. The model, enriched by the kinetic constraints, is thus given by (\ref{stnonnullgrsf},\ref{Irrsf},\ref{kcmet},\ref{kcsyn}) with $w_r>0$ (which implies $\St^{met}\vct \neq \0$). Due to the nonlinearities of the rate laws, we cannot characterize the structure of the global solution space in the linear/convex framework even in the absence of additional inhomogeneous constraints, and we have to reason individually at fixed growth rate $\mu$ and fixed metabolite concentrations $\x$, i.e., on each $\overline{C}_g^\mu(\x)$ or $\overline{P}_g^\mu(\x)$. Note that, for $\mu$ and $\x$ fixed, then the ribosomal fraction $\alpha_r$ allocated to produce the ribosome is fixed too: $\alpha_r=\mu\kappa^{syn}_r(\x)^{-1}$. If the other ribosomal fractions $\alpha_i, i\in\mathsf{Enz}$, allocated to produce the enzymes were also fixed, then, from~\eqref{kcsyn}, $\w_E$ would be fixed up to multiplication by $w_r$ and, from~\eqref{kcmet}, the same would be true for $\vct$. Now, a consequence of (\ref{stnonnullgrsf},\ref{Irrsf}) is: $\mm_c^T\w=\mu(1-\mm_x^T\x)$, which fixes the value of $w_r$. So, when $\mu$ and $\x$ are fixed, there is a unique solution $(\vct,\w)$ when $\alp_E$ is fixed. We will thus let the control parameters $\alpha_i, i\in\mathsf{Enz}$, vary freely (we will consider the constraint $\sum_{i\in\mathsf{Enz}}\alpha_i\le\overline{\alpha}-\alpha_r$ separately), and consider the kinetic constraint $\kc^\mu_\x$ as:
\begin{equation}\label{kc}
\kc^\mu_\x(\vct,\w)\df\kc^{met\text{ }\mu}_\x(\vct,\w)\land\exists\alp\text{ } \kc^{syn\text{ }\mu}_{\alp\text{ }\x}(\vct,\w). 
\end{equation}
with:
\begin{gather}
\kc^{met\text{ }\mu}_\x(\vct,\w) \df \vct = \mu^{-1}\kap^{met}(\x) \circ \w_E \label{kcmetmux}\\
\kc^{syn\text{ }\mu}_{\alp\text{ }\x}(\vct,\w) \df \w = \mu^{-1}w_r\kap^{syn}(\x) \circ \alp \label{kcsynmux}
\end{gather}
We obtain thus for the solution space in the presence of kinetic constraint $\kc$: $\overline{Sol}^>_{\St,\overline{\Irr},\kc} =\bigcup_{\mu> 0,\x\in\R_+^{\mathsf{Met}}}$ $\hat{C}_g^{\circ\mu}(\x)$, resp., $\overline{Sol}^>_{\St,\overline{\Irr},\overline{\ILC},\kc}=\bigcup_{\mu>0,\x\in\R_+^{\mathsf{Met}}}\hat{P}_g^{\circ\mu}(\x)$ (with $\x$ varying submitted to $\mm_x^T \x < 1$ and $\kap^{met}_{\overline{\Irr}}(\x)>0$, and it is enough to limit $\mu$ under $k_r$), where $\hat{C}_g^{\circ\mu}(\x)$ (resp., $\hat{P}_g^{\circ\mu}(\x)$) is obtained from $\overline{C}_g^\mu(\x)$ (resp., $\overline{P}_g^\mu(\x)$) by adding the constraint~\eqref{kcmetmux}, which has for effect to intersect it with the linear subspace $V^\mu_{\kap^{met}}(\x)$ defined by this constraint, and the constraint $w_r>0$, which has for effect to remove its face of equation $w_r=0$, if it exists:
\begin{gather}
\hat{C}_g^\mu(\x)\df\overline{C}_g^\mu(\x)\cap V^\mu_{\kap^{met}}(\x)\quad\quad\hat{P}_g^\mu(\x)\df\overline{P}_g^\mu(\x)\cap V^\mu_{\kap^{met}}(\x) \label{GCPmuxkc} \\
V^\mu_{\kap^{met}}(\x)\df \{(\vct,\w) \in \R^\mathsf{Enz} \times \R^\mathsf{Mac} \mid \mu\vct-\kap^{met}(\x) \circ \w_E=\0 \}\label{VSmuxkc}\\
\hat{C}_g^{\circ\mu}(\x)\df\hat{C}_g^\mu(\x)\backslash \hat{C}_{g E}^\mu(\x)\quad\quad\hat{P}_g^{\circ\mu}(\x)\df\hat{P}_g^\mu(\x)\backslash\hat{C}_{g E}^\mu(\x)   \label{soGCPmuxkc}\\
\hat{C}_{g E}^\mu(\x)=\hat{C}_g^\mu(\x)\cap\{(\vct,\w) \in \R^\mathsf{Enz} \times \R^\mathsf{Mac} \mid w_r=0\}. \label{face-removed}
\end{gather}
$\hat{C}_g^\mu(\x)$ and $\hat{P}_g^\mu(\x)$ are thus polyhedra (take care again that $\hat{C}_g^\mu(\x)$ is not a cone despite the symbol $C$ to denote it by consistency with previous notations). Their recession cones are equal to $\{\0\}$, which shows that both are polytopes. $\hat{C}_g^{\circ\mu}(\x)$ and $\hat{P}_g^{\circ\mu}(\x)$ are those polytopes to which the face $\hat{C}_{g E}^\mu(\x)$ of equation $w_r=0$ has been removed if it is nonempty (in this case, they are no longer topologically closed, and we will call them semi\hyp{}open).  The second kinetic constraint~\eqref{kcsynmux} uniquely defines the ribosomal fractions allocated to enzyme/ribosome synthesis associated with each solution: 
$\alp(\vct,\w) = \mu(\vct,\w)\kap^{syn}(\x(\vct,\w))^{-1} \circ (w_r^{-1}\w)$,
rewritten in $\hat{C}_g^{\circ\mu}(\x)$ (resp., $\hat{P}_g^{\circ\mu}(\x)$), i.e., for $\mu$ and $\x$ fixed, as: $\alp(\w) = \mu\kap^{syn}(\x)^{-1} \circ (w_r^{-1}\w)$,
that depends only on $\w$ (with the component $\alpha_r$ independent of the solution as already seen).

In the definition $\hat{C}_g^{\mu}(\x) = \{(\vct,\w) \in \R^\mathsf{Enz} \times \R^\mathsf{Mac} \mid \St^{met}\vct - \St^{syn}\w  =\mu\x, \mu\vct-\kap^{met}(\x) \circ \w_E=\0,\mm_c^T\w=\mu(1-\mm_x^T\x),\w\ge\0\}$, the $|\mathsf{Met}|+|\mathsf{Enz}|+1$ linear equalities define an affine non\hyp{}linear subspace of dimension $|\mathsf{Enz}|-|\mathsf{Met}|$ into $\R^\mathsf{Enz} \times \R^\mathsf{Mac}$ and the polytope is the intersection of this subspace with the orthant defined by the sign constraints $sign(\w)=+, sign(\vct)=sign(\kap^{met}(\x))$ (and the, possibly semi\hyp{}open, solution polytope $\hat{C}_g^{\circ\mu}(\x)$ by the additional constraint $w_r\neq 0$). It is proved in~\cite{Muller2021} that, if a polyhedron is the intersection of an affine, non\hyp{}linear, subspace with a closed orthant, then its vertices are its support\hyp{}minimal vectors (all with different supports). It follows that, in $\hat{C}_g^{\mu}(\x)$, the support\hyp{}minimal vectors coincide with the vertices and with the elementary vectors (idem in $\hat{C}_g^{\circ\mu}(\x)$ by retaining only those of these vectors that satisfy $w_r\neq 0$). Note that, from the equation $\mu\vct-\kap^{met}(\x) \circ \w_E=\0$, $\vct$ is entirely determined by $\w_E$ (and $\kap^{met}(\x)$). We can thus express $\vct$ in terms of $\w$ and get: $\hat{C}_g^{\mu}(\x) = \{(\mu^{-1}\kap^{met}(\x) \circ \w_E,\w) \in \R^\mathsf{Enz} \times \R^\mathsf{Mac} \mid (\St^{met}\overline{diag}(\kap^{met}(\x)) -\mu \St^{syn})\w  =\mu^2\x, \mm_c^T\w=\mu(1-\mm_x^T\x),\w\ge\0\}$, where, for a matrix $\A\in\R^{\mathsf{Enz\times\mathsf{Enz}}}$,  $\overline{\A}\in\R^{\mathsf{Enz\times\mathsf{Mac}}}$ denotes its extension by a last $\0$ column (whose index is $\mathsf{rib}$). So, we will in the following consider indifferently the polytope $\hat{C}_g^{\mu}(\x)$ in $\R^\mathsf{Enz} \times \R^\mathsf{Mac}$, expressed in terms of $(\vct,\w)$, or its projection $\hat{C}_g^{\mu}(\x)^\mathsf{Mac}$ on $\R^\mathsf{Mac}$, expressed in terms of $\w$ only, knowing that $\vct=\mu^{-1}\kap^{met}(\x) \circ \w_E$ (and thus $supp(\vct)=supp(\kap^{met}(\x))\cap supp(\w_E)$ when expressing the supports in terms of the indices in $\mathsf{Enz}$ of the reactions).  $\hat{C}_g^{\mu}(\x)^\mathsf{Mac}$ is the intersection of an affine non\hyp{}linear subspace of dimension $|\mathsf{Enz}|-|\mathsf{Met}|$ with the nonnegative orthant in $\R^\mathsf{Mac}$ and thus its support\hyp{}minimal vectors coincide also with its elementary vectors and with its vertices, that are in correspondence with their analogs in $\hat{C}_g^{\mu}(\x)$ by the one\hyp{}to\hyp{}one mapping  $\w\leftrightarrow (\vct,\w)$ with $\vct=\mu^{-1}\kap^{met}(\x) \circ \w_E$, because $(\vct,\w)$ is support\hyp{}minimal if and only if $\w$ is support\hyp{}minimal. The, possibly semi\hyp{}open, solution polytope $\hat{C}_g^{\circ\mu}(\x)^\mathsf{Mac}$ in $\w$ is obtained from it by suppressing the face of equation $w_r=0$ if it exists. This face, if nonempty (which requires $|\mathsf{Met}|<|\mathsf{Enz}|$), is the polytope of dimension $|\mathsf{Enz}|-|\mathsf{Met}|-1$ given by: $\hat{C}_{g E}^\mu(\x)^\mathsf{Mac}=\{(\w_E,0) \in \R^\mathsf{Mac} \mid (\St^{met}diag(\kap^{met}(\x)) -\mu \St^{syn}_E)\w_E  =\mu^2\x, \mm_{cE}^T\w_E=\mu(1-\mm_x^T\x),\w_E\ge\0\}$, where $\St^{syn}_E$ is obtained from $\St^{syn}$ by suppressing its last column, indexed by $\mathsf{rib}$. Now, $\hat{C}_g^{\mu}(\x)^\mathsf{Mac}$, assumed nonempty, is a compact connected set and its projection onto the $\mathsf{rib}$ axis is thus a segment $[a_r,b_r]$ in $\R^\mathsf{rib}_+$. There are two cases: either $a_r=0$, and then $\hat{C}_{g E}^\mu(\x)^\mathsf{Mac}\neq\emptyset$ and $\hat{C}_g^{\circ\mu}(\x)^\mathsf{Mac}$, if nonempty, is a semi\hyp{}open polytope that contains vectors $\w$ with $w_r$ arbitrarily small (idem for $\hat{C}_g^{\circ\mu}(\x)$), or $a_r>0$, and then $\hat{C}_{g E}^\mu(\x)^\mathsf{Mac}=\emptyset$ and $\hat{C}_g^{\circ\mu}(\x)^\mathsf{Mac}=\hat{C}_g^\mu(\x)^\mathsf{Mac}$ is a polytope on which $w_r$ is bounded from below by the positive value $a_r$ (idem for $\hat{C}_g^{\circ\mu}(\x)=\hat{C}_g^\mu(\x)$).

The solution space $\hat{P}_g^{\circ\mu}(\x)^\mathsf{Mac}$ in $\w$ associated in the same way to $\hat{P}_g^{\circ\mu}(\x)$ is the intersection of the polytope or semi\hyp{}open polytope $\hat{C}_g^{\circ\mu}(\x)^\mathsf{Mac}$ with the polyhedra $\overline{P}_{\overline{\ILC}}^\mu(\x)^\mathsf{Mac}$ defined by the inequalities  $(\B_1\overline{diag}(\kap^{met}(\x)) + \A_2+\mu\B_2)\w\ge \mu\vb-\mu\A_1\x$ (see \ref{GPxsf}). $\hat{C}_g^{\circ\mu}(\x)^\mathsf{Mac}$ (resp., $\hat{P}_g^{\circ\mu}(\x)^\mathsf{Mac}$) is completely determined by the elementary vectors of $\hat{C}_g^\mu(\x)^\mathsf{Mac}$ (resp., $\hat{P}_g^\mu(\x)^\mathsf{Mac}$), which, in this case, are their vertices, as the convex hull of these vertices, to which the face $\{w_r=0\}$, if nonempty, is removed (i.e., the convex hull is limited to positive convex combination of vertices with at least one vertex with $w_r\neq 0$).

The ribosome capacity $\sum_{i\in\mathsf{Mac}}\alpha_i\le\overline{\alpha}$ with $\overline{\alpha}\le 1$~\eqref{alpha} can be rewritten for $\mu$ and $\x$ fixed (using the formula for $\alp(\w)$) in terms of the following homogeneous linear constraint in $\w$, that defines an homogeneous closed half\hyp{}space $H^{+\mu}_{rc}(\x)$:
\begin{equation}\label{rcapw}
H^{+\mu}_{rc}(\x) \df \{\w \in \R^\mathsf{Mac} \mid  \sum_{i\in\mathsf{Enz}}\kappa_i^{syn}(\x)^{-1}\w_i -(\mu^{-1}\overline{\alpha}-\kappa_r^{syn}(\x)^{-1})w_r\le 0\}.  
\end{equation}
So, taking into account the ribosome capacity amounts to intersecting the previous solution space $\hat{C}_g^{\circ\mu}(\x)^\mathsf{Mac}$ in $\w$ with this homogeneous half\hyp{}space, obtaining the new solution space $\hat{C}_g^{\star\mu}(\x)^\mathsf{Mac}\df\hat{C}_g^{\circ\mu}(\x)^\mathsf{Mac}\cap H^{+\mu}_{rc}(\x)$ (and the analog with $\hat{P}_g^{\star\mu}(\x)^\mathsf{Mac}$). Note that, as the only element $\w\in H^{+\mu}_{rc}(\x)$, satisfying $\w\ge\0$ and $w_r=0$, is $\0$, that does not belong to $\hat{C}_g^\mu(\x)^\mathsf{Mac}$, we have: $\hat{C}_g^{\star\mu}(\x)^\mathsf{Mac}=\hat{C}_g^\mu(\x)^\mathsf{Mac}\cap H^{+\mu}_{rc}(\x)$, which is thus a (topologically closed) polytope, convex hull of its vertices, on which $w_r$ is bounded from below by a positive value (idem with $\hat{P}_g^{\star\mu}(\x)^\mathsf{Mac}$). The new solution space $\hat{C}_g^{\star\mu}(\x)$ in $(\vct,\w)$ is the polytope obtained from $\hat{C}_g^{\star\mu}(\x)^\mathsf{Mac}$ by extension to $\vct$, given by: $\vct=\mu^{-1}\kap^{met}(\x) \circ \w_E$  (idem with $\hat{P}_g^{\star\mu}(\x)$). $\hat{C}_g^{\star\mu}(\x)$ and $\hat{C}_g^{\star\mu}(\x)^\mathsf{Mac}$ being both the intersection of an affine non\hyp{}linear subspace with a closed orthant, the same argument already used concludes that there is identity between their support\hyp{}minimal vectors, their elementary vectors, and their vertices.

\subsubsection{Approximate constraint\hyp{}based kinetic model}\label{4.2.2}
Often, the exact rate laws are not known, and we have to replace the precise kinetic model with an approximate constraint\hyp{}based kinetic model. This approximate model will retain only the bounds on rate laws provided by the catalytic rate parameters, which are a measure of the enzymes or ribosome efficiency: $-k^-_i\le\kappa^{met}_i(\x)\le k^+_i$ for $i\in\mathsf{Enz}$ (with $k^-_i=0$ for $i\in\overline{\Irr}$), as what has been done in the approximate kinetic model at null growth rate~\eqref{4.1.2.1}, and $0<\kappa^{syn}_i(\x)\le k_i$ for $i\in\mathsf{Mac}$. This means that we replace the precise equations~\eqref{kinetics-met} and~\eqref{kinetics-syn} by the qualitative constraints: $-k^-_i\vc_i\le\vct_i \le k^+_i \vc_i$~\eqref{qu-kinetics-met} and $\w_i\le k_i\alpha_i c_r$, respectively. Taking into account that $\w=\mu\vc$~\eqref{steadysynsf}, these qualitative constraints are rewritten as: $-k^-_i\w_i\le\mu\vct_i\le k^+_i\w_i$, and $\mu\w_i\le k_i\alpha_i w_r$. Introducing the vectors $\ck^-,\ck^+\in\R_+^{*\mathsf{Enz}}$ and $\ck\in\R_+^{*\mathsf{Mac}}$ of the catalytic rate parameters, the precise kinetic constraints~(\ref{kcmet},\ref{kcsyn}) are thus replaced by the qualitative constraints:
\begin{gather}
\widetilde{\kc}^{met}(\vct,\w) \df \mu(\vct,\w)\vct+diag(\ck^-)\w_E\ge\0\land -\mu(\vct,\w)\vct+diag(\ck^+)\w_E\ge\0   \label{qu-kcmet}\\
\widetilde{\kc}^{syn}_{\alp}(\vct,\w) \df -\mu(\vct,\w)\w+ w_r diag(\ck)\alp\ge\0 \label{qu-kcsyn-alpha}
\end{gather}
We will again let the control parameters $\alpha_i$ vary freely, submitted to~\eqref{alpha}, and, analogously to~\eqref{kc}, consider the qualitative kinetic constraint $\widetilde{\kc}$ as:
\begin{equation}\label{qu-kc}
\widetilde{\kc}(\vct,\w)\df\widetilde{\kc}^{met}(\vct,\w)\land\exists\alp_{\sum\alpha_i\le\overline{\alpha}}\text{ }\widetilde{\kc}^{syn}_{\alp}(\vct,\w) 
\end{equation}
with the ribosome capacity expressed by the following qualitative constraint:
\begin{equation}\label{qu-kcsyn}
\exists\alp_{\sum\alpha_i\le\overline{\alpha}}\text{ }\widetilde{\kc}^{syn}_{\alp}(\vct,\w)\df -\mu(\vct,\w)(\ck^{-1})^T\w+\overline{\alpha}w_r\ge\0.
\end{equation}
Again, we have to reason at a fixed growth rate $\mu$ to stay in the linear/convex framework. We obtain thus: $\overline{Sol}^>_{\St,\overline{\Irr},\widetilde{\kc}} =\bigcup_{\mu> 0}\widetilde{C}_g^\mu$, resp., $\overline{Sol}^>_{\St,\overline{\Irr},\overline{\ILC},\widetilde{\kc}}=\bigcup_{\mu>0}\widetilde{P}_g^\mu$ (where it is enough to limit $\mu$ under $k_r$), where $\widetilde{C}_g^\mu$ (resp., $\widetilde{P}_g^\mu$) is obtained from $\overline{C}_g^\mu$ (resp., $\overline{P}_g^\mu$) by adding the linear constraints in $(\vct,\w)$~(\ref{qu-kcmet},\ref{qu-kcsyn}) for $\mu(\vct,\w)=\mu$, say $\widetilde{\LC}^\mu$, i.e., by intersecting it with the cone $C_{\widetilde{\LC}^\mu}$ defined by these constraints (note that the constraint $w_r>0$ is then automatically satisfied, because $w_r=0$ would imply $\w=\0$ from \eqref{qu-kcsyn} and thus $\vct=\0$ from \eqref{qu-kcmet}, which is inconsistent with $\mu>0$):
\begin{gather}
\widetilde{C}_g^\mu\df\overline{C}_g^\mu\cap C_{\widetilde{\LC}^\mu} \label{qu-GCmukc} \\
\widetilde{P}_g^\mu\df\overline{P}_g^\mu\cap C_{\widetilde{\LC}^\mu} \label{qu-GPmukc}  \\
C_{\widetilde{\LC}^\mu}\df\{(\vct,\w) \in \R^\mathsf{Enz} \times \R^\mathsf{Mac} \mid \widetilde{\LC}^\mu(\vct,\w)\} \text{  with}\nonumber\\
\widetilde{\LC}^\mu(\vct,\w)=\{\mu\vct+diag(\ck^-)\w_E\ge\0, -\mu\vct+diag(\ck^+)\w_E\ge\0, -\mu(\ck^{-1})^T\w+\overline{\alpha}w_r\ge\0\}\label{qu-LCmu}.
\end{gather}
$\widetilde{C}_g^\mu$ (resp., $\widetilde{P}_g^\mu$) is a convex polyhedron, whose recession cone is equal to $\overline{C}_f\cap C_{\widetilde{\LC}^\mu}$ (resp., $C_{\overline{P}_f}\cap C_{\widetilde{\LC}^\mu}$). Note that it is the intersection of the cone $\overline{C}_g\cap C_{\widetilde{\LC}^\mu}$ with the hyperplane defined by $\mu(\vct,\w)=\mu$ given by the equation  $\mm_x^T (\St^{met} \vct -  \St^{syn}\w) + \mm_c^T\w=\mu$ (resp., with the polyhedron defined as the intersection of this hyperplane with $\overline{P}_{\overline{\ILC}}^\mu$). Its conformal decomposition according to the elementary growth vectors $\egvs$ is analogous to \eqref{conv-p-generators}. Note also that we can directly express the solution spaces for the approximate kinetic model, for each given $\mu>0$, as: $\overline{Sol}^\mu_{\St,\overline{\Irr},\widetilde{\kc}}=\overline{Sol}^\mu_{\St,\overline{\Irr},\widetilde{\LC}^\mu}$ and $\overline{Sol}^\mu_{\St,\overline{\Irr},\overline{\ILC},\widetilde{\kc}}=\overline{Sol}^\mu_{\St,\overline{\Irr},\overline{\ILC}\cup\widetilde{\LC}^\mu}$. 
 
We can, in addition to the bounds of rate laws, consider their signs (for metabolic reactions), as we did at null growth rate~\eqref{4.1.2.1}, to constitute an approximate thermo\hyp{}kinetic model defined as:
\begin{gather}
\widetilde{\tkc}^{met}(\vct,\w) \df \widetilde{\kc}^{met}(\vct,\w)\land\tc^{met}(\vct,\w) \label{qu-tkcmet}\\
\widetilde{\tkc}(\vct,\w)\df\widetilde{\tkc}^{met}(\vct,\w)\land\exists\alp_{\sum\alpha_i\le\overline{\alpha}}\text{ }\widetilde{\kc}^{syn}_{\alp}(\vct,\w) \label{qu-tkc}
\end{gather}
where $\tc^{met}(\vct,\w)$ is given by~\eqref{tcsf}. To stay in the linear/convex framework, we have to reason not only at a fixed growth rate $\mu$ but also at a fixed metabolite concentration $\x$. In total, we have: $\overline{Sol}^>_{\St,\overline{\Irr},\widetilde{\tkc}} =\bigcup_{\mu> 0,x\in\R_+^{*\mathsf{Met}}}\overline{Sol}^\mu_{\St,\overline{\Irr},\widetilde{\tkc}}(\x)$, resp., $\overline{Sol}^>_{\St,\overline{\Irr},\overline{\ILC},\widetilde{\tkc}} =\bigcup_{\mu> 0,x\in\R_+^{*\mathsf{Met}}}\overline{Sol}^\mu_{\St,\overline{\Irr},\overline{\ILC},\widetilde{\tkc}}(\x)$ (where $\x$ is limited by $\mm_x^T \x < 1$ and $\kap^{met}_{\overline{\Irr}}(\x)>0$, and $\mu$ is limited from above by $k_r$), with: 
\begin{gather}
\overline{Sol}^\mu_{\St,\overline{\Irr},\widetilde{\tkc}}(\x)=\overline{Sol}^\mu_{\St,\overline{\Irr},\widetilde{\LC}^\mu,\tc^{met}}(\x)=\widetilde{C}_g^\mu(\x)_{\le\ts^{met}_\x\boldsymbol{+}}\label{qu-tkcmux}\\
\overline{Sol}^\mu_{\St,\overline{\Irr},\overline{\ILC},\widetilde{\tkc}}(\x)=\overline{Sol}^\mu_{\St,\overline{\Irr},\overline{\ILC}\cup\widetilde{\LC}^\mu,\tc^{met}}(\x)=\widetilde{P}_g^\mu(\x)_{\le\ts^{met}_\x\boldsymbol{+}}\label{qu-ilctkcmux}
\end{gather}
where:
\begin{gather}
\widetilde{C}_g^\mu(\x)\df\widetilde{C}_g^\mu\cap A^\mu_{\St^{met},\St^{syn}}(\x)=\overline{C}_g^\mu(\x)\cap C_{\widetilde{\LC}^\mu}\label{qu-GCmukcx}\\
\widetilde{P}_g^\mu(\x)\df\widetilde{P}_g^\mu\cap A^\mu_{\St^{met},\St^{syn}}(\x)=\overline{P}_g^\mu(\x)\cap C_{\widetilde{\LC}^\mu}\label{qu-GPmukcx}
\end{gather}
are convex polyhedra, with recession cones equal to $\overline{C}_f\cap C_{\widetilde{\LC}^\mu}$ and $C_{\overline{P}_f}\cap C_{\widetilde{\LC}^\mu}$, respectively.

\subsubsection{Growth states and elementary growth states}\label{4.2.3}
Let us come back to a precise kinetic model with known rate laws, given by the metabolite~\eqref{steadymetsf} and enzyme/ ribosome~\eqref{steadysynsf} steady state conditions, the enzyme~\eqref{kcmetxc} and ribosome~\eqref{kcsynxc} kinetics (satisfying the irreversibility conditions~\eqref{metirr} and~\eqref{synirr}), the dry mass constraint~\eqref{drymasssf}, plus the ribosome capacity~\eqref{alpha}, and consider first the absence of additional inhomogeneous linear constraints ($\overline{\ILC}$ empty, which is the only case handled in~\cite{Muller2021}), i.e., with solution space given by~(\ref{GCPmuxkc},\ref{VSmuxkc}), plus the linear constraint~\eqref{rcapw} equivalent to the ribosome capacity constraint. The variables of this model are thus the metabolic $\vct$ and synthesis $\w$ rate vectors, the metabolite $\x$ and enzyme/ribosome $\vc$ concentration vectors, the ribosome fractions allocation vector $\alp$, and the positive growth rate $\mu$. From~\eqref{kcsynxc}, $\w$ is expressed in terms of $\x,\alp,c_r$ (linear in $c_r$) and, from~\eqref{steadysynsf}, $\vc_E$ is expressed in terms of $\mu,\w_E$, thus in terms of $\mu,\x,\alp_E,c_r$ (linear in $c_r$), and this is the same for $\vct$ from~\eqref{kcmetxc}. But, as already shown, from the ribosome component of~(\ref{steadysynsf},\ref{kcsynxc}) and $c_r\neq 0$, we obtain: $\mu=\kappa^{syn}_r(\x)\alpha_r$, which, once introduced into the expression of $\vct$, allows expressing $\vct$ in terms of $\x,\alp,c_r$ (linear in $c_r$).  Replacing in~\eqref{drymasssf} $\vc$ by its expression in terms of $\mu,\x,\alp,c_r$ (from~(\ref{steadysynsf},\ref{kcsynxc})) provides an expression of $\mu$ in terms of $\x,\alp,c_r$ (again linear in $c_r$). Finally, we obtain that $\overline{\vct}=c_r^{-1}\vct,\overline{\w}=c_r^{-1}\w$ and $\overline{\mu}=c_r^{-1}\mu$ can all be expressed in terms of $\x,\alp$:
\begin{gather}
 \overline{\vct}(\x,\alp)=c_r^{-1}\vct=\kap^{met}(\x)\circ\kappa^{syn}_r(\x)^{-1}\kap^{syn}_E(\x)\circ\alpha_r^{-1}\alp_E\nonumber\\
 \overline{\w}(\x,\alp)=c_r^{-1}\w=\kap^{syn}(\x)\circ\alp\label{vwmu-xalpcr}\\
 \overline{\mu}(\x,\alp)=c_r^{-1}\mu=(1-\mm_x^T\x)^{-1}(\mm_c\circ\kap^{syn}(\x))^T\alp.\nonumber
\end{gather}
Dividing~\eqref{steadymetsf} by $c_r$, and keeping the formula for $\mu$, we have thus eliminated variables $\vct,\w,\vc$ and rewritten the kinetic model in terms of the only variables $\x,\alp,\mu$: 
\begin{gather}
 \St^{met}\overline{\vct}(\x,\alp) - \St^{syn}\overline{\w}(\x,\alp) = \overline{\mu}(\x,\alp) \x \label{kc-xalp}\\
 \mu=\kappa^{syn}_r(\x)\alpha_r\label{kc-muxalpr}
\end{gather}
to which is added the ribosome capacity $\sum_{i\in\mathsf{Mac}}\alpha_i\le\overline{\alpha}\le 1$~\eqref{alpha}.
Reciprocally, from the kinetic model given by~(\ref{kc-xalp},\ref{kc-muxalpr}), with definitions~\eqref{vwmu-xalpcr}, we can derive the original model~(\ref{steadymetsf},\ref{steadysynsf},\ref{kcmetxc},\ref{kcsynxc},\ref{drymasssf}), to which is added the homogeneous linear constraint \eqref{rcapw} equivalent to the ribosome capacity constraint.

While we expressed the solutions of the original model in the space $\R^\mathsf{Enz} \times \R^\mathsf{Mac}$ in terms of $(\vct,\w)$, the associated $\mu,\x,\vc,\alp$ being expressible in terms of $\vct,\w$, we will express the solutions of the new derived kinetic model in the space $\R^\mathsf{Met} \times\R^\mathsf{Mac}$ in terms of $(\x,\alp)$, the associated $\mu,\vc,\vct,\w$ being expressible in terms of $\x,\alp$ by (\ref{kc-muxalpr},\ref{vwmu-xalpcr}). If we name $\underline{Sol}^>_{\St,\overline{\Irr},\kc}$ the solution space in $(\x,\alp)$ provided by the equations~(\ref{kc-xalp},\ref{kc-muxalpr}), with definitions~\eqref{vwmu-xalpcr}, then the following transformation (derived from (\ref{steadymetsf},\ref{growthratesf}) and the formula for $\alp(\vct,\w)$ in~\eqref{4.2.1}, respectively) establishes a one\hyp{}to\hyp{}one mapping from $\overline{Sol}^>_{\St,\overline{\Irr},\kc}$ onto $\underline{Sol}^>_{\St,\overline{\Irr},\kc}$:
 \begin{gather}
 \x(\vct,\w) = (\mm_x^T (\St^{met} \vct -  \St^{syn}\w) + \mm_c^T\w)^{-1}(\St^{met}\vct - \St^{syn}\w)\nonumber\\
 \alp(\vct,\w) = (\mm_x^T (\St^{met} \vct -  \St^{syn}\w) + \mm_c^T\w)\kap^{syn}(\x(\vct,\w))^{-1} \circ (w_r^{-1}\w) \label{trvwxalp}
\end{gather}  
whose inverse transformation (derived from (\ref{vwmu-xalpcr},\ref{kc-muxalpr})) from $\underline{Sol}^>_{\St,\overline{\Irr},\kc}$ onto $\overline{Sol}^>_{\St,\overline{\Irr},\kc}$ is given by:
\begin{gather}
\vct(\x,\alp)= (1-\mm_x^T\x)((\mm_c\circ\kap^{syn}(\x))^T\alp)^{-1}\kap^{met}(\x)\circ\kap^{syn}_E(\x)\circ\alp_E\nonumber\\
\w(\x,\alp) = (1-\mm_x^T\x)((\mm_c\circ\kap^{syn}(\x))^T\alp)^{-1}\kappa^{syn}_r(\x)\alpha_r\kap^{syn}(\x)\circ\alp.\label{trxalpvw}
\end{gather}  
Note that $supp(\alp(\vct,\w))=supp(\w)$ and $supp(\w(\x,\alp))=supp(\alp)$ (and $supp(\vct(\x,\alp))=supp(\kap^{met}(\x))$ $\cap supp(\alp_E)$). In particular, in this one\hyp{}to\hyp{}one mapping, the support\hyp{}minimal vectors $\alp$ correspond to the support\hyp{}minimal vectors $\w$ (and $\mathsf{rib}$ always belongs to this support).

For each fixed $(\x,\mu)$, the expression of $\overline{\vct}(\x,\alp)$ in \eqref{vwmu-xalpcr} can be rewritten (using \eqref{kc-muxalpr}) as $\overline{\vct}(\x,\alp)=\mu^{-1}\kap^{met}(\x)\circ\kap^{syn}_E(\x)\circ\alp_E$ and all three expressions $\overline{\vct}(\x,\alp),\overline{\w}(\x,\alp),\overline{\mu}(\x,\alp)$ are then homogeneous linear in $\alp$. In particular, $(\vct,\w)$, one scaled by $c_r^{-1}$, can be expressed in terms of $\alp$ as: $c_r^{-1}(\vct,\w)=(\mu^{-1}\kap^{met}(\x)\circ\kap^{syn}_E(\x)\circ\alp_E,\kap^{syn}(\x)\circ\alp)$, and can be decomposed as such, with coefficients expressed in terms of $\alp$, on the \egms of the growth cone $\overline{C}_g$, according to \eqref{c-+-generators}. It follows that the equation~\eqref{kc-xalp}, together with the definitions~\eqref{vwmu-xalpcr}, defines a linear subspace $V^\mu_{\St,\kc}(\x)$ in $\R^\mathsf{Mac}$ as the kernel of a matrix $\A(\x,\mu)\in\R^{\mathsf{Met}\times\mathsf{Mac}}$:
\begin{gather}
V^\mu_{\St,\kc}(\x)\df \{\alp\in\R^\mathsf{Mac}\mid \A(\x,\mu)\alp=\0\}\label{kc-xmualp} \\
\A(\x,\mu)\df(\mu^{-1}\St^{met}\overline{diag}(\kap^{met}(\x)) - \St^{syn}-(1-\mm_x^T\x)^{-1}\x\mm_c^T)diag(\kap^{syn}(\x))\label{matrixAxmu}
\end{gather}
and the equation~\eqref{kc-muxalpr} defines an affine hyperplane $H^\mu_{\kappa^{syn}_r}(\x)$ (component $\alpha_r$ equal to a positive constant):
\begin{equation}\label{muxalpr}
H^\mu_{\kappa^{syn}_r}(\x)\df\{\alp\in\R^\mathsf{Mac}\mid \kappa^{syn}_r(\x)\alpha_r=\mu\}.
\end{equation}
The solution space in $\alp\in\R^\mathsf{Mac}$ for fixed $(\x,\mu)$ is thus the intersection of the affine subspace $V^\mu_{\St,\kc}(\x)\cap H^\mu_{\kappa^{syn}_r}(\x)$ (which is not linear) with the nonnegative orthant $\alp\ge\0$, i.e., a convex polyhedron $\overline{C}(\x,\mu)$ (take care that we continue to use the symbol $C$ to  denote it by consistency with previous notations, but it is not a cone) of dimension $|\mathsf{Enz}|-|\mathsf{Met}|$ (assuming $\A(\x,\mu)$ full rank): 
\begin{equation}\label{gsp}
\overline{C}(\x,\mu)\df V^\mu_{\St,\kc}(\x)\cap H^\mu_{\kappa^{syn}_r}(\x)\cap\R_+^\mathsf{Mac}=\{\alp\in\R_+^\mathsf{Mac}\mid \A(\x,\mu)\alp=\0,\kappa^{syn}_r(\x)\alpha_r=\mu\}.
\end{equation}
It is also the intersection of the s\hyp{}cone $\{\alp\in\R_+^\mathsf{Mac}\mid \A(\x,\mu)\alp=\0\}$ with the hyperplane $H^\mu_{\kappa^{syn}_r}(\x)$. Following~\cite{Muller2021}, the elements of $\overline{C}(\x,\mu)$ are called growth states (\gss) (associated to $\x,\mu$). The recession cone $C_{\overline{C}(\x,\mu)}$ of $\overline{C}(\x,\mu)$ is given by the s\hyp{}cone $\{\alp\in\R_+^\mathsf{Mac}\mid \A(\x,\mu)\alp=\0, \alpha_r=0\}$. It is not necessarily reduced to $\{\0\}$, which shows that $\overline{C}(\x,\mu)$ is not necessarily bounded (contrary to what is written in~\cite{deGroot2020}, already noted in~\cite{Muller2021}). Actually, it can even happen that $\overline{C}(\x,\mu)$ is bounded (i.e., is a polytope) for certain values of $\x,\mu$, and not bounded for others. Elementary vectors of $\overline{C}(\x,\mu)$ are thus made up of the elementary vectors of $C_{\overline{C}(\x,\mu)}$ (when not reduced to $\{\0\}$), which are its edges (due to nonnegativity), and the convex\hyp{}conformally non\hyp{}decomposable vectors of $\overline{C}(\x,\mu)$, which are its vertices (due to nonnegativity), and have been introduced in~\cite{deGroot2020} under the name of elementary growth states (\egss) (but~\cite{deGroot2020} did not introduce \gss). As $\overline{C}(\x,\mu)$ is the intersection of an affine, non\hyp{}linear, subspace with a closed orthant, its vertices, i.e., the \egss, are its support\hyp{}minimal vectors (all with different supports). 

In the same way that $\overline{Sol}^>_{\St,\overline{\Irr},\kc} =\bigcup_{\mu> 0,\x\in\R_+^{\mathsf{Met}}}\hat{C}_g^{\circ\mu}(\x)$, we have $\underline{Sol}^>_{\St,\overline{\Irr},\kc} =\bigcup_{\mu> 0,\x\in\R_+^{\mathsf{Met}}}\overline{C}(\x,\mu)$ and the transformation~\eqref{trvwxalp}, restricted to fixed $(\x,\mu)$, defines a one\hyp{}to\hyp{}one mapping from the (possibly semi\hyp{}open) polytope $\hat{C}_g^{\circ\mu}(\x)^{\mathsf{Mac}}$ onto the polyhedron $\overline{C}(\x,\mu)$ (both of dimension $|\mathsf{Enz}|-|\mathsf{Met}|$ in $\R^{\mathsf{Mac}}$):
 \begin{equation}\label{trvwalp}
 \alp(\w) = \mu\kap^{syn}(\x)^{-1} \circ (w_r^{-1}\w) 
\end{equation}  
with inverse transformation~\eqref{trxalpvw} from the polyhedron $\overline{C}(\x,\mu)$ onto the (possibly semi\hyp{}open) polytope $\hat{C}_g^{\circ\mu}(\x)^{\mathsf{Mac}}$:
\begin{equation}\label{tralpvw}
\w(\alp) = \mu(1-\mm_x^T\x)((\mm_c\circ\kap^{syn}(\x))^T\alp)^{-1}\kap^{syn}(\x)\circ\alp
\end{equation}  
where $\vct(\alp)$, determined by $\w(\alp)$, is given by~\eqref{trxalpvw}. We have $supp(\alp(\w))=supp(\w)$ and $supp(\w(\alp))=supp(\alp)$ and thus, in this one\hyp{}to\hyp{}one transformation, the support\hyp{}minimal vectors of $\overline{C}(\x,\mu)$, identical to its vertices, i.e. the \egss, are mapped onto the support\hyp{}minimal vectors of $\hat{C}_g^{\circ\mu}(\x)^{\mathsf{Mac}}$, identical to its vertices. For what concerns the entire growth modes $(\vct,\w)$ in $\hat{C}_g^{\circ\mu}(\x)$ we saw that $supp(\vct)=supp(\kap^{met}(\x))\cap supp(\w_E)=supp(\kap^{met}(\x))\cap supp(\alp_E)$ when expressed in terms of the indices in $\mathsf{Enz}$ of the reactions, i.e., $supp((\vct,\w))=\overline{supp(\w)}_{\kap^{met}(\x)}$, by noting, for given $\kap^{met}(\x)$, the extension to metabolic reactions of a subset $S$ of synthesis reactions by $\overline{S}_{\kap^{met}(\x)}=S\cup\{R^{met}_i\in\mathsf{R^{met}}\mid i\in\mathsf{Enz}\text{ s.t. } R^{syn}_i\in S\land\kappa^{met}_i(\x)\neq 0\}$, obtained by adding to $S$ the subset of metabolic reactions that are catalyzed by an enzyme produced by a synthesis reaction in $S$ and provided with a non\hyp{}null rate law in $\x$. Thus, $\kap^{met}$ and $\x$ being given, $(\vct,\w)$ is support\hyp{}minimal if and only if $\w$ is support\hyp{}minimal. So, the mapping between \egss in $\overline{C}(\x,\mu)$ and support\hyp{}minimal vectors in $\hat{C}_g^{\circ\mu}(\x)^{\mathsf{Mac}}$ extends to support\hyp{}minimal growth modes in $\hat{C}_g^{\circ\mu}(\x)$ (which can be considered as the analog, for given $\mu>0$ and $\x$, of the \efms of the case $\mu=0$). But take care that those growth modes that are support\hyp{}minimal in $\hat{C}_g^{\circ\mu}(\x)$ are not necessarily support\hyp{}minimal in $\overline{C}_g^\mu(\x)$: it may happen, for example, that the metabolic rate laws $\kappa^{met}_i(\x)$ in the kinetic model used for $\hat{C}_g^{\circ\mu}(\x)$ are all non\hyp{}null in $\x$, whereas using some other rate laws null in $\x$ (if compatible with the other constraints) would provide solution growth modes $(\vct,\w)$ with a smaller support in $\vct$ while having the same support in $\w$. 

This mapping between \egss in $\overline{C}(\x,\mu)$ and support\hyp{}minimal growth modes in $\hat{C}_g^{\circ\mu}(\x)$ partly justifies a posteriori the first introduction by~\cite{deGroot2020} of the concept of \egm (but without defining \gm) as the support of an \egs, a terminology that we do not follow, adopting the terminology of~\cite{Muller2021}: \egms are thus vectors, i.e., those \gms in $\overline{C}_g$ that are elementary, and not supports, i.e., sets, and in the correspondence with the \egss, only those, among the \gms that are elementary vectors, i.e., vertices, of $\hat{C}_g^\mu(\x)$, that verify $w_r\neq 0$ are involved, and finally, they are not in general support\hyp{}minimal neither elementary neither vertices in $\overline{C}_g^\mu(\x)$.

We know that $\hat{C}_g^{\circ\mu}(\x)$ is bounded, which is not necessarily the case of $\overline{C}(\x,\mu)$. Actually, we see that $\w(\alp)$ is bounded from above on $\overline{C}(\x,\mu)$ because $((\mm_c\circ\kap^{syn}(\x))^T\alp)^{-1}\alp\le (\mm_c\circ\kap^{syn}(\x))^{-1}$ (we denote by $\V^{-1}$, for a vector $\V>\0$, the vector given by $(\V^{-1})_i=(\V_i)^{-1}$). From another side, $\w$ is bounded from above and from below (by a positive vector) on $\hat{C}_g^{\circ\mu}(\x)$: from $\mm_c^T\w=\mu(1-\mm_x^T\x)$, it follows that $(\max_{i\in\mathsf{Mac}}\mm_{ci})^{-1}\mu(1-\mm_c^T\x)\le|\w|\le(\min_{i\in\mathsf{Mac}}\mm_{ci})^{-1}\mu(1-\mm_c^T\x)$ (where $|\w|$ denotes $\sum_{i\in\mathsf{Mac}}\w_i$). Thus, $\alp(\w)$ is bounded from above on $\hat{C}_g^{\circ\mu}(\x)$ if and only if $w_r$ is bounded from below on it by a positive value. We saw that this happens if and only if $\hat{C}_{g E}^\mu(\x)=\emptyset$, i.e., $\hat{C}_g^{\circ\mu}(\x)=\hat{C}_g^\mu(\x)$ is a (closed) polytope. In the other case ($\hat{C}_{g E}^\mu(\x)\neq\emptyset$), $\hat{C}_g^{\circ\mu}(\x)$ is semi\hyp{}open and $\overline{C}(\x,\mu)$ is not bounded (we could have alternatively used the formula $w_r(\alp) = \mu^2(1-\mm_x^T\x)((\mm_c\circ\kap^{syn}(\x))^T\alp)^{-1}$ derived from \eqref{tralpvw}, which shows that $w_r$ is bounded from below on $\overline{C}(\x,\mu)$ if and only if $\alp$ is bounded from above on it, i.e., $\overline{C}(\x,\mu)$ is bounded). In fact, the transformation above and its inverse are continuous and then transform compact sets into compact sets, and thus $\hat{C}_{g E}^\mu(\x)=\emptyset$ is equivalent to $\hat{C}_g^{\circ\mu}(\x)$ closed, equivalent to $\hat{C}_g^{\circ\mu}(\x)$ compact, equivalent to $\overline{C}(\x,\mu)$ compact, equivalent to $\overline{C}(\x,\mu)$ bounded. Note that a direct proof of $\hat{C}_{g E}^\mu(\x)\neq\emptyset\Leftrightarrow C_{\overline{C}(\x,\mu)}\neq\{\0\}$ is also possible. Actually, $\hat{C}_{g E}^\mu(\x)\neq\emptyset\Leftrightarrow\exists\w_E\in\R_+^{\mathsf{Enz}}\text{ s.t. }(\St^{met}diag(\kap^{met}(\x)) -\mu \St^{syn}_E)\w_E  =\mu^2\x, \mm_{cE}^T\w_E=\mu(1-\mm_x^T\x)$ (and then necessarily $\w_E\neq\0$) and $C_{\overline{C}(\x,\mu)}\neq\{\0\}\Leftrightarrow\exists\alp_E\in\R_+^\mathsf{Enz}\backslash\{\0\}\text{ s.t. } \A(\x,\mu)_E\alp_E=\0$ $\Leftrightarrow\exists\alp_E\in\R_+^\mathsf{Enz}\backslash\{\0\}\text{ s.t. } (\mu^{-1}\St^{met}{diag}(\kap^{met}(\x)) - \St^{syn}_E-(1-\mm_x^T\x)^{-1}\x\mm_{cE}^T)diag(\kap_E^{syn}(\x))\alp_E=\0$ $\Leftrightarrow\exists\z_E\in\R_+^\mathsf{Enz}\backslash\{\0\}\text{ s.t. } (\St^{met}{diag}(\kap^{met}(\x)) - \mu\St^{syn}_E-\mu(1-\mm_x^T\x)^{-1}\x\mm_{cE}^T)\z_E=\0$. Now, from $\w_E$ satisfying the first statement, let $\z_E=\w_E$, then $\z_E$ satisfies the second statement. And, from $\z_E$ satisfying the second statement, let $\w_E=\mu(1-\mm_x^T\x)(\mm_{cE}^T\z_E)^{-1}\z_E$, then $\w_E$ satisfies the first statement.

If we consider in addition the ribosome capacity constraint~\eqref{alpha}, the transformation~\eqref{trvwalp} induces a one\hyp{}to\hyp{}one mapping from the polytope $\hat{C}_g^{\star\mu}(\x)$ onto the polytope $\overline{C}^\star(\x,\mu)=\overline{C}(\x,\mu)\cap H^+_{rc}$, where $H^+_{rc}$ is the affine closed half\hyp{}space induced by the ribosome capacity: $H^+_{rc}=\{\alp\in\R^\mathsf{Mac}\mid \sum_{i\in\mathsf{Mac}}\alpha_i\le\overline{\alpha}\}$. This mapping preserves the support\hyp{}minimal vectors, which are also the elementary vectors and the vertices.

Consider now the case where inhomogeneous linear constraints $\overline{\ILC}$ are added to the model. We saw (cf. (\ref{GCPmuxkc},\ref{soGCPmuxkc}))  that, in the flux space $(\vct,\w)$, the solution space is the, possibly semi\hyp{}open, polytope $\hat{P}_g^{\circ\mu}(\x)=\hat{C}_g^{\circ\mu}(\x)\cap\overline{P}_{\overline{\ILC}}^\mu(\x)$ where $\overline{P}_{\overline{\ILC}}^\mu(\x)$ is the polyhedron defined by the equations: $\mu\B_1\vct + (\A_2+\mu\B_2)\w\ge \mu\vb-\mu\A_1\x$ (cf. \eqref{GPxsf}). Now, the one\hyp{}to\hyp{}one mapping \eqref{trvwalp} from the flux space to the ribosome fraction space that transforms $\hat{C}_g^{\circ\mu}(\x)$ into $\overline{C}(\x,\mu)$ transforms the polyhedron $\overline{P}_{\overline{\ILC}}^\mu(\x)$ into the cone:
\begin{equation}\label{cone-ILC}
\overline{C}_{\overline{\ILC}}(\x,\mu)\df\{\alp\in\R^\mathsf{Mac}\mid \ML(\x,\mu)\alp\ge\0\}, 
\end{equation}
where the matrix $\ML(\x,\mu)\in\R^{l \times\mathsf{Mac}}$ is defined by:
\begin{equation}
\ML(\x,\mu)\df(\B_1\overline{diag}(\kap^{met}(\x)) + (\A_2+\mu\B_2) -(1-\mm_x^T\x)^{-1}(\vb-\A_1\x)\mm_c^T)diag(\kap^{syn}(\x)),\label{matrixLxmu}
\end{equation}
and thus transforms the semi\hyp{}open polytope $\hat{P}_g^{\circ\mu}(\x)$ into the polyhedron:
\begin{equation}\label{gsp-ilc}
\overline{P}(\x,\mu)\df\overline{C}(\x,\mu)\cap\overline{C}_{\overline{\ILC}}(\x,\mu).
\end{equation}
We continue to call growth states (\gss) the elements of $\overline{P}(\x,\mu)$ and elementary growth states (\egss) its vertices, which are mapped by the one\hyp{}to\hyp{}one mapping above onto the elementary vectors (vertices) of $\hat{P}_g^{\circ\mu}(\x)$, as this mapping transforms the hyperplanes or half\hyp{}spaces which serve for defining one into those which serve for defining the other (and thus transforms the faces of one into the faces of the other). And we continue to have that $\hat{P}_g^{\circ\mu}(\x)$ is a standard (closed) polytope if and only if $\overline{P}(\x,\mu)$ is bounded (i.e., is a polytope). The only difference with the case without additional inhomogeneous linear constraints is that, as usual, there is no longer an identity between the elementary vectors (vertices) and the support\hyp{}minimal vectors. Globally, the one\hyp{}to\hyp{}one mapping establishes a correspondence between the solution spaces $\overline{Sol}^>_{\St,\overline{\Irr},\overline{\ILC},\kc}$ and  $\underline{Sol}^>_{\St,\overline{\Irr},\overline{\ILC},\kc} =\bigcup_{\mu> 0,\x\in\R_+^{\mathsf{Met}}}\overline{P}(\x,\mu)$.

Finally, if we add the ribosome capacity constraint~\eqref{alpha}, we obtain a one\hyp{}to\hyp{}one mapping from the polytope $\hat{P}_g^{\star\mu}(\x)$ onto the polytope $\overline{P}^\star(\x,\mu)=\overline{P}(\x,\mu)\cap H^+_{rc}=\overline{C}^\star(\x,\mu)\cap\overline{C}_{\overline{\ILC}}(\x,\mu)$.

\subsubsection{Growth rate maximization}\label{4.2.4}
The problem of maximizing the growth rate is now expressed (in the absence of additional inhomogeneous linear constraints) in the solution space $\underline{Sol}^>_{\St,\overline{\Irr},\kc}$. As there are some disagreements in the precise statement of the results and in the proofs between~\cite{deGroot2020} and~\cite{Muller2021}, we provide what we expect to be a final version of these results and proofs, based on their work. The problem can be stated as:
\begin{equation}\label{maxgrowth}
\max_{\x\ge\0,\mu>0}\mu\quad\text{s.t. }\overline{C}^\star(\x,\mu)\neq\emptyset.
\end{equation}
We already know that $\mu$, such that $\overline{C}^\star(\x,\mu)\neq\emptyset$, is bounded from above by $k_r$ and has a maximum $\mu^*(\x)$. Assuming the functions $\kap^{met}(\x)$ and $\kap^{syn}(\x)$ continuous in $\x$, then $\mu^*(\x)$ is continuous in $\x$, and its maximum $\mu^*$ for varying $\x$ is attained for a certain $\x^*$ (not necessarily unique). Actually, it is clear that it is attained for an $\x^*$ satisfying (\ref{drymassmetsf},\ref{metirr}), i.e.,  $\mm_x^T \x \le 1$ and $\kap^{met}_{\overline{\Irr}}(\x)\ge 0$, that define a compact space for $\x$, and in fact it satisfies $\mm_x^T \x^* < 1$: we have seen that, in the kinetic model, $\mu>0$ implies $\mm_x^T \x < 1$, thus, if $\mm_x^T \x^*$ was equal to $1$, $\mu^*$ would be null, which is impossible for the maximum growth rate. We have then $\overline{C}^\star(\x^*,\mu^*)\neq\emptyset$ and $\overline{C}^\star(\x,\mu)=\emptyset$ for all $\x$ and $\mu>\mu^*$. 

The polyhedron $\overline{C}(\x^*,\mu^*)$ has thus its intersection with the closed half\hyp{}space $H^+_{rc}$ which is a non\hyp{}empty polytope (bounded). It thus has at least one vertex $\alp^*$, i.e., an \egs, belonging to this half\hyp{}space, i.e., fulfilling the ribosome capacity constraint. The maximum $\mu^*$ is thus attained at an \egs $\alp^*$, more precisely at every \egs $\alp^*$ of $\overline{C}(\x^*,\mu^*)$ fulfilling the ribosome capacity constraint. The result extends straightforwardly in the presence of additional inhomogeneous linear constraints $\overline{\ILC}$ by replacing in the proof $\overline{C}^\star(\x,\mu)$ by $\overline{P}^\star(\x,\mu)$.

We are interested now in the following problem: does any optimal \egs $\alp^*$, i.e., any \egs at which the optimal growth rate $\mu^*$ is attained, satisfy the ribosome capacity constraint with equality, i.e., $\sum_{i\in\mathsf{Mac}}\alpha^*_i=\overline{\alpha}$ (we say then that this constraint is active)? So, let $\alp^*\in\overline{C}(\x^*,\mu^*)$ be an \egs satisfying the ribosome capacity constraint. From the definition~\eqref{gsp}, $\alp^*$ being an element of $\overline{C}(\x^*,\mu^*)$ means that $\alp^*$ is  a feasible solution (i.e., satisfying all constraints) of the following linear program $LP^*$ (in equational or standard form):
\begin{equation}\label{lp} 
(LP^*)\quad\quad\quad\B(\x^*,\mu^*)\alp=\vb(\mu^*), \quad \alp\ge\0
\end{equation}
where $\B(\x,\mu)\in\R^{\mathsf{Met}+1} \times\R^\mathsf{Mac}$ is obtained by adding to $\A(\x,\mu)$ a last row equal to $\kappa^{syn}_r(\x)\1_{\mathsf{Met}+1}^T$ and $\vb(\mu)=\mu\1_{\mathsf{Met}+1}$, where $\1_{\mathsf{Met}+1}\in\R^{\mathsf{Met}+1}$ is the unit vector with all components equal to $0$, except the last one equal to 1. We can suppose that $\A(\x^*,\mu^*)$ has full rank, say $rk-1$, possibly after having suppressed $|\mathsf{Met}|-(rk-1)$ of its rows that are linearly dependent on the $rk-1$ remaining ones (which does not change the solution set of $LP^*$ as it is assumed consistent). $\B(\x^*,\mu^*)$ has then full rank $rk$.  Now, from a standard result of Linear Programming, $\alp^*$ being an \egs of $\overline{C}(\x^*,\mu^*)$ is equivalent to $\alp^*$ being a basic feasible solution of $LP^*$, where a solution $\alp$ of $\B(\x^*,\mu^*)\alp=\vb(\mu^*)$ is called basic if it exists a subset $B\subseteq\mathsf{Mac}$ with $|B|=rk$ such that the columns of $\B(\x^*,\mu^*)$ indexed by $B$ are linearly independent, and $supp(\alp)\subseteq B$. $\B(\x^*,\mu^*)_B$ is then an invertible square matrix, where $\B(\x^*,\mu^*)_B$ denotes the submatrix of $\B(\x^*,\mu^*)$ consisting of its columns indexed by $B$. $B$ is called a basis (a feasible basis if $\alp$ is feasible, i.e., verifies also $\alp\ge\0$), and it determines $\alp$, as $\alp_B=\B(\x^*,\mu^*)_B^{-1}\vb(\mu^*)$ and $\alp_{\mathsf{Mac}\backslash B}=\0$ (where $\alp_S\in\R^S$ is made up of the components of $\alp$ whose indices are in $S$). There are two possibilities for a basic solution $\alp$: either $|supp(\alp)|=rk$ and $\alp$, which is called nondegenerate, is thus determined by a unique basis $B=supp(\alp)$, or $|supp(\alp)|<rk$ and $\alp$, which is called degenerate, is thus determined by several bases $B$ when $rk<|\mathsf{Mac}|$. $\alp$ being nondegenerate means that exactly $|\mathsf{Mac}|$ of the total constraints of $LP^*$ are active (i.e., satisfied with equality) with $\alp$: the $rk$ equality constraints and $|\mathsf{Mac}|-rk$ of the nonnegativity constraints; $\alp$ being degenerate means that more than $|\mathsf{Mac}|$ of the total constraints of $LP^*$ are active with $\alp$: the $rk$ equality constraints and more than $|\mathsf{Mac}|-rk$ of the nonnegativity constraints.

Let $B$ be a feasible basis for $\alp^*$ (note that necessarily, $\mathsf{rib}\in B$) and $F : \R_+^*\times\R^B\rightarrow\R^{rk}$ the function defined by: $F(\mu,\alp_B)\df\B(\x^*,\mu)_B\alp_B-\vb(\mu)$. From its expression~\eqref{matrixAxmu}, $\A(\x^*,\mu)$ (and thus $\B(\x^*,\mu)_B$) is continuously differentiable in $\mu$, thus $F$ is continuously differentiable, $F(\mu^*,\alp^*_B)=\0$, and the derivative $D_{\alp_B}F(\mu^*,\alp^*_B)\df(\frac{\partial{F_i}}{\partial{\alp_j}}(\mu^*,\alp^*_B))_{i,j}=\B(\x^*,\mu^*)_B$ is invertible. From the Implicit Function Theorem, it follows that there exist neighborhoods $V$ of $\mu^*$ in $\R_+^*$ and $W$ of $\alp^*_B$ in $\R^B$, and a continuously differentiable function $\widetilde{\alp}_B : V\rightarrow W$ such that: $\forall\mu\in V,\forall\alp_B\in W, F(\mu,\alp_B)=\0\Leftrightarrow\alp_B=\widetilde{\alp}_B(\mu)$. By extending $\widetilde{\alp}_B$ to $W\times\0\subseteq\R^\mathsf{Mac}$ into $\widetilde{\alp}$ by $\widetilde{\alp}_{\mathsf{Mac}\backslash B}=\0$, we have $\widetilde{\alp}(\mu^*)=\alp^*$ and this means that $\alp^*$ can be continuously extended, as a function $\widetilde{\alp}(\mu)$ in a neighborhood of $\mu^*$, to a basic solution (determined by the same basis $B$) of the linear system $\B(\x^*,\mu)\alp=\vb(\mu)$, with support included in $B$ (note that the proof does not use the optimality of $\mu^*$, so the result is valid for any growth rate). 

Assume now that $\alp^*$ is nondegenerate. $B$ is thus unique, given by: $B=supp(\alp^*)$, i.e., $\alp^*_i>0$ for all $i\in B$. By continuity, we have, in a sufficiently small neighborhood $V'$ of $\mu^*$ (with $V'\subseteq V$), $\widetilde{\alp}(\mu)_i>0$ for all $i\in B$, i.e., $supp(\widetilde{\alp}(\mu))=B$, and thus $\widetilde{\alp}(\mu)$ is in the nonnegative orthant. It follows that $\widetilde{\alp}(\mu)\in\overline{C}(\x^*,\mu)$, and $\widetilde{\alp}(\mu)$ is an \egs (because it is a basic feasible solution). If the ribosome capacity constraint were not active in $\alp^*$, we would have $\sum_{i\in\mathsf{Mac}}\alpha^*_i<\overline{\alpha}$ and thus, by continuity, $\sum_{i\in\mathsf{Mac}}\widetilde{\alp}(\mu)_i<\overline{\alpha}$, i.e., $\widetilde{\alp}(\mu)\in\overline{C}^\star(\x^*,\mu)$, on a sufficiently small neighborhood $V''$ of $\mu^*$ (with $V''\subseteq V'$), in particular for some $\mu>\mu^*$. But, using now the optimality of $\mu^*$, this is impossible as $\overline{C}^\star(\x^*,\mu)=\emptyset$ for $\mu>\mu^*$. This proves that the ribosome capacity constraint is active in every optimal $\egs$ which is nondegenerate. In conclusion, for a nondegenerate optimal \egs, there would exist \egss (with the same support) achieving a larger growth rate, but they would violate the ribosome capacity constraint.

Consider now the case where $\alp^*$ is degenerate. Whatever the choice of the feasible basis $B$ (which is then not unique if $rk<|\mathsf{Mac}|$), this means that there exists $i\in B$ such that $\alp^*_i=0$. Then, we cannot conclude anymore that the basic solution $\widetilde{\alp}(\mu)$ is feasible in a certain neighborhood of $\mu^*$, i.e., satisfies $\widetilde{\alp}(\mu)\geq\0$ and thus belongs to $\overline{C}(\x^*,\mu)$. It may happen that $\widetilde{\alp}(\mu)_i<0$ for all $\mu\in V'$ (sufficiently small neighborhood of $\mu^*$ included in $V$) such that $\mu>\mu^*$, with the consequence that $\overline{C}(\x^*,\mu)=\emptyset$ for those $\mu$'s, and that, nevertheless, the ribosome capacity constraint is not active in 
$\alp^*$, i.e., $\sum_{i\in\mathsf{Mac}}\alpha^*_i<\overline{\alpha}$. Actually, this happens when $\frac{d\widetilde{\alp}}{d\mu}(\mu^*)_i<0$, where $\frac{d\widetilde{\alp}}{d\mu}(\mu^*)=-D_{\alp_B}F(\mu^*,\alp^*_B)^{-1}D_\mu F(\mu^*,\alp^*_B)=-\B(\x^*,\mu^*)_B^{-1}(\frac{d}{d\mu}\B(\x^*,\mu)_B(\mu^*)\alp^*_B-\1_{rk})$, and the vector $\frac{d}{d\mu}\B(\x^*,\mu)_B(\mu^*)\alp^*_B$ is obtained by adding a last entry $0$ to the vector $\frac{d}{d\mu}\A(\x^*,\mu)_B(\mu^*)\alp^*_B=-\mu^{*-2}\St^{met}diag(\kap^{met}(\x^*)\circ\kap^{syn}_E(\x^*))_{B\backslash\{\mathsf{rib}\}}\alp^*_{B\backslash\{\mathsf{rib}\}}$ (where linearly dependent rows have possibly been suppressed from $\St^{met}$ accordingly to what done to $\A$ to make it full rank). 

In conclusion, for a degenerate optimal \egs, it may happen that the ribosome capacity constraint is not active for it, and nevertheless, it cannot be continuously extended to achieve a larger growth rate without violating the nonnegativity constraint. In particular, if the optimal \egss $\alp^*$ in $\overline{C}(\x^*,\mu^*)$ are all degenerate, then it may happen that the ribosome capacity constraint is never active at one \egs.  This is the result provided in~\cite{deGroot2020} with basically the same (uselessly complex) demonstration, but containing some flaws (such as the fact that $\overline{C}(\x,\mu)$ would be bounded) noted in~\cite{Muller2021}, whereas~\cite{Muller2021} claims that the ribosome capacity constraint is always active in an optimal \egs with a flawed proof.

Let us illustrate the degenerate case in which the ribosome capacity constraint is not active using two toy examples. In order to stay as close as possible to real\hyp{}world cases, we will take care to respect the constraints on the form of matrix $\A(\x,\mu)$, particularly concerning the occurrence of $\mu$ among its elements. From~\eqref{matrixAxmu}, it follows that $\mu$ never appears in the last column (indexed by the ribosome) of $\A(\x,\mu)$, and may appear in the rest of the matrix only as $\mu^{-1}$.

Consider first the following example in dimension $3$ for $\alp$ ($|\mathsf{Met}|=|\mathsf{Enz}|=2,|\mathsf{Mac}|=3$):
\begin{equation}\label{ex1}
 \A(\x,\mu)=  
 \begin{pmatrix}
  k_1(\x) & 0 & -k(\x)k_1(\x)\kappa_r^{syn}(\x) \\
  \mu^{-1}k_2(\x) & -k_2(\x) & -k_2(\x)\kappa_r^{syn}(\x) 
 \end{pmatrix}
\end{equation}
where $k(\x),k_1(\x),k_2(\x)$ are positive functions. $\A(\x,\mu)$ has full rank $2$ ($rk=3$). We assume that $k(\x)$ is bounded from above and reaches its maximum at a value $\x^*: k(\x^*)\ge k(\x)$ for all $\x$, and that $k(\x^*)(k(\x^*)+\kappa_r^{syn}(\x^*)^{-1})<\overline{\alpha}$. We obtain:
\begin{equation}\label{gspex1}
 \overline{C}(\x,\mu)=\{\alp\in\R_+^{\{1,2,r\}}\mid \alp_1=\mu k(\x),\alp_2=k(\x)-\mu,\alp_r=\mu\kappa_r^{syn}(\x)^{-1}\}.  
\end{equation}
When nonempty, i.e., for $\mu\le k(\x)$, $\overline{C}(\x,\mu)$, of dimension $0$, is thus reduced to one \egs (a vertex), given by the vector $\alp(\x,\mu)=(\mu k(\x)\quad k(\x)-\mu\quad  \mu\kappa_r^{syn}(\x)^{-1})^T$, with feasible basis $B=\{1,2,r\}$. This \egs is nondegenerate for $\mu<k(\x)$ and degenerate for $\mu=k(\x)$. For each given $\x$, the maximum for $\mu$ is thus attained for the degenerate \egs $\alp(\x,k(\x))=(k(\x)^2\quad 0\quad  k(\x)\kappa_r^{syn}(\x)^{-1})^T$, and equal to $k(\x)$. The maximum $\mu^*=k(\x^*)$ is thus attained for $\x^*$ and for the degenerate \egs $\alp^*=\alp(\x^*,k(\x^*))=(k(\x^*)^2\quad 0\quad  k(\x^*)\kappa_r^{syn}(\x^*)^{-1})^T$. We have $\alpha^*_1+\alpha^*_2+\alpha^*_r= k(\x)^*(k(\x^*)+\kappa_r^{syn}(\x^*)^{-1})<\overline{\alpha}$ with the assumption made. This shows that the ribosome capacity constraint is satisfied by $\alp^*$, and thus $\mu^*$ is optimal such that $\overline{C}^\star(\x,\mu)\neq\emptyset$, and $\overline{C}^\star(\x^*,\mu^*)=\{\alp^*\}$, but this constraint is not active in $\alp^*$. Actually, $\frac{d\alp(\x^*,\mu)}{d\mu}(\mu^*)_2=\frac{d(k(\x^*)-\mu)}{d\mu}(\mu^*)=-1<0$, and $\alp^*$ cannot be continuously extended to achieve a growth rate larger than $\mu^*$ without violating the constraint $\alpha_2\ge 0$.

Consider now the following second example in dimension $4$ for $\alp$ ($|\mathsf{Met}|=2,|\mathsf{Enz}|=3,|\mathsf{Mac}|=4$):
\begin{equation}\label{ex2}
 \A(\x,\mu)=  
 \begin{pmatrix}
  -k_1(\x) & -k_1(\x) & \mu^{-1}k(\x)k_1(\x) & -k_1(\x)\kappa_r^{syn}(\x) \\
  0 & 0 &  k_2(\x) & -k_2(\x)\kappa_r^{syn}(\x) 
 \end{pmatrix}
\end{equation}
where $k(\x),k_1(\x),k_2(\x)$ are positive functions. $\A(\x,\mu)$ has full rank $2$ ($rk=3$). We assume that $k(\x)$ is bounded from above and reaches its maximum at a value $\x^*: k(\x^*)\ge k(\x)$ for all $\x$, and that $k(\x^*)(1+\kappa_r^{syn}(\x^*)^{-1})<\overline{\alpha}$. We obtain:
\begin{equation}\label{gspex2}
 \overline{C}(\x,\mu)=\{\alp\in\R_+^{\{1,2,3,r\}}\mid \alp_1+\alp_2=k(\x)-\mu, \alp_3=\mu,\alp_r=\mu\kappa_r^{syn}(\x)^{-1}\}.  
\end{equation}
$\overline{C}(\x,\mu)$ is nonempty for $\mu\le k(\x)$. For $\mu< k(\x)$, $\overline{C}(\x,\mu)$, of dimension $1$, is a segment with endpoints the \egs (vertices) given by the vectors $\alp^1(\x,\mu)=(k(\x)-\mu\quad 0\quad \mu\quad \mu\kappa_r^{syn}(\x)^{-1})^T$ and $\alp^2(\x,\mu)=(0\quad k(\x)-\mu\quad \mu\quad \mu\kappa_r^{syn}(\x)^{-1})^T$, with feasible bases $B_1=\{1,3,r\}$ and $B_2=\{2,3,r\}$, respectively. These two \egs are nondegenerate but, for $\mu= k(\x)$, they merge in a unique degenerate \egs $\alp(\x)=(0\quad 0\quad k(\x)\quad k(\x)\kappa_r^{syn}(\x)^{-1})^T$ (with the two feasible bases $B_1$ and $B_2$) and $\overline{C}(\x,k(\x))=\{\alp(\x)\}$ has dimension $0$. For each given $\x$, the maximum for $\mu$ is thus attained for this degenerate \egs $\alp(\x)$, and equal to $k(\x)$. The maximum $\mu^*=k(\x^*)$ is thus attained for $\x^*$ and for the degenerate \egs $\alp^*=\alp(\x^*)=(0\quad 0\quad k(\x^*)\quad  k(\x^*)\kappa_r^{syn}(\x^*)^{-1})^T$. We have $\alpha^*_1+\alpha^*_2+\alpha^*_3+\alpha^*_r= k(\x)^*(1+\kappa_r^{syn}(\x^*)^{-1})<\overline{\alpha}$ with the assumption made. This shows that the ribosome capacity constraint is satisfied by $\alp^*$, and thus $\mu^*$ is optimal such that $\overline{C}^\star(\x,\mu)\neq\emptyset$, and $\overline{C}^\star(\x^*,\mu^*)=\{\alp^*\}$, but this constraint is not active in $\alp^*$. Actually, $\frac{d\alp^1(\x^*,\mu)}{d\mu}(\mu^*)_1=\frac{d\alp^2(\x^*,\mu)}{d\mu}(\mu^*)_2=\frac{d(k(\x^*)-\mu)}{d\mu}(\mu^*)=-1<0$, and $\alp^*$ cannot be continuously extended to achieve a growth rate larger than $\mu^*$ without violating one of the constraints $\alpha_1\ge 0,\alpha_2\ge 0$.

These examples provide mathematical confirmation that the ribosome capacity constraint is not necessarily active in an optimal \egs, when this one is degenerate. Nevertheless, for real\hyp{}word cases, i.e., given stoichiometric matrices and kinetic laws, it may happen that such a degenerate situation does not occur. 

\subsubsection{Relationship between autocatalysis and kinetics}\label{4.2.5}
Cellular growth is autocatalytic in the sense that the cell fabricates itself.  We refer here to the notion of ``network autocatalysis'' and borrow the following definitions from~\cite{Muller2021,Muller2022}, to which we refer for more detailed discussion. In particular, these definitions apply to coarse\hyp{}grained models, the only ones we consider in this paper, where catalysis occurs on the level of individual reactions and cannot thus be identified from the stoichiometry matrix. They can be stated for a general metabolic model of cellular growth at steady state, given by (\ref{steady},\ref{Irr},\ref{drymass}). 

Given such a model, a growth mode $\V\in C_g$ is said autocatalytic (AC)~\cite{Muller2021,Muller2022} if it is both basically catalytic (BC) and catalytically closed (CC). $\V$ is BC if it owns at least one active catalytic reaction: $\exists r\in supp(\V)\cap\mathsf{Cat}$, where $\mathsf{Cat}\subseteq\mathsf{R}$ is the subset of catalytic reactions. $\V$ is CC if: $\forall r\in supp(\V)\cap\mathsf{Cat}$, $(\St\V)_{c(r)}>0$, where $c(r)\in\mathsf{Mol}$ is the catalyst of reaction $r$, which is equivalent (from \eqref{steady}), to saying that the growth rate is positive: $\mu>0$, and the catalysts of all the active catalytic reactions involved in $\V$ have all positive concentrations, thus are produced. A subset of reactions $\mathcal{R}\subseteq\mathsf{R}$ (necessarily nonempty) is said autocatalytic (AC) if it is the support of an autocatalytic growth mode: $\exists \V\in C_g, \V \text{AC}, supp(\V)=\mathcal{R}$. A subset of reactions is said to be minimally autocatalytic (MAC) if it is AC and inclusion\hyp{}minimal among AC sets of reactions. Another related concept is kinetic consistency~\cite{Muller2022}: a growth mode $\V\in C_g$ is kinetically consistent (KC) (note that, in~\cite{Muller2021}, it is called strict and included in the definition of AC) if: $\forall r\in supp(\V), \forall s\in \mathsf{Mol}, \St_{sr}\neq 0 \Rightarrow (\St\V)_s>0$, which means that all species involved in active reactions of $\V$ have positive concentrations. CC and KC are analogous concepts: the first concerns catalysts of (catalytic) reactions, and the second concerns all species involved in reactions. Note that both CC and KC are given by stoichiometry alone, independently of kinetics, but we will see that CC has a deep relationship with kinetics. We will not consider kinetic consistency, as it is not generally satisfied even in kinetic models: a species may be produced by one reaction and consumed by another as it is produced, so that its steady\hyp{}state concentration may be zero.

In order to investigate the relationship between autocatalysis and kinetics, let us apply the concepts above to the more specific simple model of self\hyp{}fabrication, given by (\ref{steadymetsf},\ref{steadysynsf},\ref{Irrsf},\ref{drymasssf}), i.e., to growth modes $(\vct,\w)\in\overline{C}_g$. Note that the property BC is automatically verified by any growth mode as, in this coarse\hyp{}grained model, all reactions are catalytic (metabolic reactions being catalyzed by an enzyme, and synthesis reactions by the ribosome). The property CC is rephrased as follows in this model: $(\vct,\w)$ is CC if $\forall i\in\mathsf{Enz}, \vct_i\neq 0\Rightarrow\w_i>0$ and $\w_i\neq 0\Rightarrow w_r>0$ or, equivalently (from \eqref{steadysynsf}), $\mu>0$ and $\vct_i\neq 0\Rightarrow\vc_i>0$ and $\w_i\neq 0\Rightarrow c_r>0$. We see that, if we add the kinetic constraints~(\ref{kinetics-met},\ref{kinetics-syn}) to the model, this property CC is automatically satisfied. This means that, for any given $\mu>0, \x$, any growth mode $(\vct,\w)\in \hat{C}_g^{\circ\mu}(\x)$ is AC. The supports of these growth modes, given by $\overline{supp(\w)}_{\kap^{met}(\x)}$ where the $supp(\w)$'s are identical to the supports of the \gss in $\overline{C}(\x,\mu)$, are thus AC sets of reactions. We now show that, by varying the kinetic rate laws, we obtain all the AC sets of reactions in this way and thus all the MAC sets of reactions, keeping only the sets that are minimal for inclusion.

To establish this relationship between autocatalysis (defined solely by stoichiometry) and kinetics, note that the definition of CC property, if it does not imply the kinetic constraints~(\ref{kinetics-met},\ref{kinetics-syn}), and in particular does not imply the proportionality of the reaction rate to the concentration of its catalyst (enzyme for metabolic reaction, and ribosome for synthesis reaction), is consistent with these constraints (the definition is actually the minimum one ensuring the possibility of existence of such a proportionality, i.e., $\vc_i=0\Rightarrow\vct_i=0$ and $c_r=0\Rightarrow\w_i=0$), which is enough to prove the desired relationship. Let $\mathcal{R}$ be an arbitrary AC set of reactions and let $(\vct^0,\w^0)\in\overline{C}_g$ an AC growth mode with support equal to $\mathcal{R}$, and let $\mu^0=\mu(\vct^0,\w^0)>0$, $\x^0=\x(\vct^0,\w^0)$ and $\vc^0=\vc(\vct^0,\w^0)=(\mu^0)^{-1}\w^0$. Define the rate laws $\kappa_i^{met}(\x)$, for $i\in\mathsf{Enz}$, as the constant functions $\kappa^{met}_i(\x)=(\vc^0_i)^{-1}\vct^0_i$ for $i\in supp(\vct^0)$ (well defined because, from the AC property, $\vc^0_i>0$), and $\kappa^{met}_i(\x)=0$ for $i\notin supp(\vct^0)$. We can define the rate laws $\kappa_i^{syn}(\x)$, for $i\in\mathsf{Mac}$, as positive constant functions, e.g., $\kappa^{syn}_i(\x)=1$. We add to the model the kinetic constraints~(\ref{kinetics-met},\ref{kinetics-syn}) associated to these rate laws: $\vct_i=\kappa^{met}_i(\x)\vc_i$ and $\w_i=\kappa^{syn}_i(\x)\alpha_i c_r$. By construction, the given AC growth mode $(\vct^0,\w^0)$ satisfies these kinetic constraints: $\vct^0_i=\kappa^{met}_i(\x)\vc^0_i$ and $\w^0_i=\kappa^{syn}_i(\x)\alpha_i c^0_r$ (by taking $\alpha_i=\kappa^{syn}_i(\x)^{-1}(c^0_r)^{-1}\w^0_i$ for $i\in supp(\w^0_i)$, well defined as $c^0_r>0$ from the AC property, and $\alpha_i=0$ for $i\notin supp(\w^0_i)$). Note that, if we want in addition that the ribosome capacity constraint~\eqref{alpha} be satisfied for $(\vct^0,\w^0)$, it is enough to choose $\kappa^{syn}_i(\x)=(c^0_r)^{-1}\overline{\alpha}^{-1}|\w^0|$ instead of $1$. This proves that $(\vct^0,\w^0)\in\hat{C}_g^{\circ{\mu^0}}(\x^0)$, the solution space of the kinetic model obtained, provided with these rate laws. By the one\hyp{}to\hyp{}one mapping from this solution space onto $\overline{C}(\x^0,\mu^0)$ preserving supports of $\w$ from one side and $\alp$ from the other side, one concludes that $\mathcal{R}=\overline{supp(\w^0)}_{\kap^{met}(\x^0)}$ where $supp(\w^0)$ is the support of a \gs. The collection of the AC sets of reactions is thus identical to the collection of the supports of the \gss (for the synthesis reactions), extended by the metabolite reactions catalyzed by an enzyme produced by one of these active synthesis reactions and provided with a non\hyp{}null rate law $\kappa^{met}(\x)$ for $\x$, for all possible kinetic rate laws (note that it is not necessary to vary $\mu$ as $\overline{C}_g^\mu(\x)=\mu\overline{C}_g^1(\x$), so the supports of the growth modes are independent of $\mu>0$). The MAC sets of reactions are obtained by restricting the construction of this collection to the case where $supp(\w)$ is the support of an \egs, i.e., a vertex, of the polyhedra $\overline{C}(\x,\mu)$, and varying the kinetic rate laws while choosing $\kappa^{met}_i(\x)=0$ each time it is consistent with the other constraints (in order to obtain minimal $supp(\vct)$) (a result that was informally conjectured by~\cite{Muller2021}). A relationship has thus been established between network autocatalysis, a concept that depends only on stoichiometry, and enzyme and ribosome kinetics, which depend on metabolite concentrations.

\subsubsection{Examples}\label{examples}\label{4.2.6}
We borrow the following three toy examples from~\cite{Muller2021}, which we develop in much greater detail. Although their simplicity does not begin to reflect the complexity of real metabolic networks, they are sufficient to illustrate the concepts and results of this subsection, particularly the geometrical structure of the various solution spaces.
\paragraph{Example 1}
This is the minimal network possible built on our model of self\hyp{}fabrication. It is made of a metabolic reaction $\xrightarrow{\text{E}}$, catalyzed by enzyme E and producing a metabolite P (precursor) from an external metabolite, and two synthesis reactions $\rightarrow\!\!\text{E}$ and $\rightarrow\!\!\text{R}$, catalyzed by the ribosome R, and synthesizing respectively enzyme E and ribosome R from P. We have: $\mathsf{R^{met}}=\{\xrightarrow{\text{E}}\}$, $\mathsf{R^{syn}}=\{\rightarrow\!\!\text{E},\rightarrow\!\!\text{R}\}$, $\mathsf{Met}=\{\text{P}\}$, $\mathsf{Enz}=\{\text{E}\}$, $\mathsf{Mac}=\{\text{E},\text{R}\}$. The concentrations of P, E, and R are noted: $x=[\text{P}], c=[\text{E}], c_r=[\text{R}]$. The molar masses $\rho_\text{P}, \rho_\text{E}, \rho_\text{R}$ are equal by mass conservation, note $\rho$ their common value. The stoichiometry is given by: $\St^{met}=\begin{pmatrix}1\end{pmatrix}$, $\St^{syn}=\begin{pmatrix}1&1\end{pmatrix}$ and thus $\St=\begin{psmallmatrix*}[r]1&-1&-1\\0&1&0\\0&0&1\end{psmallmatrix*}$. Let $v,w,w_r$ be the fluxes in $\xrightarrow{\text{E}},\rightarrow\!\!\text{E},\rightarrow\!\!\text{R}$, respectively.

The steady state equations are given by: $v-w-w_r=\mu x, w=\mu c, w_r=\mu c_r$, and $\rho(x+c+c_r)=1$ (thus $x\le\rho^{-1}$). We have thus $v\ge 0$, which shows that $\xrightarrow{\text{E}}$ is necessarily irreversible: $\overline{\Irr}=\{\xrightarrow{\text{E}}\}$. The growth rate associated to each solution is given by: $\mu(v,w,w_r)=\rho v$ and, for $\mu\neq 0$, i.e., $v\neq 0$, the associated concentrations of P, E, and R are given by: $x(v,w,w_r)=\rho^{-1}-(\rho v)^{-1}(w+w_r), c(v,w,w_r)=(\rho v)^{-1}w, c_r(v,w,w_r)=(\rho v)^{-1}w_r$. The growth cone has dimension $3$ and is given by: $\overline{C}_g=\{(v,w,w_r)\in\R_+^3\mid v\ge w+w_r\}$. The flux cone corresponding to zero growth rate is reduced to its face of dimension 0, i.e., its vertex: $\overline{C}_f=\{\0\}$. The \egms are the three edges of $\overline{C}_g$, with normalized representatives given by: $ue^1,ue^2,ue^3$ (the factor $u=1$ mol/g/s being introduced to get correct units) with $e^1=\begin{psmallmatrix}1\\0\\0\end{psmallmatrix},  e^2=\begin{psmallmatrix}1\\1\\0\end{psmallmatrix}, e^3=\begin{psmallmatrix}1\\0\\1\end{psmallmatrix}$. We have $\mu(ue^1)=\mu(ue^2)=\mu(ue^3)=u\rho$, and $\rho x(ue^1)=1,\rho c(ue^1)=0,\rho c_r(ue^1)=0$, $\rho x(ue^2)=0,\rho c(ue^2)=1,\rho c_r(ue^2)=0$, $\rho x(ue^3)=0,\rho c(ue^3)=0,\rho c_r(ue^3)=1$. Concerning autocatalysis, the three \egms are BC, but none is CC, as, for each one, at least one catalyst of an active reaction has zero associated concentration. An arbitrary growth mode, expressed as a conical combination of the \egms, $\sum_{i=1}^3 \lambda_i ue^i, \lambda_i\ge 0$, is CC (and thus AC) if and only if $\lambda_2,\lambda_3>0$. Its support is then equal to $\{\xrightarrow{\text{E}},\rightarrow\!\!\text{E},\rightarrow\!\!\text{R}\}$, which is thus the unique MAC set of reactions.

For $\mu>0$ fixed, the growth modes with growth rate $\mu$ are given by the 2\hyp{}dimension polytope $\overline{C}^\mu_g=\{(\rho^{-1}\mu,w,w_r)\in\R_+^3\mid w+w_r\le\rho^{-1}\mu\}$, which is a triangle, whose vertices are the (scaled for growth rate $\mu$) \egms $\rho^{-1}\mu e^1,  \rho^{-1}\mu e^2, \rho^{-1}\mu e^3$. The concentrations associated with each solution are given by: $x(w,w_r)=\rho^{-1}-\mu^{-1}(w+w_r)$, $c(w,w_r)=\mu^{-1}w$, $c_r(w,w_r)=\mu^{-1}w_r$. If we fix also the concentration $x$ of metabolite P, the solution space is, for $x<\rho^{-1}$, the 1\hyp{}dimension polytope (segment) $\overline{C}^\mu_g(x)=\{(\rho^{-1}\mu,w,w_r)\in\R_+^3\mid w+w_r=\rho^{-1}(1-\rho x)\mu\}=\{\lambda_2\epsilon^2+\lambda^3\epsilon^3\mid\lambda_i\ge 0,\lambda_2+\lambda_3=1\}$ with vertices (endpoints of the segment) $\epsilon^2=\rho^{-1}\mu\begin{psmallmatrix}1\\1-\rho x\\0\end{psmallmatrix}$ and  $\epsilon^3=\rho^{-1}\mu\begin{psmallmatrix}1\\0\\1-\rho x\end{psmallmatrix}$, degenerated, for $x=\rho^{-1}$, into the 0\hyp{}dimension polytope given by the vector $\rho^{-1}\mu e^1$.

Add now to this model the kinetic constraints corresponding to the metabolite rate law $\kappa^{met}(x)$ given by a nonnegative (as $\xrightarrow{\text{E}}$ is irreversible) bounded function $\kappa(x)$, and the synthesis rate laws $\kappa^{syn}_\text{E}(x)$, $\kappa^{syn}_\text{R}(x)$, assumed to be equal, and given by a positive bounded function $\overline{\kappa}(x)$: $v=\kappa(x)c, w=\overline{\kappa}(x)\alpha c_r, w_r=\overline{\kappa}(x)\alpha_r c_r$, where $\alpha$ and $\alpha_r$ are the fractions of the ribosome pool devoted to the catalysis of $\rightarrow\!\!\text{E}$ and $\rightarrow\!\!\text{R}$, respectively. For given $\mu>0$ and $x$, the 0\hyp{}dimension polytope $\hat{C}_g^\mu(x)$ is given by $\{(\rho^{-1}\mu,w,w_r)\in\R_+^3\mid w+w_r=\rho^{-1}(1-\rho x)\mu, \rho^{-1}\mu=\kappa(x)\mu^{-1}w\}$. It is nonempty if and only if $\kappa(x)>0, x<\rho^{-1}$ and $\mu\le\hat{\mu}(x)$, where we note $\hat{\mu}(x)=\kappa(x)(1-\rho x)$ the upper bound for $\mu$, and equal then to a unique vector: $\hat{e}(x,\mu)=\rho^{-1}\mu\begin{psmallmatrix}1\\\kappa(x)^{-1}\mu\\\kappa(x)^{-1}(\hat{\mu}(x)-\mu)\end{psmallmatrix}$. The solution space $\hat{C}_g^{\circ\mu}(x)$ has to satisfy the supplementary constraint $w_r>0$, which requires $\mu<\hat{\mu}(x)$, and is then identical to $\hat{C}_g^\mu(x)=\{\hat{e}(x,\mu)\}$. The solution vector $\hat{e}(x,\mu)$ can be expressed as the following conformal sum of the scaled \egms: $\hat{e}(x,\mu)=\rho x\rho^{-1}\mu e^1+\kappa(x)^{-1}\mu\rho^{-1}\mu e^2+\kappa(x)^{-1}(\hat{\mu}(x)-\mu)\rho^{-1}\mu e^3$. Its associated enzyme and ribosome concentrations are given by: $c=\rho^{-1}\kappa(x)^{-1}\mu$ and $c_r=\rho^{-1}\kappa(x)^{-1}(\hat{\mu}(x)-\mu)$, both positive, and $\hat{e}(x,\mu)$ is AC and has for support the unique MAC set of reactions (all three reactions). Note that the upper bound value for $\mu$ is maximal for a (not necessarily unique) certain $\hat{x}, 0\le\hat{x}<\rho^{-1}$: $\hat{\mu}(\hat{x})\ge\hat{\mu}(x)$ for all $x$ (this maximum is reached for $\hat{x}<\rho^{-1}$ because $\hat{\mu}(x)\rightarrow 0$ when $x\rightarrow\rho^{-1}$), but the maximal upper bound $\hat{\mu}=\hat{\mu}(\hat{x})$ is not reached by any solution vector, as $w_r>0$ imposes $\mu<\hat{\mu}(x)$ and, in particular, $\mu<\hat{\mu}$.

Consider now adding the ribosome capacity constraint~\eqref{rcapw}. It expresses as: $\overline{\kappa}(x)^{-1}w-(\mu^{-1}\overline{\alpha}-\overline{\kappa}(x)^{-1})w_r\le 0$, i.e., $w\le(\overline{\kappa}(x)\mu^{-1}\overline{\alpha}-1)w_r$, which rewrites as: $\mu\le\mu^*(x)$, where $\mu^*(x)$ denotes the maximum growth rate (given $x$) imposed by the ribosome capacity, given by: $\mu^*(x)=\frac{\hat{\mu}(x)\overline{\kappa}(x)\overline{\alpha}}{\hat{\mu}(x)+\overline{\kappa}(x)\overline{\alpha}}<\hat{\mu}(x)$. For $\mu\le\mu^*(x)$, the solution space is thus given by: $\hat{C}_g^{\star\mu}(x)=\hat{C}_g^\mu(x)=\{\hat{e}(x,\mu)\}$. The maximum growth rate is reached for a (not necessarily unique) certain $x^*, 0\le x^*<\rho^{-1}$ (because $\mu^*(x)\rightarrow 0$ when $x\rightarrow\rho^{-1}$). It is then given by $\mu^*=\mu^*(x^*)$, reached by the solution vector $\hat{e}^*=\hat{e}(x^*,\mu^*)$, at which the ribosome capacity constraint is active (i.e., satisfied with equality).

Express now the solutions, for each given $\mu>0$ and $x<\rho^{-1}$, in the space $(\alpha,\alpha_r)$ instead of the space $(v,w,w_r)$. The $1\times 2$ matrix $\A(x,\mu)$~\eqref{matrixAxmu} is given by: $\A(x,\mu)=(\mu^{-1}\begin{pmatrix}\kappa(x)&0\end{pmatrix}-\begin{pmatrix}1&1\end{pmatrix}-(1-\rho x)^{-1}\rho x\begin{pmatrix}1&1\end{pmatrix})\overline{\kappa}(x)\begin{psmallmatrix}1&0\\0&1\end{psmallmatrix}=\overline{\kappa}(x)\begin{pmatrix}\mu^{-1}\kappa(x)-(1-\rho x)^{-1}&-(1-\rho x)^{-1}\end{pmatrix}$. The solution space is nonempty if and only $\mu<\hat{\mu}(x)$, and then given by the 0\hyp{}dimension polyhedron $\overline{C}(x,\mu)=\{(\alpha,\alpha_r)\in\R_+^2\mid(\mu^{-1}\kappa(x)-(1-\rho x)^{-1})\alpha-(1-\rho x)^{-1}\alpha_r=0,\overline{\kappa}(x)\alpha_r=\mu\}=\{\overline{e}(x,\mu)\}$, where the solution vector $\overline{e}(x,\mu)$ is given by: $\overline{e}(x,\mu)=\overline{\kappa}(x)^{-1}\mu\begin{psmallmatrix}(\hat{\mu}(x)-\mu)^{-1}\mu\\1\end{psmallmatrix}$. $\overline{e}(x,\mu)$ is thus the only \gs and is actually an \egs, whose support $\{\text{E},\text{R}\}$ provides the MAC set of reactions $\overline{\{\rightarrow\!\!\text{E},\rightarrow\!\!\text{R}\}}_{\kappa(x)}=\{\xrightarrow{\text{E}},\rightarrow\!\!\text{E},\rightarrow\!\!\text{R}\}$. The one\hyp{}to\hyp{}one mapping from $\hat{C}_g^{\circ\mu}(x)=\{\hat{e}(x,\mu)\}$ onto $\overline{C}(x,\mu)=\{\overline{e}(x,\mu)\}$ is given by: $\alpha(w,w_r)=\overline{\kappa}(x)^{-1}\mu w w_r^{-1}, \alpha_r=\overline{\kappa}(x)^{-1}\mu$, and its inverse mapping by: $w(\alpha,\alpha_r)=\rho^{-1}(1-\rho x)\mu\alpha(\alpha+\alpha_r)^{-1}, w_r(\alpha,\alpha_r)=\rho^{-1}(1-\rho x)\mu\alpha_r(\alpha+\alpha_r)^{-1}$, and $v=\mu^{-1}\kappa(x)w=\rho^{-1}\mu$. The previous decomposition of the solution vector $\hat{e}(x,\mu)$ on the three \egms, can be rewritten, once scaled by $(\overline{\kappa}(x)c_r)^{-1}$ and thus dimensionless, as: $\overline{\kappa}(x)^{-1}c_r^{-1}\hat{e}(x,\mu)=\rho x(1-\rho x)^{-1}(\alpha+\alpha_r)e^1+\alpha e^2+\alpha_r e^3$.

Adding the ribosome capacity constraint, $\alpha+\alpha_r\le\overline{\alpha}$, limits the growth rate to $\mu\le\mu^*(x)$, and for such $\mu$, we get the solution space $\overline{C}^\star(x,\mu)=\overline{C}(x,\mu)=\{\overline{e}(x,\mu)\}$. The maximum growth rate $\mu^*$ is reached by the optimal \egs $\overline{e}^*=\overline{e}(x^*,\mu^*)$, which is nondegenerate. The ribosome capacity constraint is active at  $\overline{e}^*$.

\paragraph{Example 2} The network is made of two metabolic reactions $\xrightarrow{\text{E}_1}$ and $\xrightarrow{\text{E}_2}$, catalyzed by enzymes $\text{E}_1$  and $\text{E}_2$, assumed irreversible, and producing and consuming, respectively, a metabolite P (precursor), and three synthesis reactions $\rightarrow\!\!\text{E}_1$, $\rightarrow\!\!\text{E}_2$, and $\rightarrow\!\!\text{R}$, catalyzed by the ribosome R, and synthesizing respectively enzymes $\text{E}_1$ and $\text{E}_2$, and ribosome R from P. We have: $\mathsf{R^{met}}=\{\xrightarrow{\text{E}_1},\xrightarrow{\text{E}_2}\}=\overline{\Irr}$, $\mathsf{R^{syn}}=\{\rightarrow\!\!\text{E}_1,\rightarrow\!\!\text{E}_2,\rightarrow\!\!\text{R}\}$, $\mathsf{Met}=\{\text{P}\}$, $\mathsf{Enz}=\{\text{E}_1,\text{E}_2\}$, $\mathsf{Mac}=\{\text{E}_1,\text{E}_2,\text{R}\}$. The concentrations of P, $\text{E}_1$, $\text{E}_2$ and R are noted: $x=[\text{P}], c_1=[\text{E}_1], c_2=[\text{E}_2], c_r=[\text{R}]$. The molar masses $\rho_\text{P}, \rho_{\text{E}_1}, \rho_{\text{E}_2}, \rho_\text{R}$ are equal by mass conservation, note $\rho$ their common value. The stoichiometry is given by: $\St^{met}=\begin{pmatrix}1&-1\end{pmatrix}$, $\St^{syn}=\begin{pmatrix}1&1&1\end{pmatrix}$ and thus $\St=\begin{psmallmatrix*}[r]1&-1&-1&-1&-1\\0&0&1&0&0\\0&0&0&1&0\\0&0&0&0&1\end{psmallmatrix*}$. Let $v_1,v_2,w_1,w_2,w_r$ be the nonnegative fluxes in $\xrightarrow{\text{E}_1},$ $\xrightarrow{\text{E}_2},\rightarrow\!\!\text{E}_1,\rightarrow\!\!\text{E}_2,\rightarrow\!\!\text{R}$, respectively.

The steady state equations are given by: $v_1-v_2-w_1-w_2-w_r=\mu x, w_1=\mu c_1, w_2=\mu c_2, w_r=\mu c_r$, and $\rho(x+c_1+c_2+c_r)=1$ (thus $x\le\rho^{-1}$). The growth rate associated to each solution is given by: $\mu(v_1,v_2,w_1,w_2,w_r)=\rho (v_1-v_2)$ and, for $\mu\neq 0$, i.e., $v_1\neq v_2$, the associated concentration of P is given by: $x(v_1,v_2,w_1,w_2,w_r)=\rho^{-1}-(\rho (v_1-v_2))^{-1}(w_1+w_2+w_r)$, and those of  $\text{E}_1$, $\text{E}_2$, and R are given by: $ c_i(v_1,v_2,w_1,w_2,w_r)=(\rho (v_1-v_2))^{-1}w_i, i=1,2,r$. The growth cone has dimension $5$ and is given by: $\overline{C}_g=\{(v_1,v_2,w_1,w_2,w_r)\in\R_+^5\mid v_1\ge v_2+w_1+w_2+w_r\}$. The \egms are the five edges of $\overline{C}_g$, with normalized representatives given by $ue^i,1\le i\le 5$ (with $u=1$ mol/g/s) with $e^1=\begin{psmallmatrix}1\\0\\0\\0\\0\end{psmallmatrix},  e^2=\begin{psmallmatrix}1\\0\\1\\0\\0\end{psmallmatrix}, e^3=\begin{psmallmatrix}1\\0\\0\\1\\0\end{psmallmatrix}, e^4=\begin{psmallmatrix}1\\0\\0\\0\\1\end{psmallmatrix}, e^5=\begin{psmallmatrix}1\\1\\0\\0\\0\end{psmallmatrix}$. We have $\mu(ue^i)=u\rho, 1\le i\le 4, \mu(ue^5)=0$, and $\rho x(ue^1)=1, \rho x(ue^i)=0,2\le i\le 4$, and $\rho c_1(ue^2)=1,\rho c_1(ue^i)=0,1\le i\le 4,i\neq 2$, and $\rho c_2(ue^3)=1,\rho c_2(ue^i)=0,1\le i\le 4,i\neq 3$, and $\rho c_r(ue^4)=1,\rho c_r(ue^i)=0,1\le i\le 4,i\neq 4$. The flux cone corresponding to zero growth rate is reduced to its face of dimension $1$ generated by the \efm $ue^5$: $\overline{C}_f=\{(v_1,v_2,w_1,w_2,w_r)\in\R_+^5\mid v_1=v_2, w_1=w_2=w_r=0\}=\{\lambda ue^5\mid\lambda\ge 0\}$. The solution space for non\hyp{}null growth rate is thus given by the cone $\overline{C}_g$ to which this edge has been removed: $\overline{C}_g\backslash\overline{C}_f=\{(v_1,v_2,w_1,w_2,w_r)\in\R_+^5\mid v_1\ge v_2+w_1+w_2+w_r, v_1>v_2\}=\{\sum_{i=1}^5\lambda_i ue^i\mid\lambda_i\ge 0,\sum_{i=1}^4\lambda_i>0\}$. Concerning autocatalysis, the five \egms are BC, but none is CC: in particular, for $ue^1,ue^2,ue^3,ue^4$, at least one catalyst of an active reaction has zero associated concentration. An arbitrary growth mode, expressed as a conical combination of the \egms, $\sum_{i=1}^5 \lambda_i ue^i, \lambda_i\ge 0$, is AC if and only if $\lambda_2,\lambda_4>0$, and $\lambda_3>0$ if $\lambda_5>0$. The supports of AC growth modes, i.e., the AC sets of reactions, are thus $\{\xrightarrow{\text{E}_1},\rightarrow\!\!\text{E}_1,\rightarrow\!\!\text{R}\}$, $\{\xrightarrow{\text{E}_1},\rightarrow\!\!\text{E}_1, \rightarrow\!\!\text{E}_2,\rightarrow\!\!\text{R}\}$, and $\{\xrightarrow{\text{E}_1}, \xrightarrow{\text{E}_2},\rightarrow\!\!\text{E}_1, \rightarrow\!\!\text{E}_2,\rightarrow\!\!\text{R}\}$. The unique MAC set of reactions is then equal to $\{\xrightarrow{\text{E}_1},\rightarrow\!\!\text{E}_1,\rightarrow\!\!\text{R}\}$. 

For $\mu>0$ fixed, the growth modes with growth rate $\mu$ are given by the 4\hyp{}dimension polyhedron $\overline{C}^\mu_g=\{(v_1,v_2,w_1,w_2,w_r)\in\R_+^5\mid v_1=v_2+\rho^{-1}\mu, w_1+w_2+w_r\le\rho^{-1}\mu\}$, which is the product of the ray of equation $v_1=v_2+\rho^{-1}\mu$ in $\R_+^2$, i.e., with origin $(\rho^{-1}\mu,0)$ and slope $+1$, with the tetrahedron of equation $w_1+w_2+w_r\le\rho^{-1}\mu$ in $\R_+^3$, i.e., with vertices $\begin{psmallmatrix}0\\0\\0\end{psmallmatrix},  \rho^{-1}\mu\begin{psmallmatrix}1\\0\\0\end{psmallmatrix}, \rho^{-1}\mu\begin{psmallmatrix}0\\1\\0\end{psmallmatrix}, \rho^{-1}\mu\begin{psmallmatrix}0\\0\\1\end{psmallmatrix}$. Its \egms are the \efm $ue^5$ and its vertices $\rho^{-1}\mu e^i, 1\le i\le 4$ (\egms of $\overline{C}_g\backslash\overline{C}_f$ scaled for growth rate $\mu$). Thus $\overline{C}^\mu_g=\{\sum_{i=1}^4\lambda_i\rho^{-1}\mu e^i+\lambda_5 ue^5\mid \lambda_i\ge 0, \sum_{i=1}^4\lambda_i=1\}$.
The concentrations associated with each solution are given by: $x(v_1,v_2,w_1,w_2,w_r)=\rho^{-1}-\mu^{-1}(w_1+w_2+w_r)$, and $c_i(v_1,v_2,w_1,w_2,w_r)=\mu^{-1}w_i, i=1,2,r$. If we fix also the concentration $x$ of metabolite P, the solution space is the polyhedron $\overline{C}^\mu_g(x)=\{(v_1,v_2,w_1,w_2,w_r)\in\R_+^5\mid v_1=v_2+\rho^{-1}\mu, w_1+w_2+w_r=\rho^{-1}(1-\rho x)\mu\}$, which, for $x<\rho^{-1}$, is of dimension $3$, product of the previous ray of equation $v_1=v_2+\rho^{-1}\mu$ in $\R_+^2$ with the triangle of equation $w_1+w_2+w_r=\rho^{-1}(1-\rho x)\mu$ in $\R_+^3$ with vertices $\rho^{-1}(1-\rho x)\mu\begin{psmallmatrix}1\\0\\0\end{psmallmatrix}$, $\rho^{-1}(1-\rho x)\mu\begin{psmallmatrix}0\\1\\0\end{psmallmatrix}$, and  $\rho^{-1}(1-\rho x)\mu\begin{psmallmatrix}0\\0\\1\end{psmallmatrix}$. The vertices of $\overline{C}^\mu_g(x)$ are: $\epsilon^2=\rho^{-1}\mu\begin{psmallmatrix}1\\0\\1-\rho x\\0\\0\end{psmallmatrix}, \epsilon^3=\rho^{-1}\mu\begin{psmallmatrix}1\\0\\0\\1-\rho x\\0\end{psmallmatrix}, \epsilon^4=\rho^{-1}\mu\begin{psmallmatrix}1\\0\\0\\0\\1-\rho x\end{psmallmatrix}$, and $\overline{C}^\mu_g(x)=\{\sum_{i=2}^4\lambda_i\epsilon^i+\lambda_5 ue^5\mid \lambda_i\ge 0, \sum_{i=2}^4\lambda_i=1\}$. For $x=\rho^{-1}$, $\overline{C}^\mu_g(x)$ degenerates into the 1\hyp{}dimension polyhedron formed by the ray: $\overline{C}^\mu_g(\rho^{-1})=\{(v_1,v_2,0,0,0)\in\R_+^5\mid v_1=v_2+\rho^{-1}\mu\}=\{\rho^{-1}\mu e^1+\lambda_5 ue^5\mid \lambda_5\ge 0\}$, with origin $\rho^{-1}\mu e^1$ and slope $ue^5$.

Add now to this model the kinetic constraints corresponding to the metabolite rate laws $\kappa^{met}_{\text{E}_1}(x)$ and $\kappa^{met}_{\text{E}_2}(x)$ given by nonnegative (as $\xrightarrow{\text{E}_1}$ and $\xrightarrow{\text{E}_2}$ are irreversible) bounded functions $\kappa_1(x)$ and $\kappa_2(x)$, respectively, and the synthesis rate laws $\kappa^{syn}_{\text{E}_1}(x)$, $\kappa^{syn}_{\text{E}_2}(x)$, $\kappa^{syn}_\text{R}(x)$, assumed to be equal, and given by a positive bounded function $\overline{\kappa}(x)$: $v_1=\kappa_1(x)c_1, v_2=\kappa_2(x)c_2, w_1=\overline{\kappa}(x)\alpha_1 c_r, w_2=\overline{\kappa}(x)\alpha_2 c_r, w_r=\overline{\kappa}(x)\alpha_r c_r$, where $\alpha_1$, $\alpha_2$ and $\alpha_r$ are the fractions of the ribosome pool devoted to the catalysis of $\rightarrow\!\!\text{E}_1$, $\rightarrow\!\!\text{E}_2$ and $\rightarrow\!\!\text{R}$, respectively. For given $\mu>0$ and $x$, the polytope $\hat{C}_g^\mu(x)$ is given by $\{(\mu^{-1}\kappa_1(x)w_1,\mu^{-1}\kappa_2(x)w_2,w_1,w_2,$ $w_r)\in\R_+^5\mid w_1+w_2+w_r=\rho^{-1}(1-\rho x)\mu, \kappa_1(x)w_1-\kappa_2(x)w_2=\rho^{-1}\mu^2\}$. Its projection $\hat{C}_g^\mu(x)^\mathsf{Mac}$ on $(w_1,w_2,w_r)\in\R^3$ is thus the intersection of the triangle of equation $w_1+w_2+w_r=\rho^{-1}(1-\rho x)\mu$ in the nonnegative orthant  (degenerated into $\0$ if $x=\rho^{-1}$) with the hyperplane of equation $\kappa_1(x)w_1-\kappa_2(x)w_2=\rho^{-1}\mu^2$. This intersection is nonempty if and only if it is nonempty in the hyperplane $w_r=0$, i.e., if and only if  $\kappa_1(x)>0,x<\rho^{-1}$ and $\rho^{-1}\kappa_1(x)^{-1}\mu^2\le\rho^{-1}(1-\rho x)\mu$, that is $\mu\le\hat{\mu}(x)$, where we denote $\hat{\mu}(x)=\kappa_1(x)(1-\rho x)$ the upper bound for $\mu$. If $\mu<\hat{\mu}(x)$, $\hat{C}_g^\mu(x)$ is then a 1\hyp{}dimensional polytope given by the segment $[\hat{e}^1(x,\mu),\hat{e}^2(x,\mu)]$ of endpoints $\hat{e}^1(x,\mu)=\rho^{-1}\mu\begin{psmallmatrix}1\\0\\\kappa_1(x)^{-1}\mu\\0\\\kappa_1(x)^{-1}(\hat{\mu}(x)-\mu)\end{psmallmatrix}$ and $\hat{e}^2(x,\mu)=\rho^{-1}\mu\begin{psmallmatrix}(\kappa_1(x)+\kappa_2(x))^{-1}\mu^{-1}(\kappa_2(x)\hat{\mu}(x)+\kappa_1(x)\mu)\\(\kappa_1(x)+\kappa_2(x))^{-1}\kappa_2(x)\mu^{-1}(\hat{\mu}(x)-\mu)\\(\kappa_1(x)+\kappa_2(x))^{-1}(\kappa_1(x)^{-1}\kappa_2(x)\hat{\mu}(x)+\mu)\\(\kappa_1(x)+\kappa_2(x))^{-1}(\hat{\mu}(x)-\mu)\\0\end{psmallmatrix}$, and, if $\mu=\hat{\mu}(x)$, the endpoints merge, and it is degenerated as the 0\hyp{}dimensional polytope reduced to the unique vector $\hat{e}^1(x,\hat{\mu}(x))=\hat{e}^2(x,\hat{\mu}(x))=\rho^{-1}(1-\rho x)\kappa_1(x)\begin{psmallmatrix}1\\0\\1-\rho x\\0\\0\end{psmallmatrix}$. The solution space $\hat{C}_g^{\circ\mu}(x)$ has to satisfy the supplementary constraint $w_r>0$. It is thus nonempty only if $\mu<\hat{\mu}(x)$, and is then identical to $\hat{C}_g^\mu(x)\backslash\{\hat{e}^2(x,\mu)\}$, i.e., the semi\hyp{}open segment $[\hat{e}^1(x,\mu),\hat{e}^2(x,\mu)[=\{(1-\lambda)\hat{e}^1(x,\mu)+\lambda\hat{e}^2(x,\mu)\mid 0\le\lambda<1\}$. The vectors $\hat{e}^1(x,\mu)$ and $\hat{e}^2(x,\mu)$ can be expressed as the following conformal sum of the scaled \egms and the \efm: $\hat{e}^1(x,\mu)=\rho x\rho^{-1}\mu e^1+\kappa_1(x)^{-1}\mu\rho^{-1}\mu e^2+\kappa_1(x)^{-1}(\hat{\mu}(x)-\mu)\rho^{-1}\mu e^4$, and $\hat{e}^2(x,\mu)=\rho x\rho^{-1}\mu e^1+(\kappa_1(x)+\kappa_2(x))^{-1}(\kappa_1(x)^{-1}\kappa_2(x)$ $\hat{\mu}(x)+\mu)\rho^{-1}\mu e^2+(\kappa_1(x)+\kappa_2(x))^{-1}(\hat{\mu}(x)-\mu)\rho^{-1}\mu e^3+\rho^{-1}(\kappa_1(x)+\kappa_2(x))^{-1}\kappa_2(x)(\hat{\mu}(x)-\mu) e^5$, from which one deduces the decomposition of any solution vector $(1-\lambda)\hat{e}^1(x,\mu)+\lambda\hat{e}^2(x,\mu),0\le\lambda<1$. All solution growth modes of $\hat{C}_g^{\circ\mu}(x)$ are AC, with support the unique MAC set of reactions $\{\xrightarrow{\text{E}_1},\rightarrow\!\!\text{E}_1,\rightarrow\!\!\text{R}\}$ for $\hat{e}^1(x,\mu)$, and $\{\xrightarrow{\text{E}_1},\rightarrow\!\!\text{E}_1, \rightarrow\!\!\text{E}_2,\rightarrow\!\!\text{R}\}$ (if $\kappa_2(x)=0)$ or $\{\xrightarrow{\text{E}_1}, \xrightarrow{\text{E}_2},\rightarrow\!\!\text{E}_1, \rightarrow\!\!\text{E}_2,\rightarrow\!\!\text{R}\}$ (if $\kappa_2(x)>0)$ for all others ($\hat{e}^2(x,\mu)$ is not AC). Note that the upper bound value $\hat{\mu}(x)$ for $\mu$ is maximal for a (not necessarily unique) certain $\hat{x}, 0\le\hat{x}<\rho^{-1}$ (this maximum is reached for $\hat{x}<\rho^{-1}$ because $\hat{\mu}(x)\rightarrow 0$ when $x\rightarrow\rho^{-1}$), but the maximal upper bound $\hat{\mu}=\hat{\mu}(\hat{x})$ is not reached by any solution vector, as $w_r>0$ imposes $\mu<\hat{\mu}(x)$ and, in particular, $\mu<\hat{\mu}$.

Consider adding the ribosome capacity constraint now. It expresses as: $\overline{\kappa}(x)^{-1}w_1+\overline{\kappa}(x)^{-1}w_2-(\mu^{-1}\overline{\alpha}-\overline{\kappa}(x)^{-1})w_r\le 0$, i.e., $w_1+w_2+w_r\le\overline{\kappa}(x)\mu^{-1}\overline{\alpha}w_r$, which rewrites as: $w_r\ge \overline{\kappa}(x)^{-1}\rho^{-1}(1-\rho x)\overline{\alpha}^{-1}\mu^2$, that defines an half\hyp{}space. The solution space with the ribosome capacity constraint is thus the polytope $\hat{C}_g^{\star\mu}(\x)$, the intersection of $\hat{C}_g^{\circ\mu}(x)$ with this half\hyp{}space. As the maximum of $w_r$ on $\hat{C}_g^{\circ\mu}(x)$ is reached by $\hat{e}^1(x,\mu)$ and equal to $\kappa_1(x)^{-1}\rho^{-1}\mu(\hat{\mu}(x)-\mu)$, $\hat{C}_g^{\star\mu}(\x)$ is nonempty if and only if $\kappa_1(x)^{-1}\rho^{-1}\mu(\hat{\mu}(x)-\mu)\ge\overline{\kappa}(x)^{-1}\rho^{-1}(1-\rho x)\overline{\alpha}^{-1}\mu^2$, which rewrites as: $\mu\le\mu^*(x)$, where $\mu^*(x)$ denotes the maximum growth rate (given $x$) imposed by the ribosome capacity, given by: $\mu^*(x)=\frac{\hat{\mu}(x)\overline{\kappa}(x)\overline{\alpha}}{\hat{\mu}(x)+\overline{\kappa}(x)\overline{\alpha}}<\hat{\mu}(x)$. For $\mu<\mu^*(x)$, $\hat{C}_g^{\star\mu}(x)$ is a 1\hyp{}dimensional polytope, equal to the segment $[\hat{e}^1(x,\mu),\hat{e}^r(x,\mu)]$, where $\hat{e}^r(x,\mu)=(1-\lambda_r)\hat{e}^1(x,\mu)+\lambda_r\hat{e}^2(x,\mu)$ with $\lambda_r$ given by: $\kappa_1(x)^{-1}\rho^{-1}\mu(\hat{\mu}(x)-\mu)(1-\lambda_r)=\overline{\kappa}(x)^{-1}\rho^{-1}(1-\rho x)\overline{\alpha}^{-1}\mu^2$, that is: $\lambda_r=1-(\overline{\kappa}(x)\overline{\alpha}(\hat{\mu}(x)-\mu))^{-1}\mu\hat{\mu}(x)$ ($0<\lambda_r<1$). Note that $\hat{e}^r(x,\mu)$ is the only element of $\hat{C}_g^{\star\mu}(x)$ where the ribosome capacity constraint is active. For $\mu=\mu^*(x)$, both endpoints  $\hat{e}^1(x,\mu)$ and $\hat{e}^r(x,\mu)$ merge ($\lambda_r=0$) and $\hat{C}_g^{\star\mu}(x)$ is degenerated of dimension $0$, equal to $\{\hat{e}^1(x,\mu)\}$, and thus the maximal growth rate for given $x$ is achieved in $\hat{e}^1(x,\mu^*(x))$, at which the ribosome capacity constraint is active. The maximum growth rate is reached for a (not necessarily unique) certain $x^*, 0\le x^*<\rho^{-1}$ (because $\mu^*(x)\rightarrow 0$ when $x\rightarrow\rho^{-1}$). It is then given by $\mu^*=\mu^*(x^*)$, reached by the solution vector $\hat{e}^*=\hat{e}^1(x^*,\mu^*)$, at which the ribosome capacity constraint is active, and the solution space is limited to this optimal vector: $\hat{C}_g^{\star{\mu^*}}(x^*)=\{\hat{e}^*\}$.

Express now the solutions, for each given $\mu>0$ and $x<\rho^{-1}$, in the space $(\alpha_1,\alpha_2,\alpha_r)$ instead of the space $(v_1,v_2,w_1,w_2,w_r)$. The $1\times 3$ matrix $\A(x,\mu)$~\eqref{matrixAxmu} is given by: $\A(x,\mu)=(\mu^{-1}\begin{pmatrix}1&-1\end{pmatrix}$ $\begin{psmallmatrix}\kappa_1(x)&0&0\\0&\kappa_2(x)&0\end{psmallmatrix}-\begin{pmatrix}1&1&1\end{pmatrix}-(1-\rho x)^{-1}\rho x\begin{pmatrix}1&1&1\end{pmatrix})\overline{\kappa}(x)\begin{psmallmatrix}1&0&0\\0&1&0\\0&0&1\end{psmallmatrix}=\overline{\kappa}(x)(\mu^{-1}\kappa_1(x)-(1-\rho x)^{-1}\quad -\mu^{-1}\kappa_2(x)-(1-\rho x)^{-1}\quad -(1-\rho x)^{-1})$. The solution space in the space of the $\alpha$'s is thus given by: $\overline{C}(x,\mu)=\{(\alpha_1,\alpha_2,\alpha_r)\in\R_+^3\mid(\mu^{-1}\kappa_1(x)-(1-\rho x)^{-1})\alpha_1-(\mu^{-1}\kappa_2(x)+(1-\rho x)^{-1})\alpha_2 -(1-\rho x)^{-1}\alpha_r=0,\overline{\kappa}(x)\alpha_r=\mu\}=\{(\alpha_1,\alpha_2,\alpha_r)\in\R_+^3\mid(\hat{\mu}(x)-\mu)\alpha_1-(\kappa_1(x)^{-1}\kappa_2(x)\hat{\mu}(x)+\mu)\alpha_2=\overline{\kappa}(x)^{-1}\mu^2,\alpha_r=\overline{\kappa}(x)^{-1}\mu\}$. It is nonempty if and only if $\mu<\hat{\mu}(x)$ and is then a 1\hyp{}dimensional polyhedron, which is a ray of origin $\overline{e}(x,\mu)=\overline{\kappa}(x)^{-1}\mu\begin{psmallmatrix}(\hat{\mu}(x)-\mu)^{-1}\mu\\0\\1\end{psmallmatrix}$ and of direction $\overline{d}(x,\mu)\begin{psmallmatrix}\kappa_1(x)^{-1}\kappa_2(x)\hat{\mu}(x)+\mu\\\hat{\mu}(x)-\mu\\0\end{psmallmatrix}$: $\overline{C}(x,\mu)=\{\overline{e}(x,\mu)+\lambda'\overline{d}(x,\mu)\mid \lambda'\ge 0\}$. Its elements are the \gss and $\overline{e}(x,\mu)$ is the unique \egs, with support $\{\text{E}_1,\text{R}\}$, which provides the unique MAC set of reactions as $\overline{\{\rightarrow\!\!\text{E}_1,\rightarrow\!\!\text{R}\}}_{\kappa_1(x)}=\{\xrightarrow{\text{E}_1},\rightarrow\!\!\text{E}_1,\rightarrow\!\!\text{R}\}$. The other \gss have for support $\{\text{E}_1,\text{E}_2,\text{R}\}$, which provides the other, non\hyp{}minimal, AC sets of reactions $\overline{\{\rightarrow\!\!\text{E}_1,\rightarrow\!\!\text{E}_2,\rightarrow\!\!\text{R}\}}_{\kappa_1(x),\kappa_2(x)}$, equal to $\{\xrightarrow{\text{E}_1}, \xrightarrow{\text{E}_2},\rightarrow\!\!\text{E}_1, \rightarrow\!\!\text{E}_2,\rightarrow\!\!\text{R}\}$ if $\kappa_2(x)>0$ and to $\{\xrightarrow{\text{E}_1},\rightarrow\!\!\text{E}_1, \rightarrow\!\!\text{E}_2,\rightarrow\!\!\text{R}\}$ if $\kappa_2(x)=0$. The one\hyp{}to\hyp{}one mapping from $\hat{C}_g^{\circ\mu}(x)=[\hat{e}^1(x,\mu),\hat{e}^2(x,\mu)[$ onto $\overline{C}(x,\mu)=\{\overline{e}(x,\mu)+\lambda'\overline{d}(x,\mu)\mid \lambda'\ge 0\}$ is given by: $\alpha_1(w_1,w_2,w_r)=\overline{\kappa}(x)^{-1}\mu w_1 w_r^{-1},\alpha_2(w_1,w_2,w_r)=\overline{\kappa}(x)^{-1}\mu w_2 w_r^{-1}, \alpha_r=\overline{\kappa}(x)^{-1}\mu$, and its inverse mapping by: $w_1(\alpha_1,\alpha_2,\alpha_r)=\rho^{-1}(1-\rho x)\mu\alpha_1(\alpha_1+\alpha_2+\alpha_r)^{-1}, w_2(\alpha_1,\alpha_2,\alpha_r)=\rho^{-1}(1-\rho x)\mu\alpha_2(\alpha_1+\alpha_2+\alpha_r)^{-1},w_r(\alpha_1,\alpha_2,\alpha_r)$ $=\rho^{-1}(1-\rho x)\mu\alpha_r(\alpha_1+\alpha_2+\alpha_r)^{-1}$, and $v_1=\mu^{-1}\kappa_1(x)w_1,v_2=\mu^{-1}\kappa_2(x)w_2$. It maps the vector $(1-\lambda)\hat{e}^1(x,\mu)+\lambda\hat{e}^2(x,\mu)$ with $0\le\lambda<1$ in $\hat{C}_g^{\circ\mu}(x)$ onto the vector $\overline{e}(x,\mu)+\lambda'\overline{d}(x,\mu)$ in $\overline{C}(x,\mu)$ with $\lambda'$ given by: $\lambda'=(1-\lambda)^{-1}\lambda\kappa_1(x)\mu(\overline{\kappa}(x)(\kappa_1(x)+\kappa_2(x))(\hat{\mu}(x)-\mu))^{-1}$, and, in particular (for $\lambda=0$), it maps $\hat{e}^1(x,\mu)$ onto the \egs $\overline{e}(x,\mu)$. The previous decomposition of any solution vector in $\hat{C}_g^{\circ\mu}(x)$ on the five \egms $ue_i,1\le i\le 5$, can be rewritten, for a vector corresponding to $\alpha_1,\alpha_2,\alpha_r$ by the mapping above and once scaled by $(\overline{\kappa}(x)c_r)^{-1}$ and thus dimensionless, as: $\overline{\kappa}(x)^{-1}c_r^{-1}\begin{psmallmatrix}v_1\\v_2\\w_1\\w_2\\w_r\end{psmallmatrix}=\overline{\kappa}(x)^{-1}\mu w_r^{-1}\begin{psmallmatrix}v_1\\v_2\\w_1\\w_2\\w_r\end{psmallmatrix}=\begin{psmallmatrix}\mu^{-1}\kappa_1(x)\alpha_1\\\mu^{-1}\kappa_2(x)\alpha_2\\\alpha_1\\\alpha_2\\\alpha_r\end{psmallmatrix}=\rho x(1-\rho x)^{-1}(\alpha_1+\alpha_2+\alpha_r)e^1+\alpha_1 e^2+\alpha_2e^3+\alpha_r e^4 +\mu^{-1}\kappa_2(x)\alpha_2 e^5$. In particular, for $\alpha_2=0$, one obtains the following decomposition for the scaled vector corresponding to the \egs: $\overline{\kappa}(x)^{-1}c_r^{-1}\hat{e}^1(x,\mu)=\rho x(1-\rho x)^{-1}(\alpha_1+\alpha_r)e^1+\alpha_1 e^2+\alpha_r e^4$, with $\alpha_1=(\overline{\kappa}(x)(\hat{\mu}(x)-\mu))^{-1}\mu^2$ and $\alpha_r=\overline{\kappa}(x)^{-1}\mu$. One verifies that $\begin{psmallmatrix}v_1\\v_2\\w_1\\w_2\\w_r\end{psmallmatrix}=\rho^{-1}(1-\rho x)\begin{psmallmatrix}\kappa_1(x)(1+\alpha_1^{-1}\alpha_2+\alpha_1^{-1}\alpha_r)^{-1}\\\kappa_2(x)(1+\alpha_2^{-1}\alpha_1+\alpha_2^{-1}\alpha_r)^{-1}\\\mu(1+\alpha_1^{-1}\alpha_2+\alpha_1^{-1}\alpha_r)^{-1}\\\mu(1+\alpha_2^{-1}\alpha_1+\alpha_2^{-1}\alpha_r)^{-1}\\\mu(1+\alpha_r^{-1}\alpha_1+\alpha_r^{-1}\alpha_2)^{-1}\end{psmallmatrix}\rightarrow\hat{e}^2(x,\mu)$ when $\alp\rightarrow +\infty$  along the direction $\overline{d}(x,\mu)$ in $\overline{C}(x,\mu)$, i.e., when $\alpha_1,\alpha_2\rightarrow +\infty$ (and thus $w_r\rightarrow 0$) with $\alpha_2^{-1}\alpha_1\rightarrow (\hat{\mu}(x)-\mu)^{-1}(\kappa_1(x)^{-1}\kappa_2(x)\hat{\mu}(x)+\mu)$.

Let us now add the ribosome capacity constraint, $\alpha_1+\alpha_2+\alpha_r\le\overline{\alpha}$, that defines a tetrahedron in $\R_+^3$. The solution space $\overline{C}^\star(x,\mu)$, the intersection of $\overline{C}(x,\mu)$ with this tetrahedron, is nonempty if and only if the \egs $\overline{e}(x,\mu)$ satisfies the ribosome capacity constraint, i.e., $\overline{\kappa}(x)^{-1}\mu((\hat{\mu}(x)-\mu)^{-1}\mu+1)\le\overline{\alpha}$, which can be rewritten as: $\mu\le\mu^*(x)$. For $\mu<\mu^*(x)$, $\overline{C}^\star(x,\mu)$ is the 1\hyp{}dimensional polytope given by the segment $[\overline{e}(x,\mu),\overline{e}^r(x,\mu)]$, where $\overline{e}^r(x,\mu)=\overline{e}(x,\mu)+\lambda_r'\overline{d}(x,\mu)$ with $\lambda_r'$ given by: $\lambda_r'=(\overline{\kappa}(x)(1+\kappa_1(x)^{-1}\kappa_2(x))\hat{\mu}(x))^{-1}(\overline{\kappa}(x)\overline{\alpha}-(\hat{\mu}(x)-\mu)^{-1}\hat{\mu}(x)\mu)$ ($\lambda_r'>0$). Note that $\overline{e}^r(x,\mu)$ is the only element of $\overline{C}^\star(x,\mu)$ where the ribosome capacity constraint is active. For $\mu=\mu^*(x)$, both endpoints  $\overline{e}(x,\mu)$ and $\overline{e}^r(x,\mu)$ merge ($\lambda_r'=0$) and $\overline{C}^\star(x,\mu)$ is degenerated of dimension $0$, equal to $\{\overline{e}(x,\mu)\}$, and thus the maximal growth rate for given $x$ is achieved in $\overline{e}(x,\mu^*(x))$, at which the ribosome capacity constraint is active. The maximum growth rate $\mu^*=\mu^*(x^*)$ is reached by the optimal \egs $\overline{e}^*=\overline{e}(x^*,\mu^*)$, which is nondegenerate and at which the ribosome capacity constraint is thus active. The mapping above defines a one\hyp{}to\hyp{}one mapping from $\hat{C}_g^{\star\mu}(x)=[\hat{e}^1(x,\mu),\hat{e}^r(x,\mu)]$ onto $\overline{C}^\star(x,\mu)=[\overline{e}(x,\mu),\overline{e}^r(x,\mu)]$, which maps $\hat{e}^1(x,\mu)$ onto $\overline{e}(x,\mu)$, and $\hat{e}^r(x,\mu)$ onto $\overline{e}^r(x,\mu)$. In particular, it maps the optimal solution space $\hat{C}_g^{\star{\mu^*}}(x^*)=\{\hat{e}^*\}$ onto the optimal solution space $\overline{C}^\star(x^*,\mu^*)=\{\overline{e}^*\}$.

\paragraph{Example 3} The network is made of two metabolic reactions $\xrightarrow{\text{E}_1}$ and $\xrightarrow{\text{E}_2}$, catalyzed by enzymes $\text{E}_1$  and $\text{E}_2$, assumed irreversible, and both producing a same metabolite P (precursor), and three synthesis reactions $\rightarrow\!\!\text{E}_1$, $\rightarrow\!\!\text{E}_2$, and $\rightarrow\!\!\text{R}$, catalyzed by the ribosome R, and synthesizing respectively enzymes $\text{E}_1$ and $\text{E}_2$, and ribosome R from P. We have: $\mathsf{R^{met}}=\{\xrightarrow{\text{E}_1},\xrightarrow{\text{E}_2}\}=\overline{\Irr}$, $\mathsf{R^{syn}}=\{\rightarrow\!\!\text{E}_1,\rightarrow\!\!\text{E}_2,\rightarrow\!\!\text{R}\}$, $\mathsf{Met}=\{\text{P}\}$, $\mathsf{Enz}=\{\text{E}_1,\text{E}_2\}$, $\mathsf{Mac}=\{\text{E}_1,\text{E}_2,\text{R}\}$. The concentrations of P, $\text{E}_1$, $\text{E}_2$ and R are noted: $x=[\text{P}], c_1=[\text{E}_1], c_2=[\text{E}_2], c_r=[\text{R}]$. The molar masses $\rho_\text{P}, \rho_{\text{E}_1}, \rho_{\text{E}_2}, \rho_\text{R}$ are equal by mass conservation, note $\rho$ their common value. The stoichiometry is given by: $\St^{met}=\begin{pmatrix}1&1\end{pmatrix}$, $\St^{syn}=\begin{pmatrix}1&1&1\end{pmatrix}$ and thus $\St=\begin{psmallmatrix*}[r]1&1&-1&-1&-1\\0&0&1&0&0\\0&0&0&1&0\\0&0&0&0&1\end{psmallmatrix*}$. Let $v_1,v_2,w_1,w_2,w_r$ be the nonnegative fluxes in $\xrightarrow{\text{E}_1},$ $\xrightarrow{\text{E}_2},\rightarrow\!\!\text{E}_1,\rightarrow\!\!\text{E}_2,\rightarrow\!\!\text{R}$, respectively.

The steady state equations are given by: $v_1+v_2-w_1-w_2-w_r=\mu x, w_1=\mu c_1, w_2=\mu c_2, w_r=\mu c_r$, and $\rho(x+c_1+c_2+c_r)=1$ (thus $x\le\rho^{-1}$). The growth rate associated to each solution is given by: $\mu(v_1,v_2,w_1,w_2,w_r)=\rho (v_1+v_2)$ and, for $\mu\neq 0$, i.e., $(v_1,v_2)\neq(0,0)$, the associated concentration of P is given by: $x(v_1,v_2,w_1,w_2,w_r)=\rho^{-1}-(\rho (v_1+v_2))^{-1}(w_1+w_2+w_r),$ and those of $\text{E}_1$, $\text{E}_2$, and R are given by:  $c_i(v_1,v_2,w_1,w_2,w_r)=(\rho (v_1+v_2))^{-1}w_i, i=1,2,r$. The growth cone has dimension $5$ and is given by: $\overline{C}_g=\{(v_1,v_2,w_1,w_2,w_r)\in\R_+^5\mid v_1+v_2\ge w_1+w_2+w_r\}$. The \egms are the eight edges of $\overline{C}_g$, with normalized representatives given by $ue^i, 1\le i\le 8$ (with $u=1$ mol/g/s) with $e^1=\begin{psmallmatrix}1\\0\\0\\0\\0\end{psmallmatrix},  e^2=\begin{psmallmatrix}0\\1\\0\\0\\0\end{psmallmatrix}, e^3=\begin{psmallmatrix}1\\0\\1\\0\\0\end{psmallmatrix}, e^4=\begin{psmallmatrix}1\\0\\0\\1\\0\end{psmallmatrix}, e^5=\begin{psmallmatrix}1\\0\\0\\0\\1\end{psmallmatrix}, e^6=\begin{psmallmatrix}0\\1\\1\\0\\0\end{psmallmatrix}, e^7=\begin{psmallmatrix}0\\1\\0\\1\\0\end{psmallmatrix}, e^8=\begin{psmallmatrix}0\\1\\0\\0\\1\end{psmallmatrix}$. We have $\mu(ue^i)=u\rho, 1\le i\le 8$,  and $\rho x(ue^1)=\rho x(ue^2)=1, \rho x(ue^i)=0, 3\le i\le 8$, and $\rho c_1(ue^3)=\rho c_1(ue^6)=1,\rho c_1(ue^i)=0, 1\le i\le 8, i\neq 3,i\neq 6$, and $\rho c_2(ue^4)=\rho c_2(ue^7)=1,\rho c_2(ue^i)=0, 1\le i\le 8,i\neq 4,i\neq 7$, and $\rho c_r(ue^5)=\rho c_r(ue^8)=1,\rho c_r(ue^i)=0,1\le i\le 8,i\neq 7,i\neq 8$. The flux cone corresponding to zero growth rate is reduced to its vertex of dimension $0$, i.e., the null vector: $\overline{C}_f=\{\0\}$. The solution space for non\hyp{}null growth rate is thus given by $\overline{C}_g\backslash\{\0\}=\{(v_1,v_2,w_1,w_2,w_r)\in\R_+^5\mid v_1+v_2\ge w_1+w_2+w_r, v_1+v_2>0\}=\{\sum_{i=1}^8\lambda_i ue^i\mid\lambda_i\ge 0,\sum_{i=1}^8\lambda_i>0\}$. Concerning autocatalysis, the eight \egms are BC, but none is CC: at least one catalyst of an active reaction has zero associated concentration. An arbitrary growth mode, expressed as a conical combination of the \egms, $\sum_{i=1}^8 \lambda_i ue^i, \lambda_i\ge 0$, is AC if and only if either $\lambda_3,\lambda_5>0$, and $(\lambda_2>0\lor\lambda_6>0\lor\lambda_8>0\Rightarrow\lambda_4>0\lor\lambda_7>0)$, or $\lambda_7,\lambda_8>0$, and $(\lambda_1>0\lor\lambda_4>0\lor\lambda_5>0\Rightarrow\lambda_3>0\lor\lambda_6>0)$. There are thus two MAC sets of reactions: $\{\xrightarrow{\text{E}_1},\rightarrow\!\!\text{E}_1,\rightarrow\!\!\text{R}\}$, and $\{\xrightarrow{\text{E}_2},\rightarrow\!\!\text{E}_2,\rightarrow\!\!\text{R}\}$ (corresponding to $\lambda_3,\lambda_5>0,\lambda_2=\lambda_4=\lambda_6=\lambda_7=\lambda_8=0$, and to $\lambda_7,\lambda_8>0,\lambda_1=\lambda_3=\lambda_4=\lambda_5=\lambda_6=0$, respectively), and three non\hyp{}minimal  AC sets of reactions: $\{\xrightarrow{\text{E}_1},\rightarrow\!\!\text{E}_1,\rightarrow\!\!\text{E}_2,\rightarrow\!\!\text{R}\}$, $\{\xrightarrow{\text{E}_2},\rightarrow\!\!\text{E}_1, \rightarrow\!\!\text{E}_2,\rightarrow\!\!\text{R}\}$, and $\{\xrightarrow{\text{E}_1}, \xrightarrow{\text{E}_2},\rightarrow\!\!\text{E}_1, \rightarrow\!\!\text{E}_2,\rightarrow\!\!\text{R}\}$. 
 
For $\mu>0$ fixed, the growth modes with growth rate $\mu$ are given by the 4\hyp{}dimension polytope $\overline{C}^\mu_g=\{(v_1,v_2,w_1,w_2,w_r)\in\R_+^5\mid v_1+v_2=\rho^{-1}\mu, w_1+w_2+w_r\le\rho^{-1}\mu\}$, which is the product of the segment $[(0,\rho^{-1}\mu),(\rho^{-1}\mu,0)]$ in $\R_+^2$ with the tetrahedron of equation $w_1+w_2+w_r\le\rho^{-1}\mu$ in $\R_+^3$, i.e., with vertices $\begin{psmallmatrix}0\\0\\0\end{psmallmatrix},  \rho^{-1}\mu\begin{psmallmatrix}1\\0\\0\end{psmallmatrix}, \rho^{-1}\mu\begin{psmallmatrix}0\\1\\0\end{psmallmatrix}, \rho^{-1}\mu\begin{psmallmatrix}0\\0\\1\end{psmallmatrix}$. Its \egms are its vertices $\rho^{-1}\mu e^i, 1\le i\le 8$ (\egms of $\overline{C}_g\backslash\overline{C}_f$ scaled for growth rate $\mu$). Thus $\overline{C}^\mu_g=\{\sum_{i=1}^8\lambda_i\rho^{-1}\mu e^i\mid \lambda_i\ge 0, \sum_{i=1}^8\lambda_i=1\}$.
The concentrations associated with each solution are given by: $x(v_1,v_2,w_1,w_2,w_r)=\rho^{-1}-\mu^{-1}(w_1+w_2+w_r)$, and: $c_i(v_1,v_2,w_1,w_2,w_r)=\mu^{-1}w_i, i=1,2,r$. If we fix also the concentration $x$ of metabolite P, the solution space is the polytope $\overline{C}^\mu_g(x)=\{(v_1,v_2,w_1,w_2,w_r)\in\R_+^5\mid v_1+v_2=\rho^{-1}\mu, w_1+w_2+w_r=\rho^{-1}(1-\rho x)\mu\}$, which, for $x<\rho^{-1}$, is of dimension $3$, product of the previous segment of equation $v_1+v_2=\rho^{-1}\mu$ in $\R_+^2$ with the triangle of equation $w_1+w_2+w_r=\rho^{-1}(1-\rho x)\mu$ in $\R_+^3$ with vertices $\rho^{-1}(1-\rho x)\mu\begin{psmallmatrix}1\\0\\0\end{psmallmatrix}$, $\rho^{-1}(1-\rho x)\mu\begin{psmallmatrix}0\\1\\0\end{psmallmatrix}$, and  $\rho^{-1}(1-\rho x)\mu\begin{psmallmatrix}0\\0\\1\end{psmallmatrix}$. The vertices of $\overline{C}^\mu_g(x)$ are: $\epsilon^3=\rho^{-1}\mu\begin{psmallmatrix}1\\0\\1-\rho x\\0\\0\end{psmallmatrix}, \epsilon^4=\rho^{-1}\mu\begin{psmallmatrix}1\\0\\0\\1-\rho x\\0\end{psmallmatrix}, \epsilon^5=\rho^{-1}\mu\begin{psmallmatrix}1\\0\\0\\0\\1-\rho x\end{psmallmatrix},\epsilon^6=\rho^{-1}\mu\begin{psmallmatrix}0\\1\\1-\rho x\\0\\0\end{psmallmatrix}, \epsilon^7=\rho^{-1}\mu\begin{psmallmatrix}0\\1\\0\\1-\rho x\\0\end{psmallmatrix}, \epsilon^8=\rho^{-1}\mu\begin{psmallmatrix}0\\1\\0\\0\\1-\rho x\end{psmallmatrix}$, and $\overline{C}^\mu_g(x)=\{\sum_{i=3}^8\lambda_i\epsilon^i\mid \lambda_i\ge 0, \sum_{i=3}^8\lambda_i=1\}$. For $x=\rho^{-1}$, $\overline{C}^\mu_g(x)$ degenerates into the 1\hyp{}dimension polytope formed by the segment of endpoints $\rho^{-1}\mu e^1$ and $\rho^{-1}\mu e^2$: $\overline{C}^\mu_g(\rho^{-1})=\{(v_1,v_2,0,0,0)\in\R_+^5\mid v_1+v_2=\rho^{-1}\mu\}=\{\lambda_1\rho^{-1}\mu e^1+\lambda_2 \rho^{-1}\mu e^2\mid \lambda_i\ge 0,\lambda_1+\lambda_2=1\}$.

Add now to this model the kinetic constraints corresponding to the metabolite rate laws $\kappa^{met}_{\text{E}_1}(x)$ and $\kappa^{met}_{\text{E}_2}(x)$ given by nonnegative (as $\xrightarrow{\text{E}_1}$ and $\xrightarrow{\text{E}_2}$ are irreversible) bounded functions $\kappa_1(x)$ and $\kappa_2(x)$, respectively, and the synthesis rate laws $\kappa^{syn}_{\text{E}_1}(x)$, $\kappa^{syn}_{\text{E}_2}(x)$, $\kappa^{syn}_\text{R}(x)$, assumed to be equal, and given by a positive bounded function $\overline{\kappa}(x)$: $v_1=\kappa_1(x)c_1, v_2=\kappa_2(x)c_2, w_1=\overline{\kappa}(x)\alpha_1 c_r, w_2=\overline{\kappa}(x)\alpha_2 c_r, w_r=\overline{\kappa}(x)\alpha_r c_r$, where $\alpha_1$, $\alpha_2$ and $\alpha_r$ are the fractions of the ribosome pool devoted to the catalysis of $\rightarrow\!\!\text{E}_1$, $\rightarrow\!\!\text{E}_2$ and $\rightarrow\!\!\text{R}$, respectively. For given $\mu>0$ and $x$, the polytope $\hat{C}_g^\mu(x)$ is given by $\{(\mu^{-1}\kappa_1(x)w_1,\mu^{-1}\kappa_2(x)w_2,w_1,w_2,$ $w_r)\in\R_+^5\mid w_1+w_2+w_r=\rho^{-1}(1-\rho x)\mu, \kappa_1(x)w_1+\kappa_2(x)w_2=\rho^{-1}\mu^2\}$. Its projection $\hat{C}_g^\mu(x)^\mathsf{Mac}$ on $(w_1,w_2,w_r)\in\R^3$ is thus the intersection of the triangle of equation $w_1+w_2+w_r=\rho^{-1}(1-\rho x)\mu$ in the nonnegative orthant  (degenerated into $\0$ if $x=\rho^{-1}$) with the hyperplane of equation $\kappa_1(x)w_1+\kappa_2(x)w_2=\rho^{-1}\mu^2$. This intersection is nonempty if and only if it is nonempty in the hyperplane $w_r=0$, i.e., if and only if  $x<\rho^{-1}$ and either $\kappa_1(x)>0,\rho^{-1}\kappa_1(x)^{-1}\mu^2\le\rho^{-1}(1-\rho x)\mu$ or $\kappa_2(x)>0,\rho^{-1}\kappa_2(x)^{-1}\mu^2\le\rho^{-1}(1-\rho x)\mu$, that is $\mu\le\hat{\mu}(x)=\max(\hat{\mu}_1(x),\hat{\mu}_2(x))$, where we note $\hat{\mu}_1(x)=\kappa_1(x)(1-\rho x)$ and $\hat{\mu}_2(x)=\kappa_2(x)(1-\rho x)$, whose maximum is the upper bound for $\mu$, which can be rewritten as: $\hat{\mu}(x)=\kappa(x)(1-\rho x)$ with $\kappa(x)=\max(\kappa_1(x),\kappa_2(x))$. There are six cases, depending on the order relation of $\mu$ with respect to $\hat{\mu}_1(x)$ and $\hat{\mu}_2(x)$, respectively. (Case i) If $\mu<\min(\hat{\mu}_1(x),\hat{\mu}_2(x))$ (and thus $\kappa_1(x),\kappa_2(x)>0$), $\hat{C}_g^\mu(x)$ is a 1\hyp{}dimensional polytope given by the segment $[\hat{e}^1(x,\mu),\hat{e}^2(x,\mu)]$ of endpoints $\hat{e}^1(x,\mu)=\rho^{-1}\mu\begin{psmallmatrix}1\\0\\\kappa_1(x)^{-1}\mu\\0\\\kappa_1(x)^{-1}(\hat{\mu}_1(x)-\mu)\end{psmallmatrix}$ and  $\hat{e}^2(x,\mu)=\rho^{-1}\mu\begin{psmallmatrix}0\\1\\0\\\kappa_2(x)^{-1}\mu\\\kappa_2(x)^{-1}(\hat{\mu}_2(x)-\mu)\end{psmallmatrix}$, entirely included in the half\hyp{}space of equation $w_r>0$. (Case ii) If $\hat{\mu}_2(x)\le\mu<\hat{\mu}_1(x)$ (and thus $\kappa_1(x)>0$ and $\kappa_2(x)<\kappa_1(x)$), $\hat{C}_g^\mu(x)$ is a 1\hyp{}dimensional polytope given by the segment $[\hat{e}^1(x,\mu),\hat{e}(x,\mu)]$ with $\hat{e}(x,\mu)=\rho^{-1}\mu\begin{psmallmatrix}(\kappa_1(x)-\kappa_2(x))^{-1}\kappa_1(x)\mu^{-1}(\mu-\hat{\mu}_2(x))\\(\kappa_1(x)-\kappa_2(x))^{-1}\kappa_2(x)\mu^{-1}(\hat{\mu}_1(x)-\mu)\\(\kappa_1(x)-\kappa_2(x))^{-1}(\mu-\hat{\mu}_2(x))\\(\kappa_1(x)-\kappa_2(x))^{-1}(\hat{\mu}_1(x)-\mu)\\0\end{psmallmatrix}$, whose intersection with the hyperplane of equation $w_r=0$ is equal to $\{\hat{e}(x,\mu)\}$. (Case iii) If $\hat{\mu}_1(x)\le\mu<\hat{\mu}_2(x)$ (and thus $\kappa_2(x)>0$ and $\kappa_1(x)<\kappa_2(x)$), $\hat{C}_g^\mu(x)$ is a 1\hyp{}dimensional polytope given by the segment $[\hat{e}^2(x,\mu),\hat{e}(x,\mu)]$, whose intersection with the hyperplane of equation $w_r=0$ is equal to $\{\hat{e}(x,\mu)\}$. (Case iv) If $\mu=\hat{\mu}_1(x)=\hat{\mu}_2(x)$ (and thus $\kappa_1(x)=\kappa_2(x)=\kappa(x)>0$), $\hat{C}_g^{\hat{\mu}(x)}(x)$ is a 1\hyp{}dimensional polytope given by the segment $[\hat{e}^1(x,\hat{\mu}(x)),\hat{e}^2(x,\hat{\mu}(x))]$ of endpoints $\hat{e}^1(x,\hat{\mu}(x))=\rho^{-1}(1-\rho x)\kappa(x)\begin{psmallmatrix}1\\0\\1-\rho x\\0\\0\end{psmallmatrix}$ and  $\hat{e}^2(x,\hat{\mu}(x))=\rho^{-1}(1-\rho x)\kappa(x)\begin{psmallmatrix}0\\1\\0\\1-\rho x\\0\end{psmallmatrix}$, entirely included in the hyperplane of equation $w_r=0$. (Case v) If $\hat{\mu}_2(x)<\mu=\hat{\mu}_1(x)$ (and thus $\kappa_1(x)>0$ and $\kappa_2(x)<\kappa_1(x)$), the endpoints of the segment in Case ii merge and $\hat{C}_g^{\hat{\mu}_1(x)}(x)$ degenerates into the 0\hyp{}dimensional polytope reduced to the unique vector $\hat{e}^1(x,\hat{\mu}_1(x))=\hat{e}(x,\hat{\mu}_1(x))=\rho^{-1}(1-\rho x)\kappa_1(x)\begin{psmallmatrix}1\\0\\1-\rho x\\0\\0\end{psmallmatrix}$, which belongs to the hyperplane of equation $w_r=0$. (Case vi) If $\hat{\mu}_1(x)<\mu=\hat{\mu}_2(x)$ (and thus $\kappa_2(x)>0$ and $\kappa_1(x)<\kappa_2(x)$), the endpoints of the segment in Case iii merge and $\hat{C}_g^{\hat{\mu}_2(x)}(x)$ degenerates into the 0\hyp{}dimensional polytope reduced to the unique vector $\hat{e}^2(x,\hat{\mu}_2(x))=\hat{e}(x,\hat{\mu}_2(x))=\rho^{-1}(1-\rho x)\kappa_2(x)\begin{psmallmatrix}0\\1\\0\\1-\rho x\\0\end{psmallmatrix}$, which belongs to the hyperplane of equation $w_r=0$. The solution space $\hat{C}_g^{\circ\mu}(x)$ has to satisfy the supplementary constraint $w_r>0$, so it is empty in the cases iv, v, and vi. It is thus nonempty if and only if $\mu<\hat{\mu}(x)$. In case i, $\hat{C}_g^{\circ\mu}(x)=\hat{C}_g^\mu(x)=[\hat{e}^1(x,\mu),\hat{e}^2(x,\mu)]$ is a segment. In case ii, $\hat{C}_g^{\circ\mu}(x)=\hat{C}_g^\mu(x)\backslash\{\hat{e}(x,\mu)\}=[\hat{e}^1(x,\mu),\hat{e}(x,\mu)[$ is a semi\hyp{}open segment. In case iii, $\hat{C}_g^{\circ\mu}(x)=\hat{C}_g^\mu(x)\backslash\{\hat{e}(x,\mu)\}=[\hat{e}^2(x,\mu),\hat{e}(x,\mu)[$ is a semi\hyp{}open segment. The vectors $\hat{e}^1(x,\mu)$ and $\hat{e}^2(x,\mu)$ can be expressed as the following conformal sum of the scaled \egms: $\hat{e}^1(x,\mu)=\rho x\rho^{-1}\mu e^1+\kappa_1(x)^{-1}\mu\rho^{-1}\mu e^3+\kappa_1(x)^{-1}(\hat{\mu}_1(x)-\mu)\rho^{-1}\mu e^5$, $\hat{e}^2(x,\mu)=\rho x\rho^{-1}\mu e^2+\kappa_2(x)^{-1}\mu\rho^{-1}\mu e^7+\kappa_2(x)^{-1}(\hat{\mu}_2(x)-\mu)\rho^{-1}\mu e^8$. In the same way, $\hat{e}(x,\mu)$ can be decomposed on the scaled \egms: $\hat{e}(x,\mu)=\sum_{i=1,7,i\neq 5}\lambda_i\rho^{-1}\mu e^i$, with $\lambda_i\ge 0, \sum \lambda_i=1$, but this time the decomposition is not unique, due to the identities $e^1-e^2=e^3-e^6=e^4-e^7$. The $\lambda_i$'s are given by the following set of equations: $\lambda_1+\lambda_3+\lambda_4=(\kappa_1(x)-\kappa_2(x))^{-1}\kappa_1(x)\mu^{-1}(\mu-\hat{\mu}_2(x)),\lambda_2+\lambda_6+\lambda_7=(\kappa_1(x)-\kappa_2(x))^{-1}\kappa_2(x)\mu^{-1}(\hat{\mu}_1(x)-\mu),\lambda_3+\lambda_6=(\kappa_1(x)-\kappa_2(x))^{-1}(\mu-\hat{\mu}_2(x)),\lambda_4+\lambda_7=(\kappa_1(x)-\kappa_2(x))^{-1}(\hat{\mu}_1(x)-\mu)$, i.e.: $\lambda_1+\lambda_2=\rho x,\lambda_4+\lambda_7=(\kappa_1(x)-\kappa_2(x))^{-1}(\hat{\mu}_1(x)-\mu),\lambda_3=(\kappa_1(x)-\kappa_2(x))^{-1}\kappa_1(x)\mu^{-1}(\mu-\hat{\mu}_2(x))-\lambda_1-\lambda_4=(\kappa_1(x)-\kappa_2(x))^{-1}(\mu-\hat{\mu}_2(x))-(\kappa_1(x)-\kappa_2(x))^{-1}\kappa_2(x)\mu^{-1}(\hat{\mu}_1(x)-\mu)+\lambda_2+\lambda_7,\lambda_6=(\kappa_1(x)-\kappa_2(x))^{-1}\kappa_2(x)\mu^{-1}(\hat{\mu}_1(x)-\mu)-\lambda_2-\lambda_7$, which means that there are two degrees of freedom  for the decomposition, and, for example, $\lambda_2$ and $\lambda_7$ can be chosen arbitrarily and independently. From these decompositions of $\hat{e}^1(x,\mu), \hat{e}^2(x,\mu)$, and $\hat{e}(x,\mu)$, one deduces the conformal decomposition on the scaled \egms of any solution vector in $\hat{C}_g^{\circ\mu}(x)$, of the form $(1-\lambda)\hat{e}^1(x,\mu)+\lambda\hat{e}^2(x,\mu),0\le\lambda\le1$ if $\mu<\min(\hat{\mu}_1(x),\hat{\mu}_2(x))$ (case i), $(1-\lambda)\hat{e}^1(x,\mu)+\lambda\hat{e}(x,\mu),0\le\lambda<1$ if $\hat{\mu}_2(x)\le\mu<\hat{\mu}_1(x)$ (case ii), and $(1-\lambda)\hat{e}^2(x,\mu)+\lambda\hat{e}(x,\mu),0\le\lambda<1$ if $\hat{\mu}_1(x)\le\mu<\hat{\mu}_2(x)$ (case iii). All solution growth modes of $\hat{C}_g^{\circ\mu}(x)$ are AC, with support the MAC sets of reactions $\{\xrightarrow{\text{E}_1},\rightarrow\!\!\text{E}_1,\rightarrow\!\!\text{R}\}$ for $\hat{e}^1(x,\mu)$ and $\{\xrightarrow{\text{E}_2},\rightarrow\!\!\text{E}_2,\rightarrow\!\!\text{R}\}$ for $\hat{e}^2(x,\mu)$ (there are thus two MAC sets of reactions in case i, and one in cases ii and iii), and the non\hyp{}minimal  AC sets of reactions $\{\xrightarrow{\text{E}_1},\rightarrow\!\!\text{E}_1,\rightarrow\!\!\text{E}_2,\rightarrow\!\!\text{R}\}$ for vectors in $]\hat{e}^1(x,\mu),\hat{e}(x,\mu)[$ in case ii if $\kappa_2(x)=0$, $\{\xrightarrow{\text{E}_2},\rightarrow\!\!\text{E}_1, \rightarrow\!\!\text{E}_2,\rightarrow\!\!\text{R}\}$ for vectors in $]\hat{e}^2(x,\mu),\hat{e}(x,\mu)[$ in case iii if $\kappa_1(x)=0$, and $\{\xrightarrow{\text{E}_1}, \xrightarrow{\text{E}_2},\rightarrow\!\!\text{E}_1, \rightarrow\!\!\text{E}_2,\rightarrow\!\!\text{R}\}$ for vectors in $]\hat{e}^1(x,\mu),\hat{e}^2(x,\mu)[$ in case i, in $]\hat{e}^1(x,\mu),\hat{e}(x,\mu)[$ in case ii if $\kappa_2(x)\neq 0$, and in $]\hat{e}^2(x,\mu),\hat{e}(x,\mu)[$ in case iii if $\kappa_1(x)\neq 0$ ($\hat{e}^(x,\mu)$ is not AC). Note that the upper bound value $\hat{\mu}(x)$ for $\mu$ is maximal for a (not necessarily unique) certain $\hat{x}, 0\le\hat{x}<\rho^{-1}$ (this maximum is reached for $\hat{x}<\rho^{-1}$ because $\hat{\mu}(x)\rightarrow 0$ when $x\rightarrow\rho^{-1}$), but the maximal upper bound $\hat{\mu}=\hat{\mu}(\hat{x})$ is not reached by any solution vector, as $w_r>0$ imposes $\mu<\hat{\mu}(x)$ and, in particular, $\mu<\hat{\mu}$.

Consider adding the ribosome capacity constraint now. It expresses as: $\overline{\kappa}(x)^{-1}w_1+\overline{\kappa}(x)^{-1}w_2-(\mu^{-1}\overline{\alpha}-\overline{\kappa}(x)^{-1})w_r\le 0$, i.e., $w_1+w_2+w_r\le\overline{\kappa}(x)\mu^{-1}\overline{\alpha}w_r$, which rewrites as: $w_r\ge \overline{\kappa}(x)^{-1}\rho^{-1}(1-\rho x)\overline{\alpha}^{-1}\mu^2$, that defines an half\hyp{}space. The solution space with the ribosome capacity constraint is thus the polytope $\hat{C}_g^{\star\mu}(\x)$, the intersection of $\hat{C}_g^{\circ\mu}(x)$ with this half\hyp{}space. In case ii, the maximum of $w_r$ on $\hat{C}_g^{\circ\mu}(x)$ is reached by $\hat{e}^1(x,\mu)$ and equal to $\kappa_1(x)^{-1}\rho^{-1}\mu(\hat{\mu}_1(x)-\mu)$, which can be rewritten as $\kappa(x)^{-1}\rho^{-1}\mu(\hat{\mu}(x)-\mu)$ as in this case $\kappa_1(x)>\kappa_2(x)$, thus $\kappa_1(x)=\kappa(x)$. In case iii, the maximum of $w_r$ on $\hat{C}_g^{\circ\mu}(x)$ is reached by $\hat{e}^2(x,\mu)$ and equal to $\kappa_2(x)^{-1}\rho^{-1}\mu(\hat{\mu}_2(x)-\mu)$, which can be rewritten as $\kappa(x)^{-1}\rho^{-1}\mu(\hat{\mu}(x)-\mu)$ as in this case $\kappa_2(x)>\kappa_1(x)$, thus $\kappa_2(x)=\kappa(x)$. In case i, the maximum of $w_r$ on $\hat{C}_g^{\circ\mu}(x)$ is the maximum of $w_r$ for $\hat{e}^1(x,\mu)$ and $\hat{e}^2(x,\mu)$, i.e., the maximum of $\kappa_1(x)^{-1}\rho^{-1}\mu(\hat{\mu}_1(x)-\mu)=\rho^{-1}\mu(1-\rho x-\kappa_1(x)^{-1}\mu)$ and $\kappa_2(x)^{-1}\rho^{-1}\mu(\hat{\mu}_2(x)-\mu)=\rho^{-1}\mu(1-\rho x-\kappa_2(x)^{-1}\mu)$, thus equal to $\kappa(x)^{-1}\rho^{-1}\mu(\hat{\mu}(x)-\mu)$. In all three cases, the maximum of $w_r$ on $\hat{C}_g^{\circ\mu}(x)$ is thus equal to $\kappa(x)^{-1}\rho^{-1}\mu(\hat{\mu}(x)-\mu)$. It follows that $\hat{C}_g^{\star\mu}(\x)$ is nonempty if and only if $\kappa(x)^{-1}\rho^{-1}\mu(\hat{\mu}(x)-\mu)\ge\overline{\kappa}(x)^{-1}\rho^{-1}(1-\rho x)\overline{\alpha}^{-1}\mu^2$, which rewrites as: $\mu\le\mu^*(x)$, where $\mu^*(x)$ denotes the maximum growth rate (given $x$) imposed by the ribosome capacity, given by: $\mu^*(x)=\frac{\hat{\mu}(x)\overline{\kappa}(x)\overline{\alpha}}{\hat{\mu}(x)+\overline{\kappa}(x)\overline{\alpha}}<\hat{\mu}(x)$ (note that $\mu^*(x)$ is also equal to $\max(\mu_1^*(x),\mu_2^*(x))$ with $\mu_1^*(x)=\frac{\hat{\mu}_1(x)\overline{\kappa}(x)\overline{\alpha}}{\hat{\mu}_1(x)+\overline{\kappa}(x)\overline{\alpha}}<\hat{\mu}_1(x)$ and $\mu_2^*(x)=\frac{\hat{\mu}_2(x)\overline{\kappa}(x)\overline{\alpha}}{\hat{\mu}_2(x)+\overline{\kappa}(x)\overline{\alpha}}<\hat{\mu}_2(x)$). For $\mu<\mu^*(x)$ (i.e., when the growth rate does not reach its maximum), or $\mu=\mu^*(x)$ and $\kappa_1(x)=\kappa_2(x)$ (i.e., when the growth rate reaches its maximum and the rate laws are identical for both reactions $\xrightarrow{\text{E}_1}$ and $\xrightarrow{\text{E}_2}$, and so $\mu=\mu_1^*(x)=\mu_2^*(x)$), $\hat{C}_g^{\star\mu}(x)$ is a 1\hyp{}dimensional polytope, equal to a segment. In case ii ($\hat{\mu}_2(x)\le\mu<\mu_1^*(x)$), $\hat{C}_g^{\star\mu}(x)=[\hat{e}^1(x,\mu),\hat{e}^{1r}(x,\mu)]$, where $\hat{e}^{1r}(x,\mu)=(1-\lambda_r)\hat{e}^1(x,\mu)+\lambda_r\hat{e}(x,\mu)$ with $\lambda_r$ given by: $\kappa(x)^{-1}\rho^{-1}\mu(\hat{\mu}(x)-\mu)(1-\lambda_r)=\overline{\kappa}(x)^{-1}\rho^{-1}(1-\rho x)\overline{\alpha}^{-1}\mu^2$, that is: $\lambda_r=1-(\overline{\kappa}(x)\overline{\alpha}(\hat{\mu}(x)-\mu))^{-1}\mu\hat{\mu}(x)$ with $\hat{\mu}(x)=\hat{\mu}_1(x)$($0<\lambda_r<1$). $\hat{e}^{1r}(x,\mu)$ is the unique element of $\hat{C}_g^{\star\mu}(x)$ where the ribosome capacity constraint is active. In case iii ($\hat{\mu}_1(x)\le\mu<\mu_2^*(x)$), $\hat{C}_g^{\star\mu}(x)=[\hat{e}^2(x,\mu),\hat{e}^{2r}(x,\mu)]$, where $\hat{e}^{2r}(x,\mu)=(1-\lambda_r)\hat{e}^2(x,\mu)+\lambda_r\hat{e}(x,\mu)$ with $\lambda_r$ as above, but this time with $\hat{\mu}(x)=\hat{\mu}_2(x)$. $\hat{e}^{2r}(x,\mu)$ is the unique element of $\hat{C}_g^{\star\mu}(x)$ where the ribosome capacity constraint is active. In case i, there are the following three possibilities. If $\mu\le\min(\mu_1^*(x),\mu_2^*(x))=\frac{\check{\mu}(x)\overline{\kappa}(x)\overline{\alpha}}{\check{\mu}(x)+\overline{\kappa}(x)\overline{\alpha}}$, where $\check{\mu}(x)=\min(\hat{\mu}_1(x),\hat{\mu}_2(x))=\check{\kappa}(x)(1-\rho x)$ with $\check{\kappa}(x)=\min(\kappa_1(x),\kappa_2(x))$, then $\hat{C}_g^{\star\mu}(x)=\hat{C}_g^{\circ\mu}(x)=[\hat{e}^1(x,\mu),\hat{e}^2(x,\mu)]$. In particular, if $\kappa_1(x)=\kappa_2(x)$ (and thus $\mu_1^*(x)=\mu_2^*(x)$), $w_r$ is then constant on $\hat{C}_g^{\star\mu}(x)$ and $\mu$ can reach its maximum in this case, if $\mu=\mu_1^*(x)=\mu_2^*(x)$, which corresponds to the ribosome capacity constraint being satisfied on the entire $\hat{C}_g^{\star{\mu^*(x)}}(x)$ (in the other cases, the ribosome capacity constraint is active only at $\hat{e}^1(x,\mu)$ if $\mu=\mu^*_1(x)<\mu^*_2(x)$, at $\hat{e}^2(x,\mu)$ if $\mu=\mu^*_2(x)<\mu^*_1(x)$ and nowhere if $\mu<\min(\mu_1^*(x),\mu_2^*(x))$). If $\mu_2^*(x)<\mu<\mu_1^*(x)$ and $\mu<\hat{\mu}_2(x)$, $\hat{C}_g^{\star\mu}(x)=[\hat{e}^1(x,\mu),\hat{e}^{12r}(x,\mu)]$, where $\hat{e}^{12r}(x,\mu)=(1-\lambda_r)\hat{e}^1(x,\mu)+\lambda_r\hat{e}^2(x,\mu)$ with $\lambda_r$ given by: $\kappa(x)^{-1}\rho^{-1}\mu(\hat{\mu}(x)-\mu)(1-\lambda_r)+\check{\kappa}(x)^{-1}\rho^{-1}\mu(\check{\mu}(x)-\mu)\lambda_r=\overline{\kappa}(x)^{-1}\rho^{-1}(1-\rho x)\overline{\alpha}^{-1}\mu^2$, that is $\lambda_r=(\kappa(x)-\check{\kappa}(x))^{-1}\check{\kappa}(x)(\hat{\mu}(x)(\mu^{-1}-\overline{\kappa}(x)^{-1}\overline{\alpha}^{-1})-1)$, with $\kappa(x)=\kappa_1(x),\check{\kappa}(x)=\kappa_2(x),\hat{\mu}(x)=\hat{\mu}_1(x)$ ($0<\lambda'_r<1$). $\hat{e}^{12r}(x,\mu)$ is the unique element of $\hat{C}_g^{\star\mu}(x)$ where the ribosome capacity constraint is active. If $\mu_1^*(x)<\mu<\mu_2^*(x)$ and $\mu<\hat{\mu}_1(x)$, $\hat{C}_g^{\star\mu}(x)=[\hat{e}^2(x,\mu),\hat{e}^{21r}(x,\mu)]$, where $\hat{e}^{21r}(x,\mu)=(1-\lambda_r)\hat{e}^2(x,\mu)+\lambda_r\hat{e}^1(x,\mu)$ with $\lambda_r$ as above, but this time with $\kappa(x)=\kappa_2(x),\check{\kappa}(x)=\kappa_1(x),\hat{\mu}(x)=\hat{\mu}_2(x)$. $\hat{e}^{21r}(x,\mu)$ is the unique element of $\hat{C}_g^{\star\mu}(x)$ where the ribosome capacity constraint is active. For $\mu=\mu^*(x)$, i.e., when the growth rate reaches its maximum, with $\kappa_1(x)\neq\kappa_2(x)$ (and thus $\mu_1^*(x)\neq\mu_2^*(x)$), $\hat{C}_g^{\star\mu}(x)$ is degenerate of dimension $0$, reduced to one element, at which the ribosome capacity constraint is active. In case ii ($\hat{\mu}_2(x)\le\mu=\mu^*_1(x)$), both endpoints $\hat{e}^1(x,\mu)$ and $\hat{e}^{1r}(x,\mu)$ merge ($\lambda_r=0$), and $\hat{C}_g^{\star\mu}(x)=\{\hat{e}^1(x,\mu)\}$. In case iii ($\hat{\mu}_1(x)\le\mu=\mu^*_2(x)$), the two endpoints $\hat{e}^2(x,\mu)$ and $\hat{e}^{2r}(x,\mu)$ merge ($\lambda_r=0$), and $\hat{C}_g^{\star\mu}(x)=\{\hat{e}^2(x,\mu)\}$. In case i, either $\mu_2^*(x)<\mu=\mu_1^*(x)<\hat{\mu}_2(x)$ and both endpoints $\hat{e}^1(x,\mu)$ and $\hat{e}^{12r}(x,\mu)$ merge ($\lambda_r=0$) and $\hat{C}_g^{\star\mu}(x)=\{\hat{e}^1(x,\mu)\}$, or $\mu_1^*(x)<\mu=\mu_2^*(x)<\hat{\mu}_1(x)$ and both endpoints $\hat{e}^2(x,\mu)$ and $\hat{e}^{21r}(x,\mu)$ merge ($\lambda_r=0$) and $\hat{C}_g^{\star\mu}(x)=\{\hat{e}^2(x,\mu)\}$. In total, when the growth rate $\mu$ reaches its maximum $\mu^*(x)$ imposed by the ribosome capacity for given $x$, the solution space $\hat{C}_g^{\star{\mu^*(x)}}(x)$ is either equal to the segment $[\hat{e}^1(x,\mu^*(x)),\hat{e}^2(x,\mu^*(x))]$ if $\kappa_1(x)=\kappa_2(x)$, or to the unique element $\{\hat{e}^1(x,\mu^*(x))\}$ if $\kappa_1(x)>\kappa_2(x)$, or $\{\hat{e}^2(x,\mu^*(x))\}$ if $\kappa_2(x)>\kappa_1(x)$, and the ribosome capacity constraint is active on $\hat{C}_g^{\star{\mu^*(x)}}(x)$. The maximum growth rate is reached for a (not necessarily unique) certain $x^*, 0\le x^*<\rho^{-1}$ (because $\mu^*(x)\rightarrow 0$ when $x\rightarrow\rho^{-1}$). It is then given by $\mu^*=\mu^*(x^*)$, and the corresponding solution space $\hat{C}_g^{\star{\mu^*}}(x^*)$ is equal to the segment $[\hat{e}^{1*},\hat{e}^{2*}]$ if $\kappa_1(x)=\kappa_2(x)$, and to the unique element $\{\hat{e}^{1*}\}$ if $\kappa_1(x)>\kappa_2(x)$ or  $\{\hat{e}^{2*}\}$ if $\kappa_2(x)>\kappa_1(x)$   where $\hat{e}^{1*}=\hat{e}^1(x^*,\mu^*)$ and $\hat{e}^{2*}=\hat{e}^2(x^*,\mu^*)$, and the ribosome capacity constraint is active on $\hat{C}_g^{\star{\mu^*}}(x^*)$.

Express now the solutions, for each given $\mu>0$ and $x<\rho^{-1}$, in the space $(\alpha_1,\alpha_2,\alpha_r)$ instead of the space $(v_1,v_2,w_1,w_2,w_r)$. The $1\times 3$ matrix $\A(x,\mu)$~\eqref{matrixAxmu} is given by: $\A(x,\mu)=(\mu^{-1}\begin{pmatrix}1&1\end{pmatrix}$ $\begin{psmallmatrix}\kappa_1(x)&0&0\\0&\kappa_2(x)&0\end{psmallmatrix}-\begin{pmatrix}1&1&1\end{pmatrix}-(1-\rho x)^{-1}\rho x\begin{pmatrix}1&1&1\end{pmatrix})\overline{\kappa}(x)\begin{psmallmatrix}1&0&0\\0&1&0\\0&0&1\end{psmallmatrix}=\overline{\kappa}(x)(\mu^{-1}\kappa_1(x)-(1-\rho x)^{-1}\quad$ $\mu^{-1}\kappa_2(x)-(1-\rho x)^{-1}\quad -(1-\rho x)^{-1})$. The solution space in the space of the $\alpha$'s is thus given by: $\overline{C}(x,\mu)=\{(\alpha_1,\alpha_2,\alpha_r)\in\R_+^3\mid(\mu^{-1}\kappa_1(x)-(1-\rho x)^{-1})\alpha_1+(\mu^{-1}\kappa_2(x)-(1-\rho x)^{-1})\alpha_2 -(1-\rho x)^{-1}\alpha_r=0,\overline{\kappa}(x)\alpha_r=\mu\}=\{(\alpha_1,\alpha_2,\alpha_r)\in\R_+^3\mid(\hat{\mu}_1(x)-\mu)\alpha_1+(\hat{\mu}_2(x)-\mu)\alpha_2=\overline{\kappa}(x)^{-1}\mu^2,\alpha_r=\overline{\kappa}(x)^{-1}\mu\}$. It is nonempty if and only if $\mu<\hat{\mu}(x)$ and is then a 1\hyp{}dimensional polyhedron. In case i, ($\mu<\min(\hat{\mu}_1(x),\hat{\mu}_2(x))$), it is a polytope equal to a segment: $\overline{C}(x,\mu)=[\overline{e}^1(x,\mu),\overline{e}^2(x,\mu)]$, with $\overline{e}^1(x,\mu)=\overline{\kappa}(x)^{-1}\mu\begin{psmallmatrix}(\hat{\mu}_1(x)-\mu)^{-1}\mu\\0\\1\end{psmallmatrix}$ and $\overline{e}^2(x,\mu)=\overline{\kappa}(x)^{-1}\mu\begin{psmallmatrix}0\\(\hat{\mu}_2(x)-\mu)^{-1}\mu\\1\end{psmallmatrix}$. In case ii ($\hat{\mu}_2(x)\le\mu<\hat{\mu}_1(x)$), it is equal to the ray of origin $\overline{e}^1(x,\mu)$ and of direction $\overline{d}^1(x,\mu)= \begin{psmallmatrix}\mu-\hat{\mu}_2(x)\\\hat{\mu}_1(x)-\mu\\0\end{psmallmatrix}$: $\overline{C}(x,\mu)=\{\overline{e}^1(x,\mu)+\lambda'\overline{d}^1(x,\mu)\mid \lambda'\ge 0\}$. In case iii ($\hat{\mu}_1(x)\le\mu<\hat{\mu}_2(x)$), it is equal to the ray of origin $\overline{e}^2(x,\mu)$ and of direction $\overline{d}^2(x,\mu)= \begin{psmallmatrix}\hat{\mu}_2(x)-\mu\\\mu-\hat{\mu}_1(x)\\0\end{psmallmatrix}$: $\overline{C}(x,\mu)=\{\overline{e}^2(x,\mu)+\lambda'\overline{d}^2(x,\mu)\mid \lambda'\ge 0\}$. Its elements are the \gss, and $\overline{e}^1(x,\mu)$ (in cases i and ii) and $\overline{e}^2(x,\mu)$ (in cases i and iii) are the \egss.  The support $\{\text{E}_1,\text{R}\}$ of $\overline{e}^1(x,\mu)$ provides the MAC set of reactions $\overline{\{\rightarrow\!\!\text{E}_1,\rightarrow\!\!\text{R}\}}_{\kappa_1(x)}=\{\xrightarrow{\text{E}_1},\rightarrow\!\!\text{E}_1,\rightarrow\!\!\text{R}\}$ (as $\kappa_1(x)>0$ in cases i and ii) and the support $\{\text{E}_2,\text{R}\}$ of $\overline{e}^2(x,\mu)$ provides the MAC set of reactions $\overline{\{\rightarrow\!\!\text{E}_2,\rightarrow\!\!\text{R}\}}_{\kappa_2(x)}=\{\xrightarrow{\text{E}_2},\rightarrow\!\!\text{E}_2,\rightarrow\!\!\text{R}\}$ (as $\kappa_2(x)>0$ in cases i and iii). There are thus two \egss and two MAC sets of reactions in case i, and a unique \egs and a unique MAC set of reactions in cases ii and iii. All the other \gss have for support $\{\text{E}_1,\text{E}_2,\text{R}\}$, which provides the following, non\hyp{}minimal, other AC sets of reactions: $\overline{\{\rightarrow\!\!\text{E}_1,\rightarrow\!\!\text{E}_2,\rightarrow\!\!\text{R}\}}_{\kappa_1(x),\kappa_2(x)}$, equal to $\{\xrightarrow{\text{E}_1},\rightarrow\!\!\text{E}_1, \rightarrow\!\!\text{E}_2,\rightarrow\!\!\text{R}\}$ if $\kappa_2(x)=0$ (case ii only), to $\{\xrightarrow{\text{E}_2},\rightarrow\!\!\text{E}_1, \rightarrow\!\!\text{E}_2,\rightarrow\!\!\text{R}\}$ if $\kappa_1(x)=0$ (case iii only), and to $\{\xrightarrow{\text{E}_1}, \xrightarrow{\text{E}_2},\rightarrow\!\!\text{E}_1, \rightarrow\!\!\text{E}_2,\rightarrow\!\!\text{R}\}$ if $\kappa_1(x),\kappa_2(x)>0$ (cases i, ii, iii). The one\hyp{}to\hyp{}one mapping from $\hat{C}_g^{\circ\mu}(x)$ onto $\overline{C}(x,\mu)$ is given by: $\alpha_1(w_1,w_2,w_r)=\overline{\kappa}(x)^{-1}\mu w_1 w_r^{-1},\alpha_2(w_1,w_2,w_r)=\overline{\kappa}(x)^{-1}\mu w_2 w_r^{-1}, \alpha_r=\overline{\kappa}(x)^{-1}\mu$, and its inverse mapping by: $w_1(\alpha_1,\alpha_2,\alpha_r)=\rho^{-1}(1-\rho x)\mu\alpha_1(\alpha_1+\alpha_2+\alpha_r)^{-1}, w_2(\alpha_1,\alpha_2,\alpha_r)=\rho^{-1}(1-\rho x)\mu\alpha_2(\alpha_1+\alpha_2+\alpha_r)^{-1},w_r(\alpha_1,\alpha_2,\alpha_r)$ $=\rho^{-1}(1-\rho x)\mu\alpha_r(\alpha_1+\alpha_2+\alpha_r)^{-1}$, and $v_1=\mu^{-1}\kappa_1(x)w_1,v_2=\mu^{-1}\kappa_2(x)w_2$. It maps $\hat{e}^1(x,\mu)$ onto $\overline{e}^1(x,\mu)$ in cases i and ii, and $\hat{e}^2(x,\mu)$ onto $\overline{e}^2(x,\mu)$ in cases i and iii. More generally, in case i, it maps the vector $(1-\lambda)\hat{e}^1(x,\mu)+\lambda\hat{e}^2(x,\mu)$ with $0\le\lambda\le 1$ in $\hat{C}_g^{\circ\mu}(x)$ onto the vector $(1-\lambda')\overline{e}^1(x,\mu)+\lambda'\overline{e}^2(x,\mu)$ with $0\le\lambda'\le 1$ in $\overline{C}(x,\mu)$ with $\lambda'$ given by: $\lambda'=\lambda\hat{\mu}_1(x)(\hat{\mu}_2(x)-\mu)(\lambda\hat{\mu}_1(x)(\hat{\mu}_2(x)-\mu)+(1-\lambda)\hat{\mu}_2(x)(\hat{\mu}_1(x)-\mu))^{-1}$ ($\lambda'=0$ for $\lambda=0$ and $\lambda'=1$ for $\lambda=1$); in case ii, it maps the vector $(1-\lambda)\hat{e}^1(x,\mu)+\lambda\hat{e}(x,\mu)$ with $0\le\lambda<1$ in $\hat{C}_g^{\circ\mu}(x)$ onto the vector $\overline{e}^1(x,\mu)+\lambda'\overline{d}^1(x,\mu)$ with $\lambda'\ge 0$ in $\overline{C}(x,\mu)$ with $\lambda'$ given by: $\lambda'=(1-\lambda)^{-1}\lambda\kappa_1(x)\mu(\overline{\kappa}(x)(\kappa_1(x)-\kappa_2(x))(\hat{\mu}_1(x)-\mu))^{-1}$ ($\lambda'=0$ for $\lambda=0$ and $\lambda'\rightarrow +\infty$ for $\lambda\rightarrow 1$); in case iii, it maps the vector $(1-\lambda)\hat{e}^2(x,\mu)+\lambda\hat{e}(x,\mu)$ with $0\le\lambda<1$ in $\hat{C}_g^{\circ\mu}(x)$ onto the vector $\overline{e}^2(x,\mu)+\lambda'\overline{d}^2(x,\mu)$ with $\lambda'\ge 0$ in $\overline{C}(x,\mu)$ with $\lambda'$ given by: $\lambda'=(1-\lambda)^{-1}\lambda\kappa_2(x)\mu(\overline{\kappa}(x)(\kappa_2(x)-\kappa_1(x))(\hat{\mu}_2(x)-\mu))^{-1}$ ($\lambda'=0$ for $\lambda=0$ and $\lambda'\rightarrow +\infty$ for $\lambda\rightarrow 1$). The previous decomposition of any solution vector in $\hat{C}_g^{\circ\mu}(x)$ on the eight \egms $ue_i,1\le i\le 8$, can be rewritten, for a vector corresponding to $\alpha_1,\alpha_2,\alpha_r$ by the mapping above and once scaled by $(\overline{\kappa}(x)c_r)^{-1}$ and thus dimensionless, as: $\overline{\kappa}(x)^{-1}c_r^{-1}\begin{psmallmatrix}v_1\\v_2\\w_1\\w_2\\w_r\end{psmallmatrix}=\overline{\kappa}(x)^{-1}\mu w_r^{-1}\begin{psmallmatrix}v_1\\v_2\\w_1\\w_2\\w_r\end{psmallmatrix}=\begin{psmallmatrix}\mu^{-1}\kappa_1(x)\alpha_1\\\mu^{-1}\kappa_2(x)\alpha_2\\\alpha_1\\\alpha_2\\\alpha_r\end{psmallmatrix}=(\mu^{-1}\kappa_1(x)\alpha_1-(\lambda_1\alpha_1+\lambda_2\alpha_2+\lambda_r\alpha_r))e^1+(\mu^{-1}\kappa_2(x)\alpha_2-((1-\lambda_1)\alpha_1+(1-\lambda_2)\alpha_2+(1-\lambda_r)\alpha_r))e^2+\lambda_1\alpha_1 e^3+\lambda_2\alpha_2e^4+\lambda_r\alpha_r e^5 +(1-\lambda_1)\alpha_1 e^6+(1-\lambda_2)\alpha_2e^7+(1-\lambda_r)\alpha_r e^8$, where $\lambda_1,\lambda_2,\lambda_r$ can be chosen arbitrarily satisfying $0\le\lambda_1,\lambda_2,\lambda_r\le 1$ and $\lambda_1\alpha_1+\lambda_2\alpha_2+\lambda_r\alpha_r\le\mu^{-1}\kappa_1(x)\alpha_1, (1-\lambda_1)\alpha_1+(1-\lambda_2)\alpha_2+(1-\lambda_r)\alpha_r\le\mu^{-1}\kappa_2(x)\alpha_2$ (which is always possible as $\mu^{-1}\kappa_1(x)\alpha_1+\mu^{-1}\kappa_2(x)\alpha_2=(1-\rho x)^{-1}(\alpha_1+\alpha_2+\alpha_3)\ge\alpha_1+\alpha_2+\alpha_3$). For example, one can take $\lambda_1=\lambda_2=\lambda_r=\lambda$ with $0\le\lambda\le 1$ and $1-\mu^{-1}\kappa_2(x)(\alpha_1+\alpha_2+\alpha_r)^{-1}\alpha_2\le\lambda\le\mu^{-1}\kappa_1(x)(\alpha_1+\alpha_2+\alpha_r)^{-1}\alpha_1$. The case of $\overline{\kappa}(x)^{-1}c_r^{-1}\hat{e}^1(x,\mu)$ corresponds to $\alpha_2=0$, and the case of $\overline{\kappa}(x)^{-1}c_r^{-1}\hat{e}^2(x,\mu)$ corresponds to $\alpha_1=0$. One verifies that $\begin{psmallmatrix}v_1\\v_2\\w_1\\w_2\\w_r\end{psmallmatrix}=\rho^{-1}(1-\rho x)\begin{psmallmatrix}\kappa_1(x)(1+\alpha_1^{-1}\alpha_2+\alpha_1^{-1}\alpha_r)^{-1}\\\kappa_2(x)(1+\alpha_2^{-1}\alpha_1+\alpha_2^{-1}\alpha_r)^{-1}\\\mu(1+\alpha_1^{-1}\alpha_2+\alpha_1^{-1}\alpha_r)^{-1}\\\mu(1+\alpha_2^{-1}\alpha_1+\alpha_2^{-1}\alpha_r)^{-1}\\\mu(1+\alpha_r^{-1}\alpha_1+\alpha_r^{-1}\alpha_2)^{-1}\end{psmallmatrix}\rightarrow\hat{e}(x,\mu)$ when $\alp\rightarrow +\infty$  along the direction $\overline{d}^1(x,\mu)$ in $\overline{C}(x,\mu)$ in case ii, i.e., when $\alpha_2\rightarrow +\infty$ (and thus $w_r\rightarrow 0$) with $\alpha_2^{-1}\alpha_1\rightarrow (\hat{\mu}_1(x)-\mu)^{-1}(\mu-\hat{\mu}_2(x))$, or when $\alp\rightarrow +\infty$  along the direction $\overline{d}^2(x,\mu)$ in $\overline{C}(x,\mu)$ in case iii, i.e., when $\alpha_1\rightarrow +\infty$ (and thus $w_r\rightarrow 0$) with $\alpha_1^{-1}\alpha_2\rightarrow (\hat{\mu}_2(x)-\mu)^{-1}(\mu-\hat{\mu}_1(x))$.

Let us now add the ribosome capacity constraint, $\alpha_1+\alpha_2+\alpha_r\le\overline{\alpha}$, that defines a tetrahedron in $\R_+^3$. By reasoning in the hyperplane of equation $\alpha_r=\overline{\kappa}(x)^{-1}\mu$, 
comparing the respective positions of the segment $[\overline{e}^1(x,\mu),\overline{e}^2(x,\mu)]$ (in case i), or the rays $\{\overline{e}^1(x,\mu)+\lambda'\overline{d}^1(x,\mu)\mid \lambda'\ge 0\}$ (in case ii) or $\{\overline{e}^2(x,\mu)+\lambda'\overline{d}^2(x,\mu)\mid \lambda'\ge 0\}$ (in case iii), with the triangle of equation $\alpha_1+\alpha_2\le\overline{\alpha}-\overline{\kappa}(x)^{-1}\mu$ (intersection of the tetrahedron with the hyperplane), one obtains that the solution space $\overline{C}^\star(x,\mu)$, intersection of $\overline{C}(x,\mu)$ with this tetrahedron, is nonempty if and only if either the \egs $\overline{e}^1(x,\mu)$, in cases i and ii, or the \egs $\overline{e}^2(x,\mu)$, in cases i and iii, satisfies the ribosome capacity constraint, i.e., either $\overline{\kappa}(x)^{-1}(\hat{\mu}_1(x)-\mu)^{-1}\mu^2+\overline{\kappa}(x)^{-1}\mu\le\overline{\alpha}$, or $\overline{\kappa}(x)^{-1}(\hat{\mu}_2(x)-\mu)^{-1}\mu^2+\overline{\kappa}(x)^{-1}\mu\le\overline{\alpha}$, which rewrites as either $\mu\le\mu^*_1(x)$ or $\mu\le\mu^*_2(x)$, i.e., $\mu\le\mu^*(x)$. For $\mu<\mu^*(x)$ or $\mu=\mu^*(x)$ and $\kappa_1(x)=\kappa_2(x)$ (so $\mu=\mu^*_1(x)=\mu^*_2(x)$), $\overline{C}^\star(x,\mu)$ is a 1\hyp{}dimensional polytope, equal to a segment. In case ii ($\hat{\mu}_2(x)\le\mu<\mu^*_1(x)$), $\overline{C}^\star(x,\mu)=[\overline{e}^1(x,\mu),\overline{e}^{1r}(x,\mu)]$, where $\overline{e}^{1r}(x,\mu)=\overline{e}^1(x,\mu)+\lambda_r'\overline{d}^1(x,\mu)$ with $\lambda_r'$ given by: $\lambda_r'=(\overline{\kappa}(x)(\hat{\mu}(x)-\check{\mu}(x))^{-1}(\overline{\kappa}(x)\overline{\alpha}-(\hat{\mu}(x)-\mu)^{-1}\hat{\mu}(x)\mu)$ with $\hat{\mu}(x)=\hat{\mu}_1(x), \check{\mu}(x)=\hat{\mu}_2(x)$ ($\lambda_r'>0$). $\overline{e}^{1r}(x,\mu)$ is the unique element of $\overline{C}^\star(x,\mu)$ where the ribosome capacity constraint is active. In case iii ($\hat{\mu}_1(x)\le\mu<\mu^*_2(x)$), $\overline{C}^\star(x,\mu)=[\overline{e}^2(x,\mu),\overline{e}^{2r}(x,\mu)]$, where $\overline{e}^{2r}(x,\mu)=\overline{e}^2(x,\mu)+\lambda_r'\overline{d}^2(x,\mu)$ with $\lambda_r'$ as above, but this time with $\hat{\mu}(x)=\hat{\mu}_2(x), \check{\mu}(x)=\hat{\mu}_1(x)$ ($\lambda_r'>0$). $\overline{e}^{2r}(x,\mu)$ is the unique element of $\overline{C}^\star(x,\mu)$ where the ribosome capacity constraint is active. In case i, there are the following three possibilities. If $\mu\le\min(\mu^*_1(x),\mu^*_2(x))$, then $\overline{C}^\star(x,\mu)=\overline{C}(x,\mu)=[\overline{e}^1(x,\mu),\overline{e}^2(x,\mu)]$. In particular, if $\kappa_1(x)=\kappa_2(x)$, $\alpha_1+\alpha_2+\alpha_r$ is then constant on $\overline{C}^\star(x,\mu)$ and $\mu$ can reach its maximum in this case, if $\mu=\mu^*_1(x)=\mu^*_2(x)$, which corresponds to the ribosome capacity constraint being satisfied on the entire $\overline{C}^\star(x,\mu^*(x))$ (in the other cases, the ribosome capacity constraint is active only at $\overline{e}^1(x,\mu)$ if $\mu=\mu^*_1(x)<\mu^*_2(x)$, at $\overline{e}^2(x,\mu)$ if $\mu=\mu^*_2(x)<\mu^*_1(x)$, and nowhere if $\mu<\min(\mu_1^*(x),\mu_2^*(x))$). If $\mu_2^*(x)<\mu<\mu_1^*(x)$ and $\mu<\hat{\mu}_2(x)$, $\overline{C}^\star(x,\mu)=[\overline{e}^1(x,\mu),\overline{e}^{12r}(x,\mu)]$, where $\overline{e}^{12r}(x,\mu)=(1-\lambda'_r)\overline{e}^1(x,\mu)+\lambda_r'\overline{e}^2(x,\mu)$ with $\lambda_r'$ given by: $\lambda'_r=((\hat{\mu}(x)-\check{\mu}(x))\mu^2)^{-1}(\hat{\mu}(x)-\mu)(\check{\mu}(x)-\mu)(\overline{\kappa}(x)\overline{\alpha}-(\hat{\mu}(x)-\mu)^{-1}\hat{\mu}(x)\mu)$ with $\kappa(x)=\kappa_1(x),\check{\kappa}(x)=\kappa_2(x),\hat{\mu}(x)=\hat{\mu}_1(x),\check{\mu}(x)=\hat{\mu}_2(x)$ ($0<\lambda'_r<1$). $\overline{e}^{12r}(x,\mu)$ is the unique element of $\overline{C}^\star(x,\mu)$ where the ribosome capacity constraint is active. If $\mu_1^*(x)<\mu<\mu_2^*(x)$ and $\mu<\hat{\mu}_1(x)$, $\overline{C}^\star(x,\mu)=[\overline{e}^2(x,\mu),\overline{e}^{21r}(x,\mu)]$, where $\overline{e}^{21r}(x,\mu)=(1-\lambda'_r)\overline{e}^2(x,\mu)+\lambda_r'\overline{e}^1(x,\mu)$ with $\lambda_r'$ given as above, but this time with $\kappa(x)=\kappa_2(x),\check{\kappa}(x)=\kappa_1(x),\hat{\mu}(x)=\hat{\mu}_2(x),\check{\mu}(x)=\hat{\mu}_1(x)$ ($0<\lambda'_r<1$). $\overline{e}^{21r}(x,\mu)$ is the unique element of $\overline{C}^\star(x,\mu)$ where the ribosome capacity constraint is active. For $\mu=\mu^*(x)$ and  $\kappa_1(x)\neq\kappa_2(x)$, $\overline{C}^\star(x,\mu)$ is degenerate of dimension $0$, reduced to one element, at which the ribosome capacity constraint is active. In case ii ($\hat{\mu}_2(x)\le\mu=\mu^*_1(x)$), both endpoints $\overline{e}^1(x,\mu)$ and $\overline{e}^{1r}(x,\mu)$ merge ($\lambda'_r=0$), and $\overline{C}^\star(x,\mu)=\{\overline{e}^1(x,\mu)\}$. In case iii ($\hat{\mu}_1(x)\le\mu=\mu^*_2(x)$), both endpoints $\overline{e}^2(x,\mu)$ and $\overline{e}^{2r}(x,\mu)$ merge ($\lambda'_r=0$), and $\overline{C}^\star(x,\mu)=\{\overline{e}^2(x,\mu)\}$. In case i, either $\mu_2^*(x)<\mu=\mu_1^*(x)<\hat{\mu}_2(x)$ and both endpoints $\overline{e}^1(x,\mu)$ and $\overline{e}^{12r}(x,\mu)$ merge ($\lambda'_r=0$) and $\overline{C}^\star(x,\mu)=\{\overline{e}^1(x,\mu)\}$, or $\mu_1^*(x)<\mu=\mu_2^*(x)<\hat{\mu}_1(x)$ and both endpoints $\overline{e}^2(x,\mu)$ and $\overline{e}^{21r}(x,\mu)$ merge ($\lambda'_r=0$) and $\overline{C}^\star(x,\mu)=\{\overline{e}^2(x,\mu)\}$. In total, when the growth rate $\mu$ reaches its maximum $\mu^*(x)$ imposed by the ribosome capacity for given $x$, the solution space $\overline{C}^\star(x,\mu^*(x))$ is either equal to the segment $[\overline{e}^1(x,\mu^*(x)),\overline{e}^2(x,\mu^*(x))]$ if $\kappa_1(x)=\kappa_2(x)$, or to the unique element $\{\overline{e}^1(x,\mu^*(x))\}$ if $\kappa_1(x)>\kappa_2(x)$, or $\{\overline{e}^2(x,\mu^*(x))\}$ if $\kappa_2(x)>\kappa_1(x)$, and the ribosome capacity constraint is active on $\overline{C}^\star(x,\mu^*(x))$. The solution space $\overline{C}^\star(x^*,\mu^*)$ corresponding to the maximum growth rate $\mu^*=\mu^*(x^*)$ is equal to the segment $[\overline{e}^{1*},\overline{e}^{2*}]$ if $\kappa_1(x)=\kappa_2(x)$, and to the unique element $\{\overline{e}^{1*}\}$ if $\kappa_1(x)>\kappa_2(x)$ or  $\{\overline{e}^{2*}\}$ if $\kappa_2(x)>\kappa_1(x)$, where $\overline{e}^{1*}=\overline{e}^1(x^*,\mu^*)$ and $\overline{e}^{2*}=\overline{e}^2(x^*,\mu^*)$, and the ribosome capacity constraint is active on $\overline{C}^\star(x^*,\mu^*)$. In particular, $\mu^*$ is reached by the optimal \egss $\overline{e}^{1*}$ and $\overline{e}^{2*}$, which are nondegenerate and at which the ribosome capacity constraint is thus active. The mapping above defines a one\hyp{}to\hyp{}one mapping from $\hat{C}_g^{\star\mu}(x)$ onto $\overline{C}^\star(x,\mu)$, which, according to the different cases, maps $\hat{e}^1(x,\mu)$ onto $\overline{e}^1(x,\mu)$, $\hat{e}^2(x,\mu)$ onto $\overline{e}^2(x,\mu)$, $\hat{e}^{1r}(x,\mu)$ onto $\overline{e}^{1r}(x,\mu)$, $\hat{e}^{2r}(x,\mu)$ onto $\overline{e}^{2r}(x,\mu)$, $\hat{e}^{12r}(x,\mu)$ onto $\overline{e}^{12r}(x,\mu)$, and $\hat{e}^{21r}(x,\mu)$ onto $\overline{e}^{21r}(x,\mu)$. In particular, it maps the optimal solution space $\hat{C}_g^{\star{\mu^*}}(x^*)$ onto the optimal solution space $\overline{C}^\star(x^*,\mu^*)$ and, more specifically, $\hat{e}^{1*}$ onto $\overline{e}^{1*}$, and $\hat{e}^{2*}$ onto $\overline{e}^{2*}$.

For the sake of completeness, let’s conclude this section by revisiting the results obtained by~\cite{deGroot2020,Muller2021} regarding the dependence of \egss on growth rate and the relation between \egss and \efms, particularly in the simplified case of proportional synthesis.

\subsubsection{Dependence of elementary growth states on growth rate}\label{4.2.7}
Assuming the metabolite concentration vector $\x$ to be fixed, we have seen in subsection \ref{4.2.4}, by using the Implicit Function Theorem, that any nondegenerate \egs $\alp^*$ associated to a growth rate $\mu^*$ can be continuously extended (as a function of $\mu$) in an \egs of the same support in a neighborhood of $\mu^*$, and we are thus interested in determining the dependence of this \egs on growth rate. We already know that the fraction $\alpha_r$ of the ribosome pool allocated to the synthesis of the ribosome scales linearly in $\mu$: $\alpha_r=\kappa^{syn}_r(\x)^{-1}\mu$, and we want to know how the fractions $\alpha_i$ of the ribosome pool allocated to the synthesis of each enzyme $i\in\mathsf{Enz}$ scale in $\mu$. By definition, any \egs $\alp\in\overline{C}(\x,\mu)$ satisfies $\A(\x,\mu)_{B'}\alp_{B'}=\0$, in addition of $\kappa^{syn}_r(\x)\alpha_r=\mu$, where $B'=B\cup\{\mathsf{rib}\}\subseteq\mathsf{Mac}$ is a feasible basis for $\alp$ ($supp(\alp)\subseteq B'$), and thus $\A(\x,\mu)_B$ is an invertible square matrix ($|B|=|\mathsf{Met}|$ after possible suppression of linearly dependent rows indexed by metabolites). From the definition of $\A(\x,\mu)$~\eqref{matrixAxmu} it rewrites as: $\mu^{-1}\St^{met}_B{diag}(\kap^{met}_B(\x)\kap^{syn}_B(\x))\alp_B - \St^{syn}_{B'}diag(\kap^{syn}_{B'}(\x))\alp_{B'}=(1-\mm_x^T\x)^{-1}((\mm_{cB'}\circ\kap^{syn}_{B'}(\x))^T\alp_{B'})\x$, and, after replacing $\alpha_r$ by its value $\kappa^{syn}_r(\x)^{-1}\mu$, as: $(\mu^{-1}\St^{met}_B{diag}(\kap^{met}_B(\x)\kap^{syn}_B(\x)) -\St_B^{syn}diag(\kap^{syn}_B(\x))-(1-\mm_x^T\x)^{-1}\x(\mm_{cB}\circ\kap^{syn}_B(\x))^T)\alp_B=\mu(\St^{syn}_r+\rho_r(1-\mm_x^T\x)^{-1}\x)$. This linear system can be written as: $\C\alp_B=\mu\vd$, where $\C\in\R^{\mathsf{Met}\times B}$ and $\vd\in\R^{\mathsf{Met}}$ are given by $\C=\mu^{-1}\MP-\MQ$ with $\MP=\St^{met}_B{diag}(\kap^{met}_B(\x)\kap^{syn}_B(\x))$, $\MQ=\St_B^{syn}diag(\kap^{syn}_B(\x))+(1-\mm_x^T\x)^{-1}\x(\mm_{cB}\circ\kap^{syn}_B(\x))^T$, and $\vd=\St^{syn}_r+(1-\mm_x^T\x)^{-1}\rho_r\x$ being constant, i.e., independent of $\mu$. We get, for $i\in B$, $\alp_i=|\C|^{-1}\sum_{j\in\mathsf{Met}}(-1)^{i+j}|\C^{ji}|\mu\vd_j$, where $|\C|$ is the determinant of $\C$, and $|\C^{ij}|$ the $(i,j)$ minor of $\C$, i.e., the determinant of the submatrix $\C^{ij}$ obtained by deleting the $i$\hyp{}th row and $j$\hyp{}th column of $\C$. As each entry of $\C$ is a polynomial of degree $1$ in $\mu^{-1}$, it results that $|\C|$ is a polynomial of degree $m$ in $\mu^{-1}$ (by noting $m=|B|=|\mathsf{Met}|$). In the same way, each $|\C^{ij}|$ is a polynomial of degree $m-1$ in $\mu^{-1}$. In consequence, each $\alp_i$ is the product of $\mu^2$ by a rational fraction in $\mu$ obtained as the quotient of a polynomial of degree $m-1$ in $\mu$ by a polynomial of degree $m$ in $\mu$: 
\begin{equation}\label{egs-mu}
\alp_i=\mu^2\frac{\sum_{j=0}^{m-1}\beta_{ij}(\x)\mu^j}{\sum_{j=0}^{m}\gamma_j(\x)\mu^j}. 
\end{equation}
This means that the fraction of the ribosome pool allocated to the synthesis of each enzyme in any nondegenerate \egs scales non\hyp{}linearly in $\mu$ in the continuous extension of the \egs in the neighborhood of its growth rate.

A more precise dependency in terms of $\mu$ can be obtained if we assume proportional synthesis, i.e., that the reaction vectors of the synthesis reactions for enzymes and the ribosome, i.e., the columns of the matrix  $\St^{syn}$, are proportional. This means that the proportions of metabolite precursors are identical for the synthesis of each enzyme or the ribosome (the proportionality factors are equal to the ratios of the molar masses of the different enzymes or the ribosome). Or, equivalently, that the relative precursor $i$ (for each enzyme or the ribosome) consumption rates $(\St^{syn}\w)_i$ are proportional. This means that we assume that the matrix $\St^{syn}$ writes as: $\St^{syn}=\rho_r^{-1}\St^{syn}_r\mm_c^T$. In the expression of $\C$ above, matrix $\MQ$ then rewrites as: $\MQ=\rho_r^{-1}\St^{syn}_r\mm_{cB}^T diag(\kap^{syn}_B(\x))+(1-\mm_x^T\x)^{-1}\x(\mm_{cB}\circ\kap^{syn}_B(\x))^T=(\St^{syn}_r+(1-\mm_x^T\x)^{-1}\rho_r\x)\rho_r^{-1}(\mm_{cB}\circ\kap^{syn}_B(\x))^T=\vd\e_B^T$, where $\e=\rho_r^{-1}(\mm_{cB'}\circ\kap^{syn}_{B'}(\x))\in\R^{B'}$ and $\e_B\in\R^B$ (note that $\e_r=\mu\alpha_r^{-1}$). This means we have the decomposition $\MQ=\vd\e_B^T$, thus $\C=\mu^{-1}\MP-\vd\e_B^T$. Let us show, by recurrence on $m$, that, in this particular case, $|\C|$ is the sum of two monomials of degree $m$ and $m-1$ in $\mu^{-1}$. For $m=2$, the constant term in $|\C|$ is equal to $|\vd\e_B^T|=0$. Assume the property is true for $m-1$, and show it holds for $m$. Developing the determinant of $\C$ with respect for example to the first line gives: $|\C|=\sum_{j=1}^m(-1)^{1+j}(\mu^{-1}\MP_{1j}-\vd_1\e_j)|\C^{1j}|$, which, by the recurrence assumption, is equal to $\sum_{j=1}^m(-1)^{1+j}(\mu^{-1}\MP_{1j}-\vd_1\e_j)(\mu^{-(m-1)}a_j+\mu^{-(m-2)}b_j)$, thus to a sum of monomials of degree $m, m-1$, and $m-2$ in $\mu^{-1}$. Let us show that the monomial of degree $m-2$ is null. This monomial is obtained as the sum, for all permutations $\sigma\in\mathfrak{S}_m$ of $\{1,2,\ldots,m\}$ and all $k,l$ such that $1\le k<l\le m$, of terms $(-1)^{\iota(\sigma)}\mu^{-(m-2)}(\prod_{1\le i\le m, i\neq k,l}\MP_{i\sigma(i)})\vd_k\e_{\sigma(k)}\vd_l\e_{\sigma(l)}$, where $\iota(\sigma)$ is the number of inversions in $\sigma$. Grouping together two by two the terms corresponding to permutations $\sigma$ and $\sigma\circ inv(k,l)$ provides $(-1)^{\iota(\sigma)}\mu^{-(m-2)}(\prod_{1\le i\le m, i\neq k,l}\MP_{i\sigma(i)})(\vd_k\e_{\sigma(k)}\vd_l\e_{\sigma(l)}-\vd_k\e_{\sigma(l)}\vd_l\e_{\sigma(k)})=0$. We have $\alp_i=\mu|\C|^{-1}\sum_{j\in\mathsf{Met}}(-1)^{i+j}|\C^{ji}|\vd_j$, so let us examine the term $N_i=\sum_{j\in\mathsf{Met}}(-1)^{i+j}|\C^{ji}|\vd_j$. From the result above, $|\C^{ji}|$ is equal to a sum of two monomials of degree $m-1$ and $m-2$ in $\mu^{-1}$, so is $N_i$. Let us prove that the monomial of degree $m-2$ is null. We have $N_i=|\C||_i\vd|$, where the matrix $\C||_i\vd$ is obtained from the matrix $\C$ by replacing its $i$-th column by the vector $\vd$. The monomial of degree $m-2$ in $\mu^{-1}$ in $N_i$ is obtained as the sum, for all permutations $\sigma\in\mathfrak{S}_m$, and all $k$ such that $1\le k\le m, k\neq i$, of terms $(-1)^{\iota(\sigma)}\mu^{-(m-2)}(\prod_{1\le j\le m, j\neq i,k}\MP_{\sigma(j)j})\vd_{\sigma(i)}\vd_{\sigma(k)}\e_k$. Grouping together two by two the terms corresponding to permutations $\sigma$ and $\sigma\circ inv(i,k)$ provides $(-1)^{\iota(\sigma)}\mu^{-(m-2)}(\prod_{1\le j\le m, j\neq i,k}\MP_{\sigma(j)j})\e_k(\vd_{\sigma(i)}\vd_{\sigma(k)}-\vd_{\sigma(k)}\vd_{\sigma(i)})=0$. In total, $\alp_i=\mu|\C|^{-1}N_i$ is thus the quotient of a monomial of degree $m-2$ in $\mu^{-1}$ by a sum (independent on $i$) of two monomials of degree $m$ and $m-1$ in $\mu^{-1}$, so the quotient of a monomial of degree $2$ in $\mu$ by a polynomial (independent on $i$) of degree $1$ in $\mu$: 
\begin{equation}\label{egs-mu-ps}
\alp_i=\frac{\lambda_i(\x)\mu^2}{\mu_{ub}(\x)-\mu}, 
\end{equation}
so scaling non\hyp{}linearly in $\mu$ at fixed metabolite concentration $\x$. Replacing $\alp_B$ by this expression in the equation $(\mu^{-1}\MP-\vd\e_B^T)\alp_B=\mu\vd$ shows that $\mu_{ub}(\x)$ and the $\lambda_i(\x)$'s are the solutions of the linear system of size $|B'|=|\mathsf{Met}|+1$ given by: $\MP\vl-\vd\mu_{ub}=0, \e_B^T\vl=1$. We will show, following the proof in~\cite{Muller2021}, that $\mu_{ub}(\x)$ is positive, greater than $\mu$, i.e., $\mu_{ub}(\x)$ is an upper bound for $\mu$ (and thus the $\lambda_i(\x)$'s are nonnegative), and $\alp_i$ is an increasing function of the growth rate. Note that the $\mu$\hyp{}dependent part of $\alp_i$ is equal for all involved reactions $i$ synthesizing the enzymes, which shows that $\alp_B$ changes proportionally when the growth rate changes at fixed metabolite concentrations: if $\mu$ is multiplied by $\gamma>0$, i.e., $\mu=\gamma\mu^*$ in a neighborhood of $\mu^*$, then $\alp_B$ is multiplied by $\beta$, $\alp_B=\beta\alp_B^*$, with $\beta=\frac{(1-\frac{\mu^*}{\mu_{ub}})\gamma^2}{1-\frac{\mu^*}{\mu_{ub}}\gamma}$. The equation $(\mu^{-1}\MP-\vd\e_B^T)\alp_B=\mu\vd$ can be rewritten as: $\mu^{-1}\MP\alp_B=\vd\e_B^T\alp_B+\mu\vd=\e^T\alp\vd$. Consider how each hand side scales when $\mu$ varies in a neighborhood of $\mu^*$ according to $\mu=\gamma\mu^*$. We have $\mu^{-1}\MP\alp_B=\gamma^{-1}\beta\mu^{*-1}\MP\alp^*_B$. Introduce $\epsilon^*=(\mm_{cB}\circ\kap^{syn}_{B}(\x))^T\alp_B^*((\mm_{cB'}\circ\kap^{syn}_{B'}(\x))^T\alp^*)^{-1}$, so $0<\epsilon^*<1$ and $1-\epsilon^*=\rho_r\kappa_r^{syn}(\x)\alpha_r^*((\mm_{cB'}\circ\kap^{syn}_{B'}(\x))^T\alp^*)^{-1}$. We have $\e^T\alp=\rho_r^{-1}(\mm_{cB'}\circ\kap^{syn}_{B'}(\x))^T\alp=\rho_r^{-1}(\mm_{cB}\circ\kap^{syn}_{B}(\x))^T\alp_B+\kappa^{syn}_r(\x)\alpha_r=\beta\rho_r^{-1}(\mm_{cB}\circ\kap^{syn}_{B}(\x))^T\alp_B^*+\gamma\kappa^{syn}_r(\x)\alpha_r^*=(\beta\epsilon^*+\gamma(1-\epsilon^*))\rho_r^{-1}(\mm_{cB'}\circ\kap^{syn}_{B'}(\x))^T\alp^*=(\beta\epsilon^*+\gamma(1-\epsilon^*))\e^T\alp^*$. It follows that $\gamma^{-1}\beta=\beta\epsilon^*+\gamma(1-\epsilon^*)$, thus $\beta=\frac{(1-\epsilon^*)\gamma^2}{1-\epsilon^*\gamma}$, which means that $\frac{\mu^*}{\mu_{ub}}=\epsilon^*$, and so $\mu_{ub}>\mu^*>0$,  and, in the expression of $\alp_i$, $\mu_{ub}(\x)$ is positive and is an upper bound for $\mu$ at fixed $\x$, and $\lambda_i(\x)$ is nonnegative. 

Examine now how the aggregated enzyme mass fractions scale when $\mu$ varies. From \eqref{steadysynsf} and \eqref{tralpvw}, we have 
$\vc = (1-\mm_x^T\x)((\mm_c\circ\kap^{syn}(\x))^T\alp)^{-1}\kap^{syn}(\x)\circ\alp$. So, $\mm_{cB}^T\vc_B^*(\mm_{cB'}^T\vc_{B'}^*)^{-1}=(\mm_{cB}\circ\kap^{syn}_{B}(\x))^T\alp_B^*((\mm_{cB'}\circ\kap^{syn}_{B'}(\x))^T\alp^*)^{-1}=\epsilon^*$. And $\vc_B=(1-\mm_x^T\x)((\mm_{cB'}\circ\kap_{B'}^{syn}(\x))^T\alp)^{-1}\kap_B^{syn}(\x)\circ\alp_B=\beta(\beta\epsilon^*+\gamma(1-\epsilon^*))^{-1}(1-\mm_x^T\x)((\mm_{cB'}\circ\kap_{B'}^{syn}(\x))^T\alp^*)^{-1}\kap_B^{syn}(\x)\circ\alp^*_B=\gamma\vc^*_B$. It follows $\mm_{cB}^T\vc_B=\gamma\mm_{cB}^T\vc_B^*=\gamma\epsilon^*\mm_{cB'}^T\vc_{B'}^*$ and, as $\mm_{cB'}^T\vc_{B'}^*=\mm_c^T\vc^*=1-\mm_x^T\x$, we obtain (by noting that $\mm_{cE}^T\vc_E=\mm_{cB}^T\vc_B$, and then by complementing to $1-\mm_x^T\x$): 
\begin{equation}\label{aemf-mu}
\mm_{cE}^T\vc_E=(1-\mm_x^T\x)\frac{\mu}{\mu_{ub}(\x)} \quad\quad\quad  \rho_r c_r=(1-\mm_x^T\x)(1-\frac{\mu}{\mu_{ub}(\x)}). 
\end{equation}
This shows that both the aggregated enzyme mass fractions and the ribosome mass fraction scale linearly with the growth rate, $\x$ being fixed. The results of this subsection in the case of proportional synthesis are given in \cite{deGroot2020} with an additional, unnecessary assumption, and in \cite{Muller2021}, to which we have borrowed the end of our proof with the introduction of $\epsilon^*$, but where there is no direct proof given here of the expression of $\alp_B$ as a function of $\mu$.

Let us illustrate these results on the three examples of subsection~\ref{examples}, which all verify the property of proportional synthesis, as their $\St^{syn}$ one\hyp{}row matrices entries are equal to $1$. 

In Example $1$, the fraction $\alpha$ of the ribosome pool devoted to the catalysis of $\rightarrow\!\!\text{E}$ is given, for the unique \egs $\overline{e}(x,\mu)$, by: $\alpha=\frac{\mu^2}{\overline{\kappa}(x)(\hat{\mu}(x)-\mu)}$, which is of the form found above with $\lambda(x)=\overline{\kappa}(x)^{-1}$ and $\mu_{ub}(x)=\hat{\mu}(x)$. And we have: $\rho c=\kappa(x)^{-1}\mu=(1-\rho x)\frac{\mu}{\hat{\mu}(x)}$ and $\rho c_r=\kappa(x)^{-1}(\hat{\mu}(x)-\mu)=(1-\rho x)(1-\frac{\mu}{\hat{\mu}(x)})$. 

In Example $2$, the fractions $\alpha_1$ and $\alpha_2$ of the ribosome pool devoted to the catalysis of $\rightarrow\!\!\text{E}_1$ and $\rightarrow\!\!\text{E}_2$, respectively, are given, for the unique \egs $\overline{e}(x,\mu)$, by: $\alpha_1=\frac{\mu^2}{\overline{\kappa}(x)(\hat{\mu}(x)-\mu)}$ and $\alpha_2=0$, which are of the form found above with $\lambda_1(x)=\overline{\kappa}(x)^{-1}$, $\lambda_2(x)=0$ and $\mu_{ub}(x)=\hat{\mu}(x)$. And we have: $\rho c_1+\rho c_2=\rho c_1=\kappa_1(x)^{-1}\mu=(1-\rho x)\frac{\mu}{\hat{\mu}(x)}$ and $\rho c_r=\kappa_1(x)^{-1}(\hat{\mu}(x)-\mu)=(1-\rho x)(1-\frac{\mu}{\hat{\mu}(x)})$. 

In Example $3$, the fractions $\alpha_1$ and $\alpha_2$ of the ribosome pool devoted to the catalysis of $\rightarrow\!\!\text{E}_1$ and $\rightarrow\!\!\text{E}_2$, respectively, are given, for the \egs $\overline{e}^1(x,\mu)$, by: $\alpha_1=\frac{\mu^2}{\overline{\kappa}(x)(\hat{\mu}_1(x)-\mu)}$ and $\alpha_2=0$, which are of the form found above with $\lambda_1(x)=\overline{\kappa}(x)^{-1}$, $\lambda_2(x)=0$, and $\mu_{ub}(x)=\hat{\mu}_1(x)$, and, for the \egs $\overline{e}^2(x,\mu)$, by: $\alpha_1=0$ and $\alpha_2=\frac{\mu^2}{\overline{\kappa}(x)(\hat{\mu}_2(x)-\mu)}$, which are of the same form with $\lambda_1(x)=0$, $\lambda_2(x)=\overline{\kappa}(x)^{-1}$, and $\mu_{ub}(x)=\hat{\mu}_2(x)$. And we have, for $\overline{e}^1(x,\mu)$: $\rho c_1+\rho c_2=\rho c_1=\kappa_1(x)^{-1}\mu=(1-\rho x)\frac{\mu}{\hat{\mu}_1(x)}$ and $\rho c_r=\kappa_1(x)^{-1}(\hat{\mu}_1(x)-\mu)=(1-\rho x)(1-\frac{\mu}{\hat{\mu}_1(x)})$, and, for $\overline{e}^2(x,\mu)$: $\rho c_1+\rho c_2=\rho c_2=\kappa_2(x)^{-1}\mu=(1-\rho x)\frac{\mu}{\hat{\mu}_2(x)}$ and $\rho c_r=\kappa_2(x)^{-1}(\hat{\mu}_2(x)-\mu)=(1-\rho x)(1-\frac{\mu}{\hat{\mu}_2(x)})$.

\subsubsection{Relation between elementary growth states and elementary flux modes}\label{4.2.8}
Given metabolite concentration vector $\x$ and positive growth rate $\mu$, we saw in subsection~\ref{4.2.3} that the growth modes $(\vct,\w)$ solutions of the precise kinetic model, i.e., belonging to $\hat{C}_g^{\circ\mu}(\x)$, are in one\hyp{}to\hyp{}one correspondence with growth states $\alp$, i.e., elements of $\overline{C}(\x,\mu)$, by $\vct=\vct(\alp), \w=\w(\alp)$~(\ref{trxalpvw},\ref{tralpvw}), and that, due to $supp(\w(\alp))=supp(\alp)$, the support\hyp{}minimal growth modes in $\hat{C}_g^{\circ\mu}(\x)$ correspond to \egss (i.e., vertices or support\hyp{}minimal vectors of $\overline{C}(\x,\mu)$) and can be considered as the analog of the \efms of the case $\mu=0$. We want to precise this analogy by approximating the kinetic model by a model relying only on its metabolic reactions (without synthesis reactions), i.e., on $\St^{met}$, to which we add a virtual appropriate biomass reaction $\mathsf{bm}$ with fixed stoichiometry given by a vector $-\mathsf{s^{bm}}$, depending on $\x,\mu$ and $\alp$, i.e., the flux cone model $\overline{C}^{\mathsf{bm}}_f$~\eqref{FCbm}, and study under which conditions $\vct=\vct(\alp)$, i.e., the metabolic rate vector associated to the growth mode, is approximated by an \efm of this flux cone when this growth mode is support\hyp{}minimal, i.e., when $\alp$ is an \egs. 

Let $(\vct,\w)\in\hat{C}_g^{\circ\mu}(\x)$ be the growth mode corresponding to a given growth state $\alp\in\overline{C}(\x,\mu)$, i.e., $\vct=\vct(\alp),\w=\w(\alp)$. The biomass reaction $\mathsf{bm}$, whose rate flow $v_\mathsf{bm}$ is assumed to be proportional to $\mu$, has to consume all precursor metabolites necessary for cell synthesis in approximately the right proportions. As $\w$ is the enzyme/ribosome synthesis flux vector, then $\St^{syn}\w$, which is the flux vector of the metabolites consumed for cell synthesis, is a natural candidate for representing $\mathsf{s^{bm}}$, up to a proportional coefficient. As $\mathsf{s^{bm}}$ has to be dimensionless, we have to introduce a scaling factor having the dimension of the inverse of a rate times a molar mass: it is natural to take $\mu^{-1}$ for the first, as we want to make explicit the proportionality of $v_\mathsf{bm}$ with $\mu$, and let us choose, for example, the molar mass $\rho_r$ of the ribosome for the second. So, we define the stoichiometry vector $-\mathsf{s^{bm}}$ of $\mathsf{bm}$ by: 
\begin{equation}\label{sbm}
\mathsf{s^{bm}}=\frac{\rho_r}{\mu}\St^{syn}\w.    
\end{equation}
Thus, the approximate metabolic model with biomass reaction is given by the s\hyp{}cone:
\begin{equation}
\label{FCbm-egs}
  \overline{C}^{\mathsf{bm}}_f = \{(\vct^1,v_{\mathsf{bm}}) \in \R^{\mathsf{Enz}\cup\{\mathsf{bm}\}} \mid \begin{pmatrix} \St^{met} & -\mathsf{s^{bm}}\end{pmatrix} \begin{pmatrix} \vct^1 \\ v_{\mathsf{bm}}\end{pmatrix} = \0, \vct^1_{\overline{\Irr}} \ge \0, v_{\mathsf{bm}}\ge 0\}.
\end{equation}  
Now, in the complete model of self\hyp{}fabrication, we have: $ \St^{met}\vct - \St^{syn}\w = \mu \x$~\eqref{steadymetsf}, and $\kap^{met}_{\overline{\Irr}}(\x)\ge 0$~\eqref{metirr}, i.e.:
\begin{equation}\label{sf-model}
\begin{pmatrix} \St^{met} & -\mathsf{s^{bm}}\end{pmatrix} \begin{pmatrix} \vct \\ v^*\end{pmatrix} = \mu\x,\quad\vct_{\overline{\Irr}} \ge \0,\quad v^*=\rho_r^{-1}\mu.    
\end{equation}
We see the analogy between the two models, with the correspondence between the biomass rate flow and the growth rate given by $v_\mathsf{bm}=\rho_r^{-1}\mu$: the solution space defined by~\eqref{sf-model} is a polyhedron, the intersection of the hyperplane $v^*=\rho_r^{-1}\mu$ with a polyhedron (actually, the intersection of an affine subspace with a closed orthant) having $\overline{C}^{\mathsf{bm}}_f$ as its recession cone. In particular, under the assumption (made in FBA models) $\St^{met}\vct\approx\St^{syn}\w$, i.e., $\mu\x\ll |\St^{met}\vct|,|\St^{syn}\w|$ (with absolute values taken component\hyp{}wise), we see that the metabolic model equipped with the biomass reaction approximates the kinetic model correctly, with its solutions $\vct^1$ approximating the real solutions $\vct$. But this assumption is not always justified: for example, if a metabolite $i$ is not used by any synthesis reaction, then $(\St^{syn}\w)_i=0$ and thus $(\St^{met}\vct)_i=\mu\x_i$. In consequence, we will not rely on this assumption. To compare an approximate solution $\vct^1$, with $v_\mathsf{bm}=\rho_r^{-1}\mu$, with a solution $\vct$, let us introduce $\vct^2=\vct-\vct^1$. We obtain: $\St^{met}\vct^2=v_\mathsf{bm}\mathsf{s^{bm}}+\mu\x-v_\mathsf{bm}\mathsf{s^{bm}}=\mu\x$. So we can always decompose the metabolic flow rate $\vct$ of the considered growth mode as: 
\begin{equation}\label{appgm}
\vct=\vct^1+\vct^2\text{ with } (\vct^1,\rho_r^{-1}\mu)\in\overline{C}^{\mathsf{bm}}_f\text{ and } \St^{met}\vct^2=\mu\x 
\end{equation}
(recall that $\St^{met}$ is assumed to be full rank, so $\vct^1$ always exists as a solution of $\St^{met}\vct^1=\rho_r^{-1}\mu\mathsf{s^{bm}}$). We see that metabolite flux vectors $\St^{met}\vct^1$ and $\St^{met}\vct^2$ are both proportional to growth rate $\mu$ but, if the contribution of metabolites to dry weight is negligible, i.e., $\mm_x^T \x \ll 1$, then $\vct^2$ can be seen as a perturbation of $\vct^1$: $\mm_x^T\St^{met}\vct^2\ll\mm_x^T\St^{met}\vct^1\sim\mu$.

Assume now that the growth mode $(\vct,\w)$ corresponding to $\alp$ is support\hyp{}minimal in $\hat{C}_g^{\circ\mu}(\x)$, i.e., $\alp$ is an \egs, and examine under which condition we can find an approximation $\vct^1$ of $\vct$ as above such that $(\vct^1,\rho_r^{-1}\mu)$ is also support\hyp{}minimal, i.e., is an \efm of $\overline{C}^{\mathsf{bm}}_f$. Let $B'=B\cup\{\mathsf{rib}\}$, with $B\subseteq\mathsf{Enz}$, be a feasible basis for $\alp$ (unique if $\alp$ is nondegenerate), i.e., $\B(\x,\mu)_{B'}$~\eqref{lp} is a square invertible matrix ($|B|=|\mathsf{Met}|)$. We have $supp(\vct)\subseteq supp(\w_E)=supp(\alp_E)\subseteq B$. As $\overline{C}^{\mathsf{bm}}_f$ is an s\hyp{}cone, a known result (see proof in~\cite{Muller2021}) states that a nonzero vector $(\vct^1,v_\mathsf{bm})$ in $\overline{C}^{\mathsf{bm}}_f$ is support\hyp{}minimal, i.e., is an \efm, if and only if the linear subspace $\{(\vct',v_\mathsf{bm}')\mid\begin{pmatrix} \St^{met} & -\mathsf{s^{bm}}\end{pmatrix} \begin{pmatrix} \vct' \\ v_{\mathsf{bm}}'\end{pmatrix} = \0,supp((\vct',v_\mathsf{bm}'))\subseteq supp((\vct^1,v_\mathsf{bm}))\}$ has dimension one. As $v_\mathsf{bm}=\rho_r^{-1}\mu$ is positive, this is equivalent to Ker $\begin{pmatrix} \St^{met}_{supp(\vct^1)} & -\mathsf{s^{bm}}\end{pmatrix}$ is one\hyp{}dimensional, which is equivalent to Ker $\St^{met}_{supp(\vct^1)}=\{\0\}$, i.e., $\St^{met}_{supp(\vct^1)}$ has rank $|supp(\vct^1|$ ($\le |B|=|\mathsf{Met}|$). Let us thus consider the hypothesis: $\St^{met}_B$ has full rank. As $\St^{met}_B$ is a square matrix, it means that it is invertible, and thus, given $v_\mathsf{bm}=\rho_r^{-1}\mu$, there exists a unique vector $\vct^1_B$ such that $\St^{met}_B\vct^1_B=v_\mathsf{bm}\mathsf{s^{bm}}$, and thus, by extending it to $\vct^1$ by null components outside $B$, a unique vector ($\vct^1,v_\mathsf{bm})$ in $\overline{C}^{\mathsf{bm}}_f$ with $supp(\vct^1)\subseteq B$ (and thus $supp(\vct^2)\subseteq B$ too). $\St^{met}_B$ having rank $|B|$ implies that $\St^{met}_{supp(\vct^1)}$ has rank $|supp(\vct^1)|$, which means, by the result above, that ($\vct^1,v_\mathsf{bm})$ is an \efm of $\overline{C}^{\mathsf{bm}}_f$. Finally, we obtain:
\begin{gather}\label{appegs-efm}
\text{Let }\alp\in\overline{C}(\x,\mu)\text{ \egs with feasible basis }B\cup\{\mathsf{rib}\}\text{, and } \mathsf{s^{bm}}=\frac{\rho_r}{\mu}\St^{syn}\w(\alp)\text{. Then: }\St^{met}_B\text{ full rank }\Rightarrow \nonumber\\
\vct(\alp)=\vct^1+\vct^2\text{ with }(\vct^1,\rho_r^{-1}\mu)\text{ unique \efm of }\overline{C}^{\mathsf{bm}}_f\text{ with }supp(\vct^1)\subseteq B\text{, and } \St^{met}\vct^2=\mu\x. 
\end{gather}
Let us now consider the special case in which we assume proportional synthesis. This means (see subsection~\ref{4.2.7}) that $\St^{syn}=\rho_r^{-1}\St^{syn}_r\mm_c^T$. We obtain thus: $\mathsf{s^{bm}}=\frac{\mm_c^T\w}{\mu}\St^{syn}_r=(\mm_c^T\vc)\St^{syn}_r$ (from \eqref{steadysynsf}), and (from \eqref{drymasssf}):
\begin{equation}\label{sbm-ps}
\mathsf{s^{bm}}=(1-\mm_x^T\x)\St^{syn}_r.
\end{equation}
In this case, the stoichiometry of the biomass reaction is thus a fixed vector, i.e., independent of the growth rate $\mu$, and depending only on $\x$. If the \egs $\alp$ is nondegenerate (i.e., $supp(\alp_E)=B$), we have seen in~\ref{4.2.4} that $\alp$ can be continuously extended as an \egs $\widetilde{\alp}(\mu')$ (with same feasible basis) in terms of the growth rate $\mu'$, in a neighborhood of $\mu$ ($\widetilde{\alp}(\mu)=\alp$), and thus the corresponding metabolic flux values $\vct(\widetilde{\alp}(\mu'))$ are approximated by $\frac{\mu'}{\mu}\vct^1$, i.e., up to the proportional coefficient $\frac{\mu'}{\mu}$, by the same fixed vector $\vct^1$, obtained from the (unique) \efm $(\vct^1,v_\mathsf{bm})$ of $\overline{C}^{\mathsf{bm}}_f$ with support included in $B\cup\{\mathsf{rib}\}$, normalized by $v_\mathsf{bm}=\rho_r^{-1}\mu$.

Note that our proof basically follows the proofs in~\cite{deGroot2020,Muller2021} while fixing some flaws in both: \cite{deGroot2020} makes the incorrect hypothesis that $\begin{pmatrix} \St^{met}_B & -\mathsf{s^{bm}}\end{pmatrix}$, instead of $\St^{met}_B$, has full rank (already noted in~\cite{Muller2021}), and, in the case of proportional synthesis, assumes in addition that $\mathsf{s^{bm}}$ is also independent of $\x$, which cannot happen; \cite{Muller2021} deals only with the case of proportional synthesis, and assumes that $\St^{met}_{supp(\alp_E)}$, instead of $\St^{met}_B$, has full rank (note that $supp(\alp_E)\subset B$ if $\alp$ is degenerate) and claims that this assumption is also necessary to get the approximation of $\vct(\alp)$ by the \efm of $\overline{C}^{\mathsf{bm}}_f$, with an incorrect proof (as it is possible to have $supp(\vct)\subset supp(\alp_E)$).

Let us illustrate these results on the three examples of subsection~\ref{examples}, which verify the property of proportional synthesis. 

In example $1$, we have seen that there is a unique \gs $\overline{e}(x,\mu)$ for $\mu<\hat{\mu}(x)$, which is also an \egs with feasible basis $\{\text{E},\text{R}\}$. We have $\St^{syn}_r=(1)$, and thus the stoichiometry of the biomass reaction of the approximate metabolic model is given by: $\mathsf{s^{bm}}=1-\rho x$ ($\w$ being the synthesis flow rate associated to $\overline{e}(x,\mu)$, we can verify that $\frac{\rho}{\mu}\St^{syn}\w=\frac{\rho}{\mu}\begin{pmatrix}1&1\end{pmatrix}\begin{pmatrix}w\\w_r\end{pmatrix}=\frac{\rho}{\mu}(w+w_r)=1-\rho x$). As $\St^{met}=(1)$, this model is provided by the 1\hyp{}dimensional flux cone: $\overline{C}^{\mathsf{bm}}_f = \{(v^1,v_{\mathsf{bm}}) \in \R^2_+ \mid \begin{pmatrix} 1 & -(1-\rho x)\end{pmatrix}$ $\begin{pmatrix} v^1 \\ v_{\mathsf{bm}}\end{pmatrix} = \0\}$, reduced to the unique ray (\efm) of equation $v^1=(1-\rho x)v_{\mathsf{bm}}$. Once normalized by $v_{\mathsf{bm}}=\rho^{-1}\mu$, we have thus $v^1=\rho^{-1}\mu(1-\rho x)$. We have seen that the metabolic flow rate associated with $\overline{e}(x,\mu)$ is given by $v=\rho^{-1}\mu$, and thus we verify that the complete kinetic model satisfies: $\begin{pmatrix} 1 & -(1-\rho x)\end{pmatrix}\begin{pmatrix} v \\ v^*\end{pmatrix}=\mu x$ with $v^*=\rho^{-1}\mu$. We have $B=\{\text{E}\}$, and $\St^{met}_B=(1)$ has full rank one. Finally, we get the decomposition $v=\rho^{-1}\mu=v^1+v^2$ with $v^1=\rho^{-1}\mu(1-\rho x)$ and $v^2=\mu x$, and $(v^1,\rho^{-1}\mu)$ \efm of $\overline{C}^{\mathsf{bm}}_f$. We have: $\rho v^2\ll\rho v^1\approx\mu$ if $\rho x\ll 1$.

In example $2$, we have seen that \gss $\alp$ are given, for $\mu<\hat{\mu}(x)$, by the 1\hyp{}dimensional polyhedron $\overline{C}(x,\mu)=\{\overline{e}(x,\mu)+\lambda'\overline{d}(x,\mu)\mid \lambda'\ge 0\}$, and $\overline{e}(x,\mu)$ is the unique \egs, with feasible basis $\{\text{E}_1,\text{R}\}$. We have $\St^{syn}_r=(1)$, and thus the stoichiometry of the biomass reaction of the approximate metabolic model is given by: $\mathsf{s^{bm}}=1-\rho x$ ($\w$ being the synthesis flow rate associated to $\alp$, we can verify that $\frac{\rho}{\mu}\St^{syn}\w=\frac{\rho}{\mu}\begin{pmatrix}1&1&1\end{pmatrix}\begin{pmatrix}w_1\\w_2\\w_r\end{pmatrix}=\frac{\rho}{\mu}(w_1+w_2+w_r)=1-\rho x$). As $\St^{met}=\begin{pmatrix}1&-1\end{pmatrix}$, this model is provided by the 2\hyp{}dimensional flux cone: $\overline{C}^{\mathsf{bm}}_f = \{(v^1_1,v^1_2,v_{\mathsf{bm}}) \in \R^3_+ \mid \begin{pmatrix} 1 & -1 & -(1-\rho x)\end{pmatrix}$ $\begin{pmatrix} v^1_1\\v^1_2 \\ v_{\mathsf{bm}}\end{pmatrix} = \0\}$, of equation $v^1_1-v^1_2=(1-\rho x)v_{\mathsf{bm}}$, with two \efms generated by $\begin{pmatrix}1-\rho x\\0\\1\end{pmatrix}$ and $\begin{pmatrix}1\\1\\0\end{pmatrix}$, respectively. We have seen that the metabolic flow rate $\vct$ associated with $\alp$ satisfies $v_1-v_2=\rho^{-1}\mu$, and thus we verify that the complete kinetic model satisfies: $\begin{pmatrix} 1&-1 & -(1-\rho x)\end{pmatrix}\begin{pmatrix} v_1\\v_2 \\ v^*\end{pmatrix}=\mu x$ with $v^*=\rho^{-1}\mu$. Associated to the \egs $\overline{e}(x,\mu)$, we have $B=\{\text{E}_1\}$, and $\St^{met}_B=(1)$ has full rank one. Finally, we get the following decomposition of the metabolic flow rate $\vct=\rho^{-1}\mu\begin{pmatrix}1\\0\end{pmatrix}$ associated to $\overline{e}(x,\mu)$:  $\vct=\vct^1+\vct^2$ with $\vct^1=\rho^{-1}\mu\begin{pmatrix}1-\rho x\\0\end{pmatrix}$ and $\vct^2=\mu x \begin{pmatrix}1\\0\end{pmatrix}$, and $(\vct^1,\rho^{-1}\mu)=\rho^{-1}\mu\begin{pmatrix}1-\rho x\\0\\1\end{pmatrix}$ is the unique \efm of $\overline{C}^{\mathsf{bm}}_f$ with $supp(\vct^1)\subseteq B$, and $\St^{met}\vct^2=\mu x$. We have: $\mm_x^T\St^{met}\vct^2=\rho\mu x\ll\mm_x^T\St^{met}\vct^1=\mu(1-\rho x)\approx\mu$ if $\rho x\ll 1$.

In example $3$, we have seen that \gss $\alp$ are given, for $\mu<\hat{\mu}(x)$, by the 1\hyp{}dimensional polyhedron $\overline{C}(x,\mu)$, with: $\overline{C}(x,\mu)=[\overline{e}^1(x,\mu),\overline{e}^2(x,\mu)]$ in case i ($\mu<\min(\hat{\mu}_1(x),\hat{\mu}_2(x))$), where $\overline{e}^1(x,\mu)$ and $\overline{e}^2(x,\mu)$ are the two \egss,  $\overline{C}(x,\mu)=\{\overline{e}^1(x,\mu)+\lambda'\overline{d}^1(x,\mu)\mid \lambda'\ge 0\}$ in case ii ($\hat{\mu}_2(x)\le\mu<\hat{\mu}_1(x)$), where  $\overline{e}^1(x,\mu)$ is the unique \egs, and $\overline{C}(x,\mu)=\{\overline{e}^2(x,\mu)+\lambda'\overline{d}^2(x,\mu)\mid \lambda'\ge 0\}$ in case iii ($\hat{\mu}_1(x)\le\mu<\hat{\mu}_2(x)$), where  $\overline{e}^2(x,\mu)$ is the unique \egs. The feasible bases associated to the \egss $\overline{e}^1(x,\mu)$ and $\overline{e}^2(x,\mu)$ are equal to $\{\text{E}_1,\text{R}\}$ and $\{\text{E}_2,\text{R}\}$, respectively. We have $\St^{syn}_r=(1)$, and thus the stoichiometry of the biomass reaction of the approximate metabolic model is given by: $\mathsf{s^{bm}}=1-\rho x$ ($\w$ being the synthesis flow rate associated to $\alp$, we can verify that $\frac{\rho}{\mu}\St^{syn}\w=\frac{\rho}{\mu}\begin{pmatrix}1&1&1\end{pmatrix}\begin{pmatrix}w_1\\w_2\\w_r\end{pmatrix}=\frac{\rho}{\mu}(w_1+w_2+w_r)=1-\rho x$). As $\St^{met}=\begin{pmatrix}1&1\end{pmatrix}$, this model is provided by the 2\hyp{}dimensional flux cone: $\overline{C}^{\mathsf{bm}}_f = \{(v^1_1,v^1_2,v_{\mathsf{bm}}) \in \R^3_+ \mid \begin{pmatrix} 1 & 1 & -(1-\rho x)\end{pmatrix}$ $\begin{pmatrix} v^1_1\\v^1_2 \\ v_{\mathsf{bm}}\end{pmatrix} = \0\}$, of equation $v^1_1+v^1_2=(1-\rho x)v_{\mathsf{bm}}$, with two \efms generated by $\begin{pmatrix}1-\rho x\\0\\1\end{pmatrix}$ and $\begin{pmatrix}0\\1-\rho x\\1\end{pmatrix}$, respectively. We have seen that the metabolic flow rate $\vct$ associated with $\alp$ satisfies $v_1+v_2=\rho^{-1}\mu$, and thus we verify that the complete kinetic model satisfies: $\begin{pmatrix} 1&1 & -(1-\rho x)\end{pmatrix}\begin{pmatrix} v_1\\v_2 \\ v^*\end{pmatrix}=\mu x$ with $v^*=\rho^{-1}\mu$. Associated to the first \egs $\overline{e}^1(x,\mu)$ (cases i and ii), we have $B_1=\{\text{E}_1\}$, and $\St^{met}_{B_1}=(1)$ has full rank one. We get the following decomposition of the metabolic flow rate $\vct=\rho^{-1}\mu\begin{pmatrix}1\\0\end{pmatrix}$ associated to $\overline{e}^1(x,\mu)$:  $\vct=\vct^1+\vct^2$ with $\vct^1=\rho^{-1}\mu\begin{pmatrix}1-\rho x\\0\end{pmatrix}$ and $\vct^2=\mu x \begin{pmatrix}1\\0\end{pmatrix}$, and $(\vct^1,\rho^{-1}\mu)=\rho^{-1}\mu\begin{pmatrix}1-\rho x\\0\\1\end{pmatrix}$ is the unique \efm of $\overline{C}^{\mathsf{bm}}_f$ with $supp(\vct^1)\subseteq B_1$, and $\St^{met}\vct^2=\mu x$. We have: $\mm_x^T\St^{met}\vct^2=\rho\mu x\ll\mm_x^T\St^{met}\vct^1=\mu(1-\rho x)\approx\mu$ if $\rho x\ll 1$. Associated to the second \egs $\overline{e}^2(x,\mu)$ (cases i and iii), we have $B_2=\{\text{E}_2\}$, and $\St^{met}_{B_2}=(1)$ has full rank one. We get the following decomposition of the metabolic flow rate $\vct=\rho^{-1}\mu\begin{pmatrix}0\\1\end{pmatrix}$ associated to $\overline{e}^2(x,\mu)$:  $\vct=\vct^1+\vct^2$ with $\vct^1=\rho^{-1}\mu\begin{pmatrix}0\\1-\rho x\end{pmatrix}$ and $\vct^2=\mu x \begin{pmatrix}0\\1\end{pmatrix}$, and $(\vct^1,\rho^{-1}\mu)=\rho^{-1}\mu\begin{pmatrix}0\\1-\rho x\\1\end{pmatrix}$ is the unique \efm of $\overline{C}^{\mathsf{bm}}_f$ with $supp(\vct^1)\subseteq B_2$, and $\St^{met}\vct^2=\mu x$. We have: $\mm_x^T\St^{met}\vct^2=\rho\mu x\ll\mm_x^T\St^{met}\vct^1=\mu(1-\rho x)\approx\mu$ if $\rho x\ll 1$.

\section{Boolean regulatory constraints}\label{regulation}
There are bidirectional interactions between the metabolic and genetic networks. In particular, in a complete kinetic self\hyp{}fabrication model at positive growth rate, the fractions $\alpha_i$'s of the total ribosome pool that are allocated to produce enzymes $i$'s~\eqref{kinetics-syn} are the result of gene expression~\cite{deGroot2020} and controlled through a global coordination system known as proteome partitioning, which balances the cell's translation machinery with its metabolic needs~\cite{Yuan2024}. We will consider this regulation here only at a qualitative level, i.e., as an on/off (enabling/blocking) model, where the gene control of $\alpha_i$, $i\in\mathsf{Enz}$, is expressed by $\alpha_i\neq 0/\alpha_i=0$, which is equivalent to $\w_i\neq 0/\w_i=0$, i.e., a Boolean constraint on the rate of the synthesis reaction producing $i$, and then to $\vc_i\neq 0/\vc_i=0$, and thus equivalent, if the rate law $\kappa^{met}_i(\x)$ is non\hyp{}null, to $\vct_i\neq 0,\vct_i=0$ (in general, we have only $\vc_i=0\Rightarrow \vct_i=0$), i.e., a Boolean constraint on the rate of the metabolic reaction catalyzed by $i$. 

\subsection{Structure of the solution space under Boolean constraints}\label{5.1}
As we consider only regulatory constraints in this section, to the exclusion of other biological constraints, particularly kinetic constraints, we will express gene control as follows. For a general metabolic model (at null or non\hyp{}null growth rate), we will express the gene control directly by Boolean constraints $\V_i\neq 0/\V_i=0$ on the rate of certain reactions $i\in\mathsf{R}$. In the same way, for a self\hyp{}fabrication metabolic model with a positive growth rate, we will express the gene control by Boolean constraints $\vct_i\neq 0/\vct_i=0$ on the rate of certain metabolic reactions $i\in\mathsf{R^{met}}$, and $\w_i\neq 0/\w_i=0$ on the rate of certain enzyme synthesis reactions $i\in\mathsf{R^{syn}}\backslash\mathsf{R^{rib}}$ (assuming the consistency of all tthe constraints, i.e., that, if we have the constraint $\w_i=0$, resp., $\vct_i\neq 0$, then we have also the constraint $\vct_i=0$, resp., $\w_i\neq 0$, for the same $i\in\mathsf{Enz}$). Finally, for a self\hyp{}fabrication metabolic model with a null growth rate (where $\w=\0$), we will express the gene control by Boolean constraints $\vct_i\neq 0/\vct_i=0$ on the rate of certain metabolic reactions $i\in\mathsf{R^{met}}$. Coupling metabolic networks with Boolean transcriptional regulatory networks allows us to express these additional constraints imposed by gene regulatory information on a metabolic network and to take them into account when computing \efms~\cite{Jungreuthmayer2012,Jungreuthmayer2013a,Jungreuthmayer2015,Mahout2020}. 

In general, such a constraint may be given by an arbitrary Boolean formula in terms of the reactions $i$ in $\mathsf{R}$, viewed as propositional symbols, i.e., the positive literal $i$ meaning that reaction $i$ is active (nonzero flux) and the negative literal $\neg i$ meaning it is inactive (zero flux). Thus, when applying this Boolean constraint with symbols in $\mathsf{R}$ (or in $\mathsf{R^{met}}$), noted $Bc$, to a flux vector $\V$ or  $(\vct, \w_E)$ (or $\vct$), the positive literal $i$ is interpreted as $\V_i \neq 0$, i.e.,  $i \in supp(\V)$, and the negative literal $\neg i$ as $\V_i = 0$, i.e.,  $i \notin supp(\V)$ (idem for $\vct$ and $\w_E$). The regulatory constraint $\rc_{Bc}$ for $\V$ or  $(\vct, \w_E)$ ($\rc^{met}_{Bc}$ for $\vct$) induced by $Bc$ can thus be defined as:
\begin{equation}
\label{rc}
\rc_{Bc}(\V) \df Bc(\{\V_i\}), \quad\quad \rc_{Bc}(\vct,\w_E) \df Bc(\{\vct_i\}\cup\{\w_{E i}\}), \quad\quad \rc^{met}_{Bc}(\vct) \df Bc(\{\vct_i\}).
\end{equation}
Note that coupled reactions as used by Flux Coupling Analysis (FCA)~\cite{Burgard2004,Larhlimi2012,Rohl2015} can be easily represented by such constraints. For example, $i$ directionally coupled to $j$, meaning that zero flux through $i$ implies zero flux through $j$, is expressed by $Bc = i\vee \neg j$, and $i$ partially coupled to $j$, meaning that zero flux through $i$ is equivalent to zero flux through $j$, is expressed by $Bc = (i \wedge j) \vee (\neg i \wedge \neg j)$.

By rewriting the Boolean constraint $Bc$ in DNF (Disjunctive Normal Form), $Bc = \bigvee_k D_k$, the set $Sol_{\rc_{Bc}} = \{\V \in \R^\mathsf{R} \mid \rc_{Bc}(\V)\}$ of vectors $\V$ satisfying the constraint $\rc_{Bc}$ is a union of the solution spaces for each disjunct $D_k$ (and this union can be assumed to be disjoint by taking the disjuncts $D_k$ two by two inconsistent). Now, a disjunct is a conjunction of literals, where a negative literal $\neg i$ corresponds to the constraint $\V_i = 0$ and a positive literal $i$ to the constraint $\V_i \neq 0$, which can be rewritten as the disjunctive constraint $(\V_i < 0) \lor (\V_i > 0)$. Finally, a propositional symbol $i$ that does not occur in the disjunct corresponds to an absence of constraint on $\V_i$, which can be rewritten as the disjunction $(\V_i < 0) \lor (\V_i = 0) \lor (\V_i > 0)$. Thus, the solution space for a disjunct is itself the disjoint union of subsets, each one defined by a set of constraints $\{\V_i$ $op_i$ $0\}_{i\in\mathsf{R}}$, with $op_i \in \{<,=,>\}$, that is, defined by $\{\V \in \R^\mathsf{R} \mid sign(\V) = \rs\}$ for a given sign vector $\rs \in \{-,0,+\}^\mathsf{R}$, i.e., is the open orthant $\mathring{O}_\rs$ (which, for $\rs \neq \0$, is topologically open in the vector subspace it spans and is the interior in this subspace of the closed orthant $O_\rs=\{\V \in \R^\mathsf{R} \mid sign(\vct) \leq \rs\}$, which is the closure of $\mathring{O}_\rs$ in $\R^\mathsf{R}$). In summary, $Sol_{\rc_{Bc}}$ is thus the disjoint union of such open orthants: $Sol_{\rc_{Bc}}=\bigcup_j\mathring{O}_{\rs^j}$. \\
Now, it can be more practical to generalize this concept and deal with what we will call semi\hyp{}open orthants $O^\circ$, i.e., orthants $O$ without some of their faces of lesser dimension (an open orthant is thus a particular case of a semi\hyp{}open orthant, without any facet, thus without any face of lesser dimension). To do this, we can group together with any given open orthant $\mathring{O}_{\rs^j}$ in $Sol_{\rc_{Bc}}$, in a same cluster $\mathcal{C}_j$, all other open orthants $\mathring{O}_{\rs^k}$  in $Sol_{\rc_{Bc}}$  such that  $O_{\rs^k}\subset O_{\rs^j}$, i.e. $O_{\rs^k}$ is a face of $O_{\rs^j}$, and then, for any other orthant $O_{\rs^l}$ in $Sol_{\rc_{Bc}}$ with $O_{\rs^k} \subset O_{\rs^l} \subset O_{\rs^j}$ (which is equivalent to $\rs^k < \rs^l < \rs^j$), we have: $\mathring{O}_{\rs^l}\in \mathcal{C}_j$. In this case, $\bigcup_{\mathring{O}\in\mathcal{C}_j} \mathring{O}$ is a semi\hyp{}open orthant $O^\circ_j$. We can iteratively process in this way by considering, at each step, the open orthants in $Sol_{\rc_{Bc}}$ that have not yet been selected by any cluster, which guarantees that the constructed semi\hyp{}open orthants are disjoint.  In addition, by choosing as the open orthant $\mathring{O}_{\rs^j}$,  to start with at each iteration, a maximal one among those that remain, we are sure that no two of the semi\hyp{}open orthants thus built can be grouped together to constitute a bigger semi\hyp{}open orthant, i.e., the collection obtained is minimal in this sense. We finally obtain that $Sol_{\rc_{Bc}}$ can be written as a disjoint union of semi\hyp{}open orthants, with no merging possible between any two of them: $Sol_{\rc_{Bc}}=\bigcup_j O^\circ_j$. However, note that such a decomposition is not unique and that an inclusion can still exist between the closures of two such semi\hyp{}open orthants. If we consider the particular case of a Boolean constraint which is an arbitrary disjunct $D$ (i.e., a conjunction of literals), then for any closed $\mathsf{R}$\hyp{}orthant $O_{\boldsymbol{\upeta}}$, i.e., for any full support sign vector $\boldsymbol{\upeta}$, $Sol_{\rc_{D}\text{ }\le \boldsymbol{\upeta}}$ is a semi\hyp{}open orthant $O^\circ$, which is the face of $O_{\boldsymbol{\upeta}}$ defined by $\V_i=0$ for all $i$ such that $\neg i$ is a literal of $D$, without its facets of equation $\V_i=0$ for all $i$ such that $i$ is a literal of $D$. The analysis is identical for a model of self\hyp{}fabrication with $(\vct,\w_E)$ (resp., $\vct$, and thus $\rs^{met}$) instead of $\V$ and $\mathsf{R\backslash R^{rib}}$ (resp., $\mathsf{R^{met}}$) instead of $\mathsf{R}$ at non\hyp{}null (resp., null) growth rate.

We see that the situation is more complex than with thermodynamic or kinetic constraints, in the sense that, due to the disequality constraints $i$, i.e., $\V_i\neq 0$, we have to deal with open or semi\hyp{}open subsets. We conducted in~\cite{Dague2021} a comprehensive study of the solution spaces in the presence of Boolean regulatory constraints in a general metabolic model at null growth rate without additional inhomogeneous linear constraints, and we are interested in examining what results can be generalized to non\hyp{}null growth rate. We will limit ourselves here to reviewing part of the results of this study and the new concepts introduced beyond \efms and \efvs, and refer the reader to~\cite{Dague2021} for details, proofs, and examples.

Let us introduce the various solution spaces subject to Boolean regulatory constraints, depending on the metabolic model in question. For a general~\eqref{FC}, resp., self\hyp{}fabrication~\eqref{FCsf}, metabolic model at null growth rate, in the absence of additional inhomogeneous linear constraints, we have:
\begin{gather}
 Sol^0_{\St,\Irr,\rc_{Bc}} \df Sol^0_{\St,\Irr} \cap Sol_{\rc_{Bc}} = \bigcup_j C_{f =\rs^j} \label{rcFC} \\
  \overline{Sol}^0_{\St^{met},\overline{\Irr},\rc^{met}_{Bc}} \df \overline{Sol}^0_{\St^{met},\overline{\Irr}}\cap Sol_{\rc^{met}_{Bc}} = \bigcup_j {\overline{C}}_{f =\rs^{met\text{ }j}}. \label{rcFCsf}
\end{gather} 
For a general~\eqref{FP}, resp., self\hyp{}fabrication~\eqref{FPsf}, metabolic model at null growth rate, in the presence of additional inhomogeneous linear constraints, we have:
 \begin{gather}
 Sol^0_{\St,\Irr,\ILC^0,\rc_{Bc}} \df Sol^0_{\St,\Irr,\ILC^0} \cap Sol_{\rc_{Bc}} = \bigcup_j P_{f =\rs^j} \label{rcFP} \\
  \overline{Sol}^0_{\St^{met},\overline{\Irr},\overline{\ILC}^0,\rc^{met}_{Bc}} \df \overline{Sol}^0_{\St^{met},\overline{\Irr},\overline{\ILC}^0}\cap Sol_{\rc^{met}_{Bc}} = \bigcup_j {\overline{P}}_{f =\rs^{met\text{ }j}}.
 \label{rcFPsf}
\end{gather}  
We obtain that the solution spaces are the disjoint unions of the $C_f \cap \mathring{O}_{\rs^j}$'s, or the $\overline{C}_f \cap \mathring{O}_{\rs^{met\text{ }j}}$'s for a self\hyp{}fabrication model (resp., the $P_f \cap \mathring{O}_{\rs^j}$'s or the $\overline{P}_f \cap \mathring{O}_{\rs^{met\text{ }j}}$'s in the presence of additional inhomogeneous linear constraints), for certain open orthants $\mathring{O}_{\rs^j}$ or $\mathring{O}_{\rs^{met\text{ }j}}$ and, after merging,  the disjoint union of the $C_f \cap O^\circ_j$'s or $\overline{C}_f \cap O^\circ_j$'s (resp., the $P_f \cap O^\circ_j$'s or $\overline{P}_f \cap O^\circ_j$'s), for certain semi\hyp{}open orthants $O^\circ_j$, without any further merging possible. \\
Now, for a general~\eqref{GC}, resp., self\hyp{}fabrication~\eqref{GCsf}, metabolic model at any null or non\hyp{}null growth rate, in the absence of additional inhomogeneous linear constraints, we have:
\begin{gather}
 Sol_{\St,\Irr,\rc_{Bc}} \df Sol_{\St,\Irr} \cap Sol_{\rc_{Bc}} = \bigcup_j C_{g =\rs^j} \label{rcGC} \\
  \overline{Sol}_{\St,\overline{\Irr},\rc_{Bc}} \df \overline{Sol}_{\St,\overline{\Irr}}\cap Sol_{\rc_{Bc}} = \bigcup_j {\overline{C}}_{g =\rs^j}. \label{rcGCsf}
\end{gather}
If we fix a non\hyp{}null growth rate $\mu$ for this general~\eqref{GCmu}, resp., self\hyp{}fabrication~\eqref{GCmusf}, metabolic model, we obtain:
\begin{gather}
 Sol^\mu_{\St,\Irr,\rc_{Bc}} \df Sol^\mu_{\St,\Irr} \cap Sol_{\rc_{Bc}} = \bigcup_j C^\mu_{g =\rs^j} \label{rcGCmu} \\
  \overline{Sol}^\mu_{\St,\overline{\Irr},\rc_{Bc}} \df \overline{Sol}^\mu_{\St,\overline{\Irr}}\cap Sol_{\rc_{Bc}} = \bigcup_j {\overline{C}}^\mu_{g =\rs^j}. \label{rcGCmusf}
\end{gather}
Finally, for a general~\eqref{GP}, resp., self\hyp{}fabrication~\eqref{GPsf}, metabolic model at non\hyp{}null growth rate $\mu$, in the presence of additional inhomogeneous linear constraints, we have:
 \begin{gather}
 Sol^\mu_{\St,\Irr,\ILC,\rc_{Bc}} \df Sol^\mu_{\St,\Irr,\ILC} \cap Sol_{\rc_{Bc}} = \bigcup_j P^\mu_{g =\rs^j} \label{rcGPmu} \\
  \overline{Sol}^\mu_{\St,\overline{\Irr},\overline{\ILC},\rc_{Bc}} \df \overline{Sol}^\mu_{\St,\overline{\Irr},\overline{\ILC}}\cap Sol_{\rc_{Bc}} = \bigcup_j {\overline{P}}^\mu_{g =\rs^j}.
 \label{rcGPmusf}
\end{gather}  
We obtain that the solution spaces are the disjoint unions of the $C_g \cap \mathring{O}_{\rs^j}$'s or $C^\mu_g \cap \mathring{O}_{\rs^j}$'s, or of the $\overline{C}_g \cap \mathring{O}_{\rs^j}$'s or $\overline{C}^\mu_g \cap \mathring{O}_{\rs^j}$'s for a self\hyp{}fabrication model (resp., the $P^\mu_g \cap \mathring{O}_{\rs^j}$'s or the $\overline{P}^\mu_g \cap \mathring{O}_{\rs^j}$'s in the presence of additional inhomogeneous linear constraints), for certain open orthants $\mathring{O}_{\rs^j}$, and, after merging,  the disjoint union of the $C_g \cap O^\circ_j$'s or $C^\mu_g \cap O^\circ_j$'s, or of the $\overline{C}_g \cap O^\circ_j$'s or $\overline{C}^\mu_g \cap O^\circ_j$'s (resp., the $P^\mu_g \cap O^\circ_j$'s or $\overline{P}^\mu_g \cap O^\circ_j$'s), for certain semi\hyp{}open orthants $O^\circ_j$, without any further merging possible. 

We will call an open polyhedral cone (resp., open polyhedron) in dimension $n>0$ an $n$\hyp{}polyhedral cone $C$ (resp., $n$\hyp{}polyhedron $P$) without its facets, and we will denote it $\mathring{C}$ (resp., $\mathring{P}$) as it coincides with the topological interior of $C$ (resp., $P$) in the affine span of $C$ (resp., $P$). Reciprocally, $C$ (resp., $P$) is the topological closure of $\mathring{C}$ (resp., $\mathring{P}$) in $\R^n$. $\mathring{C}$ (resp., $\mathring{P}$) is defined as a general polyhedral cone (resp., polyhedron) by replacing inequalities $\ge$ by strict inequalities $>$ (and equalities for defining its affine space). We will in particular consider open faces of a cone $C$ or polyhedron $P$ as $\mathring{F}$ for $F$ a face of $C$ or $P$. $C$ (resp., $P$) is the disjoint union of its open faces (by convention, a face of dimension 0, i.e., a vertex, is equal to its open face). It follows from these definitions that, for any closed $n$\hyp{}orthant $O$ and any open orthant $\mathring{O^\prime} \subset O$, $C \cap \mathring{O^\prime}$, (resp., $P \cap \mathring{O^\prime}$), if nonempty, is a disjoint union of open faces of $C \cap O$ (resp., $P \cap O$), limited to a single open face if $C$ is an s\hyp{}cone. In all, we obtain that the solution space under the regulatory constraint defined by the arbitrary Boolean constraint $Bc$ is a finite disjoint union $\bigcup_j\mathring{C}_j$ of open polyhedral cones $\mathring{C}_j$ (at null growth rate~(\ref{rcFC},\ref{rcFCsf}) or arbitrary null or non\hyp{}null growth rate~(\ref{rcGC},\ref{rcGCsf}) without additional inhomogeneous linear constraints) or a finite disjoint union $\bigcup_j\mathring{P}_j$ of open polyhedra $\mathring{P}_j$ (in all other cases~(\ref{rcFP},\ref{rcFPsf},\ref{rcGCmu}--\ref{rcGPmusf})), which are certain open faces of all the topes of the initial solution space.\\
As we grouped together open orthants into semi\hyp{}open orthants, we can also group together with such an open face $\mathring{F}$ all those other open faces $\mathring{F^\prime}$ in question where $F^\prime$ is a face of $F$ to obtain thus a (minimal) disjoint union of semi\hyp{}open polyhedral cones (resp., semi\hyp{}open polyhedra). Here, we call a semi\hyp{}open polyhedral cone $C^\circ$ (resp., semi\hyp{}open polyhedron $P^\circ$) a polyhedral cone $C$ (resp., polyhedron $P$) without certain (between zero and all, with the rule that if a face is removed, then all the faces of this face are by definition removed) of its faces of lesser dimension, that can be thus expressed as a disjoint union of certain (between all and only $\mathring{C}$, resp., $\mathring{P}$, with the rule that, if an open face $\mathring{F}$ is present, then, for any face $F'$ such that $F$ is a face of $F'$, $\mathring{F}'$ is also present) of the open faces of $C$ (resp., $P$). We have: $\mathring{C} \subseteq C^\circ \subseteq C$ (resp., $\mathring{P} \subseteq P^\circ \subseteq P$). We obtain thus that the solution space under a regulatory constraint is a finite disjoint union $\bigcup_jC^\circ_j$ of semi\hyp{}open polyhedral cones $C^\circ_j$ (resp., $\bigcup_jP^\circ_j$ of semi\hyp{}open polyhedra $P^\circ_j$), where the $C_j$'s (resp., $P_j$'s)  are certain faces of all the topes of the initial solution space, without any possible further merging of two of them to make up a bigger semi\hyp{}open face. Note that grouping together open faces into semi\hyp{}open faces is done globally and not separately for each tope (in which case the union obtained is not disjoint in general). We also saw that there may exist a strict inclusion relationship between the closures of two semi\hyp{}open faces.

In order to use more concise notation in the following, we will group the ten definitions and results~(\ref{rcFC}--\ref{rcGPmusf}) under a single prototypic one:
\begin{equation}\label{rcsol}
Sol_{M,\rc_{Bc}} \df Sol_M \cap Sol_{\rc_{Bc}} = \bigcup_j Sol_{M =\rs^j} 
\end{equation}
where $Sol_M$ is the initial solution space (a polyhedral cone or polyhedron), depending on the metabolic model used $M$ (general or of self\hyp{}fabrication, without or with additional inhomogeneous linear constraints, at null or arbitrary or fixed non\hyp{}null growth rate), and $Sol_{M,\rc_{Bc}}$ is the new solution space under the regulatory constraint $\rc_{Bc}$, which is thus a finite disjoint union of semi\hyp{}open polyhedral cones or semi\hyp{}open polyhedra.

\subsection{Elementary flux modes and elementary vectors}\label{5.2}
From this geometrical structure of the solution space, we will now deduce what its support\hyp{}minimal vectors (\efms) and its elementary vectors (i.e., \efvs at null growth rate, $\egms$ --  or \egvs under additional inhomogeneous linear constraints -- at non\hyp{}null growth rate) are. Let us begin with a preliminary remark about topes. We know, by definition of elementary vectors and of conformal sum, that elementary vectors can be computed tope by tope, whatever the biological constraint is (being elementary inside a tope implies being globally elementary, as any conformal decomposition occurs inside a tope). We saw that \efms can also be computed tope by tope for thermodynamic constraints (and for kinetic constraints at a null growth rate in the absence of constraints on enzyme concentrations). However, this is no longer true for regulatory constraints. Actually, counter\hyp{}examples can be found in the presence of reversible reactions, used in a given direction in an \efm local to a certain tope and in the other direction in an \efm local to another tope, choosing the Boolean constraint such that it imposes a strict set inclusion between the supports of these two local \efms  (see Example $1$ in~\cite{Dague2021}). Nevertheless, in the same way as, concerning decomposition, we saw that the useful concept is not non\hyp{}decomposability but conform non\hyp{}decomposability, the useful concept concerning minimality is not support\hyp{}minimality, but sign\hyp{}{}minimality, as it is not relevant, from a biological point of view,  to compare supports of two pathways with a certain reaction in a given direction in the first support and in the other direction in the second support. Now, applying sign\hyp{}minimality is equivalent to applying support\hyp{}minimality separately for each tope. We will thus identify the \efms tope by tope, which is analogous to distinguishing a positive flux from a negative flux in a regulatory constraint (which could be done by adopting a tri\hyp{}valued logic instead of a Boolean logic to represent these constraints), and is automatically done when splitting each reversible reaction into two irreversible ones. So, we will fix in all the following a sign vector $\boldsymbol{\upeta}$, maximal among $sign(Sol_{M,\rc_{Bc}})$, and consider the tope  $Sol_{M,\rc_{Bc} \le\boldsymbol{\upeta}}$

Let us continue with a second remark concerning the disjunctive decomposition of the Boolean constraint $Bc$ into two\hyp{}by\hyp{}two exclusive disjuncts: $Bc = \bigvee_k D_k$, which has the effect of decomposing $Sol_{M,\rc_{Bc} \le\boldsymbol{\upeta}}$ into the disjoint union of the solution spaces $Sol_{M,\rc_{D_k} \le\boldsymbol{\upeta}}$ for each disjunct. Let us show that the elementary vectors of $Sol_{M,\rc_{D_k} \le\boldsymbol{\upeta}}$ are also elementary in $Sol_{M \le\boldsymbol{\upeta}}$ (and thus in $Sol_{M,\rc_{Bc} \le\boldsymbol{\upeta}}$): if such a vector was not elementary in $Sol_{M \le\boldsymbol{\upeta}}$, i.e. not an edge (if $Sol_{M \le\boldsymbol{\upeta}}$ is a polyhedral cone) or a vertex (if $Sol_{M \le\boldsymbol{\upeta}}$ is a polyhedron), it would belong to the interior of a face of dimension at least two in the first case or at least one in the second case, which satisfies the conjunctive Boolean constraint $D_k$ (as $Sol_{M,\rc_{D_k} \le\boldsymbol{\upeta}}$ is the face of $Sol_{M \le\boldsymbol{\upeta}}$ defined by $\V_i=0$ for all $i$ such that $\neg i$ is a literal of $D_k$, without its faces of equation $\V_j=0$ for all $j$ such that $j$ is a literal of $D_k$), and would thus be conformally or convex\hyp{}conformally decomposable in this face, i.e., would not be elementary in $Sol_{M,\rc_{D_k} \le\boldsymbol{\upeta}}$, which would lead to a contradiction. It follows that the elementary vectors of $Sol_{M,\rc_{Bc} \le\boldsymbol{\upeta}}$ are made up of the elementary vectors of the $Sol_{M,\rc_{D_k} \le\boldsymbol{\upeta}}$'s for all $k$'s. We can sum up the results regarding the elementary vectors \evs, i.e., \efvs, \egms, or \egvs according to the model $M$, as (the $\boldsymbol{\upeta}$'s are the maximal sign vectors in $sign(Sol_{M,\rc_{Bc}})$):
\begin{gather}\label{reg-evs}
\text{For } Bc = {\bigvee}_k D_k \text{ with } D_k \text{'s conjunctions of literals }, \nonumber \\  
\evs(Sol_{M,\rc_{Bc}}) = \evs(Sol_M) \cap Sol_{\rc_{Bc}} = {\bigcup}_{\boldsymbol{\upeta}}{\bigcup}_k \evs(Sol_{M\le\boldsymbol{\upeta}}) \cap Sol_{\rc_{D_k}}.
\end{gather} 
This means that the elementary vectors can be computed tope by tope and disjunct by disjunct. \\ 
However, for \efms,  we have to take care that a phenomenon similar to that described above still arises and that, even in a given tope, an \efm of $Sol_{M,\rc_{D_k} \le\boldsymbol{\upeta}}$ is not necessarily an \efm of $Sol_{M,\rc_{Bc} \le\boldsymbol{\upeta}}$. This depends actually on the syntactic decomposition of $Bc$ into disjuncts $D_k$, which is not unique (see Example $2$ in~\cite{Dague2021}).
So, when studying each $Sol_{M,\rc_{D_k} \le\boldsymbol{\upeta}}$ separately in order to characterize the solution space, \evs are simply obtained by collecting all the local \evs, but it is not the case for \efms: after collecting all local \efms, we must only  keep  those with minimal support:
\begin{equation}
\label{reg-efms}
\efms(Sol_{M,\rc_{Bc} \le\boldsymbol{\upeta}}) = \textit{Min}_{\textit{supp-}\subseteq}{\{ \efms(Sol_{M,\rc_{D_k} \le\boldsymbol{\upeta}})\}}_k.
\end{equation}

\subsection{Existence of new elementary flux modes}\label{5.3}
For studying the support\hyp{}minimality property more accurately, we will now focus on an arbitrary disjunct $D=\bigwedge_{i \in I} \V_i \wedge \bigwedge_{j \in J} \neg \V_j$ with $I,J \subseteq \mathsf{R}, I \cap J =\emptyset$. And we start from an initial metabolic model $M$ whose solution space $Sol_M$ is either the s\hyp{}cone $C_f$ (resp., $\overline{C}_f$) or the growth cone $C_g$ (resp., $\overline{C}_g$), which is not an s\hyp{}cone, or the polyhedron $P_f$ (resp., $\overline{P}_f$) or $C^\mu_g$ (resp., $\overline{C}^\mu_g$) or $P^\mu_g$ (resp., $\overline{P}^\mu_g$). Note that \cite{Dague2021} deals only with the s\hyp{}cone $C_f$. Thus $Sol_{M,\rc_D \le\boldsymbol{\upeta}}$ is the semi\hyp{}open face $C^\circ$ of $Sol_{M \le \boldsymbol{\upeta}}$ obtained from the face $C$ (a polyhedral cone or a polyhedron according to $M$) defined by $\{\V_j=0, j\in J\}$, i.e., $C=Sol_{M \le \boldsymbol{\upeta}} \cap \text{ } \bigcap_{j \in J} \{\V_j=0\}$, by removing its faces $\{\V_i=0\}$ for all $i\in I$. So, the tope $C^\circ$ of the solution space under the regulatory constraint given by the Boolean conjunction $D$ is a semi\hyp{}open polyhedral cone or semi\hyp{}open polyhedron. Let us note $\efms^{\rc_{D}}\df\efms(Sol_{M \le \boldsymbol{\upeta}}) \cap Sol_{\rc_{D}}=\{\V\in\efms(C)\mid supp(\V)\supseteq I\}$ those \efms of the tope $Sol_{M \le \boldsymbol{\upeta}}$ of the initial solution space defined by $\boldsymbol{\upeta}$  which satisfy the constraint $\rc_D$, and $\efms_{\rc_D}\df\efms(Sol_{M, \rc_{D}\text{ }\le \boldsymbol{\upeta}})=\efms(C^\circ)$ the \efms of the tope of the solution space under Boolean constraint $D$. Obviously, $\efms^{\rc_{D}}\subseteq\efms_{\rc_D}$. If $I=\emptyset$, $C^\circ=C$ and $\efms^{\rc_{D}}=\efms_{\rc_D}$, so we will consider the case $I\neq\emptyset$. In this case, and contrary to what happens for thermodynamic constraints (and kinetic constraints in the absence of constraints on enzyme concentrations) at a null growth rate, there is generally no longer an identity between $\efms^{\rc_{D}}$ and $\efms_{\rc_{D}}$, i.e., new \efms appear in the solution space under the Boolean constraint, which did not exist in the initial solution space~\cite{Morterol2016} (see Example $3$ in~\cite{Dague2021}). 

We will revise the construction of the \efms given in~\cite{Dague2021}, because some arguments rely on the fact that it deals with a s\hyp{}cone, which has specific properties, and not with a general polyhedral cone or polyhedron. In particular, if $C$ is an s\hyp{}cone (case of null growth rate without additional inhomogeneous linear constraints), and $F$ a face of dimension at least two of $C$, then the support of $\mathring{F}$ (as $C$ is included in a closed orthant, all vectors of $\mathring{F}$ have the same support) strictly contains the support of any vector in an arbitrary facet of $F$, while if $C$ is not an s\hyp{}cone (even if it is a polyhedral cone), this inclusion is not strict in general. Let us consider first the construction of $\efms(C)$, with $\boldsymbol{\upeta}_C$ initialized as $\boldsymbol{\upeta} [\boldsymbol{\upeta}_j/0\text{ }\forall j\in J]$, according to the following recursive algorithm $\efms()$, which applies whether $C$ is a polyhedral cone or a polyhedron (assumed nonempty and not equal to $\{\0\}$). If $C\backslash\{\0\}\subseteq\mathring{O}_{\boldsymbol{\upeta}_C}$ (this is the stopping condition of the algorithm), then $\efms(C)=C\backslash\{\0\}$. If not, i.e., in the general case, for each $k\in supp(\boldsymbol{\upeta}_C)$ such that $C_k\backslash\{\0\}\neq\emptyset$, where $C_k=C\cap\{\V_k=0\}$, compute recursively $\efms(C_k)$ with $\boldsymbol{\upeta}_{C_k}=\boldsymbol{\upeta}_C[\boldsymbol{\upeta}_{C k}/0]$, then $\efms(C)$ is the union of the $\efms(C_k)$'s. Note that the stopping condition is in particular satisfied by a given $C'$ in the recursion if the support of $\boldsymbol{\upeta}_{C'}$ has size $1$, i.e., if $C'$ is included in one edge (ray) of the orthant $O_{\boldsymbol{\upeta}_C}$ (as the interior of such a ray is equal to this ray itself, with $\0$ excluded), so is equal to this ray in the case of a cone, and equal to a ray, a segment or a vertex in the case of a polyhedron. The maximum depth of the recursion is thus equal to $|\mathsf{R}|-|J|-1$ and, at worst, the algorithm can visit the $2^{|\mathsf{R}|-|J|}$ faces of $O_{\boldsymbol{\upeta}_C}$. After having removed the duplicates, we obtain that $\efms(C)$ is made up of a disjoint union of cones or polyhedra (with $\0$ excluded) which are certain faces of $C$. In the particular case where $C$ is an s\hyp{}cone, the stopping condition cannot occur for $C'$ if $C'$ has dimension greater than one, so $\efms(C)$ is thus made up of rays (it is the well\hyp{}known result that for an s\hyp{}cone, \efms coincide with \efvs, and also with \exvs in a closed orthant). Now, we notice that this algorithm applies identically to the more general case of a semi\hyp{}open cone or polyhedron $C^\circ$ and, in this case, $\efms(C^\circ)$ is made up of a disjoint union of semi\hyp{}open cones or polyhedra (with $\0$ excluded) which are certain faces of $C^\circ$ (a face of a semi\hyp{}open cone or polyhedron $C^\circ$ being defined as $F\cap C^\circ$, where $F$ is a face of $C$ with $\mathring{F}\subseteq C^\circ$). In consequence, we can adapt the algorithm to simultaneously compute in a single run both $\efms^{\rc_{D}}$, the initial \efms satisfying the regulatory constraint, and $\efms_{\rc_D}\backslash\efms^{\rc_{D}}$, the new \efms which appear with the regulatory constraint. Starting from $C^\circ$ with $\boldsymbol{\upeta}_{C^\circ}$ initialized as $\boldsymbol{\upeta} [\boldsymbol{\upeta}_j/0\text{ }\forall j\in J]$, it works as follows. If $\overline{C^\circ}\backslash\{\0\}\subseteq\mathring{O}_{\boldsymbol{\upeta}_{C^\circ}}$ (note that the closure $\overline{C^\circ}$ of $C^\circ$ is equal to $C$), then $\efms^{\rc_{D}}(C^\circ)=C^\circ\backslash\{\0\}$ and $\efms_{\rc_D}\backslash\efms^{\rc_{D}}(C^\circ)=\emptyset$. If not, and if $C^\circ\backslash\{\0\}\subseteq\mathring{O}_{\boldsymbol{\upeta}_{C^\circ}}$, then $\efms^{\rc_{D}}(C^\circ)=\emptyset$ and $\efms_{\rc_D}\backslash\efms^{\rc_{D}}(C^\circ)=C^\circ\backslash\{\0\}$ (there are thus two stopping conditions). If not, for each $k\in supp(\boldsymbol{\upeta}_{C^\circ})$ such that $C^\circ_k\backslash\{\0\}\neq\emptyset$, where $C^\circ_k=C^\circ\cap\{\V_k=0\}$ (thus $k\notin I$), compute recursively $\efms^{\rc_{D}}(C^\circ_k)$ and $\efms_{\rc_D}\backslash\efms^{\rc_{D}}(C^\circ_k)$ with $\boldsymbol{\upeta}_{C^\circ_k}=\boldsymbol{\upeta}_{C^\circ}[\boldsymbol{\upeta}_{C^\circ k}/0]$, then $\efms^{\rc_{D}}(C^\circ)$ is the union of the $\efms^{\rc_{D}}(C^\circ_k)$'s and $\efms_{\rc_D}\backslash\efms^{\rc_{D}}(C^\circ)$ is the union of the $\efms_{\rc_D}\backslash\efms^{\rc_{D}}(C^\circ_k)$'s (duplicates are removed). The maximum depth of the recursion is equal to $|\mathsf{R}|-|I\cup J|-1$ and, at worst, the algorithm can visit the $2^{|\mathsf{R}|-|I\cup J|}$ faces of $O_{\boldsymbol{\upeta}_C}$ which are not included in any facet $\{V_i=0\}$ with $i\in I$ (note that, at each step of the recursion where the current semi\hyp{}open cone or polyhedron is $C'^\circ$, only its faces which are included in one facet $\{\V_k=0\}$, with $k\notin I$, of the current orthant $O_{\boldsymbol{\upeta}_{C'^\circ}}$ are considered at the next step). Again, if $C$ is an s\hyp{}cone, the first stopping condition cannot occur for $C'^\circ$ if $C'^\circ$ has dimension greater than one, and $\efms^{\rc_{D}}(C^\circ)$ is thus made up of rays. 

This algorithm provides the following characterization of the \efms in the presence of the Boolean constraint given by $D$: the preexisting ones that are still present and the new ones that appear. Let us first introduce the following categorization of the proper faces $F'$ of any given (not reduced to $\{\0\}$) face $F$ of $C$ (where proper means that $F'$ is a face of $F$ such that $F'\subset F$ and $F'\neq\{\0\}$, so a ray from the origin or a vertex has no proper face) satisfying $\mathring{F}\subseteq C^\circ$, i.e., $I\subseteq supp(\mathring{F})$ (and thus $F^\circ=C^\circ\cap F$ is a face of $C^\circ$ and $F=\overline{F^\circ}$): (i) $F'$ is said to be of type $1$ if $I\nsubseteq supp(\mathring{F'})$, i.e., $\exists i\in I\backslash supp(\mathring{F})$ (which means that $F'$ is included in the face of $O_{\boldsymbol{\upeta}_C}$ defined by $\{\V_i=0\}$); (ii) $F'$ is said to be of type $2$ for $F$ if $I\subseteq supp(\mathring{F'})\subset supp(\mathring{F})$, i.e., $\exists k\in\mathsf{R}\backslash(I\cup J)$ such that $k\in supp(\mathring{F})\backslash supp(\mathring{F'})$ (which means that $F'$ is included in the face of $O_{\boldsymbol{\upeta}_C}$ defined by $\{\V_k=0\}$, and $F$ is not); $F'$ is said to be of type $3$ for $F$ if it is neither of type $1$ nor of type $2$, i.e., if $supp(\mathring{F'})= supp(\mathring{F})$. Note that only being of type $1$ is independent of $F$ (and if $F'$ is of type $1$, any face of $F'$ is also of type $1$), while being of type $2$ or $3$ is significant only with regard to $F$. It follows that if $F'$ is a common proper face of two distinct faces $F_1$ and $F_2$, it is either of type $1$ for both, or independently of type $2$ or $3$ for one and $2$ or $3$ for the other. Note also that, if $F'$ is of type $3$ for $F$ and $F''$ is a face of $F$ such that $F'\subset F''\subset F$, then $F''$ is of type $3$ for $F$, and that, if $C$ is an s\hyp{}cone, the type $3$ does not exist. The two stopping conditions of the algorithm above, applied to $F^\circ$ (with $F$ of dimension greater than one if $C$ is a polyhedral cone, or of positive dimension if $C$ is a polyhedron), are expressed as: (i) all the proper faces of $F$ are of type $3$ for $F$ (and it is sufficient to consider only the faces of dimension one, i.e., the edges, when $C$ is a polyhedral cone, and of null dimension, i.e., the vertices, when $C$ is a polyhedron), and (ii) at least one proper face of $F$ is of type $1$ (and it is again enough to consider the edges or the vertices), and none is of type $2$ for $F$, respectively. And thus the recursion continues from $F^\circ$ if at least one proper face of $F$ is of type $2$ for $F$. If an $F^\circ$ of dimension one, i.e., a ray from the origin (when $C$ is a polyhedral cone), or of null dimension, i.e., a vertex (when $C$ is a polyhedron), is reached by the recursion (and thus $I\subseteq supp(F\backslash\{\0\})$) with the associated sign vector $\boldsymbol{\upeta}_{F^\circ}$, then the first stopping condition is expressed as: $supp(F\backslash\{\0\})=supp(\boldsymbol{\upeta}_{F^\circ})$, and the recursion continues if $supp(F\backslash\{\0\})\subset supp(\boldsymbol{\upeta}_{F^\circ})$ (by construction, the second stopping condition cannot occur). In these cases of a ray from the origin or a vertex, we can thus stop the recursion and return $F\backslash\{\0\}$ as $\efms^{\rc_{D}}(F^\circ)$. Finally, we obtain that $\efms^{\rc_{D}}$ is the disjoint union of the $F\backslash\{\0\}$'s for all maximal faces $F=F^\circ$ of $C^\circ$ (thus $I\subseteq supp(\mathring{F})$) such that either all the edges (when $C$ is a polyhedral cone) or all the vertices (when $C$ is a polyhedron) $F'$ of $F$ are of type $3$ for $F$, i.e., $supp(\mathring{F'})= supp(\mathring{F})$ (which never occurs if $C$ is an s\hyp{}cone) and are support\hyp{}minimal in $C$, or $F$ is a ray from the origin (when $C$ is a polyhedral cone) or a vertex (when $C$ is a polyhedron), whose support contains $I$. The common minimal support of all vectors in such an $F\backslash\{\0\}$ is given by the support of any of its edges or vertices, respectively. And $\efms_{\rc_D}\backslash\efms^{\rc_{D}}$ is the disjoint union of the $F^\circ\backslash\{\0\}$'s for all maximal faces $F^\circ$ of $C^\circ$ (thus $I\subseteq supp(\mathring{F})$) such that at least one edge (resp., vertex) $F'$ of $F$ is of type $1$, i.e., $I\nsubseteq supp(\mathring{F'})$, and all edges $F'$ of $F$, if any, which are not of type $1$, i.e., $I\subseteq supp(\mathring{F'})$, are of type $3$ for $F$, i.e., $supp(\mathring{F'})= supp(\mathring{F})$, and are support\hyp{}minimal in $C^\circ$ (i.e., among those vectors of $C$ whose support contains $I$). In particular, no proper face $F'$ of $F$ is of type $2$ for $F$. In the case where $C$ is an s\hyp{}cone, this is equivalent to: all facets of $F$ are of type $1$, i.e., no facet $F'$ of $F$ verifies $I\subseteq supp(\mathring{F'})$. The common minimal support of all vectors in such an $F^\circ\backslash\{\0\}$ is given by the support of $\mathring{F}$ (note that the dimension of $F$ is necessarily greater than one, resp. positive), also equal to the support of $\mathring{F'}$ for an arbitrary (can be chosen of minimal dimension) proper face $F'$ of $F$ of type $3$ for $F$, if any.

In the particular case where $C$ is an s\hyp{}cone (which is the zero growth case with no additional inhomogeneous linear constraints), a complete characterization of the supports of the vectors in $\efms_{\rc_D}\backslash$ $\efms^{\rc_{D}}$ is given in~\cite{Dague2021} together with several examples (see Example $4$ in~\cite{Dague2021}).

\subsection{Revisiting the concept of decomposability}\label{5.4}
Consider precisely this particular case where $C$ is an s\hyp{}cone (in the orthant $O_{\boldsymbol{\upeta}}$). We know that its \efms are equal to its elementary vectors and to its edges: $\efms=\efvs=\exvs$, and are thus conformally non\hyp{}decomposable. This is thus the case for $\efms^{\rc_{D}}$, those \efms remaining in the presence of the Boolean constraint given by $D$. But $\efms_{\rc_D}\backslash\efms^{\rc_{D}}$, the newly appeared \efms, given by the disjoint union of the $F^\circ\backslash\{\0\}$'s as above, are made up of the interiors $\mathring{F}$ of the faces $F$ of $C$ (of dimension greater than one) whose all facets are of type $1$, i.e., disappear in the presence of the constraint $D$ (thus are not part of $F^\circ$), so the interiors of polyhedral cones, and are thus conformally decomposable. But this decomposability is not meaningful from a biological perspective, because it is a quantitative decomposition of the flows (as, for example, $(\V^1,\V^2)=(0.7\V^1,0.3\V^2)+(0.3\V^1+0.7\V^2)$), not of the supports; thus, the pathways (in terms of the reactions involved) of both components of the decomposition are identical to the original pathway being decomposed (made up of reactions $1$ and $2$ in the example above). So, we are interested in finding another, stricter, biologically relevant concept of conformal decomposability (we keep the requirement that the sum is conformal, because we saw this is the concept of sum which is biologically meaningful and, in addition, it will be used in a tope, where the sum is automatically conformal), such that all vectors in $\efms_{\rc_D}$ would be non\hyp{}decomposable. And the right concept is the decomposition of the supports: can a given vector be conformally decomposed into two vectors of smaller (necessarily different) supports? (note that we rule out the decomposition with only one smaller support, the other being unchanged, as again it is not biologically meaningful).

So, we introduced in~\cite{Dague2021} the following definition (for a general cone, not necessarily an s\hyp{}cone). A nonzero vector $\x$ of a convex polyhedral cone $C$ is said to be support\hyp{}wise conformally non\hyp{}decomposable if:
\begin{equation}\label{swnd} 
\x = \x^1 \oplus \x^2, \text{ with nonzero } \x^1,\x^2 \in C, \text{ implies } supp(\x^1)=supp(\x)\text{ or } supp(\x^2)=supp(\x).
\end{equation} 
The support\hyp{}wise conformally non\hyp{}decomposable vectors in $C$ will be denoted \swndvs. Take care that, contrary to the concept of support\hyp{}minimality, which depends only on the support of $\x$, this new concept depends on $\x$ itself: two vectors may have the same support, with one conformally decomposable with smaller supports and not the other. The definition applies identically, in the presence of Boolean regulatory constraints, to a semi\hyp{}open cone $C^\circ$. In this case, we introduce (when the initial solution space is a polyhedral cone), as we did for \efms, $\swndvs^{\rc_{D}}$, those \swndvs of the initial solution space which satisfy the regulatory constraint $\rc_D$, and $\swndvs_{\rc_{D}}$, those \swndvs of the solution space under Boolean constraint $D$. We have: $\swndvs^{\rc_{D}}\subseteq\swndvs_{\rc_{D}}$. Actually, for an s\hyp{}cone, this new concept is useful only in the presence of Boolean regulatory constraints, because, if $C$ is an s\hyp{}cone (inside a given orthant), we have: $ \efms=\efvs=\exvs =\swndvs$, i.e., support\hyp{}wise conformally non\hyp{}decomposability is identical to conformally non\hyp{}decomposability: if a vector is conformally decomposable, it is not part of an edge, so it belongs to the interior of a face and can be decomposed along the edges of this face, that is in terms of vectors of smaller support (because $C$ is an s\hyp{}cone). But, for $C^\circ$, we saw that $\efms_{\rc_D}\backslash\efms^{\rc_{D}}$ is made up of the interiors of the faces of $C$ whose facets are all of type $1$ (i.e., are not part of $C^\circ$), so of vectors which are conformally decomposable but support\hyp{}wise conformally non\hyp{}decomposable. 
So, if $C$ is an s\hyp{}cone, then, in the presence of the Boolean constraint given by $D$, we have: $\efms^{\rc_{D}}=\swndvs^{\rc_{D}}\subseteq\efms_{\rc_D}\subseteq\swndvs_{\rc_D}$, and thus: $\efms^{\rc_{D}}=\swndvs^{\rc_{D}}$ and $\efms_{\rc_D}\backslash\efms^{\rc_{D}}\subseteq\swndvs_{\rc_D}\backslash\swndvs^{\rc_{D}}$.

Note that if $C$ is a polyhedral cone which is not an s\hyp{}cone, we know that there is no longer an identity between \efms and elementary vectors $\evs$, and, in general, there is also no longer an identity between support\hyp{}wise conformally non\hyp{}decomposable vectors and conformally non\hyp{}decomposable vectors: $C$ has a face $F$ with some facets $F'$ such that $supp(\mathring{F'})=supp(\mathring{F})$ and, in general, some vector in $\mathring{F}$, which is conformally decomposable, cannot be decomposed into vectors with smaller supports. We have thus in this case: $\efms\subseteq \swndvs$ and $\evs=\exvs\subseteq \swndvs$, and in the presence of the Boolean constraint given by $D$: $\efms^{\rc_{D}}\subseteq\swndvs^{\rc_{D}}\subseteq\swndvs_{\rc_D}$ and $\efms^{\rc_{D}}\subseteq\efms_{\rc_D}\subseteq\swndvs_{\rc_D}$. 

To deal with an initial solution space of our metabolic model $M$ which is a polyhedron instead of a polyhedral cone, the concept of conformally non\hyp{}decomposability in terms of smaller supports can be extended to polyhedra by considering convex combinations. We introduced in~\cite{Dague2021} the following definition for a polyhedron $P$. A vector $\x$ of a polyhedron $P$ is called support\hyp{}wise convex\hyp{}conformally non\hyp{}decomposable, if:
\begin{equation}\label{swcnd} 
\x = \lambda\x^1 \oplus (1-\lambda)\x^2, \text{ } \x^1,\x^2 \in P, \text{ } 0<\lambda<1, \text{ implies } supp(\x^1)=supp(\x)\text{ or } supp(\x^2)=supp(\x).
\end{equation}
The support\hyp{}wise convex\hyp{}conformally non\hyp{}decomposable vectors in $P$ will be also denoted \swndvs. Again, this concept depends on the vector itself, not only on its support. The previous inclusion relationships for a polyhedral cone are still valid for a polyhedron (for a tope, i.e., inside a closed orthant): $\efms\subseteq\swndvs $ and $\exps\subseteq \swndvs$, and in the presence of the Boolean constraint given by $D$: $\efms^{\rc_{D}}\subseteq\swndvs^{\rc_{D}}\subseteq\swndvs_{\rc_D}$ and $\efms^{\rc_{D}}\subseteq\efms_{\rc_D}\subseteq\swndvs_{\rc_D}$.

We saw that, even when $C$ is an s\hyp{}cone, there is not, in general, an identity between $\efms^{\rc_{D}}$ and $\efms_{\rc_D}$. From the relationships $\efms^{\rc_{D}}=\swndvs^{\rc_{D}}\subseteq\efms_{\rc_D}\subseteq\swndvs_{\rc_D}$, it results that, even when $C$ is an s\hyp{}cone, there is not, in general, an identity between $\swndvs^{\rc_{D}}$ and $\swndvs_{\rc_D}$. In fact, we showed in~\cite{Dague2021} the stronger result that, even for an s\hyp{}cone, there is generally not an identity between $\efms_{\rc_{D}}$ and $\swndvs_{\rc_D}$, i.e., it exists, in the solution space under the Boolean constraint $\rc_D$, vectors which are support\hyp{}wise conformally non\hyp{}decomposable and nevertheless are not support\hyp{}minimal (see Example $5$ in~\cite{Dague2021}). In fact, we provided in~\cite{Dague2021} a complete characterization of $\swndvs_{\rc_{D}}\backslash\efms_{\rc_{D}}$ among the different faces $F^\circ$ of $C^\circ$ when $C$ is an s\hyp{}cone (remind this is the case of null growth rate without additional inhomogeneous linear constraints), an analysis made easier by the absence of proper faces of type $3$ for $F$. We extend now these results to the general case, when $C$ is either a polyhedral cone (not necessarily an s\hyp{}cone) or a polyhedron. Note that being an elementary flux mode for $C$ is a global property in the sense that, for $F$ an arbitrary face of $C$, a vector in $F$ which is an \efm for $F$ is not necessarily an \efm for $C$, while being support\hyp{}wise conformally (resp., convex\hyp{}conformally) non\hyp{}decomposable for $C$ is a local property in the sense that, due to the convexity, any given vector in $F$ satisfies it for $F$ if and only if it satisfies it for $C$.

Let us begin by introducing some notations. Let $\ex=\{\e^g\}_{g \in G}$ be representatives of the extreme vectors (edges) of $C$ if $C$ is a polyhedral cone (resp., the extreme points (vertices) of $C$ if $C$ is a polyhedron), thus $C=cone_\oplus(\{\e^g\})$ (resp.. $C=conv_\oplus(\{\e^g\})\oplus cone_\oplus(\e'^g)$, where $\{\e'^g\}$ are representatives of the extreme vectors of the recession cone of $C$). Let \msex be the support\hyp{}minimal elements in \ex, $\ex_I$ be the elements in \ex whose support contains $I$, $\msex_I$ be the support\hyp{}minimal elements in $\ex_I$, and $\msex^I=\msex\cap\ex_I\subseteq\msex_I$ be the support\hyp{}minimal elements in \ex whose support contains $I$. There are three exclusive cases for an arbitrary face $F^\circ$ of $C^\circ$ (i.e., $F$ face of $C$ with $\mathring{F}\subseteq C^\circ$, equivalent to $I\subseteq supp(\mathring{F})$):
\begin{itemize}
    \item Either $F$ is of dimension greater than one (resp., positive) and all its edges (resp., vertices) are support\hyp{}minimal in $C$ and of type $3$ for $F$ (and thus are too all its proper faces $F'$, i.e., they verify $supp(\mathring{F'})=supp(\mathring{F})$) -- note that this case never occurs if $C$ is an s\hyp{}cone -- or $F$ is an edge (resp., a vertex) of $C$. Then $F\backslash\{\0\}\subseteq\efms^{\rc_D}$. And $\efms^{\rc_D}$ is obtained as the disjoint union of all the $F\backslash\{\0\}$ for those $F$ which are maximal. All these maximal faces $F$ in question are obtained as $cone_\oplus(\{\e^g\})$ (resp., $conv_\oplus(\{\e^g\})\oplus cone_\oplus(\e'^g)$) with $\{\e^g\}$ a maximal subset of $\msex^I$ made up of vectors with common support $S$ (and $\{\e'^g\}$ are representatives of the extreme vectors of the recession cone of $C$ with support $S$). All non\hyp{}null vectors in $F$ have common minimal support $S$.
    \item $F$ is of dimension greater than one (resp., positive) with at least one edge (resp., vertex) of type $1$, i.e., whose support does not contain $I$, and all edges $F'$ of $F$, if any, which are not of type $1$, i.e., $I\subseteq supp(\mathring{F'})$, are of type $3$ for $F$, i.e., $supp(\mathring{F'})= supp(\mathring{F})$, and are support\hyp{}minimal in $C^\circ$ (i.e., among those vectors of $C$ whose support contains $I$). In the case where $C$ is an s\hyp{}cone, this is equivalent to: all facets of $F$ are of type $1$, i.e., no facet $F'$ of $F$ verifies $I\subseteq supp(\mathring{F'})$.  Then $F^\circ\backslash\{\0\}\subseteq\efms_{\rc_D}\backslash\efms^{\rc_D}$. And $\efms_{\rc_D}\backslash\efms^{\rc_D}$ is obtained as the disjoint union of all the $F^\circ\backslash\{\0\}$ for those $F$ which are maximal. All these maximal faces $F$ in question are obtained as $cone_\oplus(\{\e^g\})$ (resp., $conv_\oplus(\{\e^g\})\oplus cone_\oplus(\e'^g)$) with $\{\e^g\}$ a maximal subset of $\ex$ made up of a subset (possibly empty) of vectors in $\msex_I$ with common support  $S$ and a nonempty subset of vectors in $\ex\backslash\ex_I$ with support included in $S$ -- if the first subset is nonempty, elsewhere we denote by $S$ the union of the supports of those vectors in $\ex\backslash\ex_I$ -- (and $\{\e'^g\}$ are representatives of the extreme vectors of the recession cone of $C$ with support $S$). All non\hyp{}null vectors in $F^\circ$ have common minimal support $S$. For any face $F'^\circ$ of dimension greater than one (resp., positive) of $F^\circ$ (including $F^\circ$ itself) -- so, no proper face of $F'$ is of type $2$ for $F'$ --, in general some vectors of $\mathring{F'}$ were already support\hyp{}wise conformally (resp., convex\hyp{}conformally) non\hyp{}decomposable in the original $F'$, i.e., along its edges (resp., vertices) of type 1, i.e., in $\ex\backslash\ex_I$ (for example, if there is only one such edge (resp., vertex)) -- this never occurs if $C$ is an s\hyp{}cone --, and some were support\hyp{}wise conformally (resp., convex\hyp{}conformally) decomposable in the original $F'$ (which requires the existence of at least two different such edges (resp., vertices)), and cannot now, in the presence of the Boolean constraint given by $D$, be decomposable in this way (decomposition on the $\e^g$'s in $\msex_I$ cannot decrease the support) -- this is the case of all vectors in $\mathring{F'}$ if $C$ is an s\hyp{}cone. So, we can express $\mathring{F'}$ as the disjoint union of two subsets $F'_1$ and $F'_2$ (one can be empty) with $F'_1\subseteq (\efms_{\rc_D}\backslash\efms^{\rc_D})\cap\swndvs^{\rc_{D}}$ ($F'_1$ is empty if $C$ is an s\hyp{}cone) and $F'_2\subseteq\efms_{\rc_D}\backslash\swndvs^{\rc_{D}}$. This shows that belonging or not to $\swndvs^{\rc_{D}}$ is generally a property of the vector, not of its support (only if one of $F'_1$ or $F'_2$ is empty, the property is shared by all vectors of support $S$).
    \item $F$ is of dimension greater than one (resp., positive) and either $F$ has a proper face $F'$ of type $2$ for $F$ (i.e., $I\subseteq supp(\mathring{F'})\subset supp(\mathring{F})$), which is equivalent to saying that $F$ has at least two different edges (resp., vertices) $\e_1^g,\e_2^g\in\ex_I$ such that $supp(\e_2^g)\backslash supp(\e_1^g)\neq\emptyset$, or all proper faces of $F$ are of type $1$ or $3$ for $F$ but $F$ is not covered by one of the two previous cases (i.e., does not appear as a face of one of the $F^\circ$'s considered in these cases, because it does not verify the requirement of support minimality of the edges). Then, there is no support\hyp{}minimal vectors in  $\mathring{F}$: $\mathring{F}\cap\efms_{\rc_D}=\emptyset$. And, as the property of being support\hyp{}wise conformally (resp., convex\hyp{}conformally) non\hyp{}decomposable is local, we can reason about this property on each $F$ without referring to $C$. In the general case, $F$ has proper faces of type $1$, $2$, and $3$, i.e., $F=cone_\oplus(\{\e^g\})$ (resp., $F=conv_\oplus(\{\e^g\})\oplus cone_\oplus(\e'^g)$) with $\{\e^g\}=\ex_1\cup\ex_2\cup\ex_3\subseteq\ex$, where $\ex_1\subseteq\ex\backslash\ex_I$, $\ex_2\subseteq\{\e^g\in\ex_I\mid supp(\e^g)\subset supp(\mathring{F})\}$, $\ex_3\subseteq\{\e^g\in\ex_I\mid supp(\e^g)= supp(\mathring{F})\}$. And $\mathring{F}$ can be expressed as the disjoint union of three subsets $F_1$, $F_2$, and $F_3$ (one or two may be empty depending on the non\hyp{}emptiness and respective sizes of $\ex_1$, $\ex_2$, and $\ex_3$): $F_1$ is made up of vectors in $\mathring{F}$ which were
    already support\hyp{}wise conformally (resp., convex\hyp{}conformally) non\hyp{}decomposable in the original $F$, i.e., along the $\e^g$'s in $\ex_1\cup\ex_2$; $F_2$ is made up of vectors in $\mathring{F}$ which were support\hyp{}wise conformally (resp., convex\hyp{}conformally) decomposable in the original $F$, i.e., along the $\e^g$'s in $\ex_1\cup\ex_2$, but are now non\hyp{}decomposable in this way along the only $\e^g$'s in $\ex_2$; finally $F_3$ is made up of vectors in $\mathring{F}$ which are support\hyp{}wise conformally (resp., convex\hyp{}conformally) decomposable along the $\e^g$'s in $\ex_2$ (obviously $\ex_3$ cannot be used for decomposition with smaller supports). So, we obtain: $F_1\subseteq\swndvs^{\rc_{D}}\backslash\efms_{\rc_{D}}$ ($F_1$ is empty if $C$ is an s\hyp{}cone), $F_2\subseteq\swndvs_{\rc_{D}}\backslash(\swndvs^{\rc_{D}}\cup\efms_{\rc_{D}})$, $F_3\cap\swndvs_{\rc_{D}}=\emptyset$. This shows that belonging or not to $\swndvs^{\rc_{D}}$ and to $\swndvs_{\rc_{D}}$ is generally a property of the vector, not of its support (only if two of $F_1$ or $F_2$ or $F_3$ are empty, the property is shared by all vectors of support $S$).
\end{itemize} 
Examples $6$ and $7$ in~\cite{Dague2021} illustrate this construction in the particular case where $C$ is an s\hyp{}cone. 

Take care that, in the case of a general Boolean constraint $Bc= \bigvee_k D_k$, if it is true that the support\hyp{}wise conformally (resp., convex\hyp{}conformally) decomposable vectors of each $Sol_{M,\rc_{D_k} \le\boldsymbol{\upeta}}$ are support\hyp{}wise conformally (resp., convex\hyp{}conformally) decomposable in $Sol_{M,\rc_{Bc} \le\boldsymbol{\upeta}}$, the converse does not hold: some vectors which are non\hyp{}decomposable in this way in $Sol_{M,\rc_{D_k} \le\boldsymbol{\upeta}}$ may be decomposable in $Sol_{M,\rc_{Bc} \le\boldsymbol{\upeta}}$.

\section{Mixing several types of constraints}\label{mixed}
In general, when analyzing a metabolic pathway, all known biological constraints must be taken into account, typically kinetic (or, if kinetics is not known, just thermodynamic)  and regulatory constraints. So, we start from a metabolic model $M$ (general or of self\hyp{}fabrication, without or with additional inhomogeneous linear constraints, at null or non\hyp{}null growth rate, with the restriction that, in the case of non\hyp{}null growth rate in the presence of additional inhomogeneous linear constraints, only the slice $M^\mu$ of the model corresponding to a fixed positive growth rate $\mu$ is considered) with initial solution space $Sol_M$, which is then a polyhedral cone or a polyhedron, depending on $M$ (see section~\ref{state-of-the-art}), and we consider two such additional biological constraints $\co_1$ and $\co_2$. Say, for example, that $\co_1$ is either a thermodynamic constraint $\tc_\X(\V)$~\eqref{tcXtsX} or $\tc^{met}_\x(\vct)$~\eqref{tctssf} (available under the forms $\tc(\V)$~\eqref{tcb} or $\tc^{met}(\vct)$~\eqref{tcbsf} at null growth rate and arbitrary concentrations of the internal molecular species) or a kinetic constraint provided by $\kc^{met}_{\x,\vc_E}(\vct)$~\eqref{kcmetxc} and $\kc^{syn}_{\x,\alp,c_r}(\w)$~\eqref{kcsynxc}
(available at null growth rate under the form $\kc^{met}_\x(\vct)$~\eqref{kcmetx=tcmetx} at fixed metabolite concentration or $\kc^{met}(\vct)=\tc^{met}(\vct)$~\eqref{kcmet=tcmet} at arbitrary metabolite concentration in the absence of constraint on enzyme concentration or $\widetilde{\tkc}^{met}(\vct)$~\eqref{null-qu-kcmet} for an approximate constraint\hyp{}based thermo\hyp{}kinetic model, and, at fixed non\hyp{}null growth rate and fixed metabolite concentration, under the form $\kc^\mu_\x(\vct,\w)$~\eqref{kc} or $\widetilde{\tkc}(\vct,\w)$~\eqref{qu-tkc} for an approximate constraint\hyp{}based thermo\hyp{}kinetic model). And that $\co_2$ is a regulatory constraint $\rc_{Bc}$ given by a Boolean constraint $Bc$ expressed in DNF as $Bc = {\bigvee}_k D_k$.

The solution space under both constraints $\co_1$ and $\co_2$ is given by: $Sol_{M,\co_1 \wedge \co_2}=Sol_M\cap Sol_{\co_1\wedge \co_2}=Sol_M\cap Sol_{\co_1}\cap Sol_{\co_2}=Sol_{M,\co_1} \cap Sol_{\co_2}=Sol_{M,\co_2} \cap Sol_{\co_1}$. That is, we can apply each constraint successively in any order. Now, starting from $Sol_M$, possibly restricted to its part $Sol_{M,\x}$ defined by a fixed metabolite concentration $\x$ according to the thermodynamic or kinetic constraint $\co_1$ considered, which is a polyhedral cone or a polyhedron, we have seen in sections~\ref{thermo} and \ref{kinetics}  that, under $\co_1$, assumed to be of one of the forms enumerated above, the solution space $Sol_{M,\co_1}$ is in all these cases a finite union of polyhedral cones or polyhedra $C_i$ that we have precisely characterized (in the particular case of $\co_1=\kc^\mu_\x$ and if the ribosome capacity constraint is not considered, it is possible to obtain a polytope to which a certain face is removed, i.e., a semi\hyp{}polyhedron): $Sol_{M,\co_1}=\bigcup_i C_i$. Now, we have seen in section~\ref{regulation} that, starting from a solution space which is a polyhedral cone or a polyhedron $C$ (whatever the way it has been obtained), applying $\co_2$ provides a finite disjoint union of semi\hyp{}open polyhedral cones or semi\hyp{}open polyhedra $C_j^\circ$ that we have precisely characterized from $C$: $C_{\co_2}=\bigcup C_j^\circ$. In all (in the particular case where a polytope without a certain face is obtained by applying $\co_1$, one applies $\co_2$ to the whole polytope and remove the face at the end, which gives also semi\hyp{}open polyhedra), we obtain: $Sol_{M,\co_1 \wedge \co_2}=\bigcup C_{i j}^\circ$, that is, the solution space under both the thermodynamic or kinetic constraint $\co_1$ and the regulatory constraint $\co_2$ is a finite disjoint union of  semi\hyp{}open polyhedral cones or semi\hyp{}open polyhedra, which is also a finite disjoint union of certain open faces (precisely determined) of the flux topes of the polyhedral cone or polyhedron which was the initial solution space. The characterization we have given of the elementary vectors and the support\hyp{}minimal vectors under each constraint $\co_1$ and $\co_2$ separately, and of the support\hyp{}wise (convex\hyp{})conformally non\hyp{}decomposable vectors under $\co_2$ allows directly the characterization of these three types of vectors under both constraints $\co_1$ and $\co_2$. For example, we have seen that, under a thermodynamic or a regulatory constraint, the elementary vectors are just those initial ones which satisfy the constraint (no new one appears), while under the kinetic constraint of the form $\kc^\mu_\x(\vct,\w)$ they are the vertices of the polytope solution space $\hat{C}_g^{\star\mu}(\x)$ or $\hat{P}_g^{\star\mu}(\x)$ (in general, new ones). So, if we combine this kinetic constraint with a regulatory constraint defined by $Bc = {\bigvee}_k D_k$, which is the most general use case, the elementary vectors under these two constraints are those vertices which satisfy the regulatory constraint. And both the support\hyp{}minimal vectors and the support\hyp{}wise convex\hyp{}conformally non\hyp{}decomposable vectors under these two constraints are obtained by the algorithm described in section~\ref{regulation}, for each conjunction $D_k$ of literals, starting from this polytope,

\section{Conclusion}\label{conclusion}
We have provided in this article a comprehensive theoretical study of the metabolic stoichiometry\hyp{}based models of cellular growth in the presence of additional biological constraints, namely thermodynamic, kinetic, or regulatory constraints, in particular of the geometrical structure of the steady\hyp{}state flux solution space. To the best of our knowledge, this is the first time such a detailed study has been conducted on both the null and non\hyp{}null growth rate cases, using unified notation to enable precise comparison between the two frameworks. We have considerably extended our previous results~\cite{Dague2021}, which were valid only for null\hyp{}growth models, to the case of non\hyp{}null cellular growth, whose models have been studied in~\cite{deGroot2020,Muller2021,Muller2022}. The main difference between the two cases is that, for non\hyp{}null cellular growth, both the growth rate and the concentrations of internal molecular species are imposed by each solution flux, while these concentrations are free to vary at null growth. So, at a positive growth rate and in the presence of additional inhomogeneous linear constraints, this obliges, if we want to keep the framework of linear/convex geometry, to restrict the flux solution space to each of its slices at a fixed growth rate. 

Our results addressing thermodynamic and regulatory Boolean constraints at a positive growth rate are entirely new. These two types of constraints are agnostic regarding the growth rate, whether null or non\hyp{}null. The only restriction is that, under thermodynamic constraints and a positive growth rate, we must separately consider each slice of the solution space at a fixed concentration of internal molecular species to stay within the linear/convex framework. With this restriction, we have obtained that the flux solution space with thermodynamic constraints is a polyhedral cone or, in the presence of additional inhomogeneous linear constraints, a polyhedron (excluding $\0$) and, with regulatory constraints, a finite disjoint union of semi\hyp{}open (i.e., without certain of their faces) polyhedral cones or polyhedra. In both cases, we have shown that the elementary vectors \evs, i.e., \efvs at null growth rate and \egms or \egvs (for fixed growth rate in the presence of additional inhomogeneous linear constraints) at non\hyp{}null growth rate, which are the pathways that cannot be decomposed without flux cancellation, are just those initial elementary vectors that satisfy the new biological constraints. In the case of regulatory constraints, we have provided an algorithm to compute, in both null and non\hyp{}null growth cases, from one side the support\hyp{}minimal vectors, i.e., \efms (which coincide with \efvs only at null growth rate and in the absence of additional inhomogeneous linear constraints), more precisely, the initial ones which verify the constraints and the new ones which appear, which are the pathways involving minimal sets of reactions, and from the other side the vectors which are (conformally or convex\hyp{}conformally) non\hyp{}decomposable in vectors of smaller support, i.e., \swndvs, again the initial ones and the new ones, which are the pathways which cannot be decomposed into pathways involving smaller subsets of reactions. 

The situation is not the same with respect to the kinetic constraints. Actually, complete kinetic self\hyp{}fabrication growth models have begun to be studied in~\cite{deGroot2020,Muller2021}. In these models, the concentrations of cell components, determined, together with the growth rate, by each solution flux, in turn affect the rates of metabolism and biosynthesis, and hence the growth rate, creating a circular problem. It obliges, to stay in the linear/convex geometry framework, to restrict the flux solution space to each of its slices at fixed positive growth rate and fixed metabolite concentrations. We have characterized for the first time the structure of this flux solution space as a polytope with, in general, one of its faces excluded, i.e. a semi\hyp{}open polytope (and a standard closed polytope if the ribosome capacity is taken into account), and the \egms or \egvs as the vertices of this polytope, the \efms being identified to these \egms in the absence of additional inhomogeneous linear constraints.  \cite{deGroot2020,Muller2021} had shown that the ribosome fraction solution space is a polyhedron (whose vertices are the \egss), and we have provided a one\hyp{}to\hyp{}one correspondence between these two solution spaces (extended to the case where linear constraints on fluxes and concentrations are added) and shown that the first one is a closed polytope if and only if the second one is bounded (i.e., is a polytope). We have also given a precise statement and a proof of a new result that was informally conjectured in~\cite{Muller2021}, and that relates autocatalysis (defined solely by stoichiometry) to kinetics: we have established that the autocatalytic sets of reactions are exactly given by the supports of the \gms belonging to the previous flux solution space, for an arbitrary growth rate, and certain kinetic rate laws and metabolite concentrations, and thus in correspondence with the supports of the \gss. And that the minimally autocatalytic sets of reactions are given by the supports of the \egms (i.e., \efms or vertices) and in correspondence with the supports of the \egss. We have also fixed inaccuracies, or even flaws, in several statements or proofs in~\cite{deGroot2020,Muller2021}: we have established that a nondegenerate \egs is continuously extendable as a function of the growth rate, and thus that the ribosome capacity constraint is satisfied with equality in every optimal \egs (i.e., an \egs where the growth rate attains its maximum) which is nondegenerate, but that these properties do not hold in general in the case the \egs is degenerate; we have given a (correct) sufficient condition on the stoichiometric matrix of metabolism for an \egs to be approximated by an \efm.  We have also given a direct proof of the dependence of an \egs on the growth rate, both in the general case and under the assumption of proportional synthesis. We have illustrated all these results in great detail on three toy examples.

Finally, we have considered the general case of mixed constraints of different types (thermodynamic and regulatory, or kinetic and regulatory) and shown how to extend these results to that case. 

We are considering two areas of research for future work, one theoretical, in the prolongation of this article, and the other practical. The first one is to extend the present work to minimal cut sets ($\mcss$). Such $\mcss$ are defined as minimal sets of reactions whose deletion will block the operation of given objectives or target reactions (e.g., those producing some toxic or undesirable product), i.e., removal of an \mcs (that is, the knockout of its reactions) implies a zero flux for the target reactions in a steady state. \mcss are important for computing intervention strategies, e.g., for metabolic engineering. For classical null\hyp{}growth metabolic models, it is known that one can compute $\mcss$ directly as the \evs of a dual network~\cite{Ballerstein2012,vonKamp2014}, obtained by transposing the stoichiometric matrix of the original network (thus, in some sense, exchanging reactions and metabolites). We plan to study whether a well\hyp{}defined dual operation on networks exists for growth models in the presence of biological constraints, thereby enabling direct computation of the \mcs of the original network in terms of the \egms or \egvs of the dual network. And compare the efficiency of this computation to that of the indirect computation as hitting sets of the target \evs of the original network. The second is to implement the algorithms described in this article and conduct tests on metabolic networks in the literature for which biological (thermodynamic, kinetic, or regulatory) data are available. As incremental integration of filtering methods in the Double Description algorithm is not possible for most of the constraints (e.g., kinetic, regulatory), satisfiability\hyp{}based methods~\cite{Morterol2016, Mahout2020}, possibly extended by constraint solvers, will be investigated.

\bibliographystyle{abbrv}
\bibliography{biblio}

\end{document}

%% file: entete.tex
\usepackage[utf8]{inputenc}
\usepackage[T1]{fontenc}
\usepackage{hyphenat}
\usepackage{fullpage}
\usepackage{amsmath}
\usepackage{mathtools}
\usepackage{amsthm}
\usepackage{upgreek}
\usepackage[font=small,labelfont=bf]{caption}
\usepackage{amsfonts}
\usepackage{amssymb}
\usepackage[colorlinks=true, allcolors=blue]{hyperref}

\usepackage{color}
\usepackage{setspace}
\usepackage{float}
\usepackage{url}
\usepackage{xspace}

\newcommand{\df}{\text{ } \stackrel{\triangle}{=}\text{ }}

\newcommand{\fms}{{\tt FMs}\xspace}
\newcommand{\fvs}{{\tt FVs}\xspace}
\newcommand{\ex}{{\tt Ex}\xspace}
\newcommand{\msex}{{\tt msEx}\xspace}
\newcommand{\exvs}{{\tt ExVs}\xspace}
\newcommand{\exps}{{\tt ExPs}\xspace}
\newcommand{\evs}{{\tt EVs}\xspace}
\newcommand{\efvs}{{\tt EFVs}\xspace}
\newcommand{\efm}{{\tt EFM}\xspace}
\newcommand{\efms}{{\tt EFMs}\xspace}
\newcommand{\gm}{{\tt GM}\xspace}
\newcommand{\gms}{{\tt GMs}\xspace}
\newcommand{\egm}{{\tt EGM}\xspace}
\newcommand{\egms}{{\tt EGMs}\xspace}
\newcommand{\gvs}{{\tt GVs}\xspace}
\newcommand{\egvs}{{\tt EGVs}\xspace}
\newcommand{\gs}{{\tt GS}\xspace}
\newcommand{\gss}{{\tt GSs}\xspace}
\newcommand{\egs}{{\tt EGS}\xspace}
\newcommand{\egss}{{\tt EGSs}\xspace}
\newcommand{\Ts}{{\tt Ts}\xspace}
\newcommand{\FT}{{\tt FT}\xspace}
\newcommand{\FTs}{{\tt FTs}\xspace}
\newcommand{\co}{\textbf{C}}
\newcommand{\swndvs}{{\tt swNDVs}\xspace}
\newcommand{\mcs}{{\tt MCS}\xspace}
\newcommand{\mcss}{{\tt MCSs}\xspace}
\newcommand{\St}{\textbf{S}}
\newcommand{\A}{\textbf{A}}
\newcommand{\B}{\textbf{B}}
\newcommand{\C}{\textbf{C}}
\newcommand{\I}{\textbf{I}}
\newcommand{\ML}{\textbf{L}}
\newcommand{\MP}{\textbf{P}}
\newcommand{\MQ}{\textbf{Q}}
\newcommand{\cc}{\textbf{CC}}
\newcommand{\tc}{\textbf{TC}}
\newcommand{\kc}{\textbf{KC}}
\newcommand{\tkc}{\textbf{TKC}}
\newcommand{\rc}{\textbf{RC}}
\newcommand{\va}{\textbf{a}}
\newcommand{\vb}{\textbf{b}}
\newcommand{\vd}{\textbf{d}}
\newcommand{\e}{\textbf{e}}
\newcommand{\ck}{\textbf{k}}
\newcommand{\vct}{\textbf{v}}
\newcommand{\vl}{\boldsymbol{\lambda}}
\newcommand{\V}{\textbf{V}}
\newcommand{\w}{\textbf{w}}
\newcommand{\X}{\textbf{X}}
\newcommand{\mm}{\boldsymbol{\rho}}
\newcommand{\x}{\textbf{x}}
\newcommand{\y}{\textbf{y}}
\newcommand{\z}{\textbf{z}}
\newcommand{\kap}{\boldsymbol{\kappa}}
\newcommand{\alp}{\boldsymbol{\alpha}}
\newcommand{\Lz}{\textbf{Z}}
\newcommand{\vc}{\textbf{c}}
\newcommand{\ts}{\textbf{ts}}
\newcommand{\rs}{\textbf{rs}}
\newcommand{\0}{\textbf{0}}
\newcommand{\1}{\textbf{1}}
\newcommand{\LX}{\textbf{lnX}}
\newcommand{\Lx}{\textbf{lnx}}
\newcommand{\Irr}{\mathcal{I}}
\newcommand{\LC}{\textbf{LC}}
\newcommand{\ILC}{\textbf{ILC}}
\newcommand{\LK}{\textbf{ln}\hat{\textbf{K}}_\textbf{{eq}}}
\newcommand{\R}{\mathbb{R}}